# Main Manuscript for

# A landscape-level pangenomic framework reveals both adaptation and vulnerability in a secretive bird

Jong Yoon Jeon[1], Natalie M. Allen[1], Audrey J. Heckel[2], Alberto Macías-Duarte[3], René Jesús Toscano-Meléndrez[4], Jesús Raúl Martínez-Sandoval[5], Angel Montoya[6], John McLaughlin[7], J. Andrew DeWoody[1,8*]

[1]Department of Forestry and Natural Resources, Purdue University; West Lafayette, Indiana, USA.

[2]Department of Sustainability Engineering and Environmental Engineering, Purdue University; West Lafayette, Indiana, USA.

[3]Cuerpo Académico de Recursos Naturales, Universidad Estatal de Sonora; Hermosillo, Sonora, Mexico.

[4]Maestría en Ciencias Ambientales, Universidad Estatal de Sonora; Hermosillo, Sonora, Mexico.

[5]Programa Académico de Ingeniero en Mecatrónica, Universidad Estatal de Sonora; Hermosillo, Sonora, Mexico.

[6]Las Cruces, New Mexico, USA.

[7]Upland Game Bird Program, Texas Parks & Wildlife Department; Lubbock, Texas, USA.

[8]Department of Biological Sciences, Purdue University; West Lafayette, Indiana, USA.

*J. Andrew DeWoody

**Email:** dewoody@purdue.edu

**Author Contributions:** Conceptualization: JYJ, AM-D, JM, JAD; Methodology: JYJ, NMA, AJH; Investigation: AM-D, AM, RJT-M, JRM-S, AM, JM; Visualization: JYJ, NMA; Funding acquisition: AM-D, JM, JAD; Project administration: AM-D, JM, JAD; Supervision: JAD; Writing – original draft: JYJ, NMA, AJH; Writing – review & editing: JYJ, NMA, AJH, AM-D, AM, JM, JAD

**Competing Interest Statement:** Authors declare that they have no competing interests.

**This PDF file includes:**

Main Text
Figures 1 to 6

# Abstract

Structural genetic variants play key roles in evolution, but their contributions to adaptation have never been considered in a conservation context across the range of a species. The Montezuma quail (*Cyrtonyx montezumae*) is a ground-dwelling bird inhabiting arid and montane habitats from southern Mexico to the southwestern United States, and it provides an opportunity to address this gap as habitat degradation, fragmentation, and climate flux threaten isolated populations. We sampled Montezuma quail across most of their geographic range, constructed a species-wide pangenome, and integrated the species’ genomic diversity with phenotypic and environmental data in a landscape-level assessment of adaptation and conservation. We identified genomic and environmental signatures of local adaptation driven primarily by winter climate and secondarily by climate variability. Patterns of adaptive variation, population structure, and genomic diversity support a historical range expansion in a ring-like fashion consistent with the central–marginal hypothesis and glacial refugia theory, whereby diversity was greatest in the core south of the species’ range and reduced in the peripheral north. Genomic offset analyses and forward-time simulations consistently indicate that isolated Central Texas populations are particularly vulnerable under multiple projected climate scenarios, and that potential translocations from populations with a similar adaptive profile may slow genomic erosion while reducing the risk of genetic swamping. Our results highlight the importance of structural variation in shaping adaptive potential and suggest that proactive genetic rescue could alleviate climate-associated risk in fragmented peripheral populations of this secretive bird.

# Significance Statement

Structural genetic variants such as chromosomal insertions, deletions, and inversions are known to underlie evolutionary adaptations, but have never been evaluated across a species’ entire range. We constructed the first range-wide pangenome, a catalog of the gene pool, to evaluate how such variants may influence conservation of the Montezuma quail (*Cyrtonyx montezumae*). Profiles of local adaptation, population structure, and phylogeography support a history of isolated glacial refugia and ring-like range expansion. Genomic and environmental predictions coupled with forward-time simulations indicated that peripheral populations are vulnerable to climate change. Proactive management (e.g., translocations) could alleviate genetic erosion in fragmented, peripheral populations of this bird. Our study demonstrates that structural variants are critical components of adaptive potential and genomic sentinels of sustainability.

# Main Text

## Introduction

Structural genetic variants (SVs), including insertions and deletions, represent a substantial yet underexplored source of genomic diversity in natural populations. By altering gene dosage, regulatory landscapes, and even genome structure, SVs often exert disproportionate influence on fitness relative to single nucleotide polymorphisms (SNPs) (1, 2). Such effects may be particularly important for conservation, where evolutionary resilience in the face of rapid environmental change depends on standing functional variation. Nevertheless, SVs remain sparsely characterized in non-model vertebrates for technical reasons such as reference bias and reliance on short-read data (3). Genome representations that integrate multiple haplotypes within a unified graph framework (4–6) offer an innovative path to overcome these technical limitations. Here, we explored the use of such graph-based pangenomes in linking structural variation with environmental adaptation and conservation forecasting (7, 8).

Adaptation to environmentally heterogeneous and fragmented habitats is especially consequential for philopatric species with limited dispersal capacity and strong climate dependence, where demographic isolation constrains evolutionary potential. The Montezuma quail (*Cyrtonyx montezumae*) is a cryptic ground-dwelling galliform distributed across arid and montane regions (9, 10) in Mexico and the southwestern United States (11). Peripheral populations in the US are often isolated, exhibit reduced SNP diversity, elevated inbreeding, and are subject to high genetic drift (12). Unknown, however, is whether these patterns arise from demographic history, intrinsic genomic features, local adaptation, their inherent site fidelity, or some combination thereof (12). The lack of genomic data from core populations in Mexico has prevented meaningful range-wide comparisons as well as the characterization of adaptive genomic variation, constraining conservation efforts (13). Across the >1000 km latitudinal range of the species, climatic gradients and habitat heterogeneity provide myriad evolutionary opportunities for adaptive evolution. Given the high winter mortality of Montezuma quail (14), we hypothesized that local adaptation would be shaped largely by environmental and climatic conditions.

Here we successfully integrate range-wide pangenomics, ecological niche modeling, adaptive landscape genomics, and forward-time eco-evolutionary simulations in a conservation framework (Fig. 1). By linking genome structure to population viability and the potential efficacy of genetic rescue, our framework positions structural variation—and the adaptive processes it underpins—as a central component of evolutionary resilience and conservation forecasting under global change, with broad applicability across taxa.

# Results

## A multi-haplotype pangenome reveals extensive structural variation

We assembled a high-quality linear reference genome (1.01 Gb composed of 287 scaffolds) for Montezuma quail with a N50 of 36.2 Mb and 98.7 % completeness (Supporting Information, table S1). An additional ten long-read genomes (20 assemblies), which span much of the species’ geographic range, also exhibited high contiguity and low fragmentation for their primary (mean length ≈ 1.04 Gb with mean N50 ≈ 7.50 Mb) and alternate (mean ≈ 0.89 Gb with mean N50 ≈ 1.08 Mb) assemblies (table S2). Building upon the reference genome, we constructed a graph pangenome that initially totaled ~1.1 Gb (~10 % larger than the linear reference) and consisted of ~57 million nodes and ~78 million edges. After augmenting the pangenome with sequences from 91 short-read individuals, the graph expanded substantially to 2.02 Gb, comprising ~1.5 billion nodes and ~2.4 billion edges that reflect the deep standing structural diversity across the vast and diverse geographic range of the species.

Using this augmented pangenome, we identified 125,677 variant sites using ‘vg call’ (15). These sites included 77,727 multiallelic sites across all chromosomes except the W (which was excluded due to coordinate inconsistencies). Across all variant alleles, 98,948 were classified as insertions or deletions relative to the reference genome; inversions could not be reliably classified using this variant classification approach and therefore are not represented as a separate SV class. After stringent filtering, 30,165 high-confidence variants remained, primarily comprising 24,195 insertions (mean length 1,055 bp) and 4,792 deletions (mean length 351 bp), with the remainder consisting of 823 SNPs and 355 variants of unknown type (fig. S1, table S3). The predominance of insertions and deletions likely reflects differences in sequencing strategy and variant classification in our short-read-augmented approach compared with long-read-only approaches (2, 16). Insertion counts and density increased proportionally with chromosome length whereas deletion density was relatively uniform across chromosomes (fig. S2). GATK ‘HaplotypeCaller’ (17) identified 24,772,027 initial SNPs from the short reads mapped to our pangenome (including 595,704 multi-allelic sites and 2,762,736 indels), of which 358,984 remained after filtering.

## Climate adaptation based on structural variation is linked to functional and phenotypic variation

Adaptive variants are largely shaped by selection in response to local environmental pressures. Herein, we use the term ‘adaptive’ variants to describe the evolutionary history of chromosomal segments shaped by climate. Using a two-step PCAdapt-Redundancy analysis (RDA) approach for outlier detection (18, 19), we identified 550 (1.82%) environmentally-associated outlier variants among the filtered genome-wide SVs, while only 64 (0.02%) SNPs were identified as outliers (i.e., a ~9x difference between SVs and SNPs). Moreover, the SV-based RDA model was statistically significant, whereas the SNP-based model was not. Thus, we focus here on SV-based results (see Supporting Information for outlier SNP-based results). Of the 550 SVs, >95% (n = 526) were insertions and deletions (373 and 153, respectively; fig. S3, table S3). Winter-related climatic variables—the coldest and driest seasonal conditions—and seasonality emerged as consistent drivers of adaptive genomic differentiation across multiple analytical frameworks. RDA axes were primarily structured by driest-period climate, with driest-quarter mean temperature (Bio9) and driest-month precipitation (Bio14) loading strongly on RDA1, and warmest-month maximum temperature (Bio5) and Bio14 on RDA2 (fig. S4). Among the RDA models, mean diurnal range (Bio2) and temperature annual range (Bio7) were significant whether using structure-defined outliers from PCAdapt or environment-associated outliers from the two-step PCAdapt-RDA. This suggests that their association with SVs could be entangled with demographic structure. In contrast, Bio14 was significant only in the environment-associated outliers, indicating that its association with the SVs is specific to the environmental gradient rather than aligned with neutral processes. Across ecological niche modeling (ENM) and RDA, Bio14 and precipitation seasonality (Bio15) showed the strongest and most consistent associations (n = 200 and 144 associated outlier SVs, respectively), followed by Bio7 and driest-quarter mean temperature (Bio9) (fig. S4, table S4). Environment-associated outlier SVs were enriched on the largest autosomes and were significantly associated with key climatic predictors (Bio7, Bio14, Bio15; fig. S3), consistent with their importance in ecological niche modeling (table S4). The most outstanding variable (i.e., Bio14) was highly correlated with broader winter climate metrics (e.g., Bio17 and Bio19; table S4), reinforcing a coherent winter-climate signal.

Because environmental associations do not necessarily imply functional relevance, we examined whether outlier SVs were associated with phenotypic variation and functional annotation. Genotype–phenotype analyses further linked these environmentally associated SVs to plumage variation that is locally adaptive (20). Multiple analytical frameworks including RDA, univariate multiple regression, and partial least squares (PLS) independently confirmed this genotype–phenotype association. Plumage lightness (L*) showed the strongest association with the primary genotype axis derived from outlier SVs (RDA1 loading = 1.067; PLS $r = 0.61$, permutation $p = 0.001$; Supporting Information). Together, these patterns suggest that adaptive SV-based genomic variation and plumage differentiation are organized along the same climatic gradients, consistent with climate-mediated phenotypic divergence (20).

We characterized candidate SVs by functional annotation, gene ontology enrichment, and window-based selection scans that contrasted the two most adaptively diverged clusters (Mexico-wide vs. Central Texas + Coahuila; see below). Functional annotation showed that 295 of the 550 candidate adaptive SVs (53.6%) occurred within or near (within 5 kb of) genes, including 253 genic SVs (46.0%; 252 intronic and one 3′ UTR), whereas 255 (46.4%) were intergenic. Two variants were annotated in regions associated with mRNA splicing : a 125-bp deletion on chromosome 1 within a splice-donor region of the *CFAP47* gene (germane to sperm motility), and a 108-bp deletion on chromosome 6 within a splice region of *PIK3AP1* (involved in expression of the immune response). Seven GO terms, including "receptor tyrosine kinase binding" and "protein domain specific binding", were nominally significant ($p < 0.05$, uncorrected for multiple testing) in two complementary gene ontology enrichment tests both (table S5).

Among the genes flagged by either approach (n = 24), the environmental predictor most strongly correlated with each variant was most often driest-month precipitation (Bio14; 7 variants) or precipitation seasonality (Bio15; 6 variants), whereas variants assigned to temperature annual range (Bio7) showed the highest mean correlation ($r = 0.54$, versus 0.39 and 0.45 for Bio14 and BIO15; table S5). Three genes showed notable patterns in the window-based analyses (table S5). *CFAP47* showed elevated $F_{ST}$ (99.0th percentile) and LD (99.5th), with nucleotide diversity and Tajima's $D$ reduced specifically in the Central Texas + Coahuila cluster (2.7th and 1.5th percentiles) while remaining at or above background in the Mexico-wide cluster (29.9th and 99.0th percentiles). Inspection of the surrounding region showed that this contrast was localized: diversity in the Central Texas + Coahuila cluster was reduced by roughly half across ~200 kb centered near the variant (Chromosome 1: 109663964) and recovered on both flanks, whereas diversity in the Mexico-wide cluster was unaffected at the variant position, and Tajima's $D$ diverged in opposite directions between the two clusters (decreasing in the Central Texas + Coahuila; figs. S5–S8), a pattern consistent with localized, cluster-specific selection. The *CFAP47* variant, not *PIK3AP1*, was the only outlier SV located within a window classified as a cluster-specific sweep.

Although it did not meet our sweep criteria, chiefly because LD was unremarkable (68.2nd percentile), *KIDINS220* showed a similar but weaker pattern ($F_{ST}$ 99.3rd percentile; nucleotide diversity 28.3rd and 6.5th percentiles, Tajima's $D$ 23.7th and 6.3rd percentiles in the Mexico-wide and Central Texas + Coahuila clusters, respectively). *SHC3* showed high $F_{ST}$ (99.3rd) and LD (99.4th), but nucleotide diversity was reduced in both clusters (0.8th and 0.3rd percentiles), a pattern more consistent with background selection or reduced recombination than with cluster-specific selection; we note it here because Tajima’s $D$ diverged between clusters (0.4th percentile of Central Texas + Coahuila vs. 14.4th percentile of Mexico-wide).

*CFAP47* encodes a large cilia- and flagella-associated protein required for sperm flagellar assembly and has been implicated both in male infertility and in the respiratory phenotype of primary ciliary dyskinesia (21). Comparative genomic work in mammals found that *CFAP47* evolves under relaxed selection and is pseudogenized in hypoxia-tolerant lineages, which the authors interpreted as part of an integrated adaptive response to hypoxic environments (e.g., high altitudes) affecting both respiration and reproduction (22). Montezuma quail occupy sky-island habitats throughout their range, and although elevation was not itself among our environmental predictors, it covaried strongly with several bioclim variables (Bio1, Bio5, Bio6, and Bio10). Thus, a sweep at this locus is consistent with (though not diagnostic of) selection related to the respiratory demands of high-elevation environments.

Our window-based analyses identified two other genes that converge on a single signaling axis. *KIDINS220* (also known as *ARMS*) encodes a transmembrane scaffold protein for neurotrophin receptors (23), and its loss disrupts the integration of neurotrophin signalling during development (24). The *KIDINS220* variant was by far the most extreme RDA outlier of the three ($q = 1.1 \times 10^{-7}$; CFAP47 $q = 0.027$, SHC3 $q = 0.017$), correlated most strongly with precipitation seasonality (Bio15; $r = 0.50$; table S5). This variant was also among the leading contributors to the first principal component of outlier-SV genotypes used in genotype-phenotype analyses (rank 12), whereas the *CFAP47* and *SHC3* variants ranked 281st and 311th. *SHC3* encodes a neuron-specific adaptor that relays neurotrophin/Trk signals to the Ras/MAPK cascade (25) and modulates the neuronal stress response under hypoxia or oxidative stresses (26). Notably, the *SHC3* variant correlated most strongly with temperature annual range (Bio7; $r = 0.61$; table S5). This axis is directly relevant to thermal biology in birds: brain-derived neurotrophic factor (BDNF) in the preoptic/anterior hypothalamus is induced by both cold and heat exposure in chicks, and its knockdown during the critical period impairs the establishment of body-temperature control and degrades thermoregulatory performance later in life (27). Notably, all three genes highlighted here were assigned to climatic axes related to environmental variability (Bio7 for *CFAP47* and *SHC3*, Bio15 for *KIDINS220*). Consistent with this, *EZH2*, which fell within a sweep region detected by the window-based analysis but was not associated with any outlier SV, is the H3K27-specific histone methyltransferase whose knockdown disrupts thermoregulation establishment and inhibits *Bdnf* expression in the same system (28).

Three additional analyses corroborate the idea that our suite of outlier SVs underlie adaptation in Montezuma quail. First, the proportion of deleterious variants (as an indicator of genomic load) across individuals was nil in outlier SVs (0 of n=550), next lowest in genome-wide SVs (mean = 0.00101), intermediate in genome-wide SNPs (mean = 0.00592) and highest in outlier SNPs (mean = 0.05819) (Fig. 2, tables S6–S9). The complete absence of predicted deleterious variants among outlier SVs is consistent with their adaptive significance, as deleterious mutations disrupting locally beneficial SVs should reduce fitness and be culled by purifying selection. The higher load of outlier SNPs may reflect deleterious variants hitchhiking with nearby selected sites, but load in outlier SNPs should be interpreted with caution given their small number (n = 64) relative to outlier SVs (n = 550). Second, this pattern was consistent across genetic populations examined (Central Texas + Coahuila, West Texas, and Mexico-wide; Fig. 2), suggesting that SVs are purged efficiently regardless of population size owing to their large fitness effects. Genome-wide genomic load (i.e., the deleterious proportion of SNPs and SVs) varied little across the range (0.0057–0.0060), was slightly lower in Chihuahua. The proportion of deleterious variants in outliers (SNPs only) was lower in Chihuahua and Central Texas and higher across Mexico. Genome-wide SV heterozygosity varied little with respect to geography (0.065–0.077 among sampled populations; table S10; Fig. 3). In contrast, heterozygosity at outlier SVs was markedly elevated in Texas (highest in Central Texas + Coahuila (0.242, 95% CI 0.190–0.304) and West Texas 0.172, 0.136–0.216)) relative to Mexican environments (0.049, 0.038–0.061; Fig. 3, table S10). This nonrandom pattern was not observed at genome-wide SVs and is consistent with selection acting on outlier SVs, suggesting greater adaptive potential in Texas populations (particularly Central Texas). Third, the site frequency spectrum of the outlier SVs clearly deviated from the neutral pattern observed at genome-wide SVs (fig. S9). Collectively, these results support a winter-driven adaptation framework in which SVs strongly contribute to polygenic responses linking climate, genomic differentiation, phenotypic variation, and functional relevance across the species’ range.

## SVs define a major east–west adaptive axis and reflect a ring-like northward expansion

As expected by population genetics theory, the inferred SV-based adaptive structure differs from genome-wide neutral patterns. Principal component analysis (PCA) of genome-wide SNPs and SVs, together with admixture analyses (K = 2; fig. S10), primarily separated northern (Texas and Coahuila) populations along neutral axes (Fig. 4**A**–4**C** and 4**E**). Outlier SVs further separated the northern cluster, representing three distinct clusters: Central Texas + Coahuila, West Texas, and the remaining Mexican individuals (Fig. 4**F**). Individual heterozygosity (range 0.00153–0.00244; mean of 0.00191) declined from south to north, with the lowest values in the northeastern periphery (i.e., Texas; Fig. 4**D**, table S10). The decoupling of neutral and adaptive genomic structure indicates that the observed spatial patterns of local adaptation are unlikely to be explained by genetic drift alone but rather by virtue of natural selection.

The two significant RDA axes revealed a pronounced east–west gradient in the putative adaptation landscape, with the most distinct profiles identified at the northeastern regions (Fig. 4**G**–4**J**). Individuals near the eastern and western extreme of the species’ geographic range were (according to RDA1) the most differentiated from those near the center of the species’ geographic range. The central Texas and southeastern Mexico (near Hidalgo and Tlaxcala) samples comprised an “eastern” adaptive regime, whereas the mountains in western Mexico (the Sierra Madre Occidental) formed a contrasting “western” regime, with Arizona, New Mexico, and West

Texas exhibiting intermediate profiles (according to RDA2). Notably, the adaptive genomic structure observed in Central Texas, a region with the lowest genetic diversity and where genetic drift is expected to be strong (12), was also detected southward into southeastern Mexico where genetic diversity is highest. When population structure was not considered, the eastern and western adaptive regimes were less distinct, forming a more continuous spatial pattern across the range (fig. S11). Collectively, the spatial distribution of heterozygosity and adaptive landscape profiles are consistent with a ring-like, northward geographic expansion of Montezuma quail populations over evolutionary timescales (12).

## Climate change threatens peripheral persistence, but targeted genetic rescue mitigates genomic erosion

Climate change can generate genomic mismatch between locally adapted populations and their future environments. Across three genomic offset approaches (RDA, Generalized Dissimilarity Modeling, and Gradient Forest) (19, 34, 35), the Central Texas region consistently exhibited the greatest predicted mismatches between future environmental conditions and contemporary genomic composition at the adaptive outlier SVs (Fig. 5, figs. S12–S15). As expected, projected mismatches intensified under the most extreme climate scenario (SSP585) compared to the most moderate scenario (SSP126). Reverse-offset analyses (36) further indicate that Central Texas will likely experience high genomic mismatch, but also suggest that conservation translocations could facilitate evolutionary rescue if sufficient adaptive variation is introduced (figs. S12–S15).

To test whether projected climate risks translate into demographic consequences, we conducted forward-time simulations. Under both extreme and moderate climate scenarios, spatial demographic simulations using Geonomics (37) predicted that populations will increasingly shift towards the northwestern frontier where habitats remained relatively stable and connected. In contrast, southern and eastern regions—including Central Texas—retained few or no individuals through time (figs. S16–S17). Landscape genomic simulations using SLiM (38) similarly predicted the rapid loss of Central Texas and southern Mexico individuals, with Chihuahua emerging as the southernmost persistent region. Over time, heterozygosity declined and the genomic fraction in runs of homozygosity ($F_{\text{ROH}}$) increased due to drift and inbreeding (fig. S18). Both potential and realized loads also increased (figs. S19–S20), consistent with drift increasing the number of deleterious variants while elevating their homozygosity (due to inbreeding) in small populations. Notably, potential load increased markedly more under both climate change scenarios than under the baseline scenario (fig. S19). These simulations demonstrate that environmental unsuitability and constraints on dispersal jointly heighten extinction risk in peripheral populations.

To evaluate whether assisted gene flow conducted once annually for three consecutive years could alter trajectories in Central Texas, we examined seven genetic rescue scenarios, each replicated ten times: a no-rescue baseline, and translocations of 50, 100, or 200 individuals from either New Mexico (for practical reasons) or from Southeastern Mexico (the region with the highest heterozygosity and the adaptive profile most similar to Central Texas; Fig. 4). Heterozygosity declined over time across all scenarios and all measures (Fig. 6 and fig. S21). Translocations from New Mexico produced rapid increases in heterozygosity across the genome that scaled with the number of translocated individuals and persisted above the no-rescue baseline (with 200 individuals, +3.9% at year 10 and +2.3% at year 100 relative to the baseline; [table S summary]). Southeastern Mexico translocations yielded more limited increases (≤1.3% at year 10) that were largely indistinguishable from the baseline by year 100, and they did not increase the length-weighted heterozygosity of all SVs (including outlier SVs), either, unlike New Mexico translocations (Fig. 6 and fig. S21). Heterozygosity at outlier SVs only did not increase in any rescue scenario ([Fig. 6]). This was expected for Southeastern Mexico donors, whose outlier SV genotypes were drawn from Central Texas allele frequencies, and is consistent with selection against New Mexico alleles at these sites (see below). The smaller heterozygosity gain from Southeastern Mexico, despite higher donor ancestry than in the New Mexico scenarios, suggests that Southeastern Mexico haplotypes differ less from Central Texas at the sampled variant sites. Across rescue scenarios and ROH length classes, $F_{ROH}$ declined sharply following translocation and then gradually increased over time (Fig. 6 and fig. S22). The reduction in $F_{ROH}$ scaled with the number of translocated individuals and diminished over time ($F_{ROH\ >1\ Mb}$ with 200 individuals: −8 to −9% at year 10 and −2 to −3% at year 100; table S13). It was slightly larger for Southeastern Mexico, in proportion to its higher donor ancestry; with 50 individuals, the reduction was small and had largely disappeared by year 100.

We further tracked donor ancestry proportion in the recipient (i.e., Central Texas) population as an indicator of genetic swamping following rescue events. Donor ancestry peaked after the third translocation (0.03–0.14), declined by about 40% by year 20 as migrant-derived genomes were selected against, and then stabilized (Fig. 6 and fig. S23). At year 100, donor ancestry remained below 0.1 for both donors (0.014–0.075; table S13), indicated no genetic swamping. Southeastern Mexico scenarios retained more donor ancestry because more migrants survived their first year in Central Texas, reflecting their higher genetic fitness in the Central Texas environment (0.63 vs. 0.57 relative to the Central Texas baseline; table S14). Donor ancestry at outlier SV sites closely tracked genome-wide ancestry in Southeastern Mexico scenarios but was lower in New Mexico scenarios (e.g., 0.056 vs. 0.060 at year 100 with 200 individuals; table S13), consistent with selection against New Mexico alleles at locally adaptive loci.

Because all deleterious variants were located at genome-wide variant sites (outlier SVs were assigned no deleterious effects), we report potential and realized loads for these sites. Their patterns differed between variants of high and low selection intensity (figs. S24, S25). Potential load of high-impact variants declined by ~20% over 100 years in all scenarios, consistent with purging in the small recipient population, and translocations raised it only slightly (≤2%) above the no-rescue baseline. Potential loads of moderate- and low-impact variants, which together dominated total load, declined only slightly over 100 years in all scenarios (by <5% without rescue) and differed little between rescue and no-rescue scenarios (<0.5%). Realized load of high-impact variants declined over time in all scenarios (by ~11% over 100 years without rescue), consistent with purging of homozygous high-impact variants, and did not differ consistently between rescue and no-rescue scenarios. Realized load of moderate- and low-impact variants, and thus total realized load, was reduced by translocations from New Mexico (e.g., −1.5% at year 10 with 200 individuals) but not from Southeastern Mexico. The inbreeding load declined over time in all scenarios (by ~9% over 100 years without rescue) but tended to remain slightly higher with translocations than in the baseline, most clearly with 200 individuals from New Mexico (+2.4% at year 10) (fig. S26). Relative genetic fitness increased over time in all scenarios as deleterious variants were purged (by 27% over 100 years without rescue), and translocations slightly reduced it (by 2–3% at year 10 with 200 individuals; fig. S26). In New Mexico scenarios, this reduction arose from the local-adaptation component, because donor alleles at outlier SVs were maladapted to the Central Texas environment, whereas the deleterious-load component remained similar to the no-rescue baseline; the reduction diminished by year 100 (−1.5%) as these alleles were removed. In Southeastern Mexico scenarios, it arose from the deleterious-load component, whereas the local-adaptation component was unchanged by design, and it persisted to year 100 (−2.9%). Thus, translocations from New Mexico reduced the homozygosity of numerous weakly deleterious variants. Translocations from both donors also introduced strongly deleterious recessive variants that increased the inbreeding load, and those from New Mexico also introduced locally maladapted alleles. These could reduce fitness following translocation (i.e., outbreeding depression) and contribute to future inbreeding depression (e.g., 39). Because deleterious variants were identified relative to a reference genome derived from a Central Texas individual, the deleterious load carried by donors is likely overestimated (see Discussion).

## Discussion

Our results establish structural variants as central drivers of local adaptation, genomic load, and conservation vulnerability in Montezuma quail—contributions that would remain invisible under neutral, SNP-only frameworks. Winter climate emerges as the primary selective force linking genomic differentiation and phenotypic variation across the species’ range followed by climate variability. Local climate adaptation (mediated by SVs) is biologically plausible given that selection is strong in New World quail, where significant winter weather events often lead to mass mortality (14). The idea that plumage lightness is mechanistically central to climate-mediated adaptation is consistent with previous phenotypic work (20). Unlike chromatic axes that reflect hue-based pigmentation, plumage lightness captures structural and condition-dependent properties—such as reflectance, wear and degradation—that are sensitive to oxidative stress and the energetic constraints of cold, dry winters (40–43). In Montezuma quail, cold and dry conditions appear to impose differential viability driven in large part by plumage variation (44, 45) and associated structural variants.

Landscape genomic patterns further illuminate phylogeographic processes. The south–north gradient of heterozygosity, together with the admixture and adaptation patterns (Fig. 4), are consistent with a historical ring-like expansion from southern Mexico via the Sierra Madre Oriental and Sierra Madre Occidental mountains (12). Eastern and western expansion routes were characterized by demographic and selective histories that are still reflected in the present-day adaptive regimes. These spatial genomic patterns align with the central–marginal hypothesis, whereby genetic diversity is highest in core populations and reduced toward peripheral populations which may harbor unique adaptive alleles. Elevated diversity in southern Mexico is also consistent with glacial refugia theory (46) and long-term persistence within the Mexican highlands, particularly the Trans-Mexican Volcanic Belt where climate-change velocity was slow during Pleistocene oscillations (47). Similar southern refugia have been documented in multiple montane taxa (47), supporting a scenario of rear-edge persistence followed by northward expansion. Together, these demographic and adaptive patterns contextualize the climatic inference and underscore the role of SVs in shaping large-scale environmental responses across the species’ range.

## Implications for conservation under climate change

Montezuma quail exhibit lower genomic diversity than most Galliformes (12, 48), implying limited adaptive potential. The IUCN’s Green Status framework, designed to evaluate the viability and functional status of a species, can be refined based on genomic metrics such as heterozygosity (49). After correction for genomic diversity using a mean heterozygosity of 0.00191, the Green Score of Montezuma quail is 0.131. This means that Montezuma quail retains only ~13% of the genomic diversity observed in non-threatened birds from the same taxonomic family, far from full ecological recovery. Multiple lines of evidence (genomic offset projections, ecological niche forecasts, spatial demographic simulations, and landscape genomic simulations) consistently converge on two conclusions: (1) climate change is expected to reduce habitat suitability and increase genomic mismatch across the species’ range, threatening marginal populations in particular; and (2) the Central Texas population emerges as a pronounced vulnerability hotspot that may not persist without intervention.

Importantly, Central Texas harbors higher adaptive potential and a distinct SV-mediated adaptive signature. This pattern may reflect either a legacy of historical northward expansion and/or continued strong natural selection, despite pronounced genomic erosion (50). Its loss would therefore represent not merely demographic contraction but erosion of unique adaptive variation within the species. At the same time, its geographic isolation, combined with the species’ limited dispersal capacity, restricts natural gene flow. Although translocations can rescue populations genetically, our simulations suggest that their benefits and risks depend also on the donor gene pool and on the scale. A genomically divergent donor population like New Mexico could maximize genetic gains but at the cost of potential outbreeding depression, introducing alleles that are maladapted to the recipient environment at adaptive loci and reducing local adaptation for decades while these alleles are gradually purged. In contrast, a donor population with a more similar adaptive profile, such as Southeastern Mexico, may provide smaller genetic gains in heterozygosity but similar reductions in inbreeding while better preserving the locally adapted genomic composition of the recipient population. In both cases, donor ancestry remained low (<0.1) and genetic swamping was not observed. The genetic benefits scaled with the number of translocated individuals but diminished over subsequent decades, suggesting that translocations should be periodically reassessed and repeated as needed. Moreover, because donors can introduce strongly deleterious recessive variants that the small recipient population is purging, the genomic load of a source population should be considered alongside its genomic diversity (39). These findings highlight a fundamental management trade-off: mitigating genomic erosion through assisted gene flow while preserving adaptive distinctiveness.

## Adaptive structural variation as an essential component of conservation genomics

More broadly, our results demonstrate that assessments based solely on neutral diversity or SNP-based metrics risk overlooking critical components of both adaptive potential and extinction vulnerability. Structural variants accounted for the vast majority of environmentally associated loci, disproportionately shaping not only adaptive genomic structure but also genomic load patterns and climate-mediated phenotypic variation—proxies both closely tied to fitness (51)—and drove rescue dynamics in forward-time simulations. Ignoring such variation could therefore underestimate both vulnerability and rescue potential under climate change. Collectively, our study indicates that the integration of SVs into conservation frameworks will be essential for accurately forecasting persistence and designing effective intervention strategies. Our integrative pangenomic approach, linking genome structure to population viability and genetic rescue efficacy, provides a general framework that has substantial advantages in evaluating the landscape of adaptive genomic characteristics and guiding conservation strategies in a rapidly changing world.

## Limitations

Several limitations should be considered when interpreting our results. SVs were identified using a single variant-calling approach (‘vg call’), and inversions could not be reliably characterized due to technical limitations of the variant caller. Furthermore, genotype–environment associations do not establish a causal role in adaptation in the absence of direct fitness data. Functional interpretations are primarily based on previously characterized gene functions and pathways, and candidate genes were identified using percentile-based criteria rather than formal hypothesis testing. The relatively small sample size of the Central Texas + Coahuila cluster ($n = 10$) increases uncertainty in population-level diversity estimates. These results should therefore be viewed as testable hypotheses for future functional and fitness-based studies. In the rescue simulations, deleterious variants were identified relative to a reference genome from a Central Texas individual, so the deleterious load of donors, and thus the load-related costs of translocation, is likely overestimated. The costs of reduced local adaptation depend on the assumed selection strength, and the advantage of the chosen Southeastern Mexico donors assumes that they share the local adaptation of Central Texas. Because the simulations started from the sampled, partly imputed genotypes without new mutations, heterozygosity and FROH should be interpreted as relative measures among scenarios rather than compared directly with empirical estimates. Our genomic simulations nonetheless illustrate how various rescue scenarios can be explored and evaluated *in silico*. Until such simulations are groundtruthed, however, they should be viewed like the weekend’s weather forecast: useful for planning purposes, although almost certainly wrong to some degree.

Nevertheless, by integrating pangenomics, landscape ecology, population genomics, phenotypic analyses, and forward-time simulations, our study provides an interdisciplinary framework for linking genomic variation to contemporary and future climate adaptation. This framework not only provides multiple lines of evidence for candidate adaptive SVs but may also offer a useful approach for translating increasingly available pangenomic resources into conservation applications.

# Materials and Methods

## Sample collection

Montezuma quail samples were collected from 2019–2024. Blood or tissue samples were stored in Longmire’s lysis buffer until sequencing. Detailed sample information, including sex and collection date, can be found in table S10 and PRJNA1085761, PRJNA1232374, PRJNA1232374.

## Long-read sequencing and pangenome construction

We used long-read sequencing to assemble a high-quality reference genome and construct a multi-haplotype graph pangenome. A single female Montezuma quail (sample ID F1298; collected in Central Texas by JM on 20 February 2023) was selected for the reference genome assembly (see Supporting Information Methods). Ten additional birds sampled across the species’ geographic range were sequenced for pangenome construction (Fig. 1).

For each individual, *de novo* assemblies were generated with hifiasm v0.19.8 (52) (using the –primary option) and redundant haplotigs were removed using purge_dups v1.2.6 (53). Assemblies were screened for contamination with Kraken2 v2.1.5 (54). Low-complexity regions were identified using WindowMasker v2.2.22 (55) and genomes were soft-masked with RepeatMasker v4.1.5 (56) with the “aves” repeat library. The Montezuma quail linear reference genome and the primary and alternate assemblies for all ten individuals were integrated into a graph pangenome using the “–pangenome” option in Cactus v2.7.0 (57).

## Short-read sequencing and variant detection

We used short-read data from 91 birds to capture species-wide genomic variation (Fig. 1; see Supporting Information Methods). Cleaned short reads were first mapped using ‘vg giraffe’ and quality-filtered using ‘vg filter’ of VG Toolkit v1.65.0 (4, 58). Individual graph alignment/map format (GAM) files were sorted and chunked for each chromosome. Next, the chunked GAM files of individuals were combined into a single GAM file per chromosome before integration with the corresponding chromosome of the graph pangenome.

Structural variants were called with ‘vg call’ (15) for each chromosome and each individual, then per-chromosome VCF files were concatenated for each individual. Variant size was capped at 100,000 bp to minimize technical artefacts associated with calling very large structural variants. Low quality variants were culled using vcftools v0.1.16 (59) (with options ‘--minQ 20 --mac 2 --min-meanDP 3 --max-missing 0.8’ and excluding loci with missing data proportion > 0.2) and vcfbub v0.1.0 (https://github.com/pangenome/vcfbub; with options ‘--max-allele-length 100000 --max-level 0’) before decomposing complex alleles with vcfwave v1.09 (60).

Single nucleotide variants were called with GATK4 ‘HaplotypeCaller’ (17) for each chromosome and each individual, then per-chromosome VCF files were concatenated for each individual. To do so, the previous GAM files were first filtered to remove secondary and ambiguous read mappings (with options ‘-r 0.90 -fu -m 1 -q 15 -D 999 -i --proper-pairs’). Filtered GAM files were projected to the reference path of the pangenome with pruning low-complex regions to generate final BAM files. Duplicate reads were marked using Picard ‘MarkDuplicates’ (https://broadinstitute.github.io/picard/).

## Adaptive landscape genomics

We identified adaptive genomic variants, with a stronger focus on SVs than SNPs, in a two-step process to resolve spatial adaptation across the species’ range. First, we used the dataset of 91 short-read individuals and R package ‘PCAdapt’ v4.4.1 (18) to detect outliers from PCA-based population structure. Linkage-disequilibrium (LD) had little effect on PCAdapt loadings notwithstanding a minor localized effect on PC4 (fig. S27), so the unpruned SV dataset was used to reduce false negatives. Second, using the adaptive SVs identified by PCAdapt from the same 91 individuals, we further screened adaptive variants with RDA implemented in the R package ‘vegan’ v2.7-2 (61) as a genotype-environment association approach. Outlier variants were identified using a q-value threshold of 0.05 in both PCAdapt and RDA to account for multiple testing within each analysis. The final outlier set comprised 550 loci: 373 insertions, 153 deletions, 18 single-nucleotide variants and 6 multi-nucleotide variants. Because the SNVs and MNVs arise as by-products of decomposing complex structural bubbles rather than as independently ascertained point mutations, and because they are physically embedded within structurally variable regions, we refer to the full set as structural variants (SVs) throughout while reporting the exact composition here. Bioclimatic (CHELSA-climatologies) (62) and topographic variables (i.e., elevation, aspect, and slope; USGS EarthExplorer) (63) served as environmental variables. Individuals with > 20 % missing data and loci with > 10 % missing data were removed. To comply with the requirements of the R packages, missing data were imputed using ‘estim_ncpPCA’ and ‘imputePCA’ functions from the R package ‘missMDA’ v1.20 (64).

We tested various models and, based on its higher adjusted $R^2$, proceeded with a partial RDA model controlling for the population genetic structure and geographic locations (table S11). Outlier SVs were identified using ‘rdadapt’ function (19) ($q$-value <0.05). The significance of these outlier variants' environmental association was assessed against a null distribution built from random sets of the same size. Specifically, we drew 550 loci at random from the initial outlier sets (PCAdapt-based), fitted the same partial RDA models, and recorded the adjusted $R^2$. Repeating this 1,000 times yielded a null distribution of adjusted $R^2$ values, against which the observed adjusted $R^2$ of the final outlier set was compared to derive an empirical p-value ($p = 0.001$). The correlation between environmental variables and SVs was calculated using the ‘cor’ function in R v4.2.2 (65). A landscape of adaptive profiles was generated using the ‘adaptive_index’ function (19) (‘method = loading’) based on RDA1 and RDA2, the only two significant axes.

Genomic offset was estimated under the SSP126 and SSP585 climate change scenarios, which represent the most moderate- and extreme-case projections, respectively. We used three different approaches: RDA; generalized dissimilarity modeling (GDM v1.6.0-7) (34) based on genetic distances among individuals measured in PC space across loci; and Gradient Forest (GF v0.1-37) (35). We used GDM and GF to estimate reverse genomic offset (36), the lowest possible genomic offset at each location assuming unlimited individual movement. Whereas genomic offset quantifies the mismatch between contemporary genomic composition and the predicted future optimal composition, reverse genomic offset assesses whether genetic rescue could reduce projected mismatches at each location (36).

To assess the robustness of the inferred adaptive landscape, we repeated the RDA modeling procedure using genome-wide variants and using models that did not account for population structure, and compared the resulting spatial patterns with those inferred from outlier variants and population-structure-corrected models. We also repeated the full analytical pipeline using SNPs.

## Structural variant profiling

We compared the outlier SVs with genome-wide SVs to evaluate whether adaptive candidates show any enrichment or deviation from background patterns. Because vg call does not directly report SV types, SVs were classified and summarized post hoc using Truvari v5.3.0 (66). Insertions and deletions could be classified using this approach, whereas inversions could not be reliably identified and were therefore not separately characterized in this study.

As an indicator of genomic load, the proportion of deleterious variants was quantified for genome-wide SVs, outlier SVs, and SNPs. VEP v108.2 (67) was used to annotate and classify variants as modifier or as high-, moderate-, or low-impact. We then calculated (for each population) the proportion of deleterious variants, with high- and moderate-impact variants considered deleterious.

## Substantiating the adaptive significance of outlier SVs

Using the environment-associated (outlier) SVs, we assessed their adaptive significance through multiple independent approaches. These include genotype-phenotype association tests, functional annotation of the variants, and tests of local versus genome-wide signatures of selection.

First, we analyzed plumage phenotypes associated with local adaptation (20). We focused on the outlier SVs in males (n=28) to avoid confounding phenotypic variation due to sexual dichromatism. Each individual was photographed at 20 equiangular positions spanning 360° around the body (from ventral to dorsal views). Mean color per image was calculated across all pixels in CIELAB space ($L^*$, lightness; $a^*$, green–red opponent axis; $b^*$, blue–yellow opponent axis) and averaged across images to obtain per-individual mean color traits. Detailed phenotypic data collection procedures are described elsewhere (20).

To corroborate the biological relevance of the outlier SVs identified in our statistical analyses, we assessed genotype–phenotype associations using mean $L^*$, $a^*$, and $b^*$ as response variables (with body mass analyzed separately). To mitigate issues arising from the limited sample size (n = 28) relative to the number of genomic predictors, we performed PCA on the outlier SV genotype matrix and the first two ‘genotype’ PCs were retained as predictors. Climatic variables were similarly summarized by PCA of the bioclimatic dataset used in the genotype–environment RDA, retaining the first two ‘bioclim’ PCs. Neutral population structure was controlled using two SNP-based ‘structure’ PCs (see *Population structure and genomic diversity* section below).

We evaluated genotype–phenotype associations using three complementary approaches designed for small datasets: RDA (‘vegan’), multiple regression for each response trait, and partial least squares regression (R package ‘mixOmics’ v3.22) (68). We repeated the same procedures using SNPs and additional details can be found in Supporting Information Methods.

To further scrutinize functional annotation of the outlier SVs, we used two independent gene annotations. The primary annotation was the NCBI RefSeq annotation of *Cyrtonyx montezumae* (GCF_038088225.1-RS_2024_06). Because this annotation was produced using transcript and protein evidence from related species rather than conspecific RNA-seq, it is expected to model coding exons well but to underrepresent untranslated regions and non-coding transcripts. We therefore supplemented it with a second annotation derived from chicken (see below). Since our reference assembly was scaffolded with RagTag v2.1.0 (69) against *Coturnix japonica* chromosomes and the chicken W chromosome (see *Reference genome assembly and annotation section* in Supporting Information Methods), annotation coordinates were therefore transferred with ‘ragtag.py updategff’ using the scaffolding AGP file. The chicken annotation (NCBI Gallus gallus Annotation Release 106) was projected onto the scaffolded *C. montezumae* assembly with Liftoff v1.6.3 (70) using ‘-exclude_partial -polish’. Of 25,440 chicken genes, 20,910 (82.2%) were successfully lifted and 4,530 were unmapped.

Variant consequences, impacts, affected genes and transcript biotypes were predicted with VEP run against each annotation separately. The native annotation was treated as primary and the chicken annotation was used only to fill gaps (i.e. it was consulted for those SVs classified as intergenic under the native annotation). Of 255 such SVs, 73 overlapped a gene in the chicken annotation; of the 89 resulting SV-gene pairs, 40 involved non-coding transcripts, consistent with the expected underrepresentation of non-coding genes in an annotation built without conspecific transcript evidence. Where the two annotations disagreed at a locus already annotated natively, we did not substitute the chicken call. Where a chicken-derived consequence depended on transcript models, we gave precedence to curated RefSeq transcripts (i.e., NM_) over predicted models (i.e., XM_).

Overlaps between SVs and genes were computed with ‘bedtools intersect’ (v2.31.0; 70) for both the outlier set and the complete SV callset. For SVs not overlapping any gene, the nearest gene and the signed distance to it were obtained with ‘bedtools closest -D ref’. Because structural variants called against a scaffolded assembly can arise from the scaffolding process itself, we tested whether our candidate SVs fell near assembly gaps or contig boundaries beforehand. Gap coordinates were extracted with ‘seqtk cutN’ (v1.5; https://github.com/lh3/seqtk) and contig termini were taken from the scaffolding AGP file. No candidate SV fell within 1 kb of an assembly gap or a contig junction.

Additionally, we conducted gene ontology enrichment analyses based on the NCBI GO annotation file accompanying the *C. montezumae* RefSeq annotation. Because this file records only direct (leaf) annotations, terms were propagated to all ancestral terms using R package ‘GO.db' v3.20.0 (72). Enrichment was tested against a background of genes overlapped by the complete SV callset (n = 4,500) rather than all annotated genes, so that biases in SV detection — repeat content, mappability and assembly quality — are shared between foreground and background. The foreground comprised the 242 genes overlapped by outlier SVs. Two complementary tests were applied. The first, ‘GOseq’ v1.64.0 (73), corrects for gene-length bias by modelling the probability of a gene being in the foreground as a function of gene length, which is necessary here because SV overlap probability scales with target size. Another R package ‘topGO’ v2.64.0 (with the weight01 algorithm; 73) accounts for the hierarchical dependence among GO terms by discounting genes already explained by more specific child terms; it was run separately for the biological process, molecular function and cellular component ontologies with nodeSize = 10. For the comparison between the two methods, terms were restricted to those with at least 10 genes in the universe, matching the topGO node-size threshold, so that both methods were evaluated on the same set of terms.

Two candidate outlier sets were carried forward: (a) SVs whose predicted impact was LOW or higher under VEP annotation, and (b) SVs overlapping genes belonging to GO terms nominally significant ($p < 0.05$) in both GOseq and topGO. We then computed window-based statistics ($F_{ST}$, nucleotide diversity, and Tajima’s $D$) for the two most differentiated clusters: Mexico-wide (n = 66) and Central Texas + Coahuila (n = 10) using genome-wide SNPs. Because the clusters differ substantially in sample size, and because reduced within-population diversity mechanically inflates $F_{ST}$, diversity-based signals detected in the smaller cluster are interpreted conservatively. All diversity statistics were computed in 50-kb sliding windows with a 10-kb step using ANGSD v0.940 (75). To compute window-based LD, we estimated genotype likelihoods for all individuals jointly with ANGSD (see *Population structure and genomic diversity* section) and ran ngsLD v1.2.0 (75; with ‘--probs --max_kb_dist 50 --min_maf 0.05’) separately per chromosome. Because ngsLD returns pairwise values rather than window summaries, $r^2$ was subsequently averaged into the same 50-kb/10-kb windows used above. To make windows comparable, only SNP pairs separated by 1–10 kb were used, since $r^2$ depends strongly on physical distance and SNP density varies among windows; windows with fewer than 20 qualifying pairs were set to missing.

Windows were flagged as outliers relative to the autosomal background distribution (i.e., upper 5% and 1% for $F_{ST}$ and $r^2$; lower 5% and 1% for nucleotide diversity and Tajima's *D*), with their thresholds computed separately for each cluster. We computed all outlier thresholds and percentile ranks from autosomal windows only because the Z chromosome has an effective population size approximately three-quarters that of the autosomes (applied to Z-linked windows only for display). Windows combining elevated $F_{ST}$, elevated $r^2$, reduced nucleotide diversity, and reduced Tajima’s *D* were then manually inspected according to whether diversity was reduced in one cluster or both. Candidate outlier SVs were assigned the mean value of all overlapping windows and expressed as percentiles of the autosomal distribution. Lastly, site frequency spectra of all SVs and outlier SVs were generated using vcftools and visually compared to see if the outliers deviated from the neutral pattern.

## Population structure and genomic diversity

We analyzed population genetic structure and genomic diversity using SNPs, employing the genotype likelihood approach to account for low-depth alignments. Individual genome-wide SNP heterozygosity was estimated from BAM files using ANGSD based on the folded site frequency spectrum. Individual heterozygosity was interpolated across the species’ range using inverse distance weighting implemented in the R package ‘gstat’ v2.1-3 (77). Population structure was assessed with a PCA (using PCAngsd v1.10) (78) and admixture analysis (using NGDadmix v32 (79)) based on LD-pruned Beagle-format files. Ancestry coefficients were interpolated by kriging and visualized using the R package ‘tess3r’ v1.1.0 (80).

We analyzed SV-based population genetic structure using PCA (PCAdapt) for genome-wide and outlier SVs to compare patterns with SNP-based structure. SNPs are expected to reflect genome-wide evolutionary processes (e.g., drift and gene flow) whereas outlier SVs should more effectively capture signatures of selection (1, 3, 16). SV heterozygosity was estimated for genome-wide and outlier SVs per individual and cluster with a custom script, both unweighted and weighted by SV length. We obtained 95% confidence intervals from 1,000 bootstrap replicates resampling individuals and 100-kb genomic blocks (to account for linkage disequilibrium), shifting percentile intervals by the bootstrap bias. Heterozygosity at outlier SVs was compared with genome-wide SVs as a proxy for adaptive genetic diversity. Individual SV heterozygosity estimates, as well as the proportion of deleterious variants (see *Structural variant profiling*), were spatially interpolated using the same approach for SNP heterozygosity to compare their geographic patterns. Additional details are provided in Supporting Information Methods.

## Forward-time simulations of climate change

We conducted landscape simulations using Geonomics v1.4.8 (37) and SLiM v4.3 (38) to evaluate demographic and genomic trajectories under alternative climate scenarios. Forward-time, individual-based simulations were implemented in SLiM under a non-Wright–Fisher model with age structure and sex. Simulations consisted of a burn-in phase that spanned a number of generations (10 × the founding population size), followed by 120 generations to represent contemporary ecological timescales. Demographic and genomic parameters (genome architecture, mutation rate, recombination rate and selection coefficients) followed Mathur et al. (2023) (12). To ensure computational tractability, population size was scaled relative to contemporary estimates while preserving parameter ratios.

The main SLiM simulations were conducted in spatial dimensions (81), with habitat suitability and land availability rasters updated every 30 generations under projected climate scenarios (SSP126 and SSP585) and held constant under a baseline scenario (see Supporting Information Methods for ecological niche modeling). Carrying capacity and genomic parameters were scaled accordingly. Adaptive mutations were introduced following each environmental update to model climate-driven selection. Population and genomic metrics, including heterozygosity, $F_{ROH}$, and genomic load were tracked using custom functions modified from Robinson et al. (2022) (82). Additional details and implementation of Geonomics are provided in Supporting Information Methods. Detailed scripts are available at https://github.com/jyj5558/monq_adaptive_genomics.

## Genetic rescue simulations

Genetic rescue simulations were conducted in SLiM to evaluate the predicted response of the population of conservation concern (Central Texas) (12) to assisted gene flow from candidate donor populations. Southeastern Mexico and New Mexico were modelled as donor sources. Thirteen individuals from Southeastern Mexico (representing high heterozygosity and comparable adaptive profiles) and seven individuals (NCBI SRA No. SRR11514058–SRR11514061, SRR11514063–SRR11514065) (33) from New Mexico (for logistical feasibility) were used to initialize donor variation.

Simulations retained most of demographic and genomic parameters from the climate change SLiM simulation, except that landscape structure was removed, the recombination rate was set to $1 \times 10^{-8}$ per site within chromosomes and 0.5 between chromosomes, and mutation rate was set to zero to focus on standing variation. Population-specific carrying capacities were set to $10N_e$ (estimated using currentNe2 v1.0.1) (83). Empirical SNPs and SVs were initialized as standing genetic variation. Each empirical variant was assigned the fitness effect of its VEP impact class (high, moderate, or low), with fixed selection and dominance coefficients per class that were identical across populations; modifier variants were neutral. Outlier SVs were assigned additive fitness effects in the Central Texas environment proportional to the allele-frequency difference between Central Texas and the mean of the two donor populations ($s = 0.01\Delta p$). Southeastern Mexico donors were assumed to share local adaptation with Central Texas, so the outlier SV genotypes of translocated Southeastern Mexico individuals were drawn from Central Texas allele frequencies at each translocation. Population regulation was implemented via age-related mortality combined with carrying-capacity-based fitness scaling. We simulated a no-rescue scenario and translocations of 50, 100, or 200 randomly selected adults from each donor population in each of three consecutive years, and followed the recipient population for 100 years after the last translocation (10 replicates per scenario). Additional details are provided in Supporting Information Methods.

## Acknowledgments

Biological samples used in the study were collected under Texas Parks and Wildlife Department Scientific Permit SPR-0410-139 and under Scientific Collection Authorizations SGPA/DGVS/00787/21 (amended by SPARN/DGVS/09377/24), SGPA/DGVS/00363/22, SGPA/DGVS/05321/22 (amended by SPARN/DGVS/09398/24), SPARN/DGVS/02020/23 (amended by SPARN/DGVS/09396/24), SPARN/DGVS/10711/23 (amended by SPARN/DGVS/09402/24), SPARN/DGVS/11844/24, and SBRA/DGVS/01113/25 issued by the Dirección General de Vida Silvestre of Mexico. Samples collected in Mexico were imported into the U.S.A. with Wildlife Export Certificates No. 53424 and No. 54484 issued by Dirección General de Vida Silvestre of Mexico. Mexico samples were imported to the United States under USDA APHIS permit 639-23-361-30776.

We are grateful to the many professionals, academics, landowners, ranchers, falconers, hunters, and hunting guides in Mexico who generously contributed to the collection of specimens. We thank R. Rodríguez at the Universidad Estatal de Sonora. We also thank DeWoody Lab members (X. Guan, B. Kahner, G. Lamka, S. Kreling, A. Tyagi, and J.W. Bickham), as well as P. Schutz (Texas Parks and Wildlife Department) and L. Gibbs (The Ohio State University) for their feedback on an early version of this paper. We are grateful to A. Hernandez for his sequencing advice and K. Walden for assembly advice. D. Terasaki Hart kindly guided the use of Geonomics and updated the software for us. P. Ralph and J.S. Min provided practical advice on designing landscape genomic simulations within the SLiM framework. ChatGPT (OpenAI) was used to assist with grammar correction and language refinement of the initial manuscript draft written by the first author, but all subsequent revisions were conducted exclusively by the authors.

Funding was supported by U.S. Fish and Wildlife Service Award F22AF01479 (AM-D, JAD) and Texas Parks and Wildlife Department Contract CA-0004020 (AM-D, JAD). NMA is supported by a graduate research fellowship with the Rob & Bessie Welder Wildlife Foundation. This manuscript is designated as Welder Contribution Number 758.

## Data and code availability

Newly generated sequencing data (PRJNA1085761, PRJNA1232374, PRJNA1232374) and reference genome assembly (RefSeq GCF_038088225.1) are available in NCBI’s GenBank. Long-read-based graph pangenome and short-read-augmented graph pangenome data are available at https://purr.purdue.edu/projects/monqlangen (DOI: 10.4231/VFC3-JQ04)(84). All scripts used in the study are available at: https://github.com/jyj5558/monq_adaptive_genomics.

# Figures and Tables

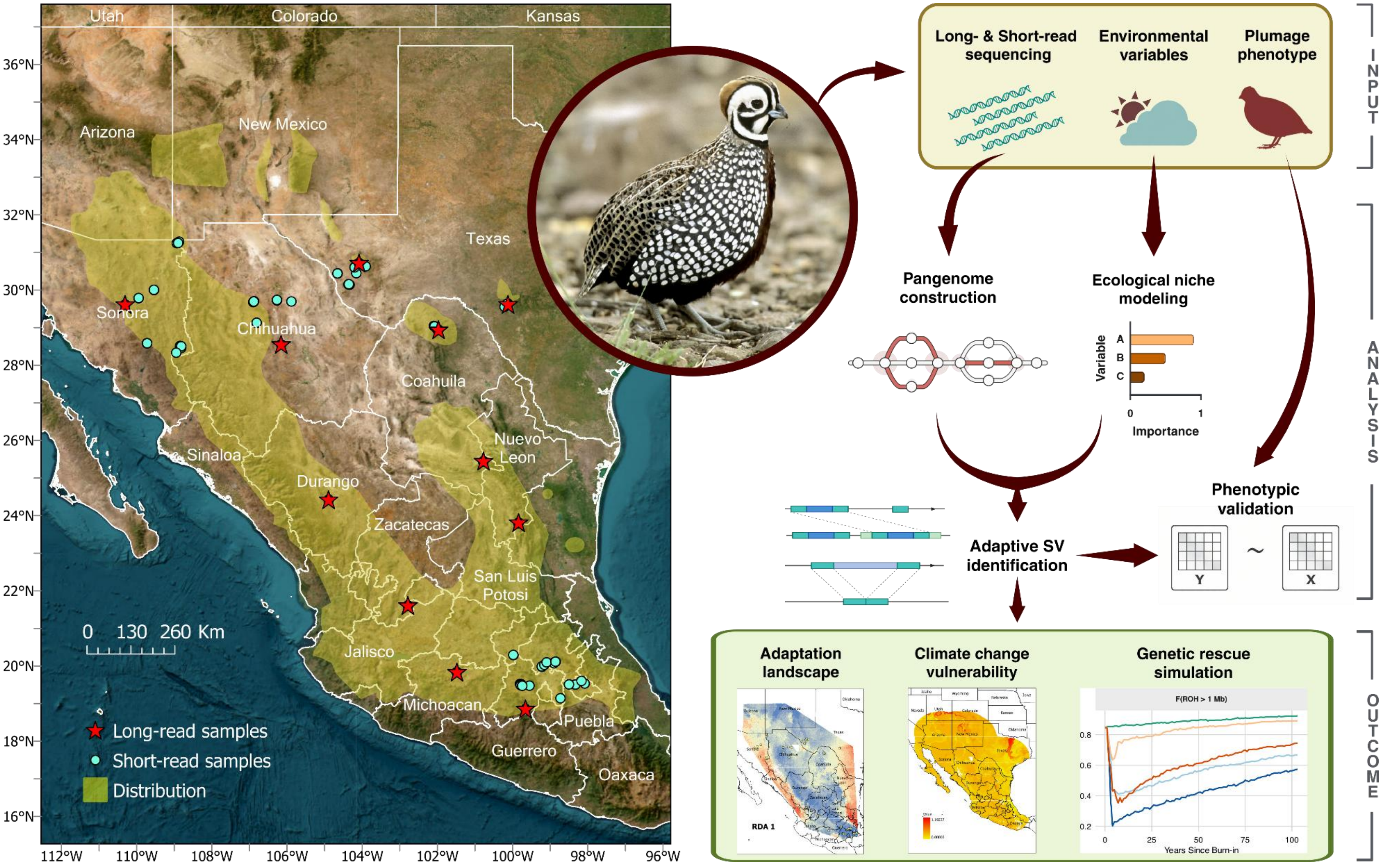

**Figure 1.** Overview of the analytical workflow and geographic distribution of sampled Montezuma quail across the species’ range (yellow shaded area denotes the estimated species distribution according to BirdLife International). Range-wide sequencing data were used to construct a pangenome and environmental variables from collection sites were used to model the species’ ecological niche, then identify key drivers of species occurrence. Genomic and ecological information were integrated to identify putatively adaptive outlier variants, which were validated using independently collected plumage data previously linked to local adaptation (20). These outlier variants were then used in downstream climate-change vulnerability analyses. Red stars and cyan points indicate sampling locations for long-read and short-read sequencing, respectively.

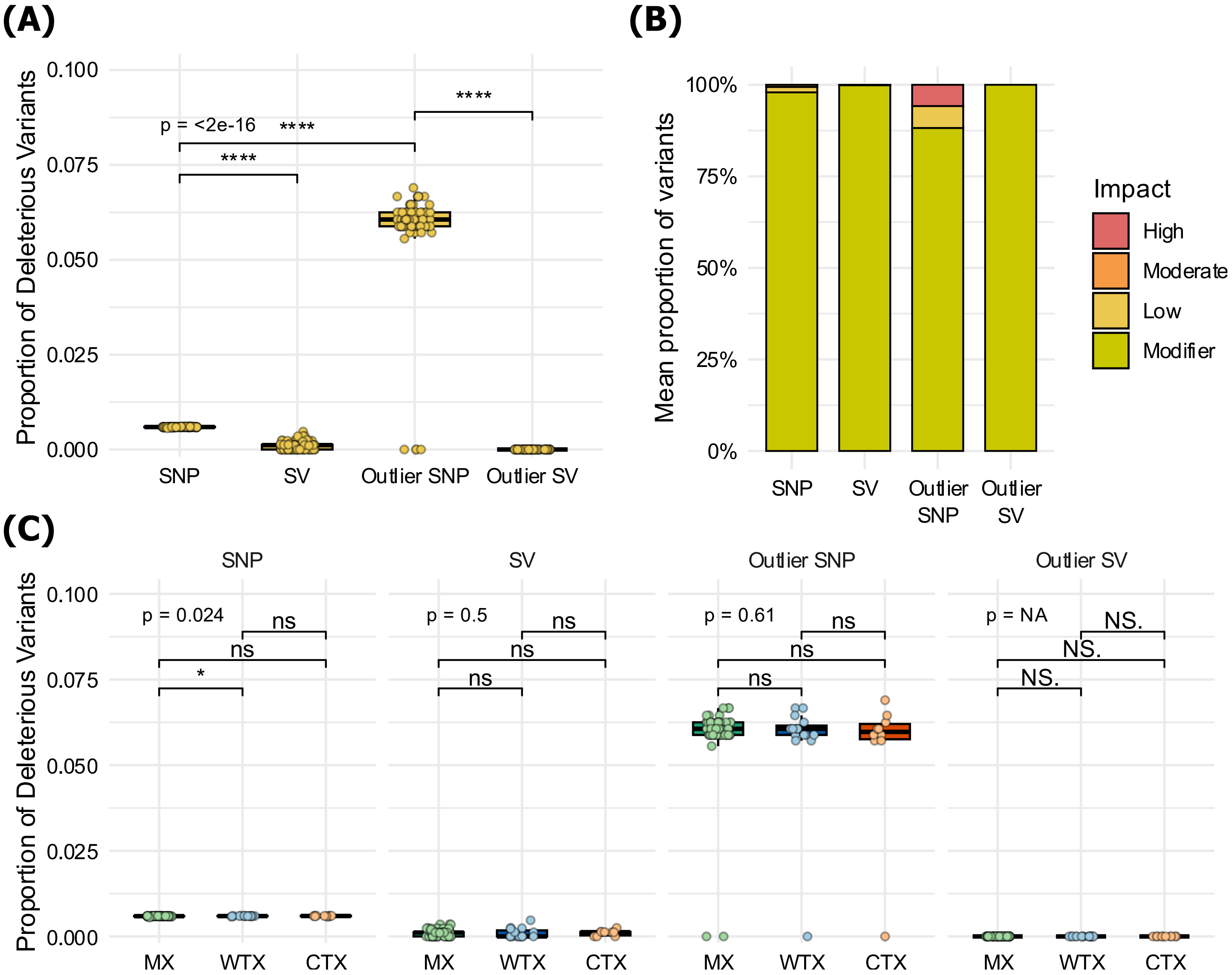

(A)
Proportion of Deleterious Variants
0.100
0.075
0.050
0.025
0.000
p = <2e-16
****
****
****
SNP
SV
Outlier SNP
Outlier SV
(B)
Mean proportion of variants
100%
75%
50%
25%
0%
SNP
SV
Outlier SNP
Outlier SV
Impact
High
Moderate
Low
Modifier
(C)
Proportion of Deleterious Variants
0.100
0.075
0.050
0.025
0.000
SNP
p = 0.024
ns
ns
*
MX
WTX
CTX
SV
p = 0.5
ns
ns
ns
MX
WTX
CTX
Outlier SNP
p = 0.61
ns
ns
ns
MX
WTX
CTX
Outlier SV
p = NA
NS.
NS.
NS.
MX
WTX
CTX

**Figure 2.** Proportion of deleterious variants across variant types, impact classes, and populations. (A) Proportion of deleterious variants by variant type. (B) Proportion of deleterious variants by predicted impact class. (C) Proportion of deleterious variants by population and variant type. Global differences were assessed using a Kruskal-Wallis test ($p$-values shown), followed by pairwise Wilcoxon rank-sum tests, with significance indicated by asterisks. Statistical comparisons between SVs and outlier SVs could not be performed because no deleterious variants were detected at outlier SVs due to prior purging. Outlier SVs and genome-wide SVs exhibit significantly lower proportions of deleterious variants than outlier SNPs and genome-wide SNPs, respectively, with smaller proportions of high-impact variants. Outlier SVs have the lowest proportion of deleterious variants in every population, consistent with more efficient purging of strongly deleterious mutations at putative adaptive loci.

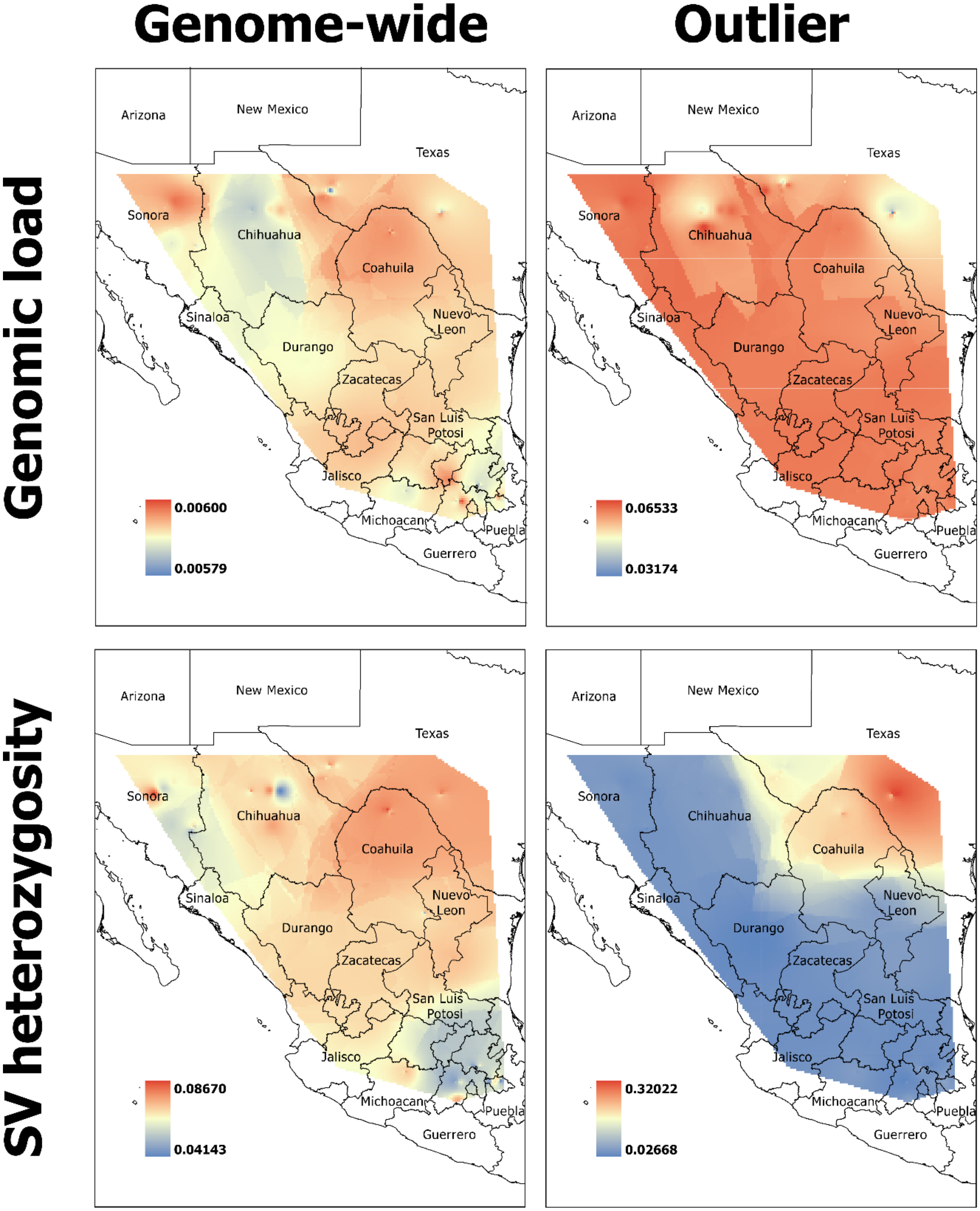

Genome-wide
Outlier
Genomic load
SV heterozygosity
Arizona
New Mexico
Texas
Sonora
Chihuahua
Coahuila
Sinaloa
Nuevo Leon
Durango
Zacatecas
San Luis Potosi
Jalisco
Michoacan
Puebla
Guerrero
0.00600
0.00579
Arizona
New Mexico
Texas
Sonora
Chihuahua
Coahuila
Sinaloa
Nuevo Leon
Durango
Zacatecas
San Luis Potosi
Jalisco
Michoacan
Puebla
Guerrero
0.06533
0.03174
Arizona
New Mexico
Texas
Sonora
Chihuahua
Coahuila
Sinaloa
Nuevo Leon
Durango
Zacatecas
San Luis Potosi
Jalisco
Michoacan
Puebla
Guerrero
0.08670
0.04143
Arizona
New Mexico
Texas
Sonora
Chihuahua
Coahuila
Sinaloa
Nuevo Leon
Durango
Zacatecas
San Luis Potosi
Jalisco
Michoacan
Puebla
Guerrero
0.32022
0.02668

**Figure 3.** Spatial patterns of genomic load (as indicated by the proportion of deleterious variants) and SV heterozygosity in Montezuma quail. Individual estimates were spatially interpolated across the sampled range. (Top left) Genome-wide proportion of predicted deleterious variants among SNPs and SVs combined. (Top right) Genomic load at outlier SNPs only; no predicted deleterious variants were found among outlier SVs due to prior purging. (Bottom left) Genome-wide and (Bottom right) outlier SV heterozygosity of all SV types, weighted by SV length. Each panel has its own color scale (red, high; blue, low). Across both load and heterozygosity, genome-wide estimates showed relatively little spatial variation across the landscape but outlier-based estimates revealed higher adaptive potential in Central Texas. Unweighted SV heterozygosity is given in table S10.

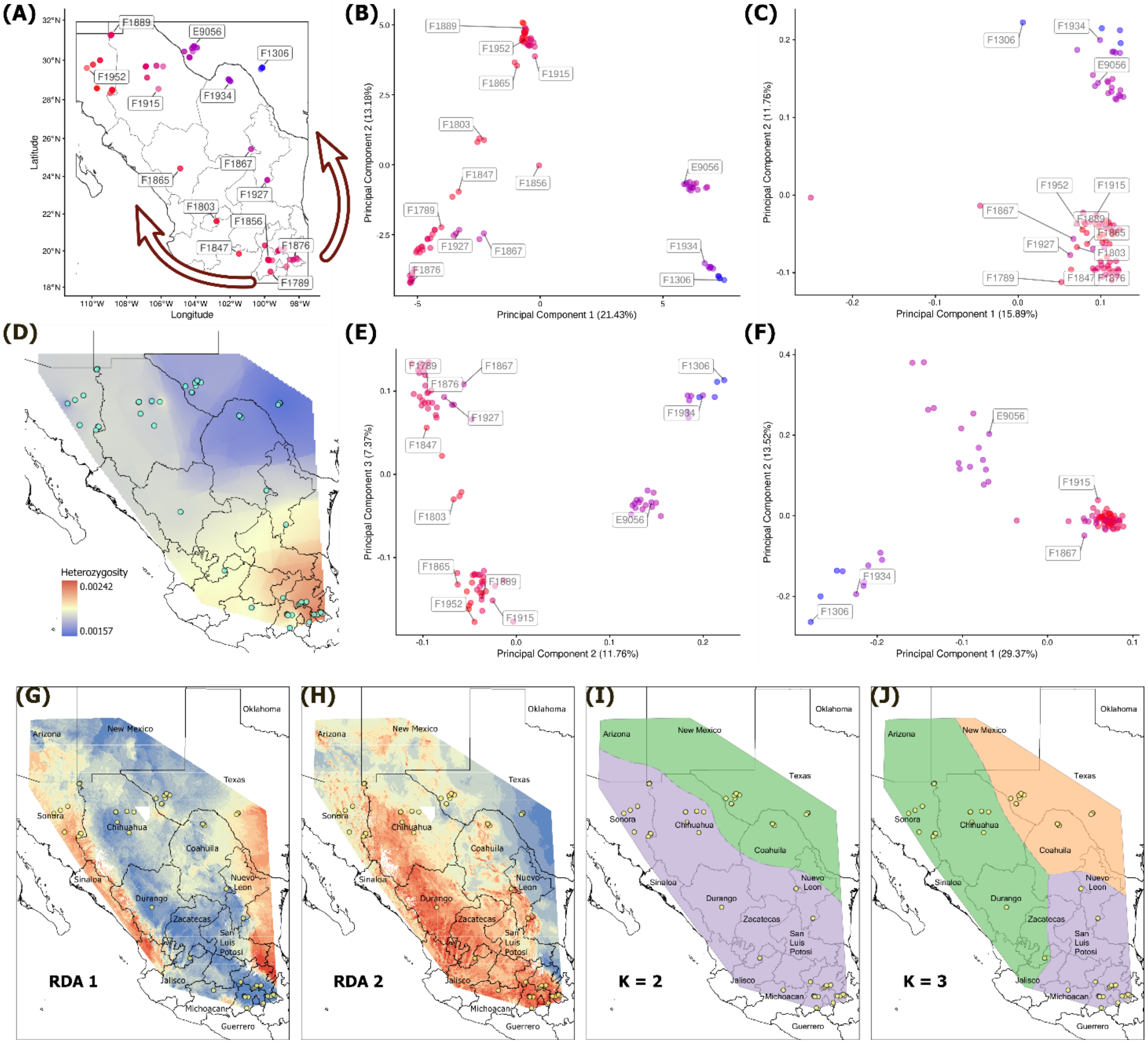

(A)
32°N
30°N
28°N
26°N
24°N
22°N
20°N
18°N
Latitude
110°W
108°W
106°W
104°W
102°W
100°W
98°W
Longitude
F1889
E9056
F1306
F1952
F1915
F1934
F1867
F1865
F1927
F1803
F1856
F1847
F1876
F1789
(B)
5.0
2.5
0.0
-2.5
Principal Component 2 (13.18%)
-5
0
5
Principal Component 1 (21.43%)
F1889
F1952
F1865
F1915
F1803
F1847
F1856
E9056
F1789
F1927
F1867
F1876
F1934
F1306
(C)
0.2
0.1
0.0
-0.1
Principal Component 2 (11.76%)
-0.2
-0.1
0.0
0.1
Principal Component 1 (15.89%)
F1306
F1934
E9056
F1952
F1915
F1867
F1889
F1865
F1927
F1803
F1789
F1847
F1876
(D)
Heterozygosity
0.00242
0.00157
(E)
0.1
0.0
-0.1
Principal Component 3 (7.37%)
-0.1
0.0
0.1
0.2
Principal Component 2 (11.76%)
F1789
F1867
F1876
F1927
F1847
F1306
F1934
F1803
E9056
F1865
F1889
F1952
F1915
(F)
0.4
0.2
0.0
-0.2
Principal Component 2 (13.52%)
-0.2
-0.1
0.0
0.1
Principal Component 1 (29.37%)
E9056
F1915
F1867
F1934
F1306
(G)
Oklahoma
Arizona
New Mexico
Texas
Sonora
Chihuahua
Coahuila
Sinaloa
Nuevo Leon
Durango
Zacatecas
San Luis Potosi
Jalisco
Michoacan
Guerrero
RDA 1
(H)
Oklahoma
Arizona
New Mexico
Texas
Sonora
Chihuahua
Coahuila
Sinaloa
Nuevo Leon
Durango
Zacatecas
San Luis Potosi
Jalisco
Michoacan
Guerrero
RDA 2
(I)
Oklahoma
Arizona
New Mexico
Texas
Sonora
Chihuahua
Coahuila
Sinaloa
Nuevo Leon
Durango
Zacatecas
San Luis Potosi
Jalisco
Michoacan
Guerrero
K = 2
(J)
Oklahoma
Arizona
New Mexico
Texas
Sonora
Chihuahua
Coahuila
Sinaloa
Nuevo Leon
Durango
Zacatecas
San Luis Potosi
Jalisco
Michoacan
Guerrero
K = 3

**Figure 4.** Spatial patterns of adaptive and neutral genetic structure in Montezuma quail across the species' range. (A) Geographic distribution of labeled samples, with colors encoding a blend of latitude and longitude to facilitate matching across panels and arrows indicating the inferred ring-like northward expansion. (B) Population structure inferred from genome-wide SNPs (PC1 vs. PC2). (C) Genome-wide SVs (PC1 vs. PC2). (D) Spatial interpolation of individual SNP heterozygosity (range: 0.00157–0.00242) across the study region. (E) Genome-wide SVs (PC2 vs. PC3). (F) Outlier SVs (PC1 vs. PC2). (G) Adaptive landscape pattern based on RDA Axis 1 (RDA1) with accounting for neutral genetic structure. (H) RDA Axis 2 (RDA2) with accounting for neutral genetic structure. (I) Neutral population structure based on $K=2$. (J) $K=3$. Genome-wide SNPs and SVs revealed broadly concordant population structure, particularly in panels (B) and (E), separating Texas and Coahuila from the remaining Mexican individuals; outlier SVs exhibited a distinct pattern, separating Central Texas + Coahuila, West Texas, and Mexico-wide individuals. The south-to-north decline in heterozygosity (D) is consistent with predictions of the central–marginal hypothesis. In (G-J), the depicted geographic range represents a minimum convex hull of occurrence records buffered by 5 km to approximate contemporary dispersal limits; distinct colors in (G-H) depict ten distinct categories of adaptation index values across the landscape (Jenks natural breaks for illustration), and in (I-J) reflect genome-wide population affinities.

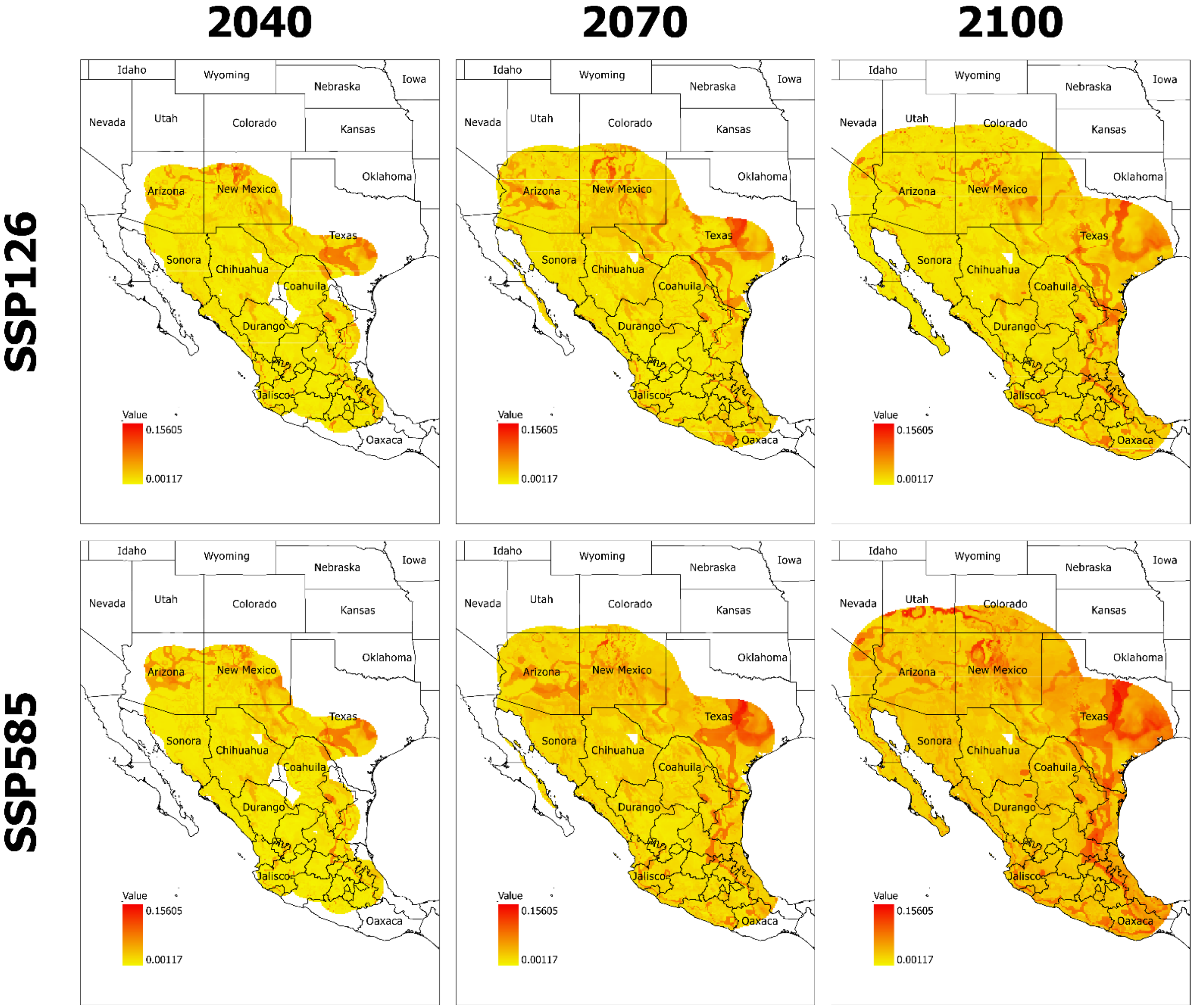

2040
2070
2100
SSP126
SSP585
Idaho
Wyoming
Nebraska
Iowa
Nevada
Utah
Colorado
Kansas
Oklahoma
Arizona
New Mexico
Texas
Sonora
Chihuahua
Coahuila
Durango
Jalisco
Oaxaca
Value
0.15605
0.00117

**Figure 5.** Projected local genomic offset using outlier SVs, derived from Gradient Forest (GF). Rows correspond to two climate scenarios: SSP126 (the most moderate scenario; top) and SSP585 (the most extreme scenario; bottom). Columns represent three future time periods: 2040 (left), 2070 (middle), and 2100 (right). The depicted geographic range at each time period reflects the maximum possible extent of the species given its dispersal capacity up to that time. Regardless of the scenario, Central Texas faces increasing genomic mismatches in the future.

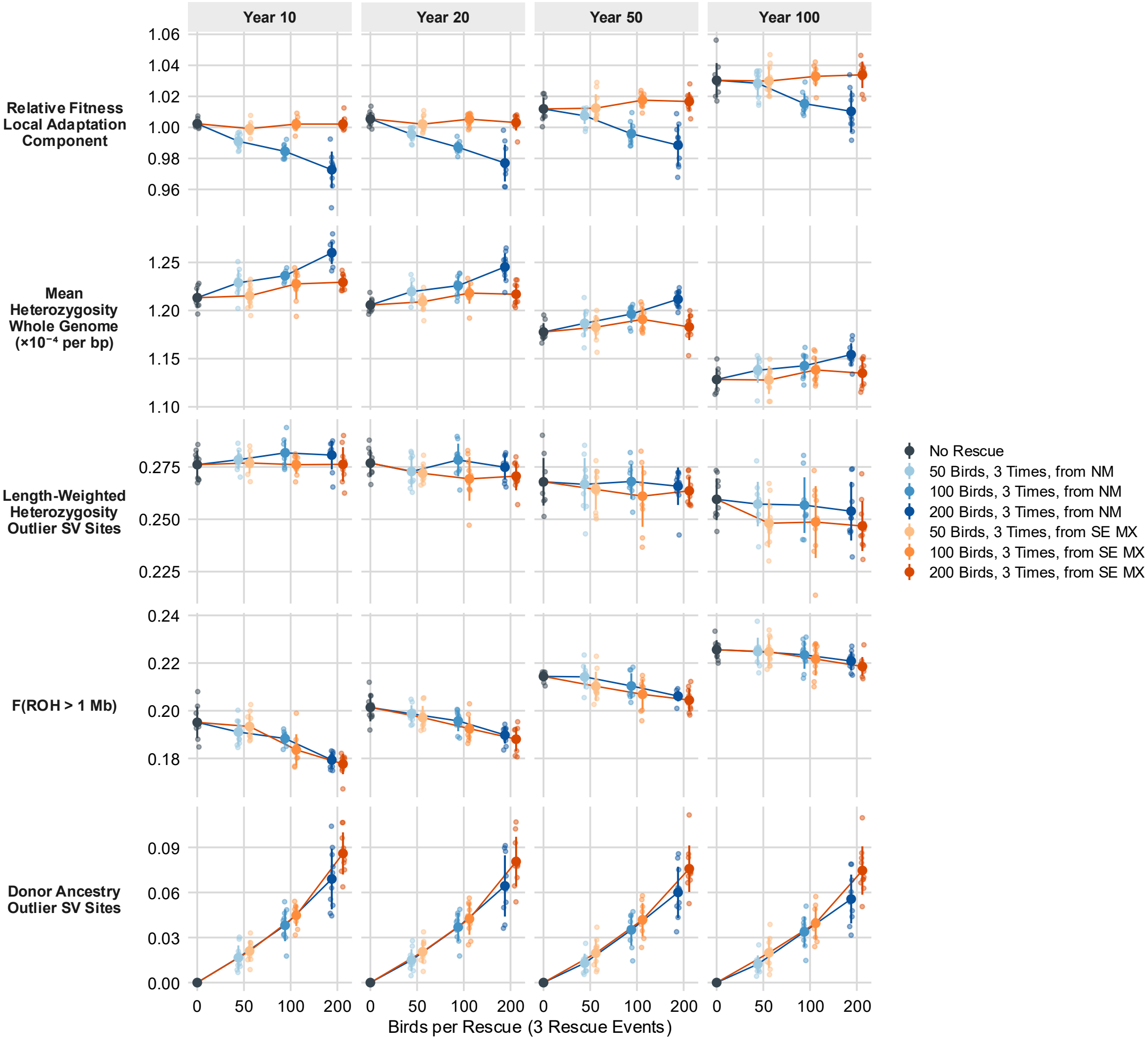

**Figure 6.** Effects of the number of translocated individuals and the donor population on the recipient population. Values are shown 10, 20, 50, and 100 years after the burn-in for the no-rescue scenario and for rescue scenarios in which 50, 100, or 200 individuals were translocated from New Mexico (NM) or Southeastern Mexico (SE MX) in each of three annual translocations (years 1–3). Rows show the local-adaptation component of relative fitness (relative to the population mean at the end of the burn-in), mean heterozygosity over the whole genome, length-weighted heterozygosity at outlier SV sites, $F_{\text{ROH > 1 Mb}}$, and donor ancestry at outlier SV sites. Small points show individual replicate simulations, and large points with bars show means ±1 SD of 10 replicates; lines connect the means for each donor population, starting from the no-rescue scenario. NM and SE MX points are offset horizontally for clarity. Translocations from New Mexico lowered the local-adaptation component, increasingly with the number of translocated individuals, whereas translocations from Southeastern Mexico did not, because Southeastern Mexico donors were assumed to share local adaptation with the recipient population (see Materials and Methods). Translocations increased mean heterozygosity, more with New Mexico, and reduced $F_{\text{ROH > 1 Mb}}$, more with Southeastern Mexico, increasingly with the number of translocated individuals, but these differences from no rescue narrowed over time. Translocations did not appreciably increase heterozygosity at outlier SV sites. Donor ancestry at outlier SV sites increased with the number of translocated individuals, was higher with Southeastern Mexico than with New Mexico, and decreased only slightly between years 10 and 100. Full time series are shown in figs. S21–S23, and S26.

# Supporting Information for

# A landscape-level pangenomic framework reveals both adaptation and vulnerability in a secretive bird

Jong Yoon Jeon[1], Natalie M. Allen[1], Audrey J. Heckel[2], Alberto Macías-Duarte[3], René Jesús Toscano-Meléndrez[4], Jesús Raúl Martínez-Sandoval[5], Angel Montoya[6], John McLaughlin[7], J. Andrew DeWoody[1,8*]

J. Andrew DeWoody
Email: dewoody@purdue.edu

**This PDF file includes:**

Supporting information text
Figures S1 to S35
SI References

**Other supporting materials for this manuscript include the following:**

Tables S1 to S14

# Supporting information text

## Methods

### Library preparation for long-read sequencing

Genomic DNA (gDNA) from tissue samples preserved in lysis buffer was extracted using a MagAttract HMW DNA kit (Qiagen), then the gDNA was sheared to a mean length of 18 kb using a Megaruptor 3 (Diagenode). Sheared fragments were converted to libraries using the SMRTBell Prep kit (3.0) and SMRTbell adaptor index plate 96C. The PacBio HiFi longread sequencing was performed with SPARQ chemistry in a REVIO instrument with a 30hs movie and CCS analysis was done on the instrument. Demultiplexing was conducted using SMRTlink 25.1. The resultant sequencing depth was approximately 10x for each sample. Read quality was assessed using FastQC v0.12.1 (1) and adapters were trimmed with fastp v0.23.2 (2).

### Library preparation for short-read sequencing

Genomic DNA was extracted using Qiagen DNeasy Blood & Tissue kit and the Shotgun genomic libraries were prepared with the Qiagen Magattract HMW DNA kit. The libraries were pooled and quantitated by qPCR before being sequenced on a 25B lane for 151 cycles from both ends of the fragments with V1.0 sequencing kits. Sequencing was performed on the Illumina NovaSeq X Plus platform. Resultant FASTQ files were generated and demultiplexed with the bcl-convert v4.1.7 Conversion Software (Illumina). The resultant sequencing depth was approximately 10x on average. Read quality control was performed with FastQC and Trim Galore v0.6.10 (https://github.com/FelixKrueger/TrimGalore). Contaminated reads were removed using Kraken2. Unpaired reads after this contamination removal were culled using BBmap v38.96 (3) (‘repair.sh’).

### Reference genome assembly and annotation

We extracted genomic DNA (gDNA) from heart tissue (sample F1298 at Purdue University) preserved in lysis buffer using a MagAttract HMW DNA kit (Qiagen). The gDNA was then sheared to an average fragment length of 13 kb using a Megaruptor 3 (Diagenode). Sheared fragments were converted to libraries using the SMRTBell Express Template prep kit (3.0). The library was sequenced on one SMRTcell 8M on a PacBio Sequel IIe using the CCS sequencing mode and a 30hs movie time. The same tissue was used to generate Tell-seq libraries, which were prepared with the TellSeq Whole Genome Sequencing Library Prep kit (Universal Sequencing). The library was quantitated by quantitative polymerase chain reaction (qPCR) and sequenced on one 10B lane for 151 cycles from both ends of the fragments on a NovaSeq X Plus. All benchworks after DNA extraction were conducted at the Roy J. Carver Biotechnology Center, University of Illinois at Urbana-Champaign.

PacBio CCS analysis was conducted with SMRTLink v11.1 using the following parameters: ccs –min-passes 3 –min-rq 0.99. Tell-seq FASTQ files were generated and demultiplexed with bcl2fastq v2.20 Conversion Software (Illumina). The raw sequences were then trimmed with TellRead v1.0.3 (Universal Sequencing) with default parameters. Trimmed sequences were reformatted (interleaved) for ARCS with TellReads (Universal Sequencing). We filtered out short HiFi CCS reads (<1kb) before downstream analyses. We then counted $k$-mers to inform genome assembly with Jellyfish v.2.31 (4) using following parameters: jellyfish count -C -m 21 -s 1000000000. A histogram of $k$-mer counts was then used to estimate genome assembly size and heterozygosity with GenomeScope (5). PacBio HiFi CCS reads were assembled using hifiasm v0.18.5-r499 (6) with default parameters. Following de novo assembly, haplotigs were identified and removed using purge_dups v1.2.5 (7) following the developer’s guideline. Contaminated contigs were checked using Blobtools v1.1.1 (8), but none were detected. Tell-seq reads were then used to scaffold contigs using the $k$-mer approach ($k = 60$) implemented in ARKS (9). We checked assembly quality after each step with BUSCO v5.4.1 (10) using 8,338 orthologs in the Avian database and QUAST v5.2.0 (11). As a final curation step, we tested whether each contig could be mapped by independent samples. We downloaded and processed short reads (SRR13748625–SRR13748634) from NCBI using SRA-Tools v2.11.0-pl5262 (https://github.com/ncbi/sra-tools/), Trim Galore v0.6.10 (https://github.com/FelixKrueger/TrimGalore), then we mapped them to our new genome assembly with bwa v0.1.17 using bwa-mem algorithm (12). All contigs were validated as mappable by calculating alignment depth using mosdepth v0.3.6 (13). Following assembly curation, repeat masking and gene annotation were completed by the NCBI Eukaryotic Annotation Pipeline. Assembly completeness was again evaluated with BUSCO using the Avian database.

Finally, we performed reference-guided scaffolding using RagTag v2.1.0 (14) against a chromosome-scale Japanese quail reference genome (GCF_001577835.2) to further improve contiguity by assigning chromosomes and for downstream analyses. Because the Japanese quail reference genome does not include the W chromosome, we extracted the W chromosome from the domestic chicken reference genome (GCF_016699485.2) and appended it to the Japanese quail genome before scaffolding (15). Out of 287 contigs of 1,011,858,581 bp in total, 148 contigs of 1,001,962,697 bp were placed in scaffolds. A total of 80 gaps of 830,690 bp were added.

## Statistical approaches for genotype-phenotype association

We validated genotype–phenotype associations between outlier SVs and plumage traits using three complementary statistical approaches robust to small sample sizes. First, we performed RDA with the multivariate phenotype matrix (scaled L*, a*, b*) as the response and the first two genotype PCs as predictors. We also conditioned a partial RDA model on the two population structure PCs or two bioclim PCs (constructed among significant bioclim variables of the genotype-environment association RDA) to identify their contributions to the model. Finally, variance partitioning of plumage data was conducted among genotype PCs, structure PCs, and bioclim PCs. Model significance was assessed using permutation tests (n = 999), recording adjusted $R^2$ and model rank (table S12).

Second, we fit separate linear models for each response trait (L*, a*, b*, and body mass) using genotype PCs as focal predictors while controlling for the structure PCs and bioclim PCs. Based on the multivariate RDA results and to avoid overfitting, we used the first two genotype PCs as focal predictors in the main models. When body mass was the response variable, we included binary ‘age’ (juvenile or adult) as an additional control variable. For each model, we reported overall model fit ($p$-value and adjusted $R^2$) and coefficient-level inference for each predictor. We computed partial effect sizes (i.e., partial $\omega^2$) using type III ‘Anova’ function of the R package ‘car’ (16) to summarize the relative contribution of individual predictors.

Lastly, we used partial least squares (PLS) regression using R package ‘mixOmics’ v3.22 (17) to quantify covariation between the phenotype response matrix (L*, a*, b*) and the genotype predictor matrix (first two genotype PCs). We selected the number of PLS components using repeated M-fold cross-validation (5 folds, 100 repeats) and the predictive $Q^2$ criterion. In practice, a single component (ncomp = 1) for L* was supported and used for final models. We summarized PLS results by (1) the correlation between phenotype and genotype scores on the first component (PLS1) and (2) cross-validated *Q*2 values for each response trait. To assess whether the observed covariation exceeded that expected by random chance, we additionally conducted a permutation test (n = 999) by permuting sample labels in the predictor matrix and recalculating the PLS1 score correlation. Finally, to evaluate whether genotype–phenotype covariation persisted after accounting for shared climatic and/or population-structure gradients, we repeated the PLS analysis using residualized genotypes (residuals from linear models regressing each genotype PC on bioclim PCs or structure PCs).

## Population structure and genomic diversity

To analyze population genetic structure and genomic diversity using SNPs, we first created SNP binary alignment/map (BAM) files from graph alignment/map (GAM) files. BAM files were generated by projecting per-chromosome GAM files of each individual onto the reference individual’s path within the graph pangenome pruning low-complex regions. The per-chromosome BAM files were then merged for each individual and sorted using samtools v1.22.1 (18). Duplicates were marked using picard tools v3.3.0 (http://broadinstitute.github.io/picard).

We employed ANGSD v0.940 (19) to estimate genotype likelihood and generate beagle-format files, accounting for low-depth alignments. We also filtered low-quality genomic regions from the BAM files. To do so, we first linearized the reference path in the graph pangenome to represent a reference linear genome for consistent chromosome assignment. Repeats were masked using RepeatMasker and mappability was computed using genmap v1.3.0 (20) with ‘-K 100 -E 2’ options. Chromosomes larger than 100 kb were retained while repeat-masked regions and sites with mappability $< 1$ were excluded from the downstream ANGSD step with ‘-GL 1 -doglf 2 -minmaf 0.05 -snp_pval 1e-6 -dopost 1 -minQ 30 -minInd 91/2 -docounts 1 -domajorminor 5 -domaf 1 -only_proper_pairs 1 -remove_bads 1 -uniqueOnly 1 -baq 2 -C 50’ options. Based on these genotype likelihoods, we inferred the folded site frequency spectrum for each individual. Individual heterozygosity was then calculated as the proportion of heterozygous sites, defined as the number of heterozygous sites divided by the total number of analyzed genomic sites. We interpolated individual heterozygosity across the species’ range using inverse distance weighting implemented in the R package ‘gstat’ v2.1-3 (21).

Population structure was investigated with a principal component analysis (PCA) and admixture analysis using the BEAGLE-format files. The BEAGLE format files were filtered to reduce the number of variants for computational efficiency and performed linkage disequilibrium pruning using ngsLD v1.1.1 (22) and prune_graph (https://github.com/fgvieira/prune_graph). We used PCAngsd v1.10 (23) for the PCA and NGSadmix v32 (24) to generate admixture plots (based on a model of Hardy-Weinberg equilibrium) with five replicates for each K value from 1 to 10. To calculate $\Delta K$ and evaluate the most likely number of clusters, we employed the Evanno method (25). For each value of K, we used the R package ‘tess3r’ v1.1.0 (26) to generate ancestry barplots and visualize spatial patterns of ancestry using kriging-based interpolation of ancestry coefficients across the sampled region.

We analyzed SV-based (genome-wide and outlier SVs) and outlier SNP-based population genetic structure using PCA (PCAdapt) to compare patterns with genome-wide SNP-based structure. Genome-wide SNPs are expected to reflect genome-wide evolutionary processes (e.g., drift and gene flow) whereas outlier SVs should more effectively capture signatures of selection (15, 27, 28).

## Ecological niche modeling

The Montezuma quail is highly dependent on climate conditions throughout its life cycle, including nesting and brooding (29–34). Understanding its climate niche and predicting future habitat suitability are crucial for assessing the species' persistence under climate change. To achieve this, as well as to use as input files for downstream simulations, we employed ecological niche modeling (ENM), also known as species distribution modeling or habitat suitability modeling, depending on the end goal. ENM identifies key environmental conditions, infers species distribution, and estimates habitat suitability by correlating species occurrence data with environmental variables (35). When combined with genomic data (36), it provides a comprehensive profile of species adaptation at the organismal level.

We first obtained species occurrence records from Global Biodiversity Information Facility (GBIF) and iNaturalist using the R packages ‘rgbif’ v3.8.1 (37) and ‘rinat’ v0.1.9 (38). From GBIF, we extracted ‘PRESENT’ records and filtered them by record type, removing 'MATERIAL_CITATION', 'MATERIAL_SAMPLE', and 'PRESERVED_SPECIMEN'. From iNaturalist, we collected research-grade records with unobscured coordinates. We included occurrence points recorded since 1970, with an accuracy threshold of ≤1700 m, based on the species’ reported home range (39). Further filtering was conducted using the R packages ‘CoordinateCleaner’ v3.0.1 (40) and ‘scrubr’ v0.4.0 (41) with specific filters (‘capitals’, ‘centroids’, ‘gbif’, ‘institutions’, ‘outliers’, ‘seas’, and ‘zeros’) and functions (‘coord_incomplete’, ‘coord_imprecise’, ‘coord_impossible’, and ‘coord_unlikely’). The cleaned dataset was supplemented with in-lab geo-coordinates from biological samples. A final visual inspection in ArcGIS Pro v3.2 (42) removed three points that fell outside the species' putative range (43). To delineate the contemporary species distribution, we generated a minimum convex hull and applied a 5 km buffer, reflecting the species’ mean dispersal distance (44). To estimate the species' potential range after dispersal, we created geodesic buffered polygons at 150 km (~30-year dispersal), 300 km (~60-year dispersal), and 450 km (~90-year dispersal), with a final 500 km buffer used as a template for data processing to avoid edge effect. Since these buffered polygons included oceanic areas, we clipped them using a ‘landmass’ polygon derived from the Natural Earth database (https://www.naturalearthdata.com/), combining ‘Land’ and ‘Minor Islands’ polygons.

We collected topographic and bioclimatic variables for ENM and processed them in ArcGIS Pro. For topographic data, we downloaded 30-m resolution digital elevation model (DEM) rasters from USGS (SRTM1 DEM) (45) covering the USA and Mexico. Nineteen bioclimatic variable rasters (1-km resolution) were obtained from the CHELSA database (46) for four time periods: present (1980–2010), early-century (~2040; 2011–2040), mid-century (~2070; 2041–2070), and late-century (~2100; 2071–2100). We used variables from the most optimistic shared socioeconomic pathway (i.e., SSP126), which targets less than 2 °C increase by the year 2100, and the most pessimistic one (i.e., SSP585), which targets more than 4 °C increase, of the earth system model ‘GFDL-ESM4’ from the database. To maximize environmental variation for ENM, all environmental rasters were clipped using the 500 km-buffered template polygon. We computed ‘Aspect’ and ‘Slope’ from the clipped DEM using the ‘Surface’ tool, then bilinearly resampled them to match the resolution of bioclimatic rasters. To reduce multicollinearity, we conducted a Pearson correlation test using the ‘Band Collection Statistics’ tool and selected the least correlated variables relevant to the species' ecological characteristics (9, 10, 14, 83–86, 95): Bio2, Bio5, Bio7, Bio8, Bio9, Bio14, Bio15, Bio18, Aspect, and Slope. The final environmental rasters were clipped using 150 km-, 300 km-, and 450 km-buffered polygons to represent potential future ranges.

Ecological niche modeling can be affected by sampling bias, a bias in input occurrence data due to different accessibility of regions. To minimize the influence of spatial sampling bias in species occurrence data, we implemented two corrective measures using SDMtoolbox v2.6 (47). First, spatial thinning was applied by retaining a single occurrence record per 0.5 kilometers (48), reducing overrepresentation from frequently surveyed locations. Second, a bias layer was generated to represent the Gaussian kernel density of 0.25-degree distance with rarefied occurrence points. This bias layer was subsequently used to generate 10,000 background points, with point selection weighted by density values using the R package ‘dismo’ v1.3-14 (49).

The entire process of ENM was performed in RStudio 2024.09.1+394 (50) using R v4.4.1 (51). To choose the best ENM approach, multiple modeling algorithms were tested using the R package ‘biomod2’ v4.2-5-2 (52), with cross-validation parameters set as follows: OPT.strategy = ‘tuned’, CV.strategy = ‘block’, CV.nb.rep = 3, CV.perc = 0.7, var.import = 3. The models included ‘Random Forest (RF)’, ‘Generalized Linear Model’, ‘Artificial Neural Network’, ‘Flexible Discriminant Analysis’, ‘Generalized Additive Model’, ‘Gradient Boosting Machine’, ‘Multivariate Adaptive Regression Splines’, ‘Surface Range Envelope’, ‘Extreme Gradient Boosting’, ‘Classification Tree Analysis’, and ‘Maximum Entropy (MaxEnt)’. A separate MaxEnt model was further evaluated using manual tuning with the R package ‘ENMeval’ v2.0.4 (53). The models were compared based on two evaluation metrics, ‘True Skill Statistic (TSS)’ and ‘Receiver Operating Characteristic curve (ROC)’.

Among these models, RF exhibited the highest predictive performance, achieving a mean True Skill Statistic (TSS) of 0.99 and a Receiver Operating Characteristic (ROC) score of 1.00. Based on this performance, RF was selected as the algorithm for downstream ENM. We then derived a robust ensemble prediction, averaging the results from three cross-validation runs weighted by their TSS scores (the final TSS = 0.928; ROC = 0.994). The final ensemble model was projected across four temporal scenarios: present (1980–2010), early-century (~2040; 2011–2040), mid-century (~2070; 2041–2070), and late-century (~2100; 2071–2100). Finally, the present ENM raster (initially used 500-km buffered data) was clipped by the minimum convex hull from above to represent the current range.

Subsequently, we processed the output rasters in ArcGIS Pro to meet the requirements of downstream simulations. To address regions of missing data, we applied inverse distance weighting interpolation with default parameters to fill ‘NA’ areas. The habitat suitability rasters were then aggregated by a factor of ten, while preserving the maximum value among input cells, to reduce their resolution to 258 × 291 cells (approximately 10 km × 10 km per cell) for improved computational efficiency. To ensure consistency across all rasters, we used Raster Calculator to expand their extent to match the largest bounding box among them (xmin = -117.0085, xmax = -93.30847, ymin = 15.63319, ymax = 39.36653). Non-land areas within the expanded region were assigned a value of ‘0’. Additionally, the original scale of habitat suitability values (0–1000) was rescaled to a 0–1 range. The rasters were projected from the geographic coordinate system (WGS 1984) to the projected coordinate system (North America Albers Equal Area Conic) using the ‘Nearest Neighbor’ resampling methods since the downstream simulations relied on Euclidean geographic distances (e.g., kilometers). Lastly, the land availability rasters were generated by a similar approach from the original habitat suitability rasters, but converting all non-NA values to ‘1’.

## Spatial demographic simulations of climate change (Geonomics)

The Geonomics simulation v1.4.8 (54) was conducted to complement the ecological niche models by incorporating species-specific biological constraints. While ecological niche models identify geographic regions where a species can theoretically persist under given ecological conditions, actual occupancy may be constrained by factors such as limited dispersal ability or recruitment failure (55). Thus, the main goal here was to see if the species can escape unfavorable habitats and survive. Geonomics is a Python package for spatially-explicit, forward-time, individual-based simulations that integrate biological traits. The simulation framework consists of four sequential stages per generation: movement → mating → mortality → environmental change, allowing for species traits to be parameterized at each stage. Additionally, individuals possess a genome that influences their phenotype, which in turn determines fitness, calculated as the difference between the individual’s phenotypic value and the environmental value at its location. Using this approach, we assessed whether the species could adapt to shifting environmental conditions over time. Below we briefly describe the simulation set-up. The detailed scripts can be found at https://github.com/jyj5558/monq_adaptive_genomics.

The Geonomics simulation was run for two iterations, each spanning 150 generations following burn-in period. The initial 60 generations of each iteration were designated for non-neutral burn-in, during which species’ mean fitness stabilized over the final 10 generations based on landscape suitability values and individual phenotypic traits. The duration of the non-neutral burn-in period was determined through preliminary runs using the Augmented Dickey-Fuller stationarity test in the R package ‘tseries’ v0.10-58 (56). The habitat suitability raster was used as the input landscape, influencing movement, carrying capacity, and trait-based selection under the assumption that individuals are drawn to more suitable habitats, where larger populations can persist and climate-adapted genotypes are preferentially selected. To simulate future climate change, the landscape raster was updated at generation 60, 90, and 120 to reflect projected environmental shifts.

We aimed to incorporate biological realism into parameter selection to ensure ecologically meaningful simulations. The initial population size was set at 500,000 individuals, representing females only for computational efficiency, under the assumption that each female moves as a pair with a male. This starting population size was derived from an estimated present-day population of 1,000,000 individuals approximately (57). Carrying capacity per raster cell was set at 500 female individuals (58). Mating was allowed from age 1 to 3 (out of age 0-3), with an intrinsic rate of population growth set at 0.2, based on an annual mortality rate of 0.8 (43). The intrinsic birth rate, defined as the probability of successful mating, was set at 0.5 to account for the fact that in the simulation, a female may encounter another female (failed mating) or an unmodeled male moved with this female as an imaginary pair (successful mating). Potential mates were selected using inverse distance weighting within 1.255 raster cells (approximately 12.55 km), based on the maximum reported home range of 15,751.36 ha (44). Offspring per pair were drawn from a Poisson distribution with a lambda ($\lambda$) of four (32), under the assumption of a 1:1 sex ratio. Mortality probabilities were parameterized with a minimum of 0.4 (30) and a maximum of 1.0, while local population density was estimated using a 1.255-cell window.

Movement and dispersal distances were drawn from lognormal distributions fitted to empirical data. Movement distance followed a distribution with parameters $\mu = -0.856$ and $\sigma = 0.420$, based on the mean home range of 2,149.37 ha and maximum of 15,751.36 ha (*95*). Dispersal distance followed a distribution with $\mu = -0.851$ and $\sigma = 0.424$, based on a mean straight-line dispersal distance of 4.67 km and maximum of 12.74 km (44).

Although more detailed genomic simulations were conducted using SLiM, we also implemented a basic genomic architecture in Geonomics. The simulated genome consisted of 2,256 loci unequally distributed across 32 chromosomes; for exact locus distribution, see simulation scripts of this study or Mathur et al., 2023 (57). To limit the analysis to standing genetic variation, mutations were disabled, and all neutral loci were initialized at a frequency of 0.5. Loci were treated as codominant, with a fixed recombination rate of 0.001. A single universally advantageous trait was subject to strong selection (selection coefficient = 1) based on habitat suitability. This trait was associated with four loci, calculated as $(2,256 \times 2.31) / (1,000 + 231 + 2.31)$, following the proportion of beneficial mutations derived from Mathur et al. (2023) (57). Effect sizes for these loci were drawn from a normal distribution with a mean of 0.1 (59). All other parameters were set to default. The individuals’ locations, the number of individuals, and mean fitness were collected every 10 years.

## Landscape genomic simulations of climate change (SLiM)

SLiM v4.3 (60) was used to conduct forward-time, individual-based evolutionary genomic simulations. We used a two-step process: burn-in for (10 × founding population size) generations, followed by 120 generations to trace evolutionary trajectories over ecological timescales relevant to conservation efforts. During the burn-in phase, we employed a non-Wright-Fisher model with sex and set 11,200 individuals (0.01x of the contemporary population size estimate from Mathur et al. (2023) (57) for computational efficiency) as both the founding population size and as the total carrying capacity. We used a mutation rate ($\mu$), recombination rate ($r$), and selection coefficients ($s$) that were 100x higher than Mathur et al. (2023) (57) since our founding population was 100 times smaller to maintain the same $N_e\mu$, $N_er$, and $N_es$ (with this setting, 112,000 burn-in generations took about six weeks). We used the same 13 mutation types (six deleterious, six beneficial, and one neutral) from Mathur et al. (2023) (57). For detailed simulation parameters, we followed Mathur et al. (2023) (57) for the number of genes (= 2,256), gene length (= 1,500 bp), sequence length (= 2,256 × 1,500 bp). Age was randomly assigned to individuals by drawing from a binomial distribution ($n = 3$ trials; $p = 0.5$ per trial). Mortality rates of [0.8, 0.8, 0.2, 0.2] were assigned to age categories [0, 1, 2, 3] (43). Any individuals older than 3 were culled each generation. Extra individuals above the total carrying capacity were also randomly selected and culled for computational efficiency. Each female could mate with multiple males (with probability chosen from a Poisson distribution with $\lambda = 1$) whereas the number of offspring in each pair was randomly chosen from a Poisson distribution with $\lambda = 8$ (i.e., 2 × 4). Mating was allowed only for individuals of age 1–3. We followed Mathur et al. (2023) (57) for genomic parameters (e.g., genome architecture, mutation rate ($\mu$), recombination rate ($r$), and selection coefficients ($s$))

We simulated three scenarios after burn-in: a baseline with present-day rasters held constant, SSP126, and SSP585. In all scenarios, the fitness effects of deleterious and beneficial mutations were set to 1.0 from the start of the main simulations, so that these mutations were tracked but did not affect survival or fecundity. This is because the multiplicative genetic fitness inherited from the burn-in varied by several orders of magnitude among individuals and caused an artificial population collapse when applied as absolute survival. Mutations fixed by the end of the burn-in were also converted to substitutions. Individuals were randomly assigned ages of 0, 1, or 2 with relative weights of 1.0, 0.2, and 0.04, respectively, at the start of main simulations corresponding to the expected proportions of individuals surviving to each age under the age-specific mortality rates (43).

Based on the same parameters of burn-in simulations, the main simulations added landscape parameters (‘xy’ dimension), following Chevy et al. (2025) (59), such as the interaction distance ‘Sx’, mating distance ‘Sm’, and movement distance ‘Sv’ (= 0.418 cell of the 10 km × 10 km size, such that 3 × Sx = 3 × Sm = 3 × Sv = 12.55 km), and dispersal distance ‘Sd’ (= 0.425 cell, such that 3 × Sd = 12.74 km) (61). For fecundity- and mortality-based spatial selection, selection coefficients (= 0.1; S_FEC and S_MOR) and dominance coefficients (= 0.5; H_FEC and H_MOR) were set for the adaptive mutation. To regulate the population size based on local density dependence, we set a constant ‘rho’ (59) using a local carrying capacity of 1000 in each cell (58). The local density was calculated on the land availability raster based on the maximum interaction distance (3 × Sx). At every ‘first’ stage, adults moved towards more suitable habitats within the maximum dispersal distance (3 × Sv). Then in each ‘early’ stage, chicks dispersed towards more suitable habitats within the maximum dispersal distance (3 × Sd). Individuals’ fitness was adjusted by local density and habitat suitability at its location (scaled as 0.5 + 0.5 × suitability), and individuals were removed after age 3. At the start and every 30 years when the habitat suitability map (and the corresponding land availability map; see *Ecological niche modeling* section above for habitat suitability and land availability rasters) was updated, an adaptive mutation was added to a single offspring individual randomly chosen at the location of the highest suitability to model climate-driven selection. During reproduction, females could mate with multiple males, the same as the burn-in period, but mates (males aged ≥ 1) were chosen from within the maximum mating distance (3 × Sm) with probability proportional to a Gaussian kernel. In addition, if a female had the most recently added adaptive mutation, its fecundity increased according to a selection coefficient of 2 × S_FEC × (H_FEC × the number of heterozygotes + the number of adaptive homozygotes) (59). No cap was imposed on the total population size, which emerged from local density regulation. To correspond to a total carrying capacity of 112,000 (0.1x of Mathur et al. (2023) (57)), µ, r, and s were rescaled to 10x the burn-in values.

At every ‘late’ stage of the main simulations, we recorded various population and genomic metrics using a custom function based on Robinson et al. (2022) (62) which are: the population size, mean population fitness, mean individual heterozygosity, mean inbreeding load, mean fraction of runs of homozygosity ($F_{\text{ROH}}$) for various lengths (> 100 kb, 500 kb, 1 Mb, or 10 Mb), the number of deleterious and beneficial mutations under different selection intensities (very strong, $|s| \geq 0.5$; strong, $|s| \geq 0.1$; moderate, $|s| \geq 0.01$; weak, $|s| \geq 0.0001$), mean potential load and mean realized load (see Mathur & DeWoody (2021) (63) for equations and formal definitions) of various mutation types (high, moderate, low), and mean genetic fitness calculated from the background mutations, the adaptive mutation, and both combined. All metrics except population size and inbreeding load were calculated from 100 randomly sampled individuals.

## Genetic rescue simulations

We conducted genetic rescue simulations in SLiM to determine how the Central Texas population of conservation concern (57) might respond to assisted gene flow from a donor population. Southeastern Mexico and New Mexico were evaluated as potential donors because of their comparable adaptive profiles (in the case of southeastern Mexico) and for logistical feasibility (New Mexico). For the southeastern Mexico samples, we selected 13 individuals from locations closest to the region sharing a comparable adaptive profile with the recipient population and exhibiting the highest heterozygosity. For New Mexico samples, we selected seven samples previously sequenced by Mathur & DeWoody (2021) (63) (NCBI SRA No. SRR11514058–SRR11514061 and SRR11514063–SRR11514065).

For the genetic rescue simulations, we kept most parameters and the model structure the same as the landscape genomic simulations, including the mean number of offspring per female, age range, culling of oldest individuals, and model type (non-Wright-Fisher model). However, we did not apply ‘xy’ dimension and landscape features as the simulations are time-intensive and we focused on the dynamics of genetic rescue. We incorporated the empirical variants of the focal donor and recipient populations when rescue simulations were initiated. We assigned a population-specific carrying capacity ($K$) as $10N_e$ where $N_e$ was estimated using currentNe2 v1.0.1 (64) and the SNP data. Because the estimates did not converge for the Central Texas and New Mexico samples when analyzed separately, we pooled each with a genetically and geographically proximate population (Central + West Texas; New Mexico + Mexican Sonora) and estimated $N_e$ for the combined cluster. The cluster-level estimate was then divided by two (i.e., the number of pooled populations) to approximate $N_e$ for each focal population. New mutations were disabled to focus on the dynamics of existing empirical variants in contrast to the climate change simulations. We initialized standing genetic variation using VCF files that contained empirical variants (both SNPs and SVs) on the 28 autosomes (the Z and W chromosomes were excluded), and we specified ancestral nucleotide states using a FASTA file. To increase biological realism, fitness effects were estimated from the VCF data, including New Mexico samples and assigned to each variant according to its VEP impact class (the most severe impact among the consequences at each position), identically for all populations: high-, moderate-, and low-impact variants received fixed selection coefficients of −0.01, −0.001, and −0.0001 and dominance coefficients of 0, 0.4, and 0.5, respectively (105, 1,770, and 4,645 variants in the simulations), and modifier variants were neutral. Outlier SVs were kept neutral with respect to deleterious load and instead carried local-adaptation effects: the derived allele at each outlier SV had a selection coefficient of $0.01 \times \Delta p$ (the same magnitude as high-impact variants; $h = 0.5$), where $\Delta p$ is its frequency in Central Texas minus its mean frequency in the two donor populations. These effects acted in the Central Texas and southeastern Mexico environments and were neutral in the New Mexico environment. Population regulation was implemented via age-related mortality combined with carrying-capacity–based fitness scaling. To keep each population at $K$ at its initial level of genetic load, the scaling was normalized by the population's mean genetic fitness in its own environment at the end of the burn-in (W_REF), so that the expected number of survivors equalled $K$ at that baseline fitness while hard selection on genetic fitness was retained; the Central Texas W_REF also served as the baseline for migrants and for all relative-fitness metrics. A relaxed mating system was used in which females sampled a Poisson-distributed number of mates, allowing repeated mating with the same male only under male-limited conditions.

For compatibility with SLiM, we converted SVs to dummy SNPs, recoded all derived states in multiple-allelic polymorphisms as the first derived allele, and merged records at the same position into a single site, coding a haplotype as derived if it carried a derived allele in any of the merged records, using custom python scripts (https://github.com/jyj5558/monq_adaptive_genomics). Missing genotypes were imputed with caller-specific rules, because a missing call has a different meaning in the two variant callers. In GATK HaplotypeCaller calls (SNPs), a missing genotype can represent either a homozygous reference genotype or a lack of coverage; these were set to the reference allele, which is conservative with respect to derived (including deleterious) alleles. The exception was the four low-coverage New Mexico samples, whose missing genotypes were drawn from a posterior distribution based on the allele frequencies of the three high-coverage New Mexico samples and calibrated to match their mean derived-allele dosage. In vg calls (SVs), which report reference genotypes explicitly, a missing genotype indicates no read coverage; these alleles were drawn from the derived-allele frequency of the sample's population, or of all three populations combined when no allele was called in that population. To enable tracking of non-variant sites, pre-existing empirical variant sites (hereafter, genome-wide variant sites), and outlier SV positions during the simulations, we encoded their reference alleles in the ancestral FASTA as C, A, and G, respectively. To represent multiple chromosomes in SLiM’s single-chromosome framework, we concatenated the chromosomes, converted variant positions to coordinates on the concatenated sequence, and inserted a “T” between chromosomes to enforce a recombination rate of 0.5 at those boundaries, with a per-site recombination rate of $1 \times 10^{-8}$ within chromosomes.

After population initialization, we ran a single short burn-in period to stabilize population sizes without substantially altering the empirical genetic state: all populations reached carrying capacity within four years (SLiM ticks) under neutrality, after which fitness effects were assigned. W_REF was calculated from all Central Texas individuals and an equal number of individuals sampled from each donor population. Because survival was scaled by this baseline, assigning fitness effects did not induce a demographic shock, and no further burn-in was required. The model subsequently implemented three rescue events in consecutive years, each introducing 50, 100, or 200 randomly selected adults (aged 1–2 years) from southeastern Mexico or New Mexico, after which the donor populations were removed. The survival of migrants was scaled with the Central Texas baseline, and the survival of all Central Texas individuals was recalculated after each arrival. To simulate the best-case scenario of selecting southeastern Mexico samples from locations sharing the recipient's adaptive profile (Fig 4**G**, **H**), we assumed that southeastern Mexico donors share the local adaptation of Central Texas: at each release, the outlier SV genotypes of southeastern Mexico migrants were redrawn from the current Central Texas allele frequencies under Hardy–Weinberg proportions, while the rest of their genomes was retained. Each of the six rescue scenarios and a no-rescue scenario was replicated ten times with different random seeds. We then tracked the same metrics as in the climate-change simulations, except for the numbers of mutations by selection class, every year for 100 years from 100 randomly sampled individuals. In addition, we recorded genetic fitness in the Central Texas environment relative to the Central Texas baseline (overall, and its deleterious-load and local-adaptation components), the inbreeding load of the whole population, and the length-weighted heterozygosity of SVs for all SVs and for outlier SVs. We additionally monitored donor ancestry proportions in the recipient population with neutral markers placed on all migrant genomes at positions spaced every 1 Mb, at approximately 1,000 evenly sampled genome-wide variant sites, and at all outlier SV positions. Potential and realized loads were recorded at genome-wide variant sites, where all deleterious variants were located. Ancestry markers were used only to calculate donor ancestry. Results are presented as means ± 1 SD across the ten replicates.

# Results

## Reference genome assembly and annotation

One SMRTcell of PacBio HiFi CCS sequencing yielded 36.1 Gbps among 2.3 M reads with a mean read length of 15.7 kb. Jellyfish analysis of 21-mers predicted a 0.883 Gb haploid genome length, with a heterozygosity percentage of 0.657% (≈ 1 heterozygous site per 152 bp). Following de novo assembly, 901 contigs were retained with a N50 of 8.1 Mb, L50 of 37, and genome length of 1.027 Gb. No contig was identified as contaminated. Purging haplotigs kept 521 out of 901 contigs. From the de novo assembly before scaffolding, 96.7% complete BUSCOs were identified (consisting of 96.4% sing-copy, 0.3% duplicated, 0.4% fragmented, and 2,9% missing BUSCOs). A total of 974 M Tell-seq read-pairs were yielded by a NovaSeq X Plus run by which the assembly contigs were then scaffolded. All the resultant scaffolds could be mapped and covered by our test data (i.e., independently downloaded short reads). This resulted in 287 scaffolds, with a N50 of 36.2 Mb, a L50 of 7, and haploid genome length of 1.012 Gb (table S1). The NCBI Eukaryotic Genome Annotation Pipeline identified 16,760 total genes with a mean length of 31,466 bp (16,975 including pseudogenes; GCF_038088225.1). Of these, 15,455 protein-coding genes contained 98.7% of the Avian orthologs, which were classified as complete (98.4% single copy, 0.3% duplicated), 0.2% as fragmented, and 1.1% as missing. Furthermore, 25,270 fully-supported mRNAs and 1,243 fully-supported non-coding RNAs were annotated in the MONQ scaffold level assembly. The annotation pipeline masked 21.50% of the reference genome as repeat regions.

## Comparisons with previous non-model bird pangenomes

Considering our data size of 20 haplotypes at ~10x, plus 2 haplotypes at ~36x (reference individual), our initial graph pangenome was comparable to previous non-model bird pangenomes. The number of nodes (~57 million) and edges (~78 million) were two thirds compared to the barn swallow pangenome (92 million nodes, 126 million edges, 1.2 Gb; reconstructed from Secomandi et al. 2023) (65, 66) where 12 haplotypes at ~20x depth were used, 3–4 times lower than the house finch pangenome (67) that incorporated 35 haplotypes at ~42x, and 4–5 times lower than the capuchino seedeater pangenome. Augmenting the pangenome with 91 short-read individuals increased the size from 1.1 Gb to 2.02 Gb, which is about two times larger than the linear reference genome (1.01 Gb).

From the augmented pangenome, over five times more insertions were found (24,195 insertions vs. 4792 deletions) with three times longer length (mean 1055 bp of insertions vs. 351 bp of deletions) than deletions after quality filtering. Our two-step outlier detection approach also detected about 2.5 times more insertions (373 insertions vs. 153 deletions) with twice as long (mean 626 bp of insertions vs. 327 bp of deletions) than deletions. However, A higher proportion of selection outliers was observed among deletions (3.19%) than insertions (1.54%), suggesting a greater contribution of deletions to environmental adaptation. Thus, while insertions were a primary SV type of the species, the species adaptation could be driven by deletions. But note that defining insertions or deletions could be flipped based on the reference genome sequence in our backbone-based pangenome approach which is different from backbone-free approach employed by Edwards et al. (2025) (15) where deletions were dominant SVs. Yet, the mean lengths of our insertions (1055 bp) and deletions (351 bp) were comparable to theirs (insertions: 826–1201; deletions: 325–331).

Overall, our range-wide pangenome, one of the first in a wild bird, encompasses far more intraspecific variation than any single reference genome and provides a comprehensive basis for downstream adaptive analyses. The adaptive outlier SVs in the pangenome, in particular, aligned with pronounced phenotypic differentiation and broad environmental conditions across the landscape. These SVs were not merely statistical artifacts but were consistently associated with environmental variables and phenotypic traits using independently collected datasets, underscoring their biological relevance.

## Phenotypic variation

Associations with phenotypic variation revealed that outlier SVs exerted measurable effects on plumage traits. The RDA model with two outlier genotype PCs as independent variables indicated a significant association between outlier SV genotype PCs and phenotypic variation, explaining 19.5% after adjustment. Among the genotype axes, genotype PC1 was the only significant predictor, identifying genoPC1 as the primary genetic axis associated with phenotypic variation, whereas RDA1 was the only significant constrained axis, explaining 23.4% of the constrained phenotypic variance. However, no individual locus showed strong loading on this genotype PC, suggesting that this axis reflects a diffuse polygenic signal rather than the effect of a single highly influential locus. Response loadings on RDA1 indicated that L* contributed most strongly to the constrained axis (loading = 1.067), followed by b* (0.833) and a* -0.519). Variance partitioning among three different sets of explanatory variables (two genotype PCs, two structure PCs, or two bioclim PCs) showed that all variables together explained 32.8% of observed phenotypic variation. The unique genotype effect explained 4.4% of the phenotypic variance; no unique population structure effect was detected. The largest individual fraction was attributable to the pairwise overlap between population structure and bioclimatic variation, accounting for 17.2% of the phenotypic variance. Therefore, we fitted partial RDA models conditioning on either two structure or bioclim PCs, and neither of them were significant.

Univariate multiple regression further supported this pattern. The model with L* as the response variable was highly significant ($p = 1.552 \times 10^{-7}$; adjusted $R^2 = 0.802$), with bioclim PC2 emerging as a significant predictor ($p = 0.001$). Its standardized effect size (partial $\omega^2 = 0.31$) indicates that bioclimatic variation captured by bioPC2, primarily reflecting bio14 and bio7, substantially associated with plumage lightness independently of adaptive genetic variation and broad-scale population structure. In contrast, models with a* and b* as response variables were not significant overall. Body mass was also significantly explained ($p = 0.008$), but this effect was driven by age rather than genotype PCs. Partial least squares (PLS) analyses corroborated the association between genotype PCs and plumage lightness. In the optimal one-component model, the first PLS axis explained 89.8% of the variance in genotype predictors and 68.5% of the variance in phenotypic responses. The correlation between genotypes and multivariate phenotype scores was 0.59, increasing to 0.61 when considering L* alone, and remained significant after 999 permutations ($p = 0.001$). However, when the effects of population structure and/or climatic variables were removed in genotypic variation prior to PLS, predictive power was lost (all $Q^2 < 0$) and permutation tests were no longer significant.

## Population structure based on genome-wide SNPs

The PCA of SNPs revealed clear population structure aligned with geography (while the genome-wide SV-based PCA yielded similar but not identical patterns; Fig. 4). Texas and Coahuila populations separated from the rest of Mexico along PC1 (21.4% variance), while Mexican individuals formed a linear continuum from Sonora to Mexico City along PC2 (13.2% variance). West and Central Texas populations separated along PC3 (1.8% variance). Admixture analysis supported K = 2 as the optimal clustering (fig. S10), distinguishing U.S. from Mexican individuals, with K = 3 further dividing southeastern Mexico of the Sierra Madra Oriental from western Mexico along the Sierra Madre Occidental.

## Notes on ecological niche modeling results

Briefly, the final ensemble model performed strongly (TSS = 0.928; ROC = 0.994). Projected habitat suitability fluctuated through time under both climate scenarios, with sustained decreases (2041–2070) and increases (2011–2040 and 2071–2100) (figs. S28–S29). Habitat suitability generally declined under higher future temperatures, with a decrease in maximum suitability, and differences among scenarios were relatively small. Suitable habitats in Central Texas disappeared, whereas habitats in the Northwestern region—such as Arizona, New Mexico, Sonora, Chihuahua—remained or expanded. West Texas exhibited transient suitability only during periods of overall habitat rebound. We do not describe the ENM in detail here, as it is not the primary focus of this study and is used only as background for the genomic simulations. Readers interested in more comprehensive and rigorous ENMs are referred to a forthcoming independent paper.

## Outlier SNP-based results

The RDA model based on initial outlier SNPs (derived from PCAdapt) was not significant, unlike the corresponding SV-based model, which was significant and explained 2.3% of the total variance. In contrast, the model using final SNP candidates (derived from the two-step PCAdapt-RDA), filtered for association with environmental axes, was significant as expected. After conditioning on genome-wide structure and geography, the SNP candidate model explained 6.2% of the genotypic variation based on adjusted $R^2$, whereas the SV candidate model explained 4.2%. Marginal tests identified several temperature-related predictors as significant, including mean diurnal range (Bio2), warmest-month maximum temperature (Bio5), temperature annual range (Bio7), wettest-quarter mean temperature (Bio8), and driest-quarter mean temperature (Bio9). Only RDA1 was significant in the SNP model, indicating that SNP candidates primarily captured a temperature-related environmental axis. In contrast, SV candidates showed significant associations along both RDA1 and RDA2, suggesting that SVs captured environmental variation across multiple constrained axes rather than a single temperature-dominated axis (see main text).

In contrast to outlier SVs, adaptive population structure based on PCA of outlier SNPs did not clearly separate northern populations from Texas and Coahuila (fig. S30 **A** and **B**). Along PC1–PC3, individuals from Central Texas, West Texas, and Coahuila were scattered, whereas individuals from Mexico were more tightly clustered. Adaptive landscape patterns based on the significant RDA1 axis revealed a less pronounced east–west adaptive gradient than that inferred from outlier SVs, forming a more continuous spatial pattern across the range, similar to the pattern observed for genome-wide SVs.

Overall, outlier SNPs captured only a subset of the adaptive signal detected from outlier SVs. RDA1 primarily differentiated individuals near the eastern boundary of the species range from those in the central part of the range. Along RDA2, populations in the mountains of western Mexico, including the Sierra Madre Occidental, formed a contrasting western regime. The adaptive genomic structure observed in Central Texas was again detected far south near southeastern Mexico along RDA1. When genome-wide SNPs were used, only the western regime was pronounced. For genomic offset, outlier SNPs broadly mirrored outlier SVs across all three approaches (RDA, GDM, and GF), although the magnitude of genomic mismatch was lower for outlier SNPs (figs. S31 to S35).

Overall, genotype–phenotype analyses using outlier SNPs mirrored findings of outlier SVs. The RDA model with two outlier SNP genotype PCs demonstrated significant association ($p = 0.016$) with phenotypic variation with adjusted $R^2$ of 0.188. Genotype PC2 and RDA1 were the only significant predictor and constrained axis, respectively. No individual locus showed strong loading on this genotype PC while the RDA1 explained 24% of the total phenotypic variance. Response loadings on RDA1 indicated that L* contributed most strongly to the constrained axis (loading = 1.219), followed by b* (0.746) and a* -0.395). Variance partitioning across three predictor sets (two genotype PCs, two structure PCs, or two bioclim PCs) indicated that phenotypic variation was explained primarily by shared rather than unique components. The largest fraction of explained variance was attributable to the overlap between genotype and bioclimatic variables (16%), followed by the three-way overlap among genotype, bioclimate, and population structure (14%). In contrast, no unique genotype effect was detected, and the unique contribution of population structure was limited to 2% of the variation. Consistent with this pattern, partial RDA models conditioning on either population structure or bioclimatic PCs were not significant.

Univariate multiple regression produced similar results: the model for L* was highly significant ($p = 8.072 \times 10^{-5}$; adjusted $R^2 = 0.614$), but no individual predictor was significant. Models with a* and b* as response variables were not significant overall. Body mass was also significantly explained ($p = 0.008$), but this association was driven by age rather than genotype PCs. Partial least squares (PLS) analyses further supported the link between genotype PCs and plumage lightness. The optimal one-component model summarized most variation in both genotype predictors and phenotypic responses (permutation $p = 0.008$), with the first PLS axis explaining 89.5% and 67.1% of their variance, respectively. Genotype and multivariate phenotype scores were moderately correlated ($r = 0.54$), and this correlation increased when the analysis was restricted to L* ($r = 0.60$). When genotype predictors were residualized against population structure and/or climatic variables before PLS, however, model performance collapsed (all $Q^2 < 0$), and permutation tests were no longer significant.

# Figures

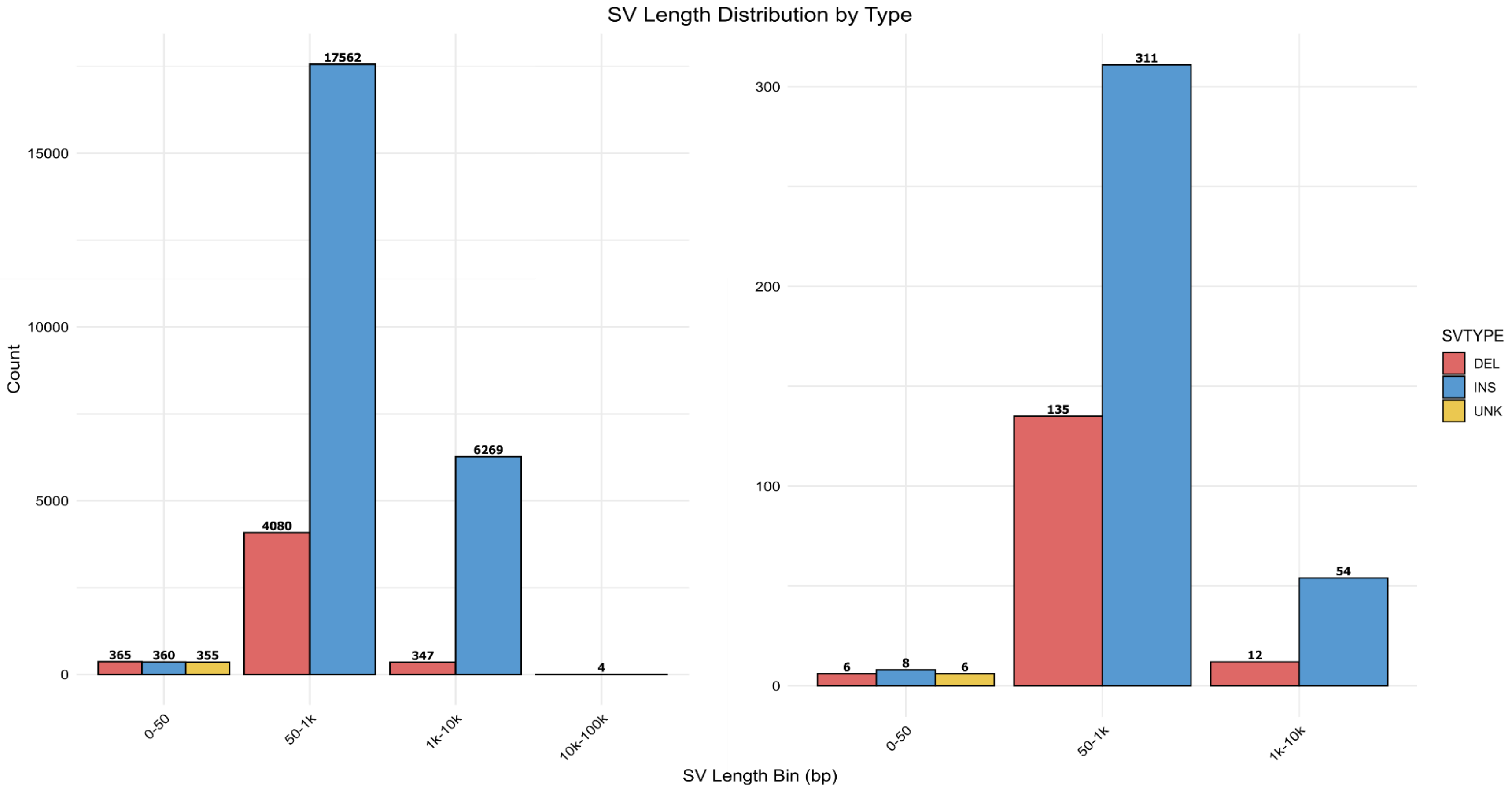

**Fig. S1.** Length distribution of all structural variants (SVs; left) and outlier SVs (right) by type. The SV type includes deletion (DEL), insertion (INS), and unknown (UNK; mostly multi-nucleotide polymorphisms).

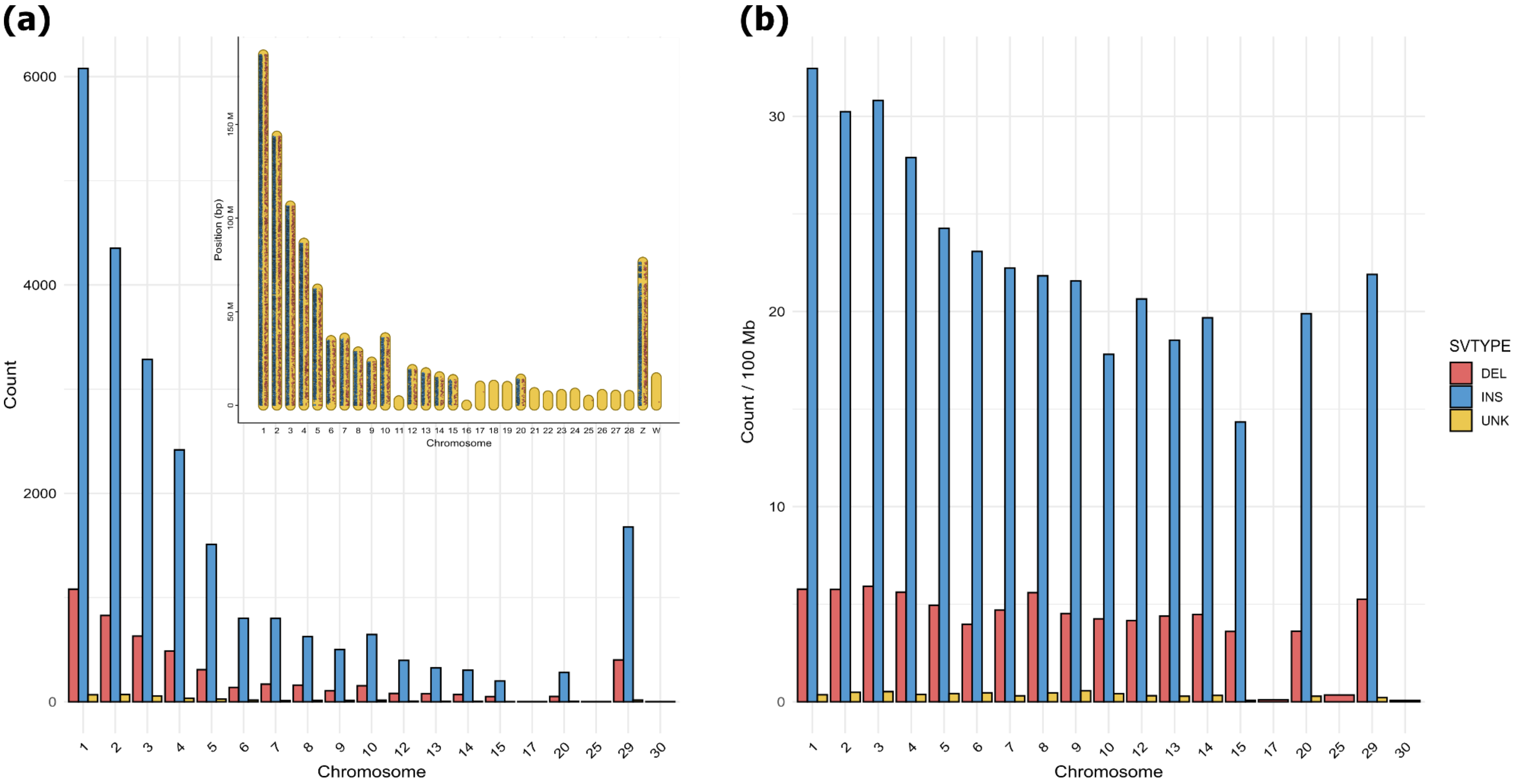

**Fig. S2.** Chromosomal distribution of genome-wide structural variants (SVs) that mapped to the chicken genome. SV types include deletions (DEL), insertions (INS), and unknown variants (UNK; primarily multi-nucleotide polymorphisms). (a) Number of genome-wide SVs per chromosome. (b) Number of genome-wide SVs per 100 Mb per chromosome. Only chromosomes harboring SVs are shown on the x-axis. The inset displays the distribution of SVs across all chromosomes. Genome-wide SV counts and density scaled with chromosome length and showed no evidence of chromosome-specific clustering.

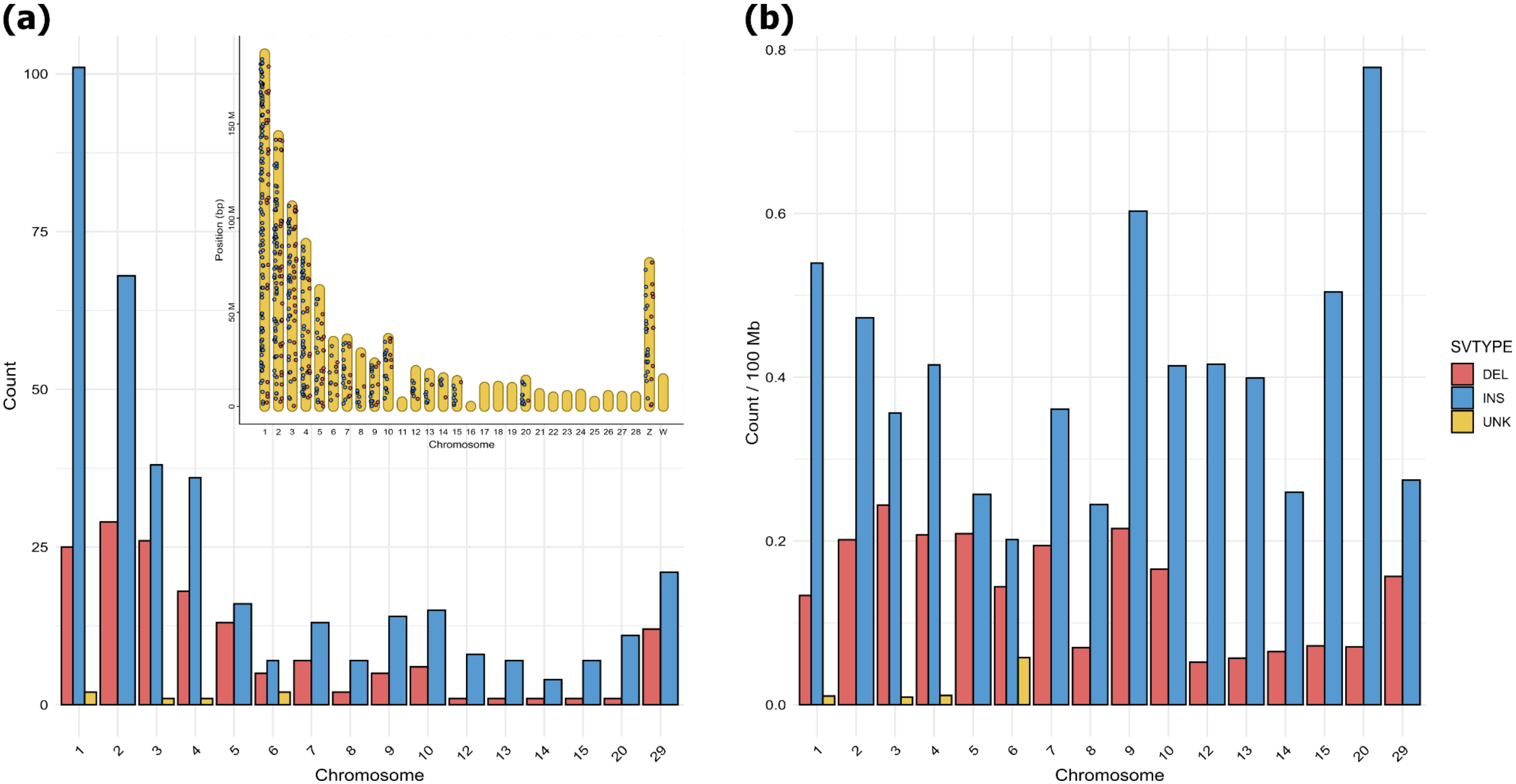

**Fig. S3.** Chromosomal distribution of outlier structural variants (SVs) that mapped to the chicken genome. SV types include deletions (DEL), insertions (INS), and unknown variants (UNK; primarily multi-nucleotide polymorphisms). (a) Number of outlier SVs per chromosome. (b) Number of outlier SVs per 100 Mb per chromosome. Only chromosomes harboring SVs are shown on the x-axis. The inset displays the distribution of SVs across all chromosomes. Outlier SV counts and density did not scale with chromosome length but showed suggestive evidence of chromosome-specific clustering.

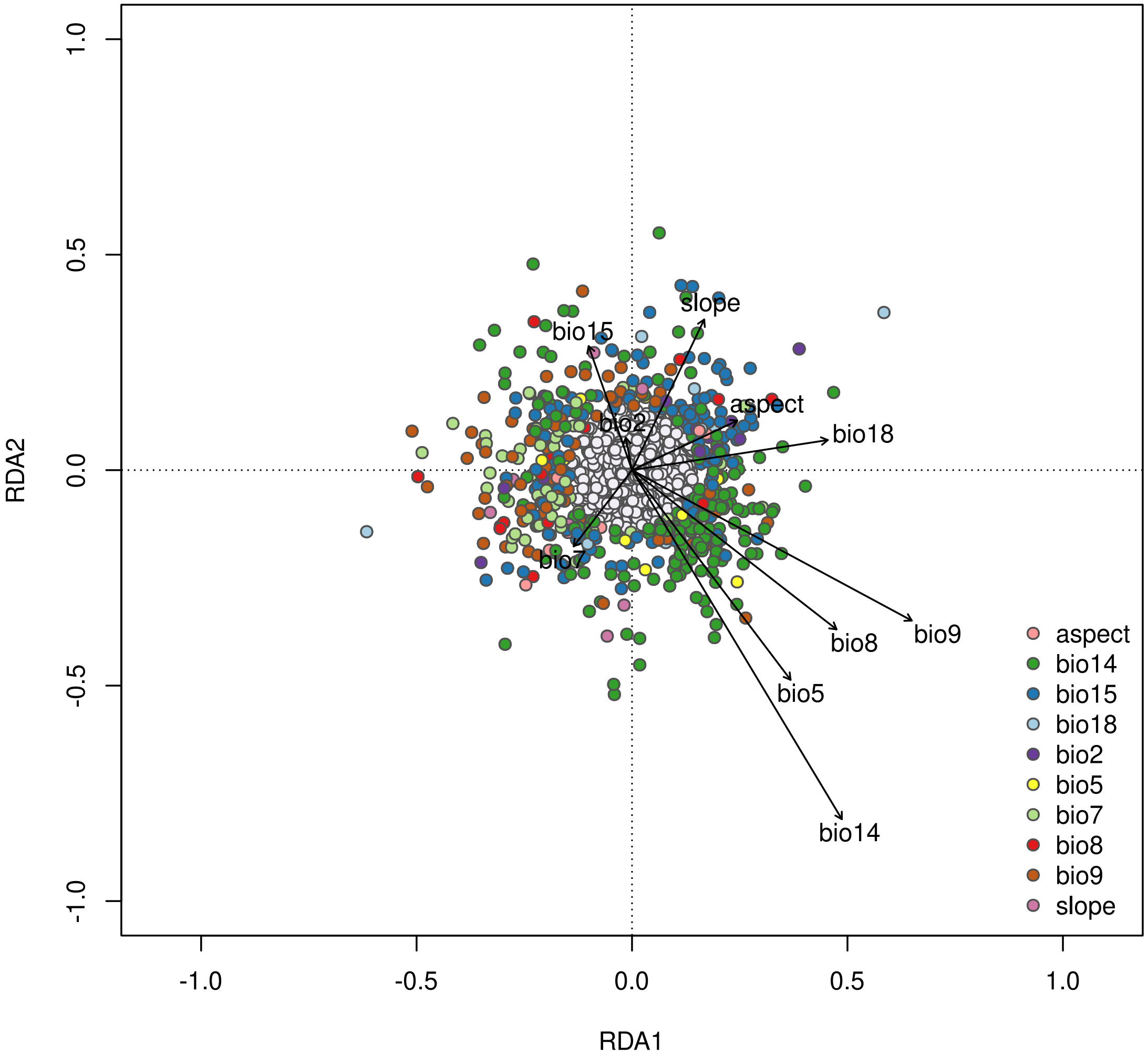

RDA2
1.0
0.5
0.0
-0.5
-1.0
-1.0
-0.5
0.0
0.5
1.0
RDA1
slope
bio15
aspect
bio2
bio18
bio7
bio8
bio9
bio5
bio14
aspect
bio14
bio15
bio18
bio2
bio5
bio7
bio8
bio9
slope

**Fig. S4.** RDA biplot of environmental variables and structural genomic variants. Neutral variants are shown in grey and outlier variants are color-coded according to the environmental variable of the highest correlation. The environmental arrows were scaled for proper visualization of their relative lengths. The Bio14 and Bio15 variables were the dominant environmental factors associated with the most outliers ($n = 200$ and 144, respectively). The two most influential environmental variables on RDA1 and RDA2 were Bio9 & Bio14 for the former and Bio5 & Bio14 for the latter.

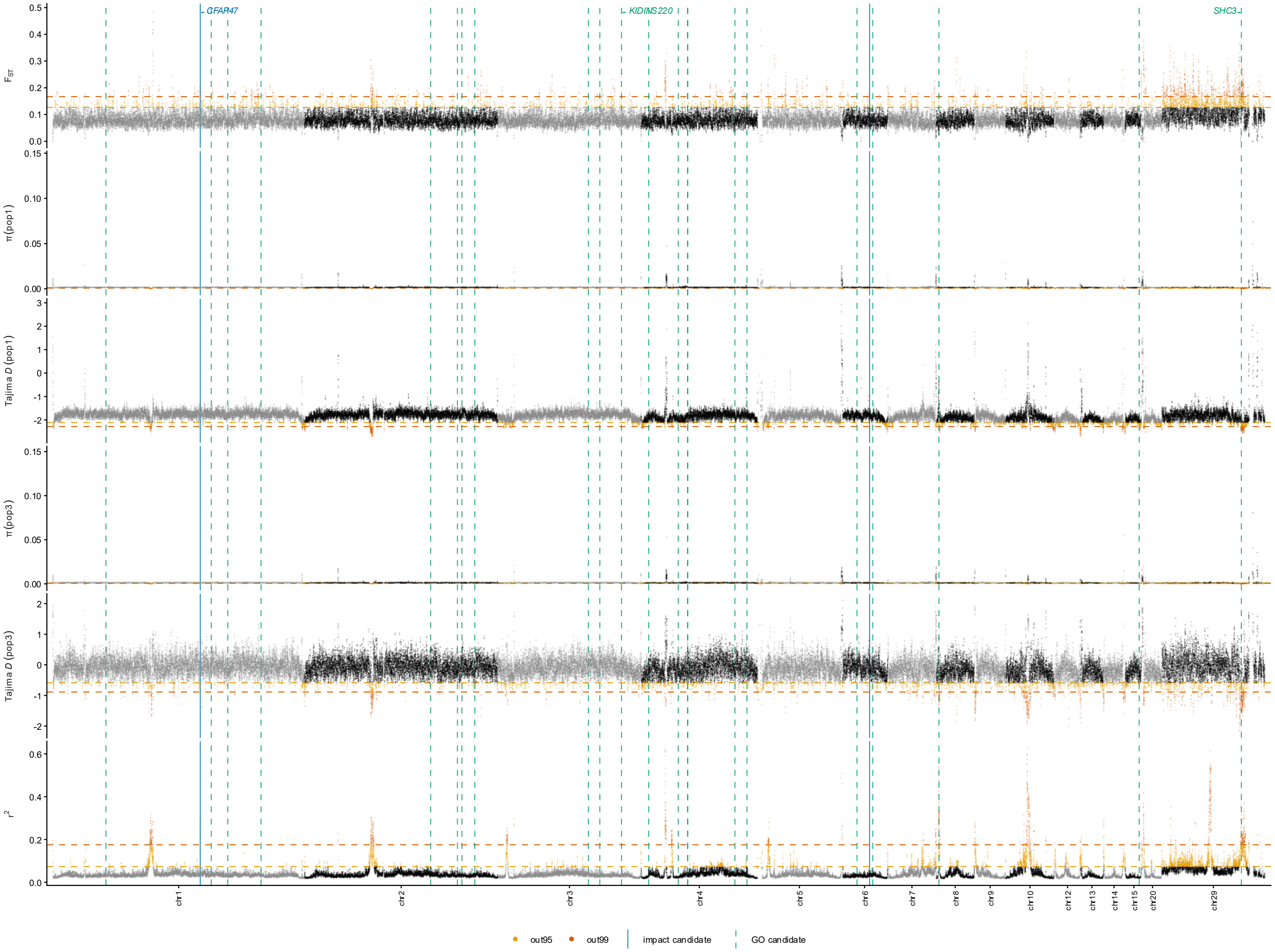

CFAP47
KIDINS220
SHC3
$F_{ST}$
0.5
0.4
0.3
0.2
0.1
0.0
π (pop1)
0.15
0.10
0.05
0.00
Tajima *D* (pop1)
3
2
1
0
-1
-2
π (pop3)
0.15
0.10
0.05
0.00
Tajima *D* (pop3)
2
1
0
-1
-2
$r^2$
0.6
0.4
0.2
0.0
chr1
chr2
chr3
chr4
chr5
chr6
chr7
chr8
chr9
chr10
chr12
chr13
chr14
chr15
chr20
chr29
out95
out99
impact candidate
GO candidate

**Fig. S5.** Genome-wide scans of differentiation, diversity, neutrality and linkage disequilibrium between the two most divergent clusters of Montezuma quail. Panels show, from top to bottom, $F_{ST}$ between the Mexico-wide (pop1; n = 66) and Central Texas + Coahuila (pop3; n = 10) clusters; nucleotide diversity ($\pi$) and Tajima's $D$ for each cluster; and linkage disequilibrium (mean $r^2$ among SNP pairs 1–10 kb apart). All statistics were estimated from genotype likelihoods in 50-kb windows with a 10-kb step. Points alternate grey and black by chromosome; orange and red points indicate windows beyond the 95th and 99th percentiles of the autosomal distribution, respectively, taken from the upper tail for $F_{ST}$ and $r^2$ and from the lower tail for $\pi$ and Tajima's $D$ (dashed horizontal lines). Vertical lines mark outlier SVs with a predicted functional impact (solid) and SVs overlapping genes in GO terms nominally significant in both enrichment tests (dashed); genes discussed in the text are labelled. Chromosome 29 corresponds to the Z chromosome; because its effective population size is lower than that of the autosomes, its elevated $F_{ST}$ and $r^2$ relative to autosomal thresholds are expected and should not be interpreted as evidence of selection.

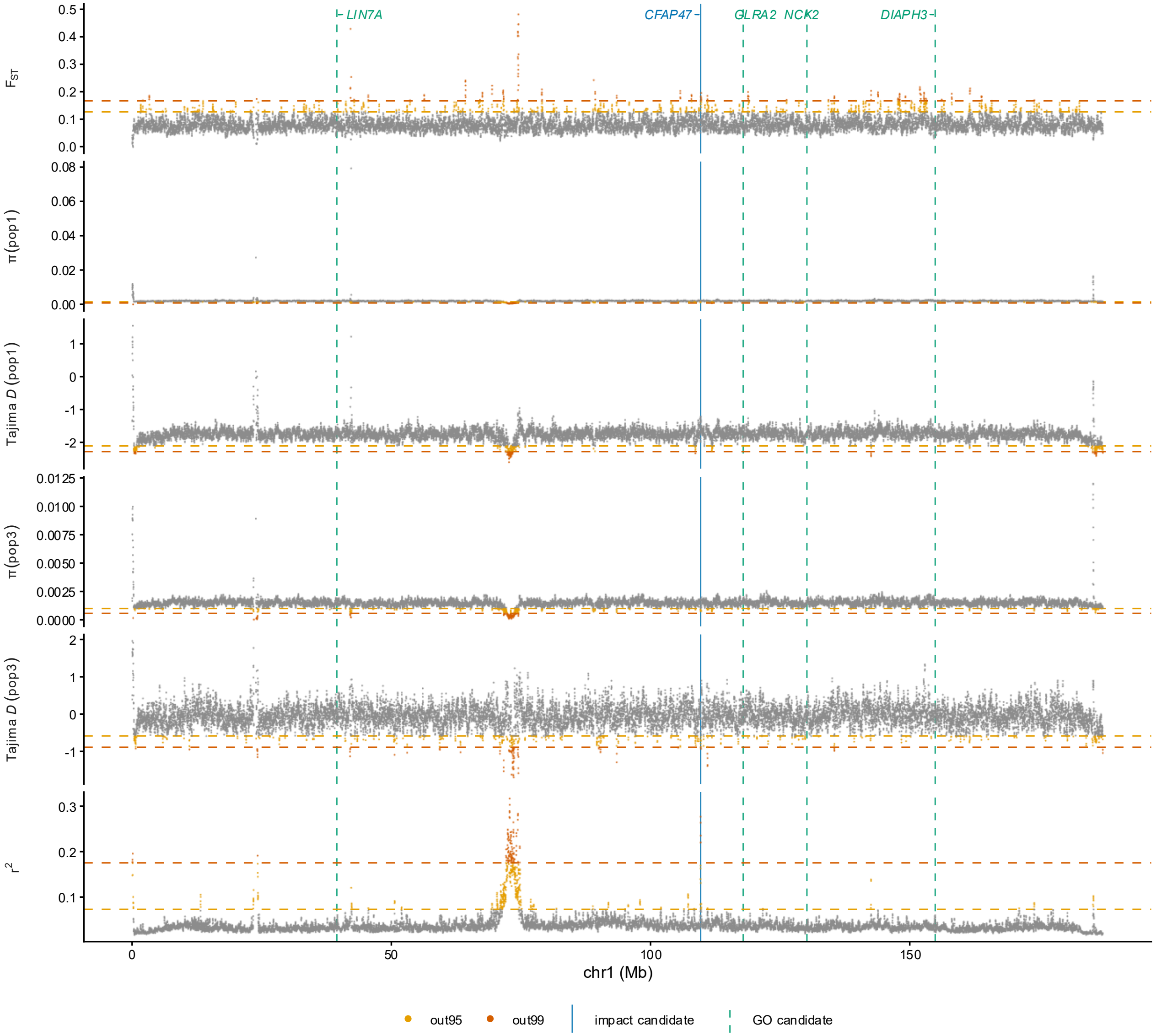

LIN7A
CFAP47
GLRA2
NCK2
DIAPH3
$F_{ST}$
0.5
0.4
0.3
0.2
0.1
0.0
π (pop1)
0.08
0.06
0.04
0.02
0.00
Tajima *D* (pop1)
1
0
-1
-2
π (pop3)
0.0125
0.0100
0.0075
0.0050
0.0025
0.0000
Tajima *D* (pop3)
2
1
0
-1
$r^2$
0.3
0.2
0.1
0
50
100
150
chr1 (Mb)
out95
out99
impact candidate
GO candidate

**Fig. S6.** Scans of differentiation, diversity, neutrality and linkage disequilibrium along chromosome 1 between the two most divergent clusters of Montezuma quail. Panels show, from top to bottom, $F_{ST}$ between the Mexico-wide (pop1; n = 66) and Central Texas + Coahuila (pop3; n = 10) clusters; nucleotide diversity ($\pi$) and Tajima's *D* for each cluster; and linkage disequilibrium (mean $r^2$ among SNP pairs 1–10 kb apart). All statistics were estimated from genotype likelihoods in 50-kb windows with a 10-kb step. Orange and red points indicate windows beyond the 95th and 99th percentiles of the autosomal distribution, respectively, taken from the upper tail for $F_{ST}$ and $r^2$ and from the lower tail for $\pi$ and Tajima's *D* (dashed horizontal lines). Vertical lines mark outlier SVs with a predicted functional impact (solid; *CFAP47*) and SVs overlapping genes in GO terms nominally significant in both enrichment tests (dashed; *LIN7A*, *GLRA2*, *NCK2*, *DIAPH3*).

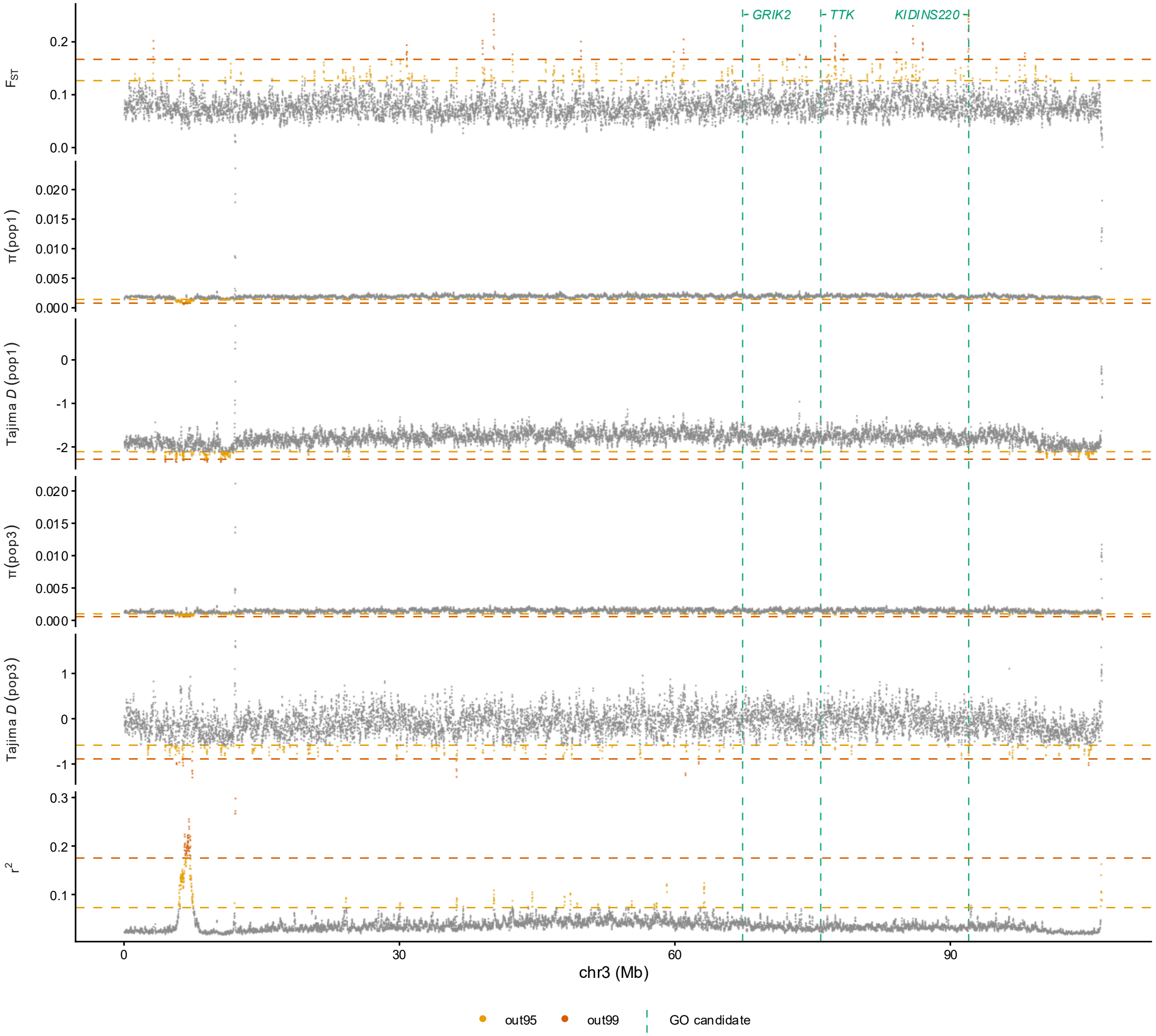

GRIK2
TTK
KIDINS220
$F_{ST}$
0.2
0.1
0.0
π (pop1)
0.020
0.015
0.010
0.005
0.000
Tajima D (pop1)
0
-1
-2
π (pop3)
0.020
0.015
0.010
0.005
0.000
Tajima D (pop3)
1
0
-1
$r^2$
0.3
0.2
0.1
0
30
60
90
chr3 (Mb)
out95
out99
GO candidate

**Fig. S7.** Scans of differentiation, diversity, neutrality and linkage disequilibrium along chromosome 3 between the two most divergent clusters of Montezuma quail. Panels show, from top to bottom, $F_{ST}$ between the Mexico-wide (pop1; n = 66) and Central Texas + Coahuila (pop3; n = 10) clusters; nucleotide diversity ($\pi$) and Tajima's *D* for each cluster; and linkage disequilibrium (mean $r^2$ among SNP pairs 1–10 kb apart). All statistics were estimated from genotype likelihoods in 50-kb windows with a 10-kb step. Orange and red points indicate windows beyond the 95th and 99th percentiles of the autosomal distribution, respectively, taken from the upper tail for $F_{ST}$ and $r^2$ and from the lower tail for $\pi$ and Tajima's *D* (dashed horizontal lines). Vertical lines mark outlier SVs overlapping genes in GO terms nominally significant in both enrichment tests (dashed; *GRIK2*, *TTK*, *KIDINS220*).

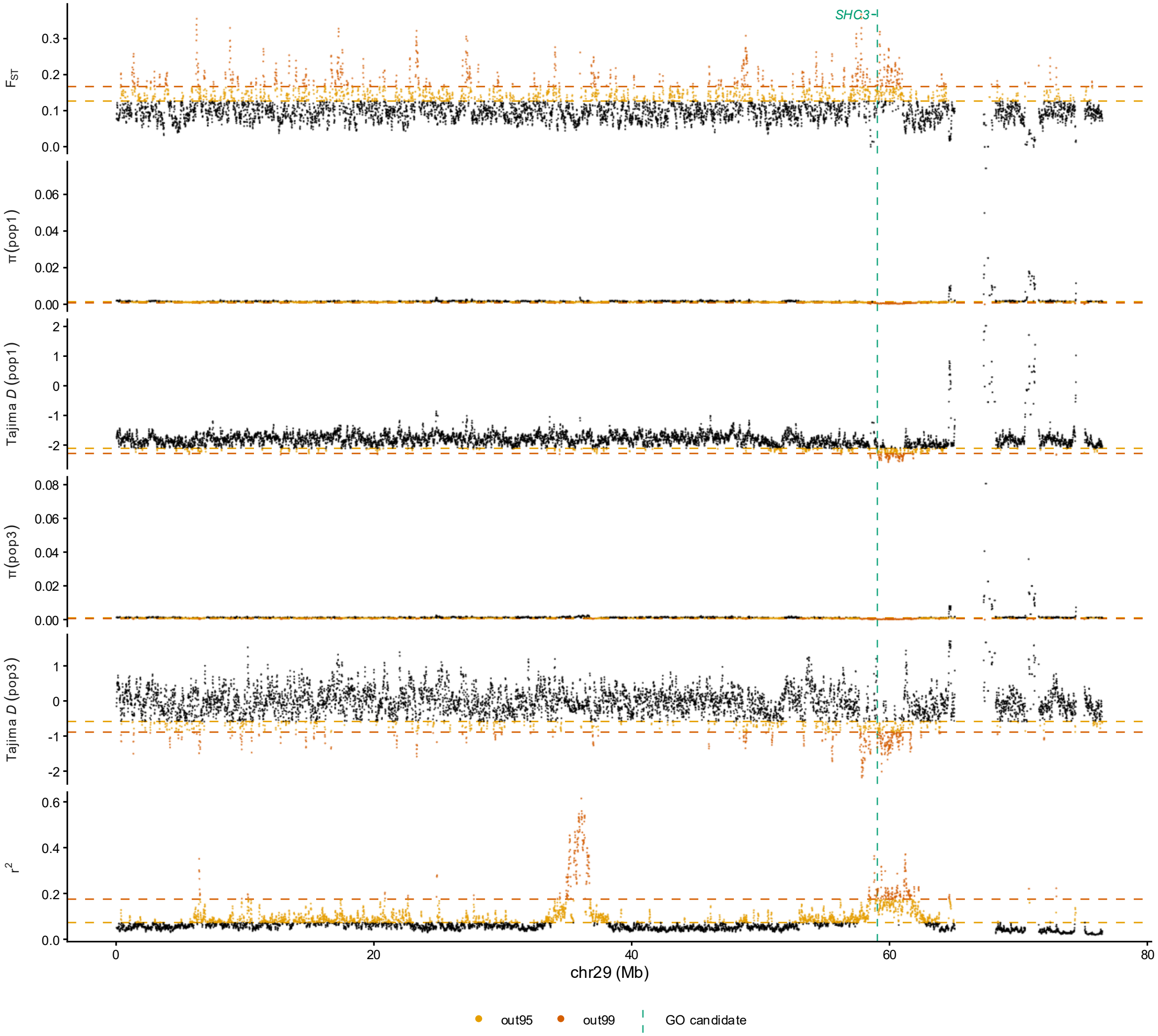

SHC3
$F_{ST}$
0.3
0.2
0.1
0.0
π (pop1)
0.06
0.04
0.02
0.00
Tajima *D* (pop1)
2
1
0
-1
-2
π (pop3)
0.08
0.06
0.04
0.02
0.00
Tajima *D* (pop3)
1
0
-1
-2
$r^2$
0.6
0.4
0.2
0.0
0
20
40
60
80
chr29 (Mb)
out95
out99
GO candidate

**Fig. S8.** Scans of differentiation, diversity, neutrality and linkage disequilibrium along chromosome Z (= chromosome 29) between the two most divergent clusters of Montezuma quail. Panels show, from top to bottom, $F_{ST}$ between the Mexico-wide (pop1; n = 66) and Central Texas + Coahuila (pop3; n = 10) clusters; nucleotide diversity (π) and Tajima's *D* for each cluster; and linkage disequilibrium (mean $r^2$ among SNP pairs 1–10 kb apart). All statistics were estimated from genotype likelihoods in 50-kb windows with a 10-kb step. Orange and red points indicate windows beyond the 95th and 99th percentiles of the autosomal distribution, respectively, taken from the upper tail for $F_{ST}$ and $r^2$ and from the lower tail for π and Tajima's *D* (dashed horizontal lines). A vertical line marks an outlier SV overlapping a gene in GO terms nominally significant in both enrichment tests (dashed; *SHC3*).

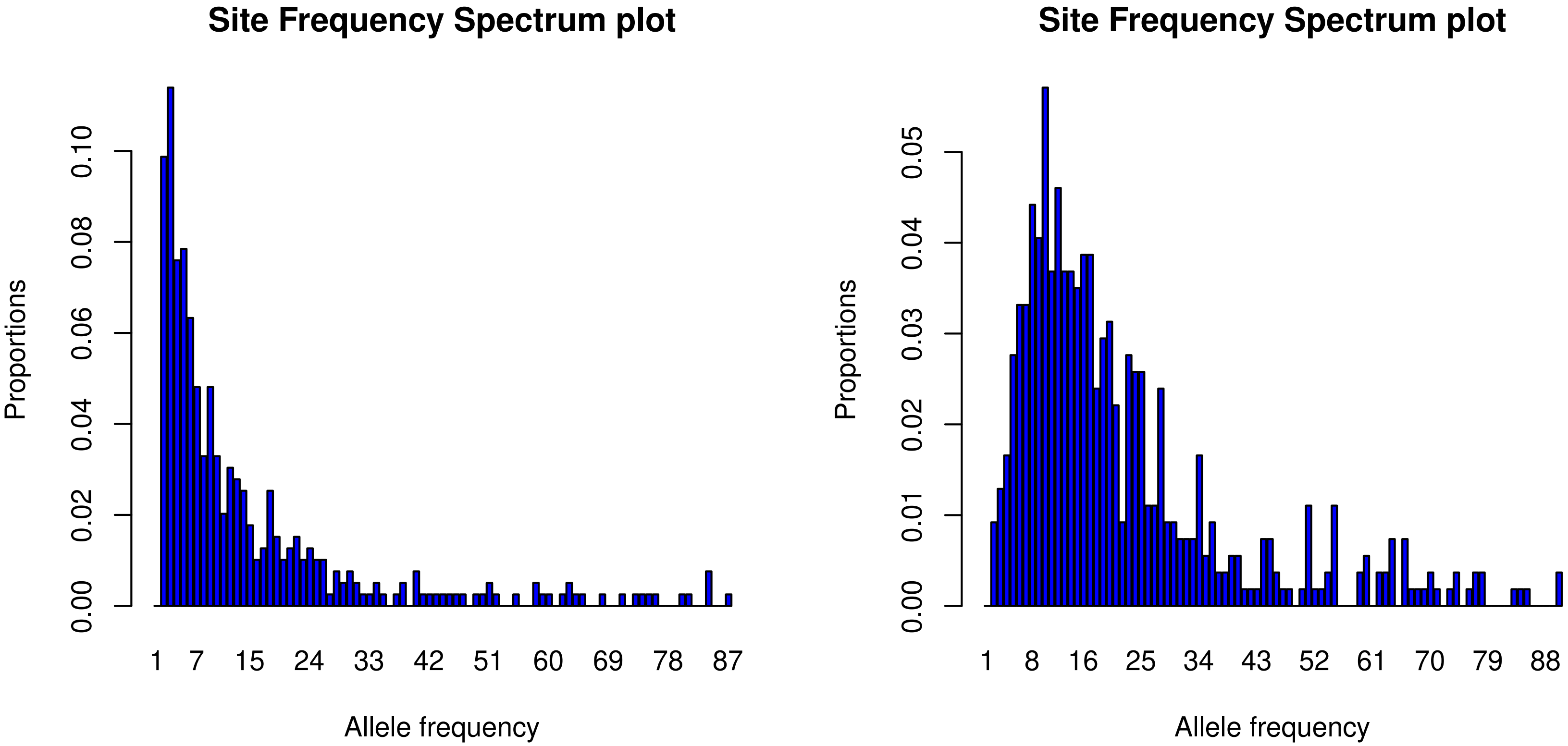

**Fig. S9.** Site frequency spectra of all structural variants (left) and outlier structural variants (right), shown as proportions of variants in each folded frequency class across all 91 individuals. The full SV set provides a genome-wide empirical reference reflecting demographic history and predominantly neutral processes. Outlier SVs depart from this reference, with fewer rare variants and a relative excess at intermediate frequencies.

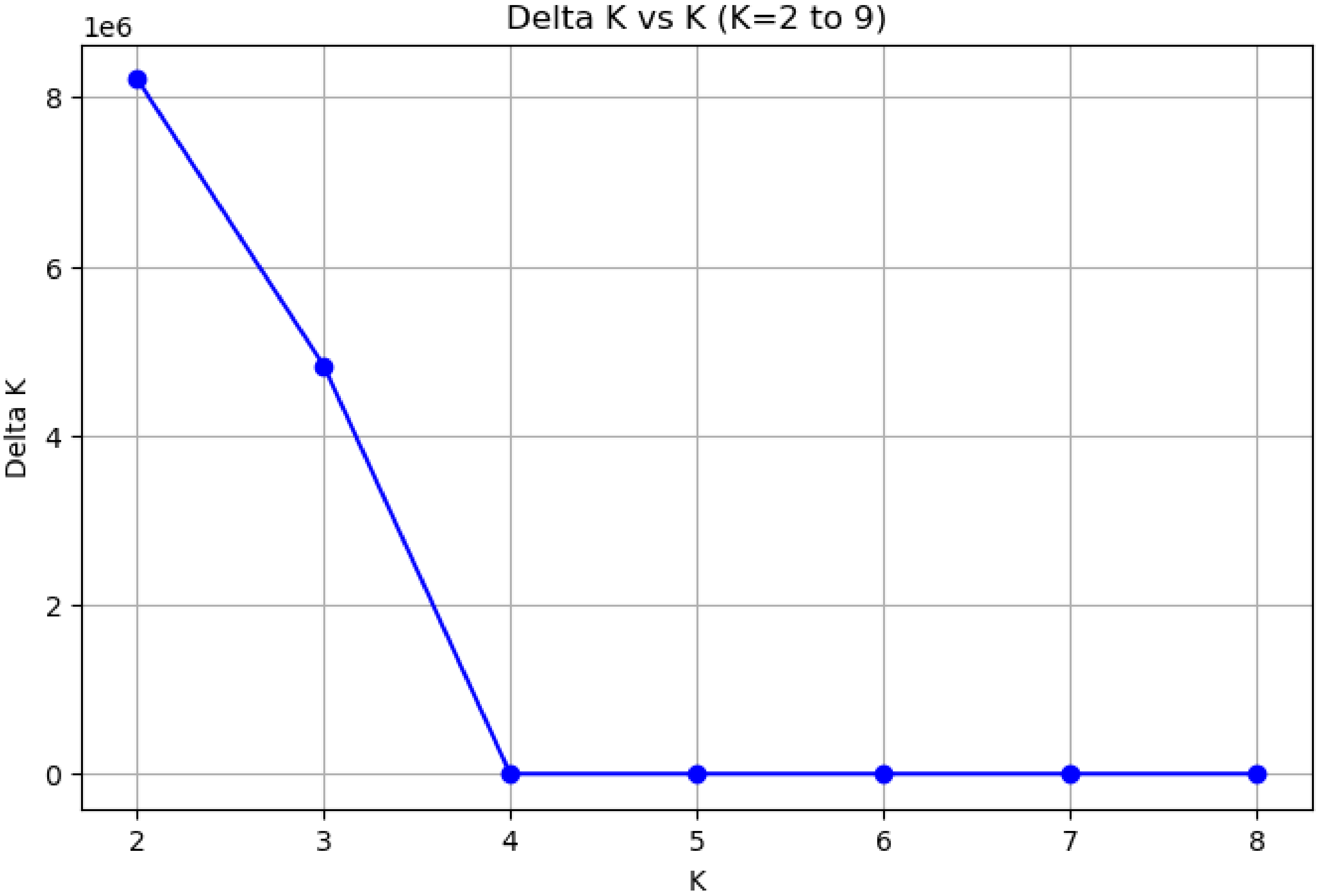

Delta K vs K (K=2 to 9)
1e6
Delta K
8
6
4
2
0
2 3 4 5 6 7 8
K

**Fig. S10.** Delta K values from K = 2 to K= 9 from admixture analysis according to the Evanno et al. (2005) (25) method. The best-supported K value was 2.

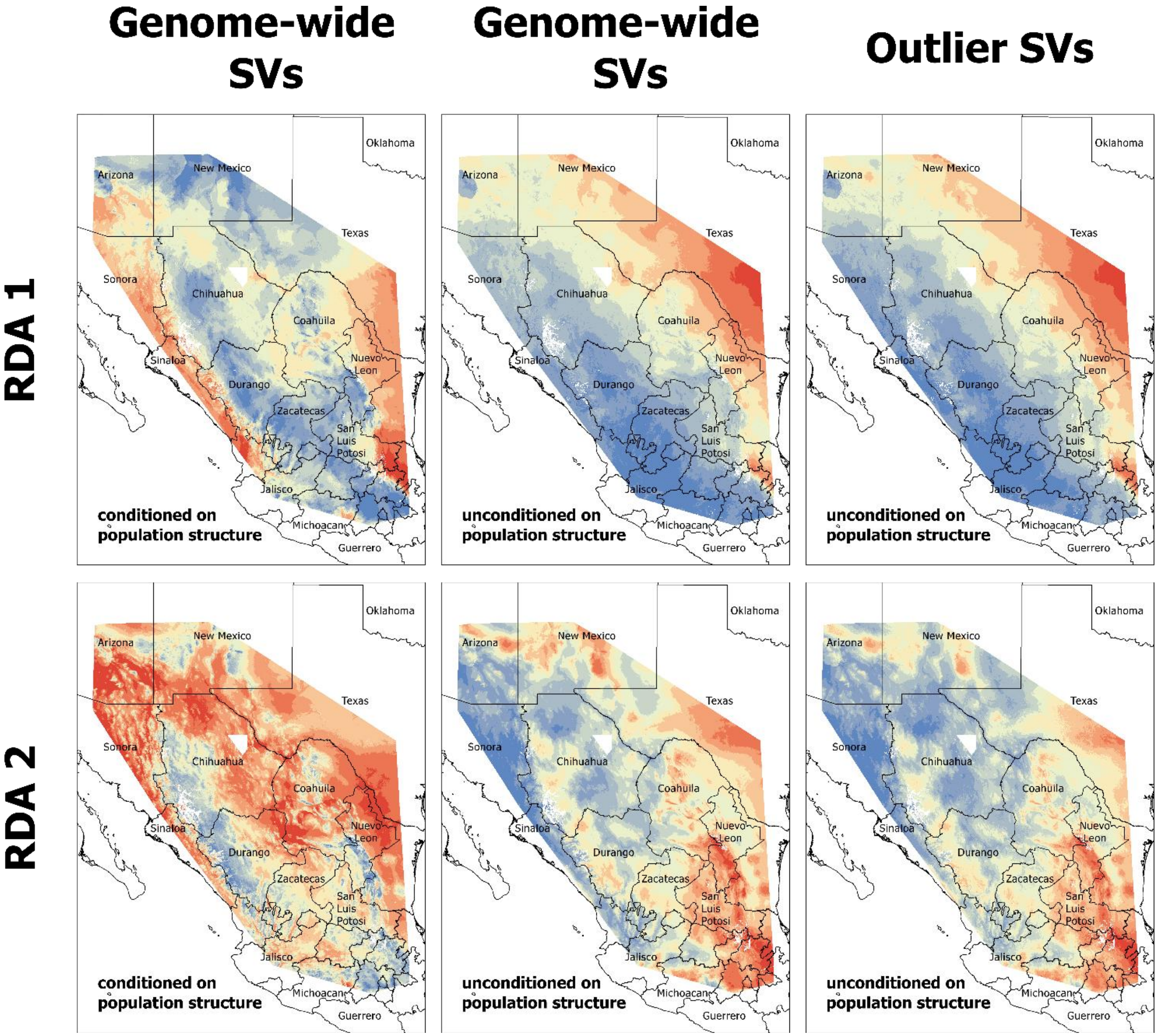

Genome-wide SVs
Genome-wide SVs
Outlier SVs
RDA 1
Oklahoma
Arizona
New Mexico
Texas
Sonora
Chihuahua
Coahuila
Sinaloa
Nuevo Leon
Durango
Zacatecas
San Luis Potosi
Jalisco
Michoacan
Guerrero
conditioned on population structure
Oklahoma
Arizona
New Mexico
Texas
Sonora
Chihuahua
Coahuila
Sinaloa
Nuevo Leon
Durango
Zacatecas
San Luis Potosi
Jalisco
Michoacan
Guerrero
unconditioned on population structure
Oklahoma
Arizona
New Mexico
Texas
Sonora
Chihuahua
Coahuila
Sinaloa
Nuevo Leon
Durango
Zacatecas
San Luis Potosi
Jalisco
Michoacan
Guerrero
unconditioned on population structure
RDA 2
Oklahoma
Arizona
New Mexico
Texas
Sonora
Chihuahua
Coahuila
Sinaloa
Nuevo Leon
Durango
Zacatecas
San Luis Potosi
Jalisco
Michoacan
Guerrero
conditioned on population structure
Oklahoma
Arizona
New Mexico
Texas
Sonora
Chihuahua
Coahuila
Sinaloa
Nuevo Leon
Durango
Zacatecas
San Luis Potosi
Jalisco
Michoacan
Guerrero
unconditioned on population structure
Oklahoma
Arizona
New Mexico
Texas
Sonora
Chihuahua
Coahuila
Sinaloa
Nuevo Leon
Durango
Zacatecas
San Luis Potosi
Jalisco
Michoacan
Guerrero
unconditioned on population structure

**Fig. S11.** Spatial patterns of adaptive genetic structure in Montezuma quail across the species' range. Rows correspond to RDA Axes, RDA1 and RDA2.Columns represent SV sets, genome-wide SVs and outlier SVs. In-panel text box indicates whether population genetic structure was accounted for. The depicted geographic range represents a minimum convex hull of occurrence records buffered by 5 km to approximate contemporary dispersal limits; distinct colors depict ten distinct categories of adaptation index values across the landscape (Jenks natural breaks for illustration). When neutral genetic structure was accounted for, differences between the spatial adaptive patterns inferred from outlier SVs and genome-wide SVs became more pronounced (see also Fig. 3 G and H). Both the RDA1 and RDA2 patterns were more spatially continuous for genome-wide SVs (leftmost) than for outlier SVs (Fig. 3 G and H).

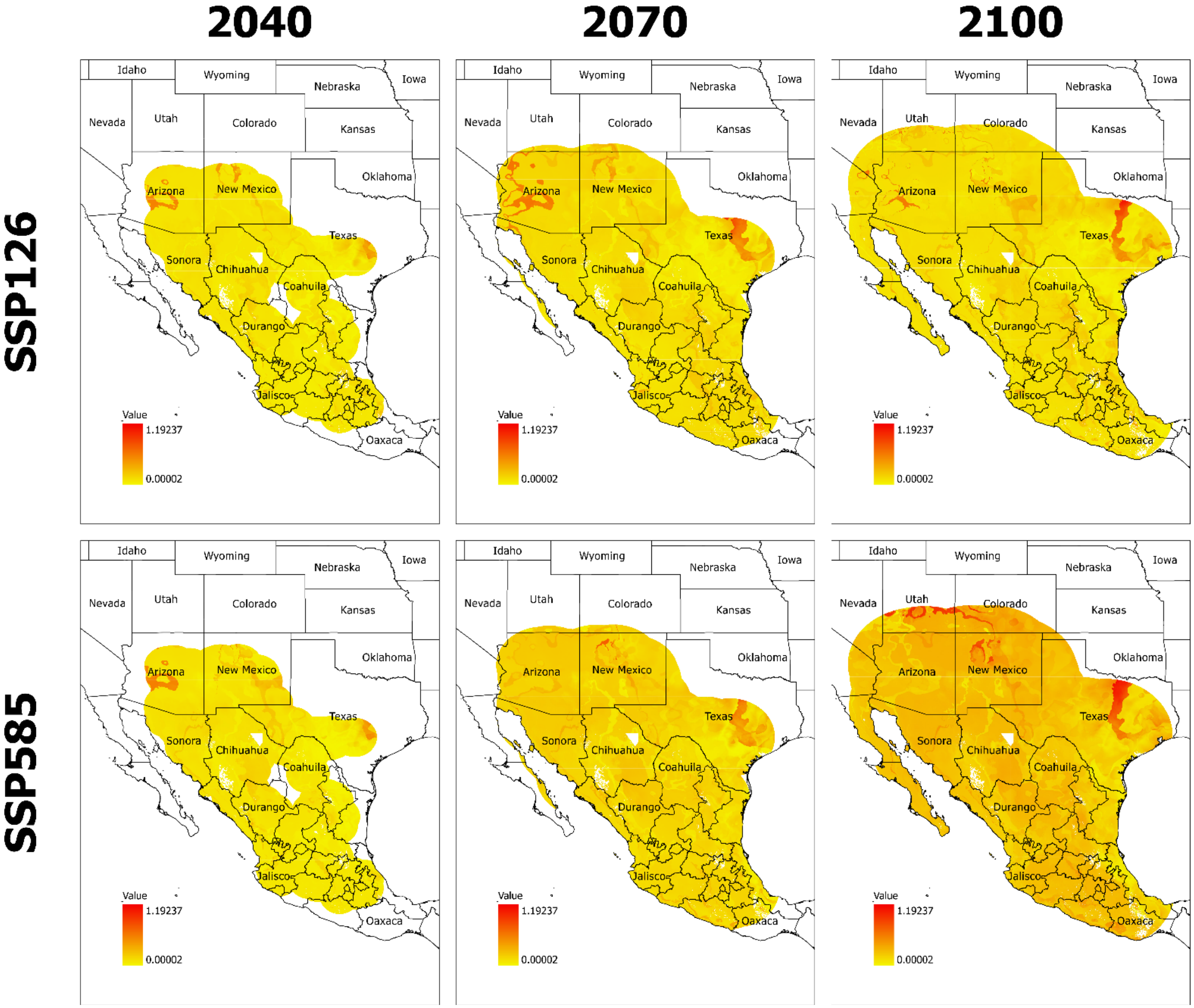

2040
2070
2100
SSP126
SSP585

Idaho
Wyoming
Nebraska
Iowa
Nevada
Utah
Colorado
Kansas
Oklahoma
Arizona
New Mexico
Texas
Sonora
Chihuahua
Coahuila
Durango
Jalisco
Oaxaca
Value
1.19237
0.00002

Idaho
Wyoming
Nebraska
Iowa
Nevada
Utah
Colorado
Kansas
Oklahoma
Arizona
New Mexico
Texas
Sonora
Chihuahua
Coahuila
Durango
Jalisco
Oaxaca
Value
1.19237
0.00002

Idaho
Wyoming
Nebraska
Iowa
Nevada
Utah
Colorado
Kansas
Oklahoma
Arizona
New Mexico
Texas
Sonora
Chihuahua
Coahuila
Durango
Jalisco
Oaxaca
Value
1.19237
0.00002

Idaho
Wyoming
Nebraska
Iowa
Nevada
Utah
Colorado
Kansas
Oklahoma
Arizona
New Mexico
Texas
Sonora
Chihuahua
Coahuila
Durango
Jalisco
Oaxaca
Value
1.19237
0.00002

Idaho
Wyoming
Nebraska
Iowa
Nevada
Utah
Colorado
Kansas
Oklahoma
Arizona
New Mexico
Texas
Sonora
Chihuahua
Coahuila
Durango
Jalisco
Oaxaca
Value
1.19237
0.00002

Idaho
Wyoming
Nebraska
Iowa
Nevada
Utah
Colorado
Kansas
Oklahoma
Arizona
New Mexico
Texas
Sonora
Chihuahua
Coahuila
Durango
Jalisco
Oaxaca
Value
1.19237
0.00002

**Fig. S12.** Projected genomic offset derived from Redundancy analysis (RDA) using outlier SVs. Rows correspond to two climate scenarios: SSP126 (the most moderate scenario; top) and SSP585 (the most eextreme scenario; bottom). Columns represent three future time periods: 2040 (left), 2070 (middle), and 2100 (right). The depicted geographic range at each time period reflects the maximum possible extent of the species given its dispersal capacity up to that time. Regardless of the scenario, SSP126 or 585, U.S. peripheral populations consistently show greater genomic mismatch over time, with mismatches intensifying under SSP585.

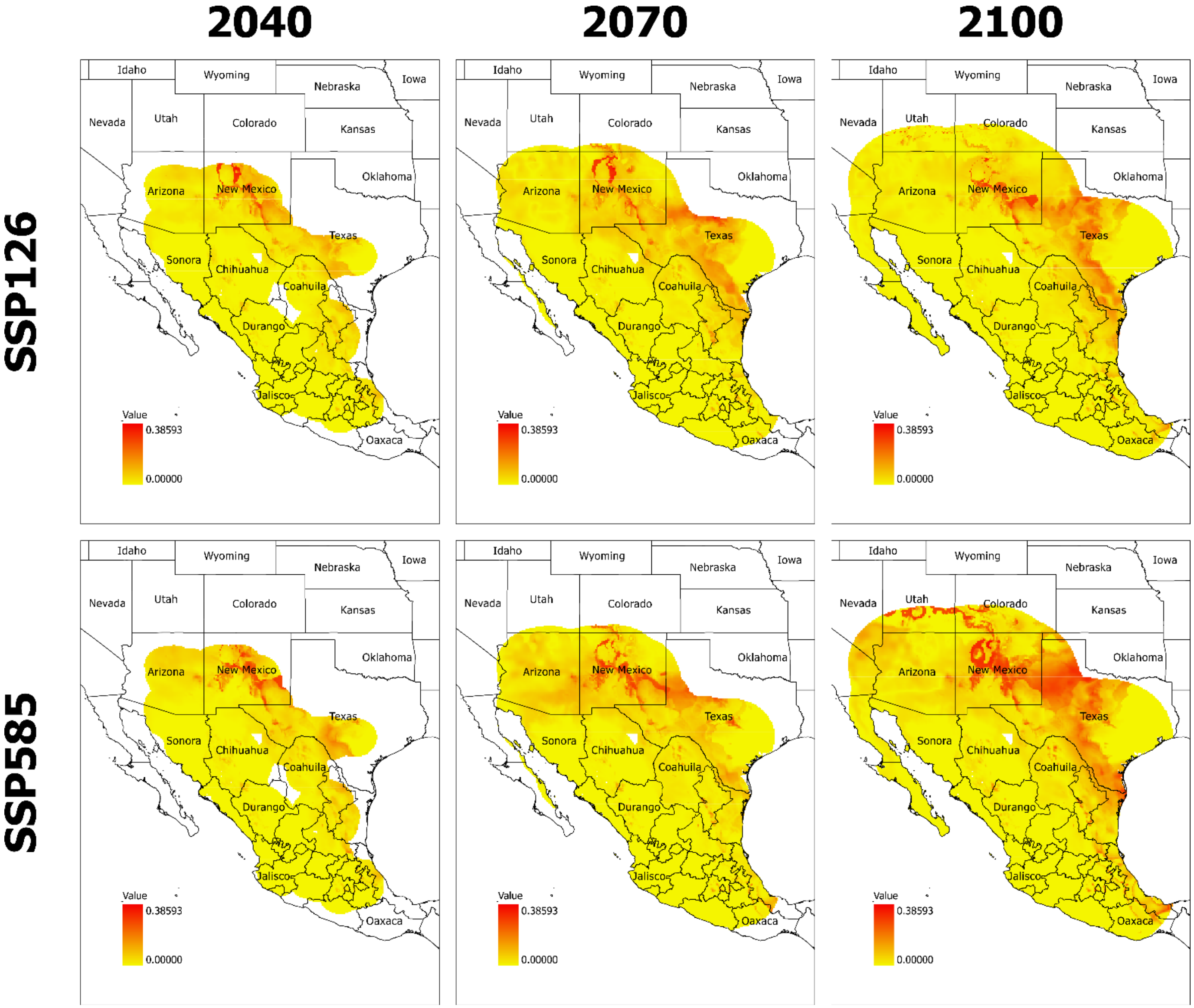

2040
2070
2100
SSP126
SSP585
Idaho
Wyoming
Nebraska
Iowa
Nevada
Utah
Colorado
Kansas
Arizona
New Mexico
Oklahoma
Texas
Sonora
Chihuahua
Coahuila
Durango
Jalisco
Oaxaca
Value
0.38593
0.00000
Idaho
Wyoming
Nebraska
Iowa
Nevada
Utah
Colorado
Kansas
Arizona
New Mexico
Oklahoma
Texas
Sonora
Chihuahua
Coahuila
Durango
Jalisco
Oaxaca
Value
0.38593
0.00000
Idaho
Wyoming
Nebraska
Iowa
Nevada
Utah
Colorado
Kansas
Arizona
New Mexico
Oklahoma
Texas
Sonora
Chihuahua
Coahuila
Durango
Jalisco
Oaxaca
Value
0.38593
0.00000
Idaho
Wyoming
Nebraska
Iowa
Nevada
Utah
Colorado
Kansas
Arizona
New Mexico
Oklahoma
Texas
Sonora
Chihuahua
Coahuila
Durango
Jalisco
Oaxaca
Value
0.38593
0.00000
Idaho
Wyoming
Nebraska
Iowa
Nevada
Utah
Colorado
Kansas
Arizona
New Mexico
Oklahoma
Texas
Sonora
Chihuahua
Coahuila
Durango
Jalisco
Oaxaca
Value
0.38593
0.00000
Idaho
Wyoming
Nebraska
Iowa
Nevada
Utah
Colorado
Kansas
Arizona
New Mexico
Oklahoma
Texas
Sonora
Chihuahua
Coahuila
Durango
Jalisco
Oaxaca
Value
0.38593
0.00000

**Fig. S13.** Projected local genomic offset derived from Generalized Dissimilarity Modeling (GDM) using outlier SVs. Rows correspond to two climate scenarios: SSP126 (the most moderate scenario; top) and SSP585 (the most eextreme scenario; bottom). Columns represent three future time periods: 2040 (left), 2070 (middle), and 2100 (right). The depicted geographic range at each time period reflects the maximum possible extent of the species given its dispersal capacity up to that time. Regardless of the scenario, SSP126 or 585, southwestern USA and eastern Mexico regions show higher genomic mismatches than others.

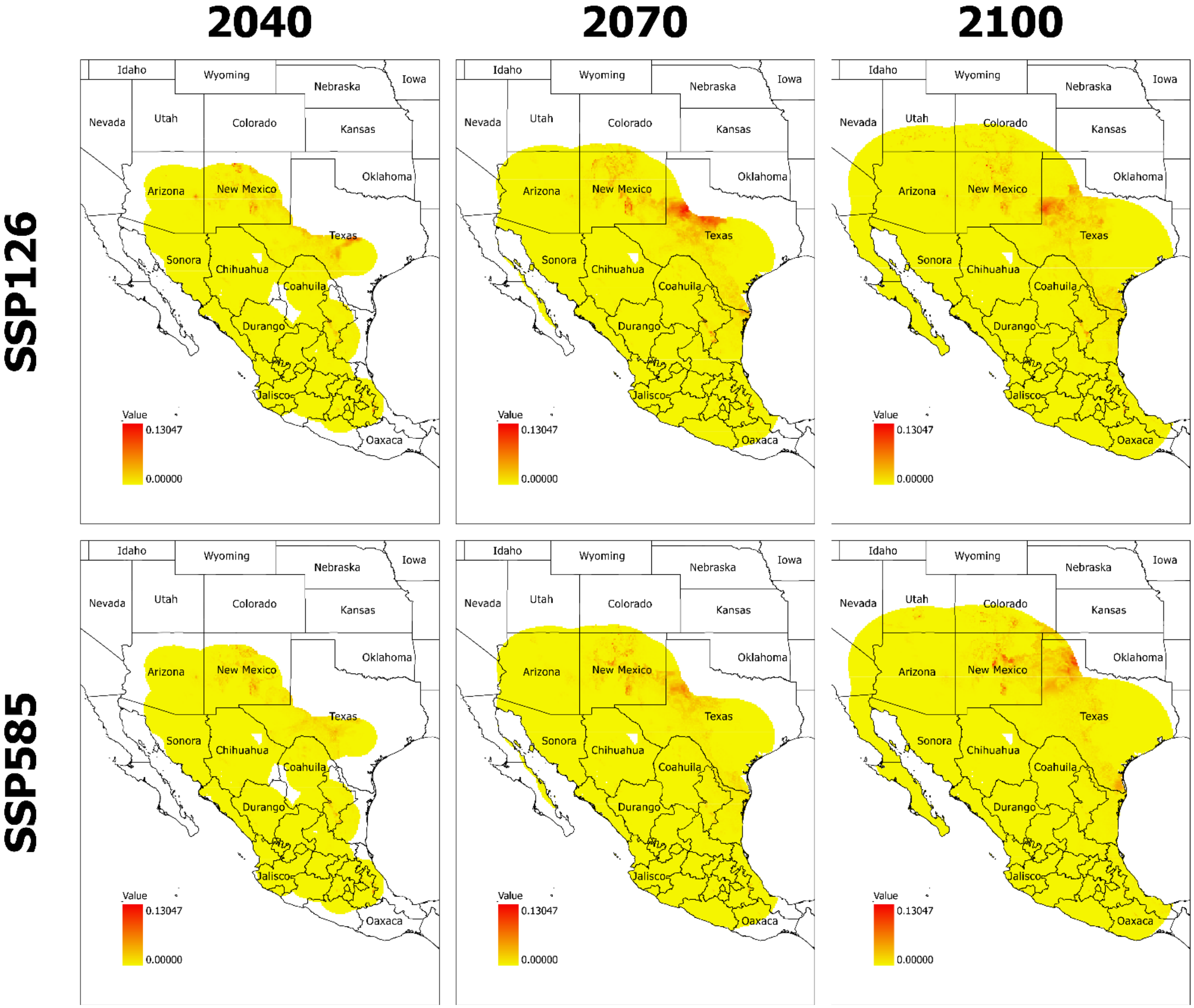

2040
2070
2100
SSP126
Idaho
Wyoming
Nebraska
Iowa
Nevada
Utah
Colorado
Kansas
Arizona
New Mexico
Oklahoma
Texas
Sonora
Chihuahua
Coahuila
Durango
Jalisco
Oaxaca
Value
0.13047
0.00000
Idaho
Wyoming
Nebraska
Iowa
Nevada
Utah
Colorado
Kansas
Arizona
New Mexico
Oklahoma
Texas
Sonora
Chihuahua
Coahuila
Durango
Jalisco
Oaxaca
Value
0.13047
0.00000
Idaho
Wyoming
Nebraska
Iowa
Nevada
Utah
Colorado
Kansas
Arizona
New Mexico
Oklahoma
Texas
Sonora
Chihuahua
Coahuila
Durango
Jalisco
Oaxaca
Value
0.13047
0.00000
SSP585
Idaho
Wyoming
Nebraska
Iowa
Nevada
Utah
Colorado
Kansas
Arizona
New Mexico
Oklahoma
Texas
Sonora
Chihuahua
Coahuila
Durango
Jalisco
Oaxaca
Value
0.13047
0.00000
Idaho
Wyoming
Nebraska
Iowa
Nevada
Utah
Colorado
Kansas
Arizona
New Mexico
Oklahoma
Texas
Sonora
Chihuahua
Coahuila
Durango
Jalisco
Oaxaca
Value
0.13047
0.00000
Idaho
Wyoming
Nebraska
Iowa
Nevada
Utah
Colorado
Kansas
Arizona
New Mexico
Oklahoma
Texas
Sonora
Chihuahua
Coahuila
Durango
Jalisco
Oaxaca
Value
0.13047
0.00000

**Fig. S14.** Projected reverse genomic offset derived from Generalized Dissimilarity Modeling (GDM) using outlier SVs. Rows correspond to two climate scenarios: SSP126 (the most moderate scenario; top) and SSP585 (the most extreme scenario; bottom). Columns represent three future time periods: 2040 (left), 2070 (middle), and 2100 (right). The depicted geographic range at each time period reflects the maximum possible extent of the species given its dispersal capacity up to that time. Regardless of the scenario, SSP126 or 585, Texas and New Mexico regions show higher genomic mismatches than other regions.

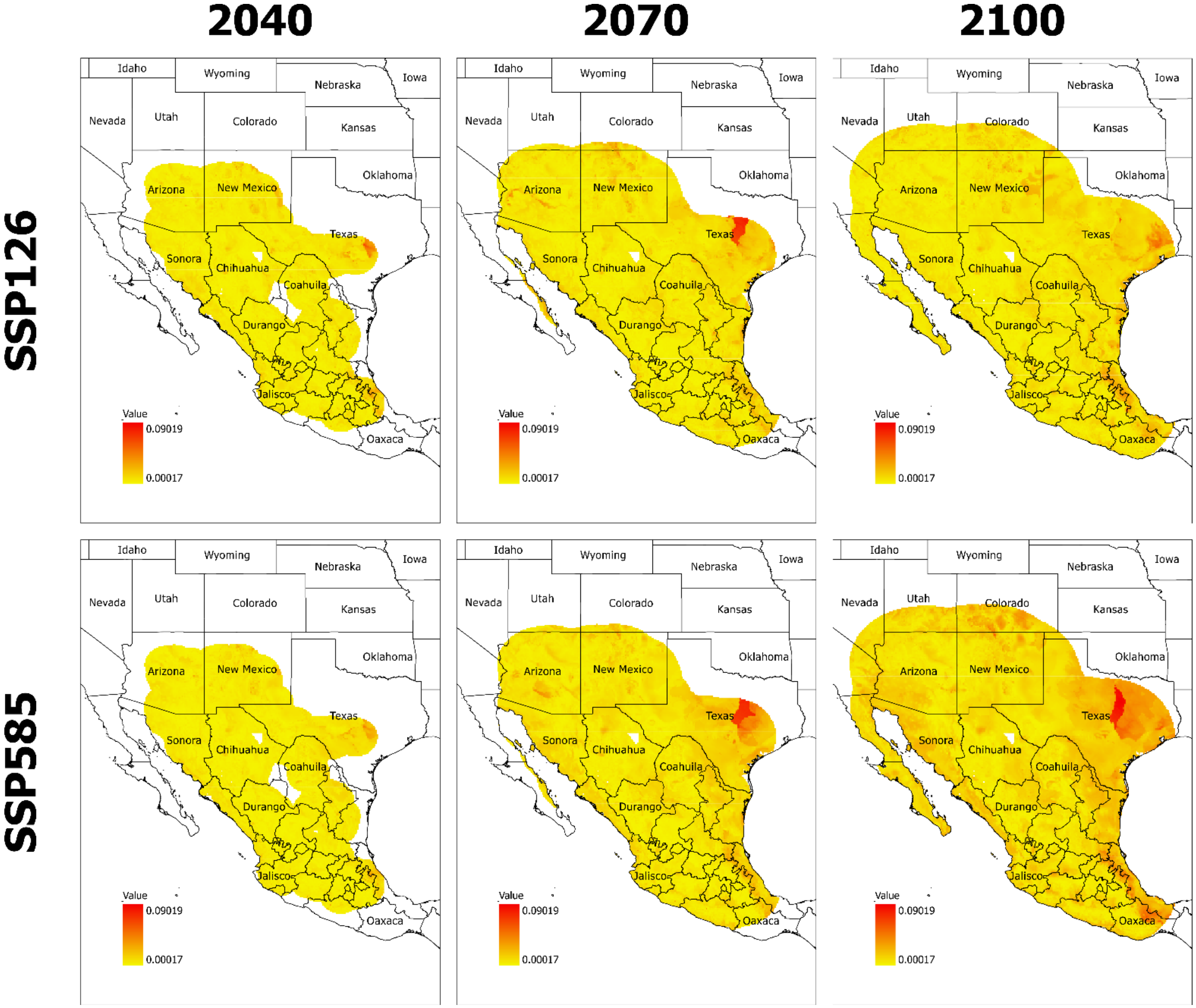

2040
2070
2100
SSP126
SSP585
Idaho
Wyoming
Nebraska
Iowa
Nevada
Utah
Colorado
Kansas
Oklahoma
Arizona
New Mexico
Texas
Sonora
Chihuahua
Coahuila
Durango
Jalisco
Oaxaca
Value
0.09019
0.00017

**Fig. S15.** Projected reverse genomic offset derived from Gradient Forest (GF) using outlier SVs. Rows correspond to two climate scenarios: SSP126 (the most moderate scenario; top) and SSP585 (the most extreme scenario; bottom). Columns represent three future time periods: 2040 (left), 2070 (middle), and 2100 (right). The depicted geographic range at each time period reflects the maximum possible extent of the species given its dispersal capacity up to that time. Regardless of the scenario, SSP126 or 585, central Texas and southeastern Mexico regions show increasing genomic mismatches farther into the future and this pattern was more pronounced under SSP585.

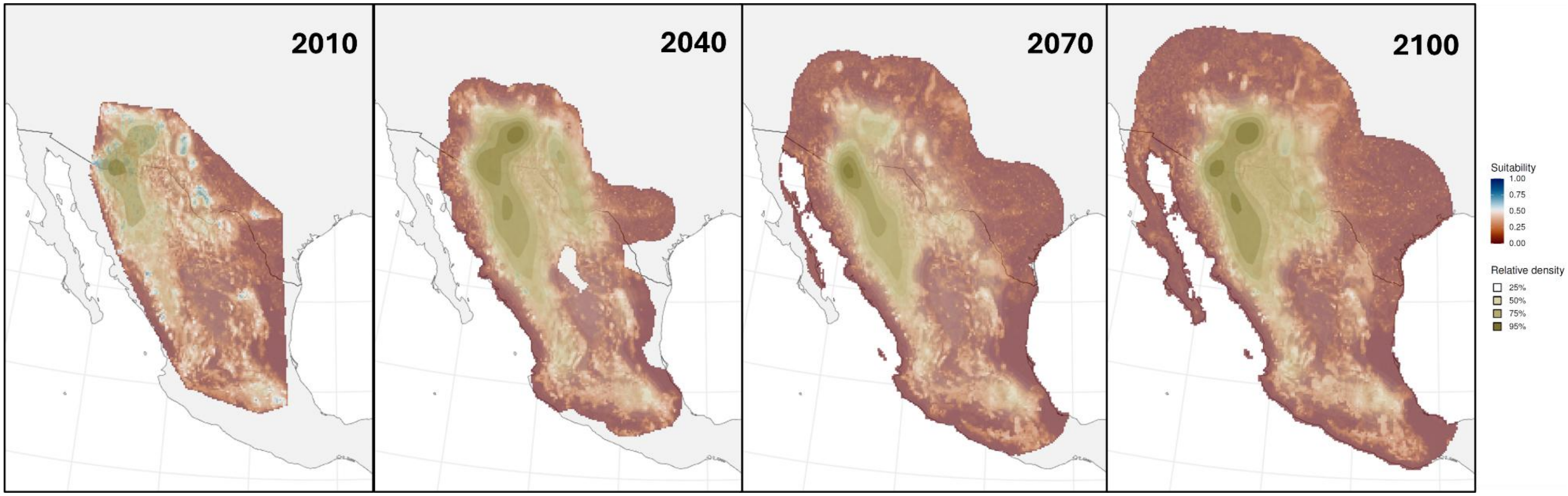

**Fig. S16.** Population density and suitable habitat trend of the Montezuma quail from the present ($1^{st}$ column) to 2040 ($2^{nd}$ column), 2070 ($3^{rd}$ column), and 2100 ($4^{th}$ column) based on the most moderate climate change scenario (SSP126). Population density is shown as a khaki gradient overlaid on habitat suitability maps, with suitable habitat shown in blue. The depicted geographic range at each time period reflects the maximum possible extent of the species given its dispersal capacity up to that time. In general, most individuals kept moving northwest in the future periods, even beyond the suitable habitat range.

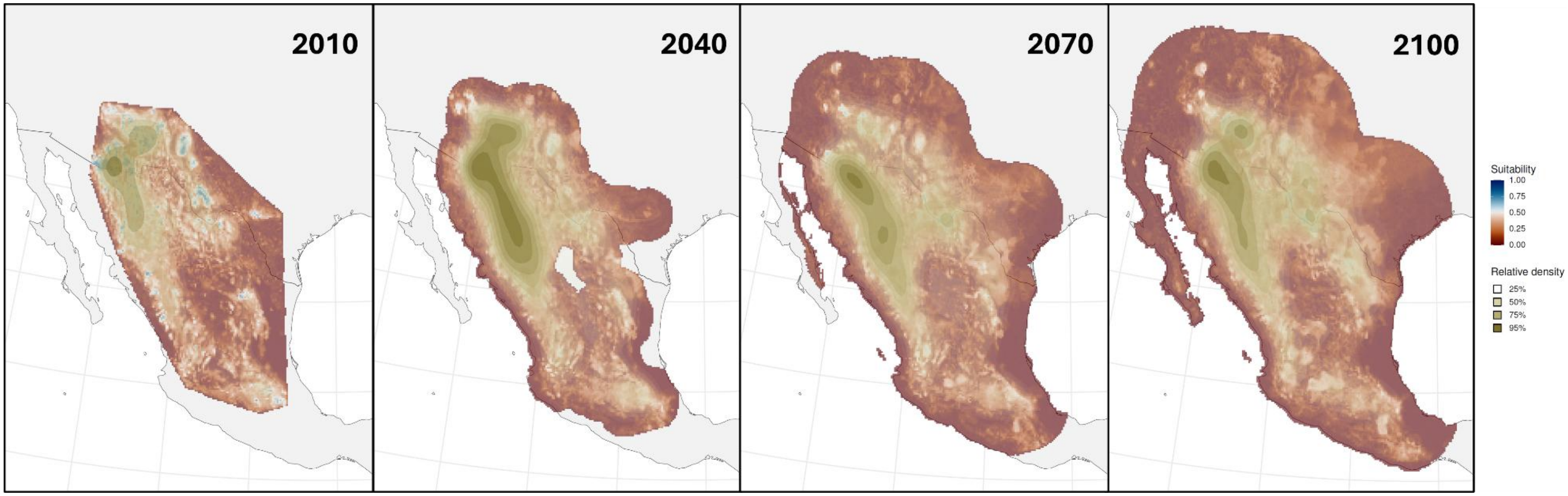

**Fig. S17.** Population density and suitable habitat trend of the Montezuma quail from the present ($1^{st}$ column) to 2040 ($2^{nd}$ column), 2070 ($3^{rd}$ column), and 2100 ($4^{th}$ column) based on the most extreme climate change scenario (SSP585). Population density is shown as a khaki gradient overlaid on habitat suitability maps, with suitable habitat shown in blue. The depicted geographic range at each time period reflects the maximum possible extent of the species given its dispersal capacity up to that time. In general, most individuals kept moving northwest in the future periods, even beyond the suitable habitat range.

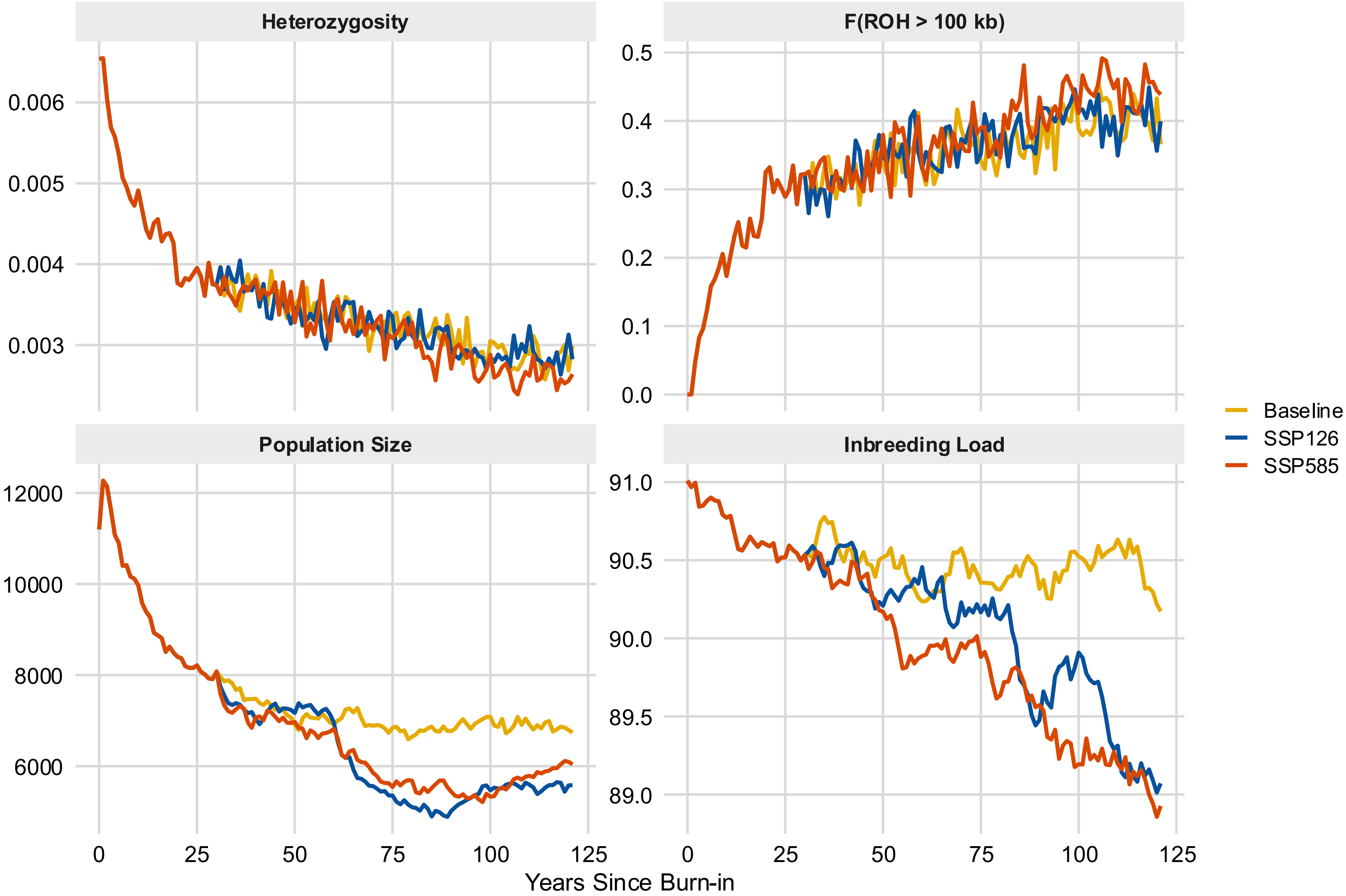

Heterozygosity
0.006
0.005
0.004
0.003
F(ROH > 100 kb)
0.5
0.4
0.3
0.2
0.1
0.0
Population Size
12000
10000
8000
6000
0 25 50 75 100 125
Inbreeding Load
91.0
90.5
90.0
89.5
89.0
0 25 50 75 100 125
Years Since Burn-in
Baseline
SSP126
SSP585

**Fig. S18.** Heterozygosity, fraction of runs of homozygosity ($F_{ROH}$) longer than 100 kb, population size, and inbreeding load under the baseline and climate change scenarios. The baseline (present-day habitat held constant), the most moderate (SSP126), and the most extreme (SSP585) scenarios are color-coded as indicated in the legend. Heterozygosity decreases and $F_{ROH}$ increases in all scenarios, with the stronger changes under the most extreme scenario. Population size declines in all scenarios and subsequently remains higher under the baseline than under the climate change scenarios. Inbreeding load decreases under both climate change scenarios, consistent with purging.

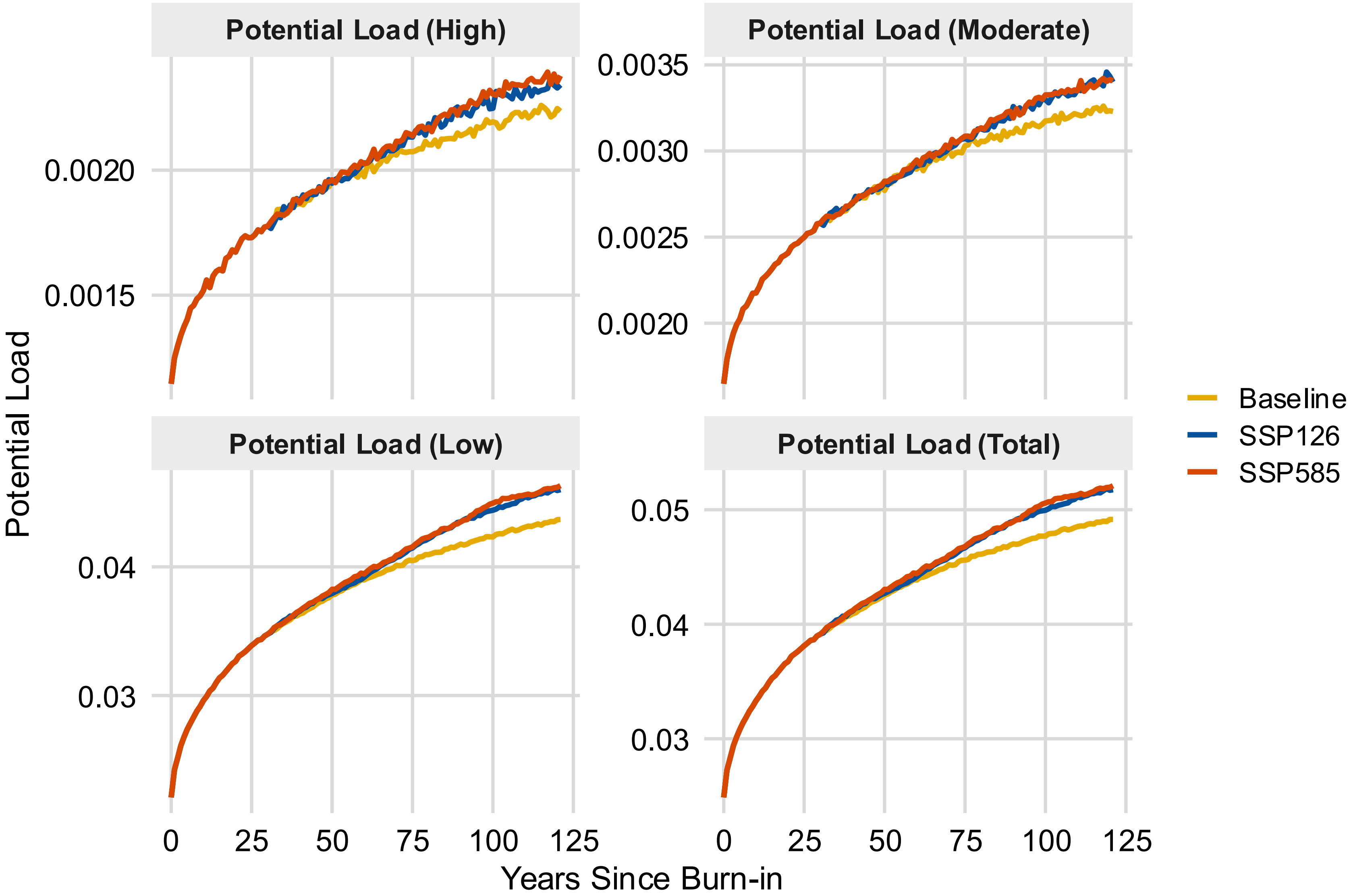

Potential Load
Potential Load (High)
0.0020
0.0015
Potential Load (Moderate)
0.0035
0.0030
0.0025
0.0020
Potential Load (Low)
0.04
0.03
0 25 50 75 100 125
Potential Load (Total)
0.05
0.04
0.03
0 25 50 75 100 125
Years Since Burn-in
Baseline
SSP126
SSP585

**Fig. S19.** Potential genomic load under the baseline and climate change scenarios, partitioned by the intensity of selection coefficients (High, Moderate, Low, and Total). The baseline (present-day habitat held constant), the most moderate (SSP126), and the most extreme (SSP585) scenarios are color-coded as indicated in the legend. Potential genomic load increases in all scenarios, but more steeply under both climate change scenarios than under the baseline.

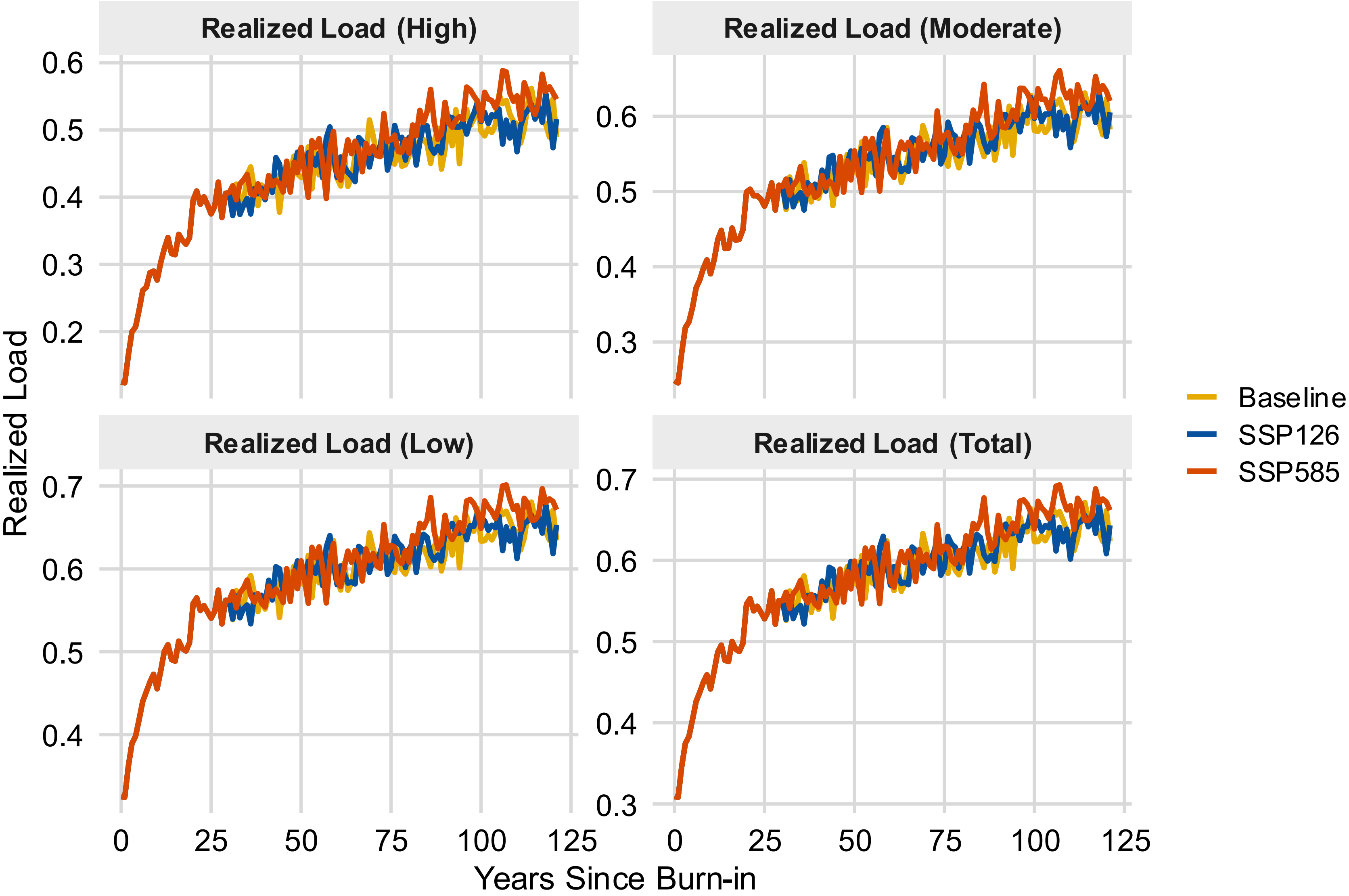

Realized Load
Realized Load (High)
0.6
0.5
0.4
0.3
0.2
Realized Load (Moderate)
0.6
0.5
0.4
0.3
Realized Load (Low)
0.7
0.6
0.5
0.4
0 25 50 75 100 125
Realized Load (Total)
0.7
0.6
0.5
0.4
0.3
0 25 50 75 100 125
Years Since Burn-in
Baseline
SSP126
SSP585

**Fig. S20.** Realized genomic load under the baseline and climate change scenarios, partitioned by the intensity of selection coefficients (High, Moderate, Low, and Total). The baseline (present-day habitat held constant), the most moderate (SSP126), and the most extreme (SSP585) scenarios are color-coded as indicated in the legend. Realized genomic load increases in all scenarios, reaching the highest level under the most extreme scenario.

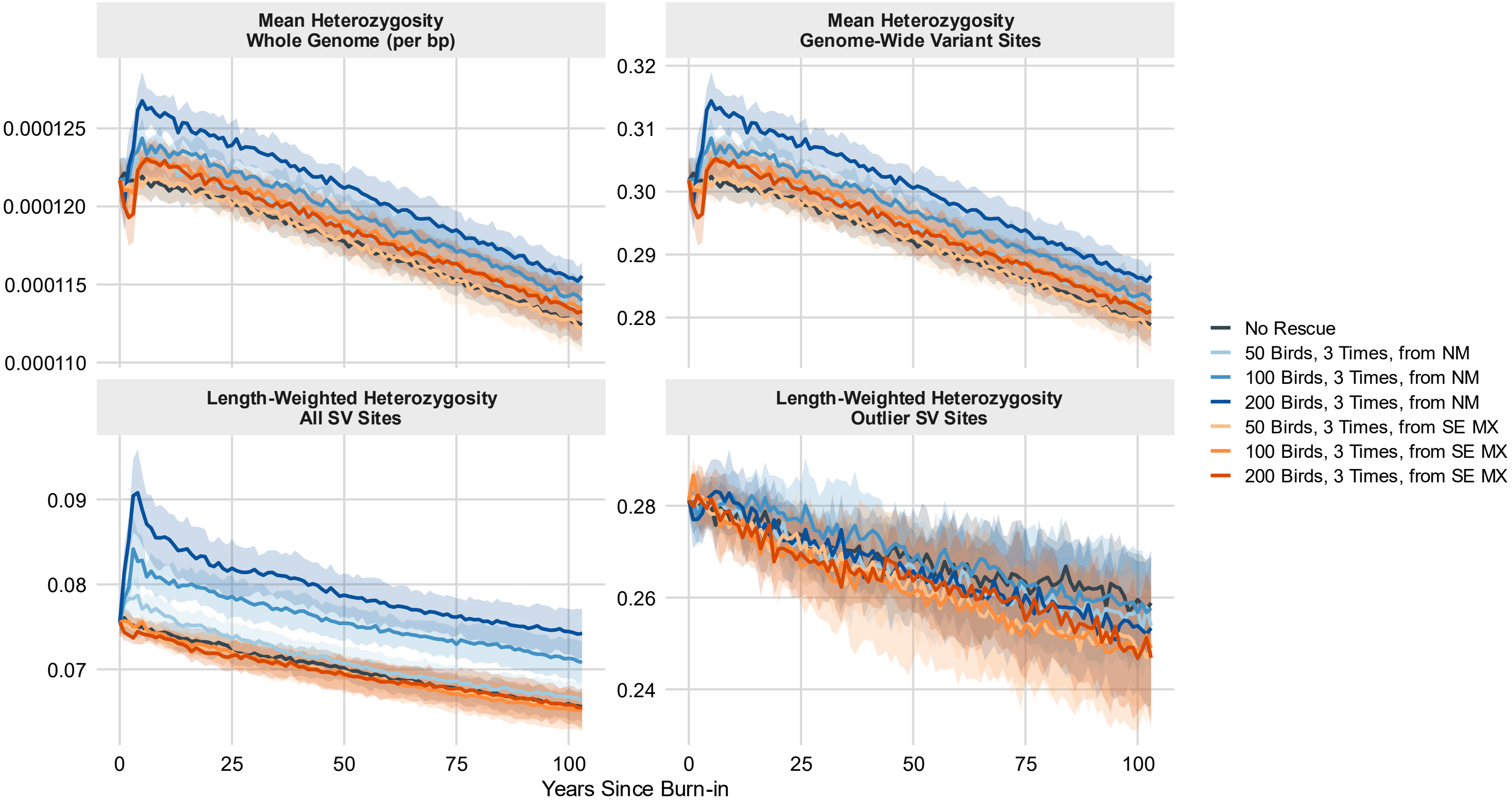

**Fig. S21.** Heterozygosity of the recipient population under genetic rescue scenarios. Mean heterozygosity is the proportion of sites at which an individual is heterozygous, over the whole genome (per bp) or over genome-wide variant sites. Length-weighted heterozygosity is the summed length of SVs at which an individual is heterozygous divided by the summed length of all SVs (including outlier SVs) or of outlier SVs only. Lines show means of 10 replicate simulations and shaded areas ±1 SD; scenarios are color-coded as indicated in the legend (NM, New Mexico; SE MX, Southeastern Mexico). All four measures declined over time in all scenarios. Translocations from New Mexico increased mean heterozygosity, increasingly with the number of translocated individuals, and it remained above the no-rescue baseline through year 100. Translocations from Southeastern Mexico lowered mean heterozygosity slightly during the translocation years and then raised it with 100 or 200 individuals, but did not increase heterozygosity at all SV sites. Translocations did not appreciably increase heterozygosity at outlier SV sites, and differences among scenarios were small relative to the variation among replicates.

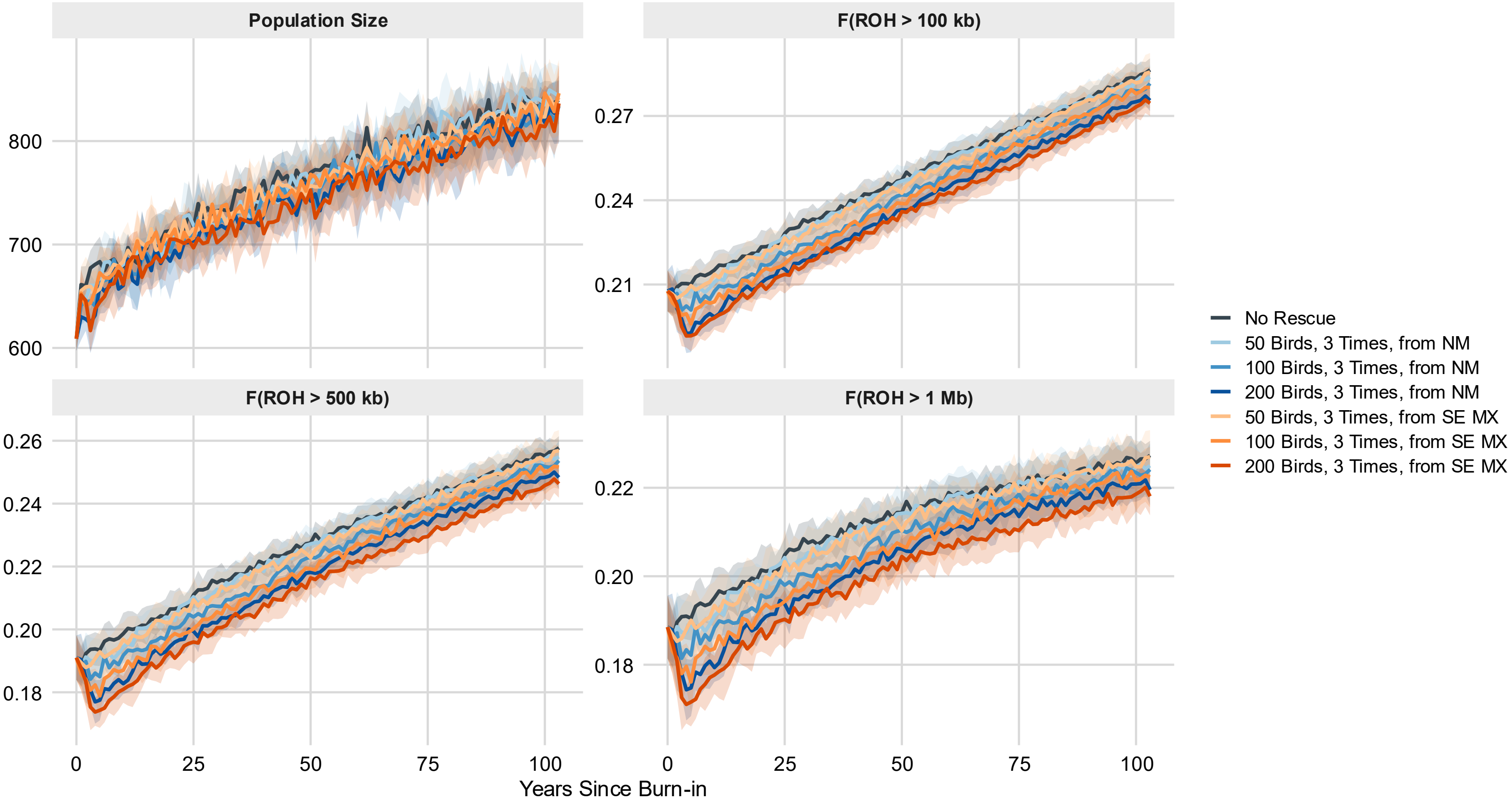

**Fig. S22.** Population size and inbreeding ($F_{ROH}$) of the recipient population under genetic rescue scenarios. $F_{ROH}$ is the fraction of the genome in runs of homozygosity longer than 100 kb, 500 kb, or 1 Mb. Lines show means of 10 replicate simulations and shaded areas ±1 SD; scenarios are color-coded as indicated in the legend (NM, New Mexico; SE MX, Southeastern Mexico). Population size increased over time in all, tracking the increase in relative fitness (fig. S21). $F_{ROH}$ increased over time in all scenarios, but translocations reduced $F_{ROH}$ during and shortly after the translocation years, increasingly with the number of translocated individuals. With 100 or 200 individuals, the reduction was slightly larger for Southeastern Mexico than for New Mexico. This reduction relative to the no-rescue baseline narrowed over time but remained through year 100.

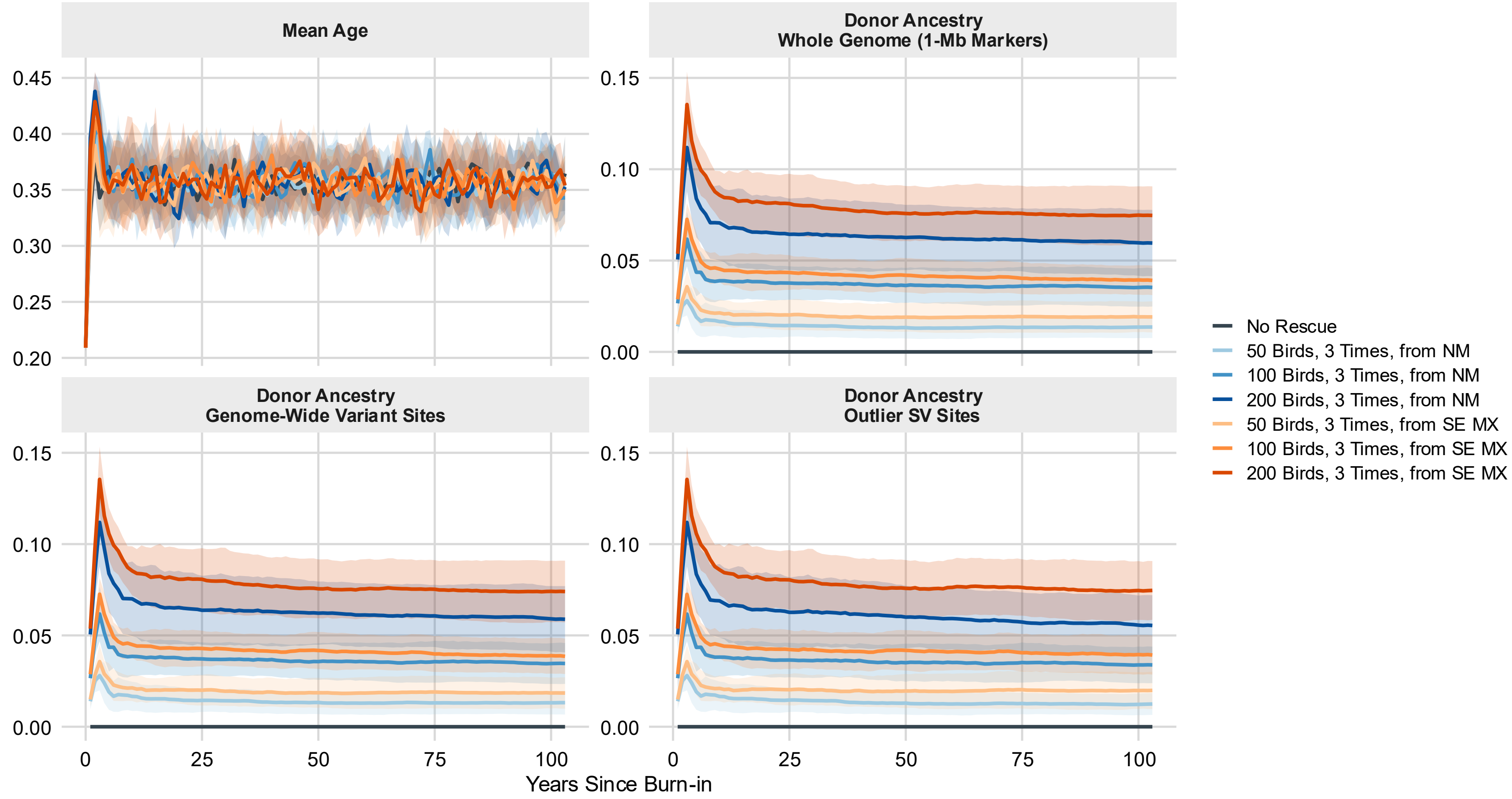

**Fig. S23.** Mean age and donor ancestry of the recipient population under genetic rescue scenarios. Mean age includes juveniles (age 0). Donor ancestry is the proportion of genome copies in the recipient population that descend from translocated individuals, tracked with neutral markers placed every 1 Mb across the whole genome, at ~1,000 genome-wide variant sites, or at all outlier SV sites. Lines show means of 10 replicate simulations and shaded areas ±1 SD; scenarios are color-coded as indicated in the legend (NM, New Mexico; SE MX, Southeastern Mexico). Mean age rose during the translocation years because translocated individuals were adults (aged 1–2 years), and then returned to the no-rescue level (~0.36 years). Donor ancestry peaked at the last translocation, declined during the following decade, and then decreased only slowly. For the same number of translocated individuals, donor ancestry was higher with Southeastern Mexico than with New Mexico. The three marker sets gave similar estimates, except that donor ancestry from New Mexico was slightly lower at outlier SV sites than across the genome.

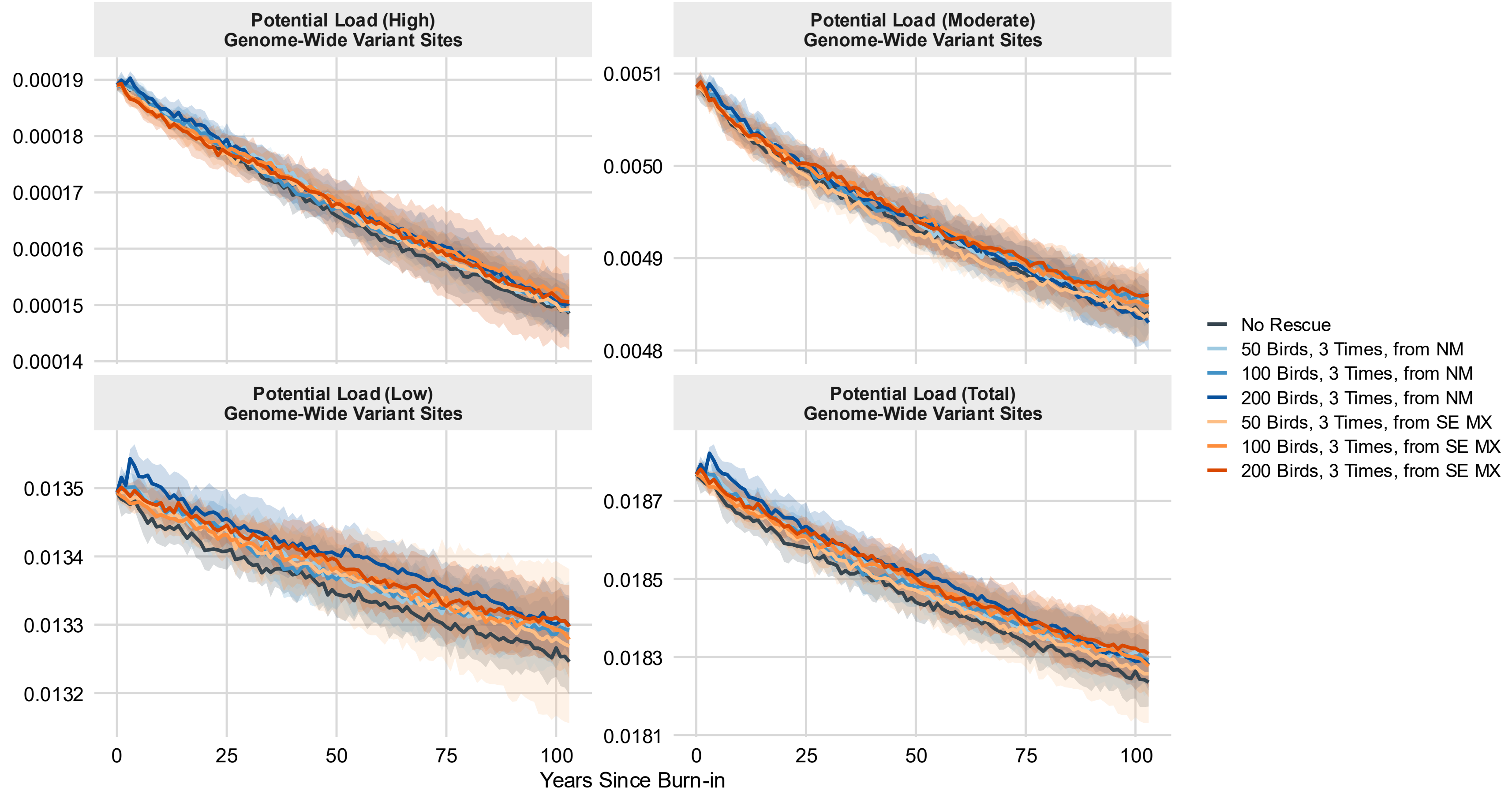

**Fig. S24.** Potential genomic load at genome-wide variant sites under genetic rescue scenarios, by VEP impact class: high-, moderate-, and low-impact variants (selection coefficients of −0.01, −0.001, and −0.0001, respectively) and all deleterious variants combined (Total). Potential load is the proportion of derived alleles carried at genome-wide variant sites that belong to each class. Lines show means of 10 replicate simulations and shaded areas ±1 SD; scenarios are color-coded as indicated in the legend (NM, New Mexico; SE MX, Southeastern Mexico). Potential load of high-impact variants declined steadily in all scenarios (by ~20% over 100 years without rescue), consistent with purging of recessive high-impact variants in the small recipient population, and translocations raised it only slightly (≤2%) above the no-rescue baseline. Potential loads of

moderate- and low-impact variants declined only slightly (by <5% and <2%, respectively, without rescue) and differed little among scenarios (<0.5%). The low-impact load was slightly higher in rescue scenarios, most visibly shortly after translocations of 200 individuals from New Mexico. Because low-impact variants were far more numerous than high-impact variants, total potential load closely followed the low-impact pattern.

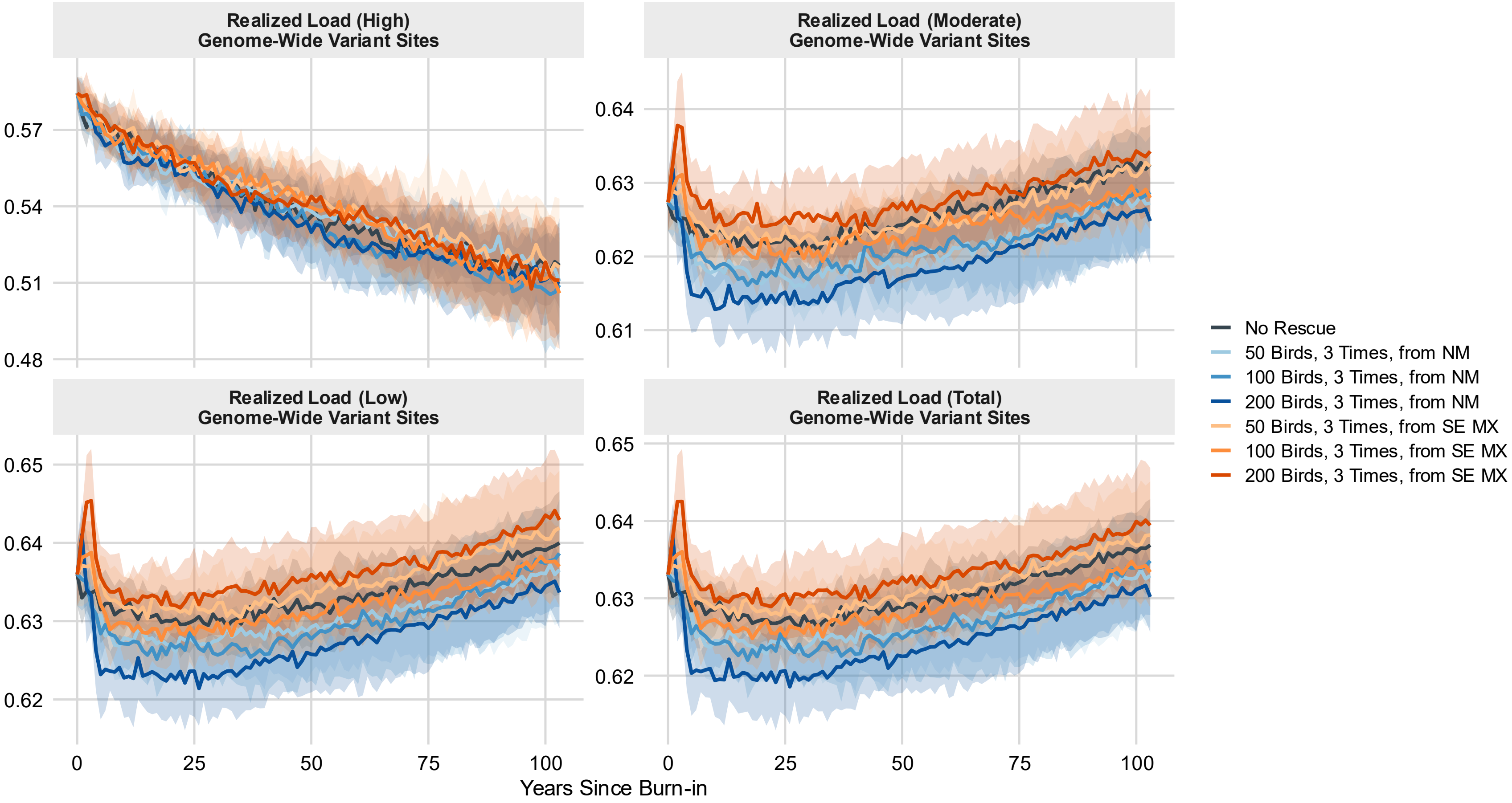

**Fig. S25.** Realized genomic load at genome-wide variant sites under genetic rescue scenarios, by VEP impact class: high-, moderate-, and low-impact variants and all deleterious variants combined (Total). Realized load is the proportion of the deleterious variant sites carried by an individual that are homozygous. Lines show means of 10 replicate simulations and shaded areas ±1 SD; scenarios are color-coded as indicated in the legend (NM, New Mexico; SE MX, Southeastern Mexico). Realized load of high-impact variants declined steadily in all scenarios (by ~11% over 100 years without rescue), consistent with purging of homozygous high-impact variants, and did not differ consistently among scenarios. Realized loads of moderate- and low-impact variants, and thus total realized load, decreased slightly during the first two decades and then

increased as inbreeding accumulated. Translocations from New Mexico reduced them in proportion to the number of translocated individuals (e.g., total realized load −1.5% at year 10 with 200 individuals), with the reduction diminishing over time. Translocations from Southeastern Mexico did not reduce them and, with 200 individuals, increased them transiently during the translocation years.

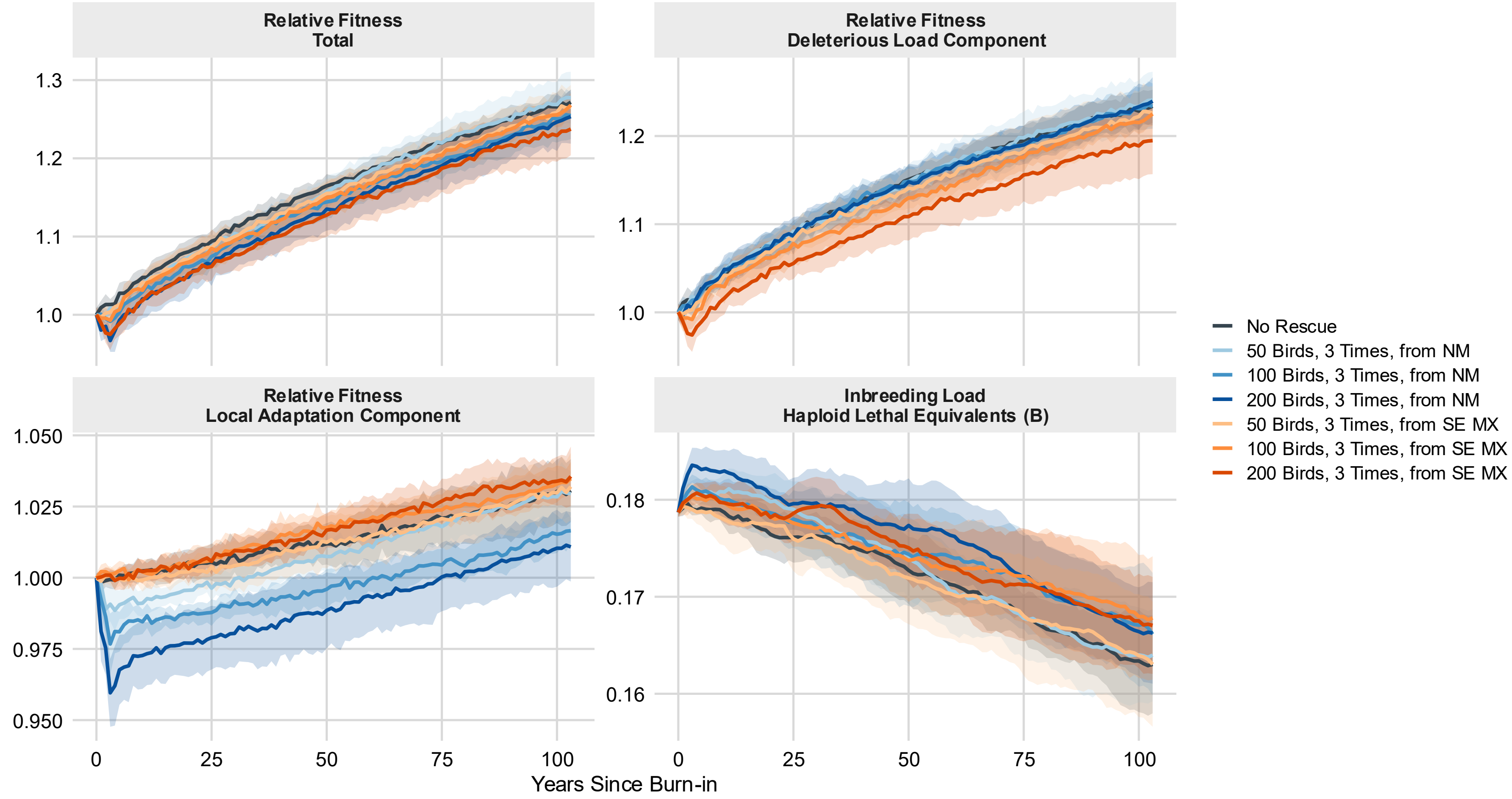

**Fig. S26.** Relative fitness and inbreeding load of the recipient population under genetic rescue scenarios. Relative fitness is the mean genetic fitness of individuals relative to the population mean at the end of the burn-in (year 0), in total and separately for the deleterious-load component (high-, moderate-, and low-impact variants) and the local-adaptation component (outlier SVs). Inbreeding load (B) is expressed in haploid lethal equivalents. Lines show means of 10 replicate simulations and shaded areas ±1 SD; scenarios are color-coded as indicated in the legend (NM, New Mexico; SE MX, Southeastern Mexico). Total relative fitness increased over time in all scenarios, mainly through the deleterious-load component, consistent with purging, and to a lesser extent through the local-adaptation component. Translocations lowered total relative fitness,

increasingly with the number of translocated individuals. Translocations from New Mexico mainly reduced the local-adaptation component and changed the deleterious-load component little. Translocations from Southeastern Mexico reduced the deleterious-load component but not the local-adaptation component. Inbreeding load declined over time in all scenarios but remained higher with translocations of 100 or 200 individuals.

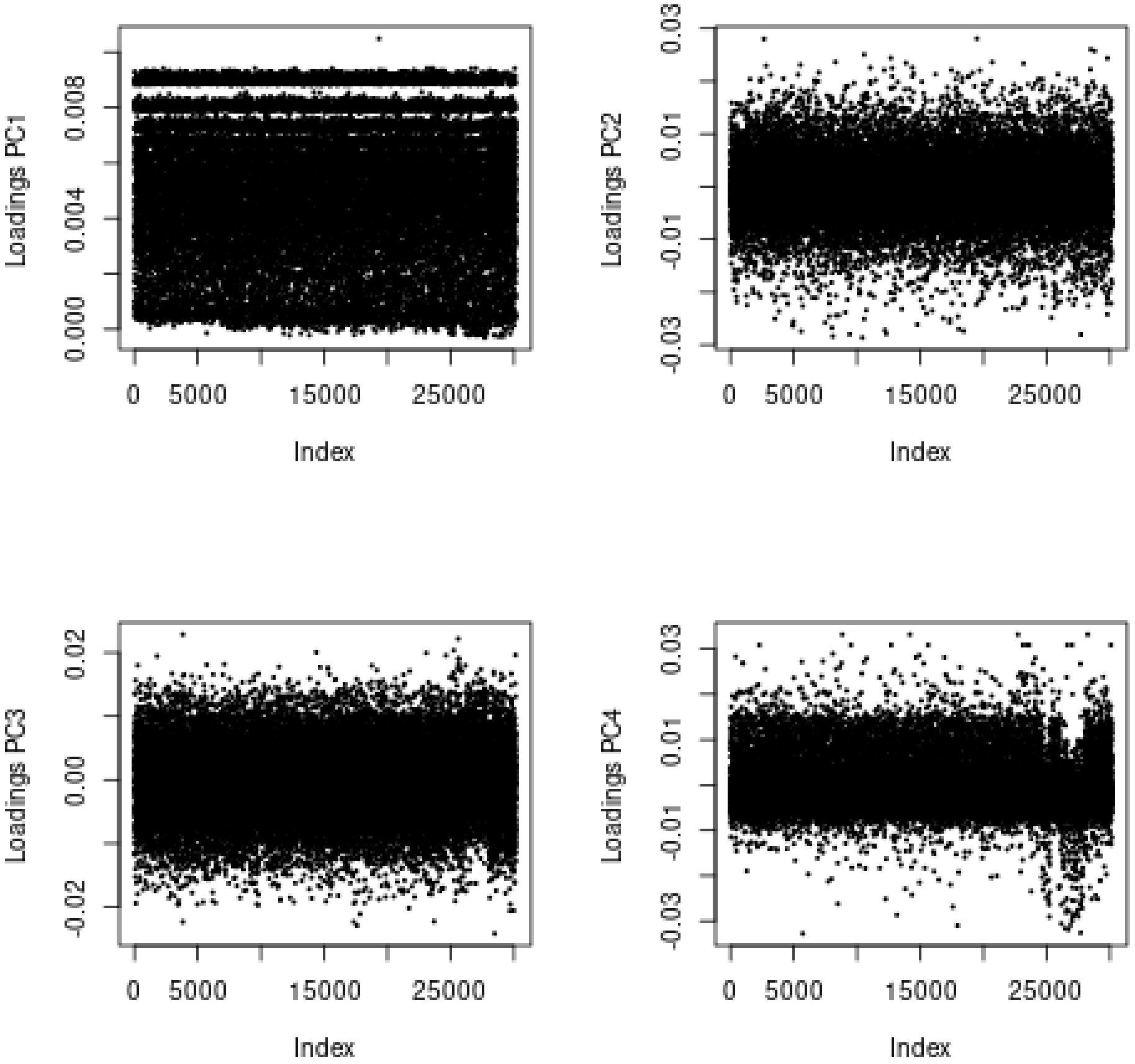

**Fig. S27.** Loadings of structural variants on PCAdapt PC1–PC4 in genomic order. Loadings are evenly distributed except for a minor localized cluster on PC4, indicating little effect of linkage disequilibrium.

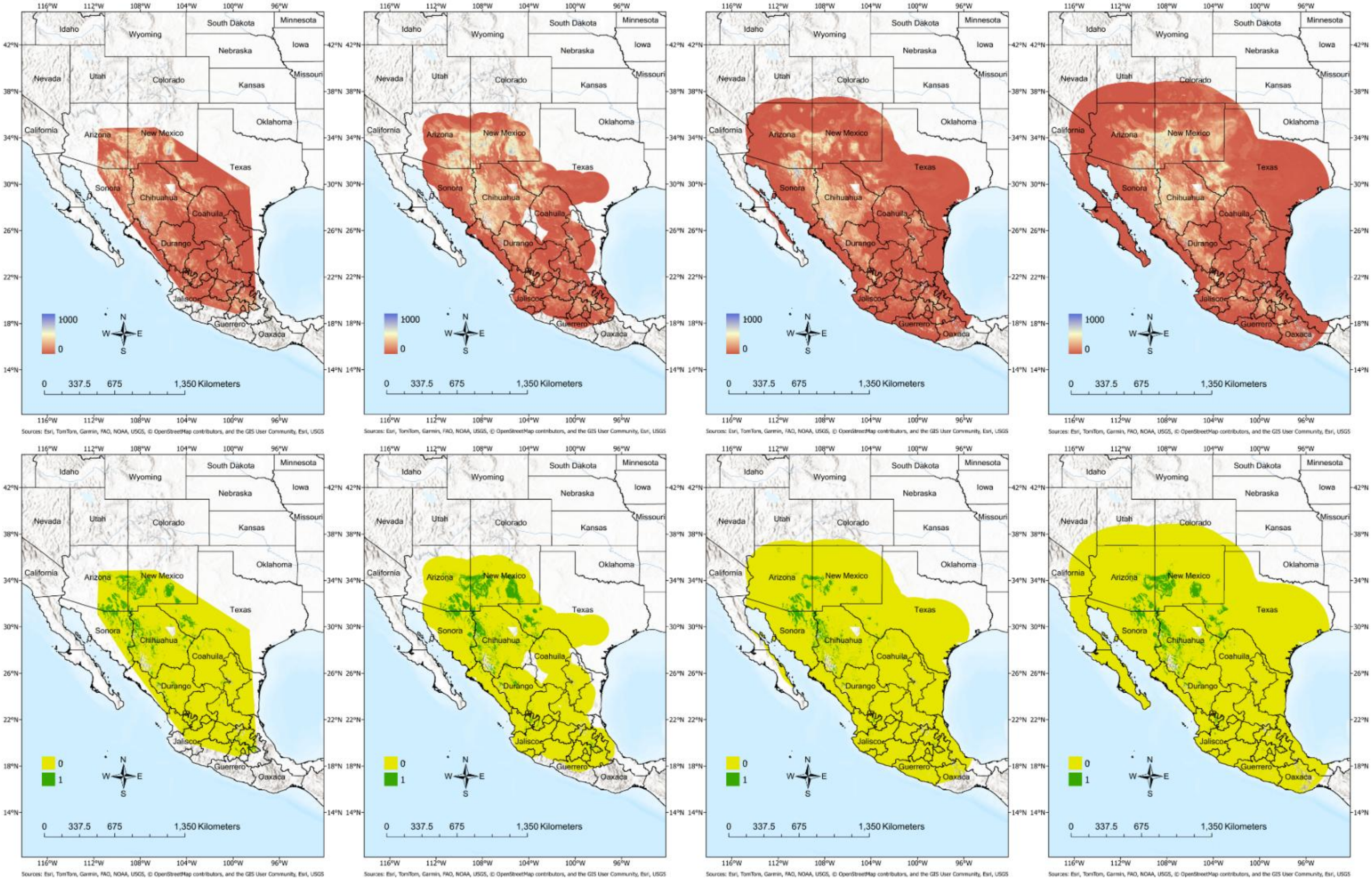

116°W 112°W 108°W 104°W 100°W 96°W
42°N 38°N 34°N 30°N 26°N 22°N 18°N 14°N
Idaho
Wyoming
South Dakota
Minnesota
Nebraska
Iowa
Nevada
Utah
Colorado
Kansas
Missouri
California
Arizona
New Mexico
Oklahoma
Texas
Sonora
Chihuahua
Coahuila
Durango
Jalisco
Guerrero
Oaxaca
N
W E
S
1000
0
0 337.5 675 1,350 Kilometers
Sources: Esri, TomTom, Garmin, FAO, NOAA, USGS, © OpenStreetMap contributors, and the GIS User Community, Esri, USGS
0
1

**Fig. S28.** Habitat suitability trend of the Montezuma quail from the present ($1^{st}$ column), to 2040 ($2^{nd}$ column), 2070 ($3^{rd}$ column), and 2100 ($4^{th}$ column) with continuous (top row) or binary (bottom row) predictions based on the most moderate climate change scenario (SSP126). Blue and green indicate suitable habitats (continuous and binary, respectively), whereas red and yellow indicate unsuitable habitats. The depicted geographic range at each time period reflects the maximum possible extent of the species given its dispersal capacity up to that time. The suitable habitats fluctuated (increasing in 2040, 2100 and decreasing in 2070) and mostly remained at the northeast of the species’ entire range.

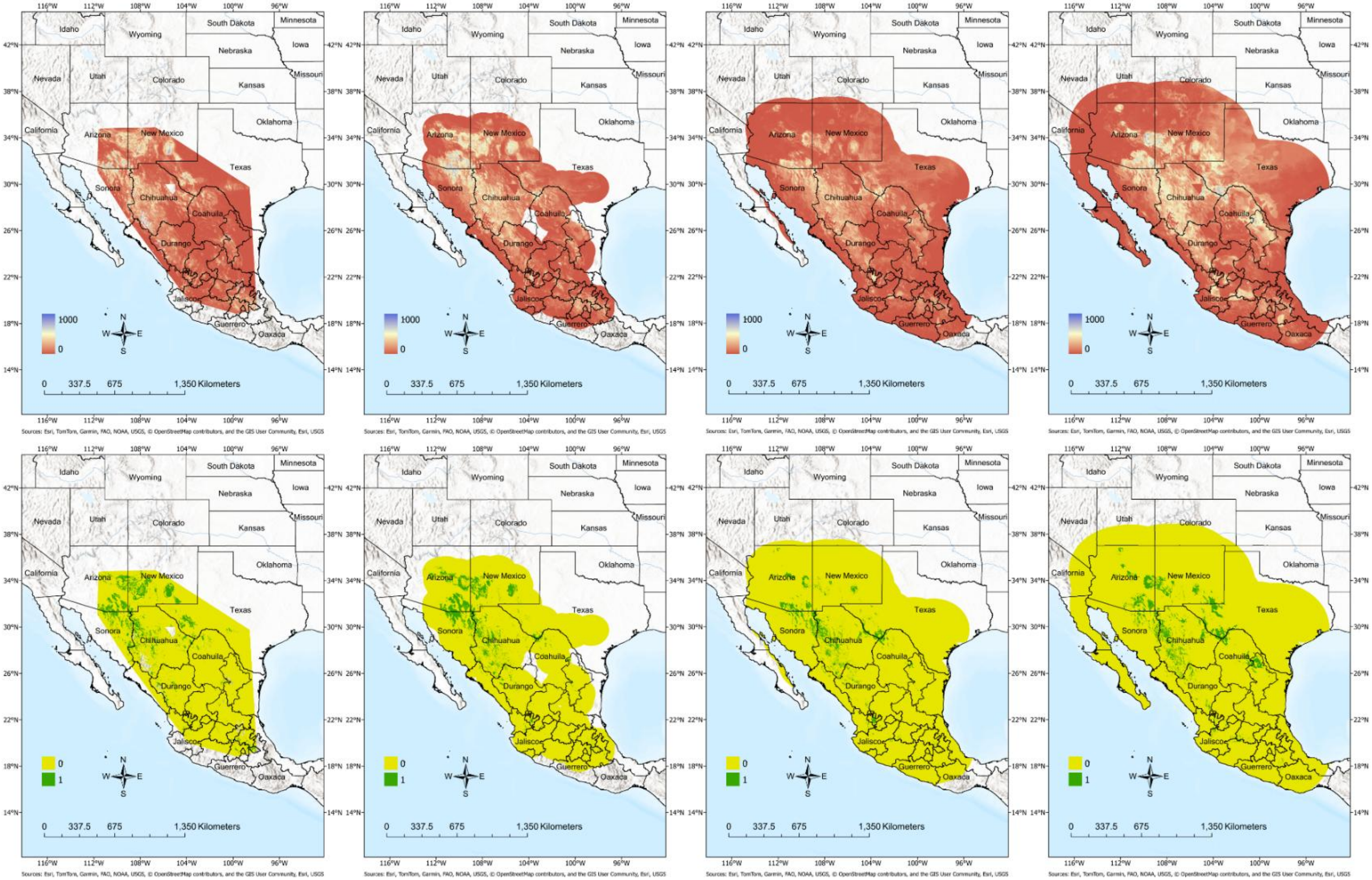

116°W 112°W 108°W 104°W 100°W 96°W
42°N 38°N 34°N 30°N 26°N 22°N 18°N 14°N
Idaho Wyoming South Dakota Minnesota Nebraska Iowa
Nevada Utah Colorado Kansas Missouri
California Arizona New Mexico Oklahoma Texas
Sonora Chihuahua Coahuila Durango Jalisco Guerrero Oaxaca
1000
0
N W E S
0 337.5 675 1,350 Kilometers
Sources: Esri, TomTom, Garmin, FAO, NOAA, USGS, © OpenStreetMap contributors, and the GIS User Community, Esri, USGS
116°W 112°W 108°W 104°W 100°W 96°W
42°N 38°N 34°N 30°N 26°N 22°N 18°N 14°N
Idaho Wyoming South Dakota Minnesota Nebraska Iowa
Nevada Utah Colorado Kansas Missouri
California Arizona New Mexico Oklahoma Texas
Sonora Chihuahua Coahuila Durango Jalisco Guerrero Oaxaca
1000
0
N W E S
0 337.5 675 1,350 Kilometers
Sources: Esri, TomTom, Garmin, FAO, NOAA, USGS, © OpenStreetMap contributors, and the GIS User Community, Esri, USGS
116°W 112°W 108°W 104°W 100°W 96°W
42°N 38°N 34°N 30°N 26°N 22°N 18°N 14°N
Idaho Wyoming South Dakota Minnesota Nebraska Iowa
Nevada Utah Colorado Kansas Missouri
California Arizona New Mexico Oklahoma Texas
Sonora Chihuahua Coahuila Durango Jalisco Guerrero Oaxaca
1000
0
N W E S
0 337.5 675 1,350 Kilometers
Sources: Esri, TomTom, Garmin, FAO, NOAA, USGS, © OpenStreetMap contributors, and the GIS User Community, Esri, USGS
116°W 112°W 108°W 104°W 100°W 96°W
42°N 38°N 34°N 30°N 26°N 22°N 18°N 14°N
Idaho Wyoming South Dakota Minnesota Nebraska Iowa
Nevada Utah Colorado Kansas Missouri
California Arizona New Mexico Oklahoma Texas
Sonora Chihuahua Coahuila Durango Jalisco Guerrero Oaxaca
1000
0
N W E S
0 337.5 675 1,350 Kilometers
Sources: Esri, TomTom, Garmin, FAO, NOAA, USGS, © OpenStreetMap contributors, and the GIS User Community, Esri, USGS
116°W 112°W 108°W 104°W 100°W 96°W
42°N 38°N 34°N 30°N 26°N 22°N 18°N 14°N
Idaho Wyoming South Dakota Minnesota Nebraska Iowa
Nevada Utah Colorado Kansas Missouri
California Arizona New Mexico Oklahoma Texas
Sonora Chihuahua Coahuila Durango Jalisco Guerrero Oaxaca
0
1
N W E S
0 337.5 675 1,350 Kilometers
Sources: Esri, TomTom, Garmin, FAO, NOAA, USGS, © OpenStreetMap contributors, and the GIS User Community, Esri, USGS
116°W 112°W 108°W 104°W 100°W 96°W
42°N 38°N 34°N 30°N 26°N 22°N 18°N 14°N
Idaho Wyoming South Dakota Minnesota Nebraska Iowa
Nevada Utah Colorado Kansas Missouri
California Arizona New Mexico Oklahoma Texas
Sonora Chihuahua Coahuila Durango Jalisco Guerrero Oaxaca
0
1
N W E S
0 337.5 675 1,350 Kilometers
Sources: Esri, TomTom, Garmin, FAO, NOAA, USGS, © OpenStreetMap contributors, and the GIS User Community, Esri, USGS
116°W 112°W 108°W 104°W 100°W 96°W
42°N 38°N 34°N 30°N 26°N 22°N 18°N 14°N
Idaho Wyoming South Dakota Minnesota Nebraska Iowa
Nevada Utah Colorado Kansas Missouri
California Arizona New Mexico Oklahoma Texas
Sonora Chihuahua Coahuila Durango Jalisco Guerrero Oaxaca
0
1
N W E S
0 337.5 675 1,350 Kilometers
Sources: Esri, TomTom, Garmin, FAO, NOAA, USGS, © OpenStreetMap contributors, and the GIS User Community, Esri, USGS
116°W 112°W 108°W 104°W 100°W 96°W
42°N 38°N 34°N 30°N 26°N 22°N 18°N 14°N
Idaho Wyoming South Dakota Minnesota Nebraska Iowa
Nevada Utah Colorado Kansas Missouri
California Arizona New Mexico Oklahoma Texas
Sonora Chihuahua Coahuila Durango Jalisco Guerrero Oaxaca
0
1
N W E S
0 337.5 675 1,350 Kilometers
Sources: Esri, TomTom, Garmin, FAO, NOAA, USGS, © OpenStreetMap contributors, and the GIS User Community, Esri, USGS

**Fig. S29.** Habitat suitability trend of the Montezuma quail from the present ($1^{st}$ column), to 2040 ($2^{nd}$ column), 2070 ($3^{rd}$ column), and 2100 ($4^{th}$ column) with continuous (top row) or binary (bottom row) predictions based on the most extreme climate change scenario (SSP585). Blue and green indicate suitable habitats (continuous and binary, respectively), whereas red and yellow indicate unsuitable habitats. The depicted geographic range at each time period reflects the maximum possible extent of the species given its dispersal capacity up to that time. The suitable habitats fluctuated (increasing in 2040, 2100 and decreasing in 2070) and mostly remained at the northeast of the species’ entire range.

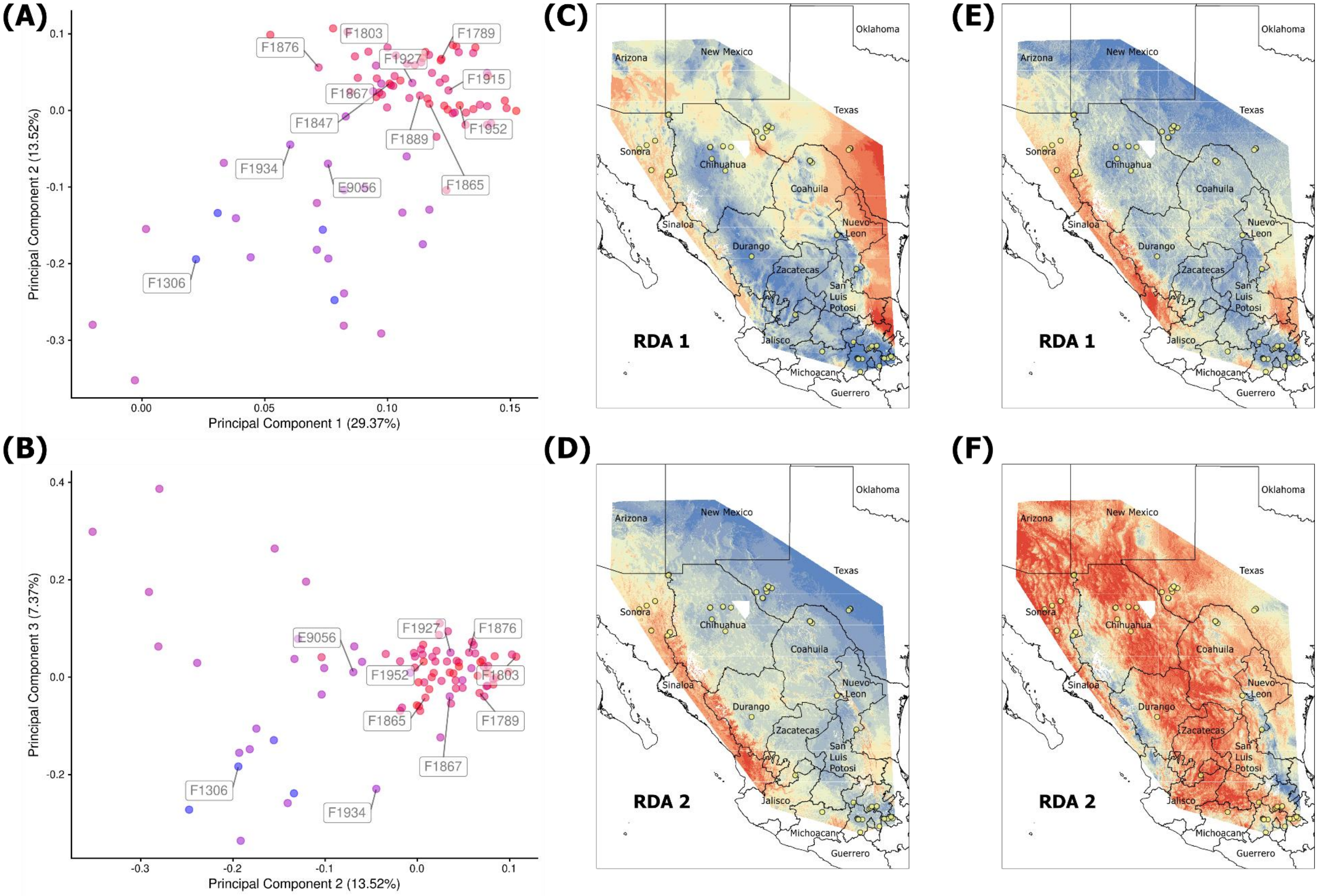

(A)
Principal Component 2 (13.52%)
0.1
0.0
-0.1
-0.2
-0.3
0.00
0.05
0.10
0.15
Principal Component 1 (29.37%)
F1876
F1803
F1789
F1927
F1915
F1867
F1847
F1889
F1952
F1934
E9056
F1865
F1306
(B)
Principal Component 3 (7.37%)
0.4
0.2
0.0
-0.2
-0.3
-0.2
-0.1
0.0
0.1
Principal Component 2 (13.52%)
E9056
F1927
F1876
F1952
F1803
F1865
F1789
F1867
F1306
F1934
(C)
Oklahoma
New Mexico
Arizona
Texas
Sonora
Chihuahua
Coahuila
Sinaloa
Nuevo Leon
Durango
Zacatecas
San Luis Potosi
Jalisco
Michoacan
Guerrero
RDA 1
(D)
Oklahoma
New Mexico
Arizona
Texas
Sonora
Chihuahua
Coahuila
Sinaloa
Nuevo Leon
Durango
Zacatecas
San Luis Potosi
Jalisco
Michoacan
Guerrero
RDA 2
(E)
Oklahoma
New Mexico
Arizona
Texas
Sonora
Chihuahua
Coahuila
Sinaloa
Nuevo Leon
Durango
Zacatecas
San Luis Potosi
Jalisco
Michoacan
Guerrero
RDA 1
(F)
Oklahoma
New Mexico
Arizona
Texas
Sonora
Chihuahua
Coahuila
Sinaloa
Nuevo Leon
Durango
Zacatecas
San Luis Potosi
Jalisco
Michoacan
Guerrero
RDA 2

**Fig. S30.** Spatial patterns of adaptive genetic structure in Montezuma quail across the species' range. (A) Population structure inferred from outlier SNPs (PC1 vs. PC2). (B) Outlier SNPs (PC2 vs. PC3). (C) Adaptive landscape pattern based on RDA Axis 1 (RDA1) of outlier SNPs. (D) RDA Axis 2 (RDA2) of outlier SNPs. (E) RDA Axis 1 of genome-wide SNPs. (F) RDA Axis 2 of genome-wide SNPs. In (C-F), the depicted geographic range represents a minimum convex hull of occurrence records buffered by 5 km to approximate contemporary dispersal limits; distinct colors in (C-F) depict ten distinct categories of adaptation index values across the landscape (Jenks natural breaks for illustration).

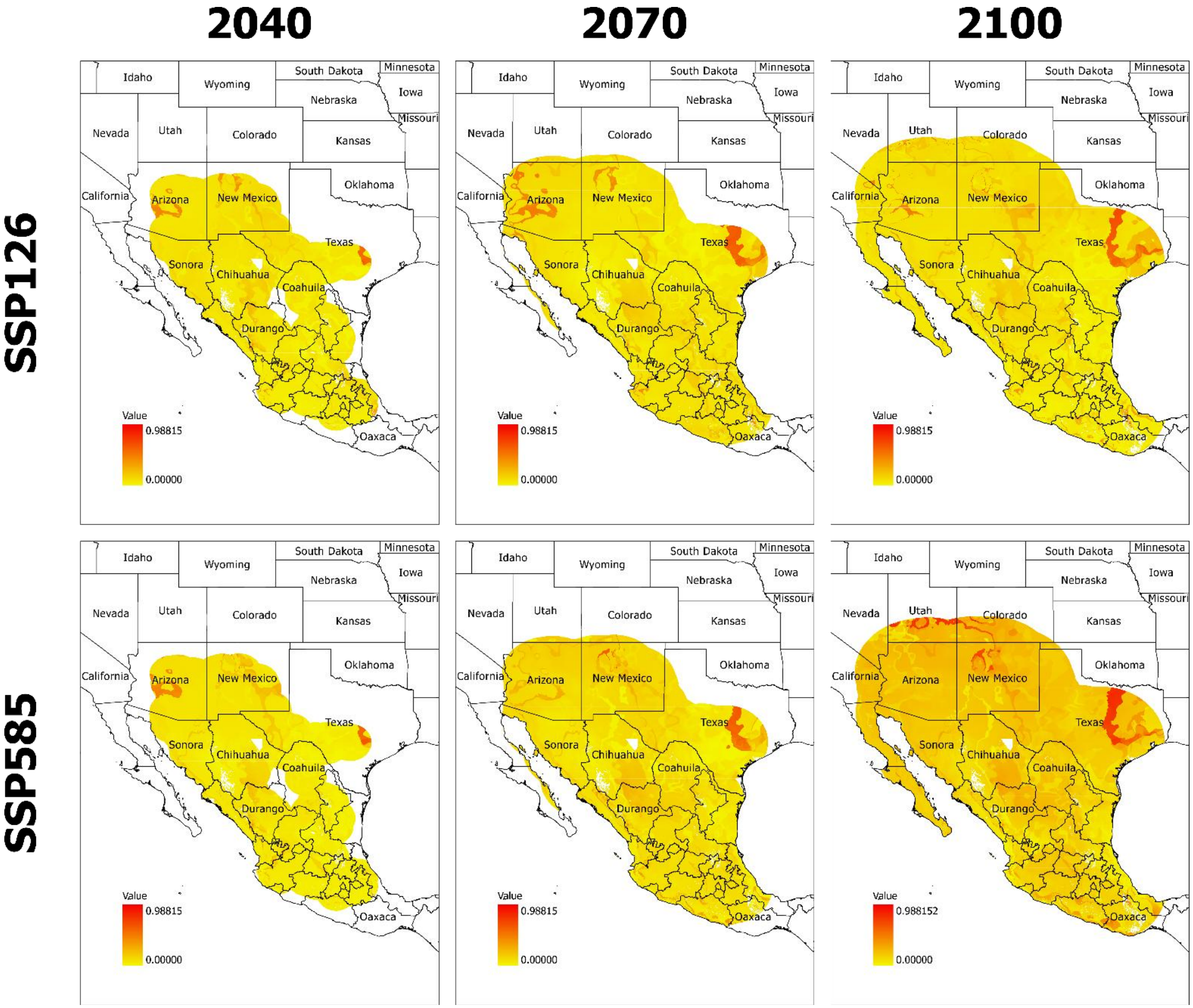

2040
2070
2100
SSP126
SSP585

SSP126, 2040:
Idaho
Wyoming
South Dakota
Minnesota
Nebraska
Iowa
Missouri
Nevada
Utah
Colorado
Kansas
California
Arizona
New Mexico
Oklahoma
Texas
Sonora
Chihuahua
Coahuila
Durango
Oaxaca
Value
0.98815
0.00000

SSP126, 2070:
Idaho
Wyoming
South Dakota
Minnesota
Nebraska
Iowa
Missouri
Nevada
Utah
Colorado
Kansas
California
Arizona
New Mexico
Oklahoma
Texas
Sonora
Chihuahua
Coahuila
Durango
Oaxaca
Value
0.98815
0.00000

SSP126, 2100:
Idaho
Wyoming
South Dakota
Minnesota
Nebraska
Iowa
Missouri
Nevada
Utah
Colorado
Kansas
California
Arizona
New Mexico
Oklahoma
Texas
Sonora
Chihuahua
Coahuila
Durango
Oaxaca
Value
0.98815
0.00000

SSP585, 2040:
Idaho
Wyoming
South Dakota
Minnesota
Nebraska
Iowa
Missouri
Nevada
Utah
Colorado
Kansas
California
Arizona
New Mexico
Oklahoma
Texas
Sonora
Chihuahua
Coahuila
Durango
Oaxaca
Value
0.98815
0.00000

SSP585, 2070:
Idaho
Wyoming
South Dakota
Minnesota
Nebraska
Iowa
Missouri
Nevada
Utah
Colorado
Kansas
California
Arizona
New Mexico
Oklahoma
Texas
Sonora
Chihuahua
Coahuila
Durango
Oaxaca
Value
0.98815
0.00000

SSP585, 2100:
Idaho
Wyoming
South Dakota
Minnesota
Nebraska
Iowa
Missouri
Nevada
Utah
Colorado
Kansas
California
Arizona
New Mexico
Oklahoma
Texas
Sonora
Chihuahua
Coahuila
Durango
Oaxaca
Value
0.988152
0.00000

**Fig. S31.** Projected local genomic offset derived from Redundancy Analysis (RDA) using outlier SNPs. Rows correspond to two climate scenarios: SSP126 (the most moderate scenario; top) and SSP585 (the most extreme scenario; bottom). Columns represent three future time periods: 2040 (left), 2070 (middle), and 2100 (right). The depicted geographic range at each time period reflects the maximum possible extent of the species given its dispersal capacity up to that time. U.S. peripheral populations consistently show greater genomic mismatch over time, with mismatches intensifying under SSP585.

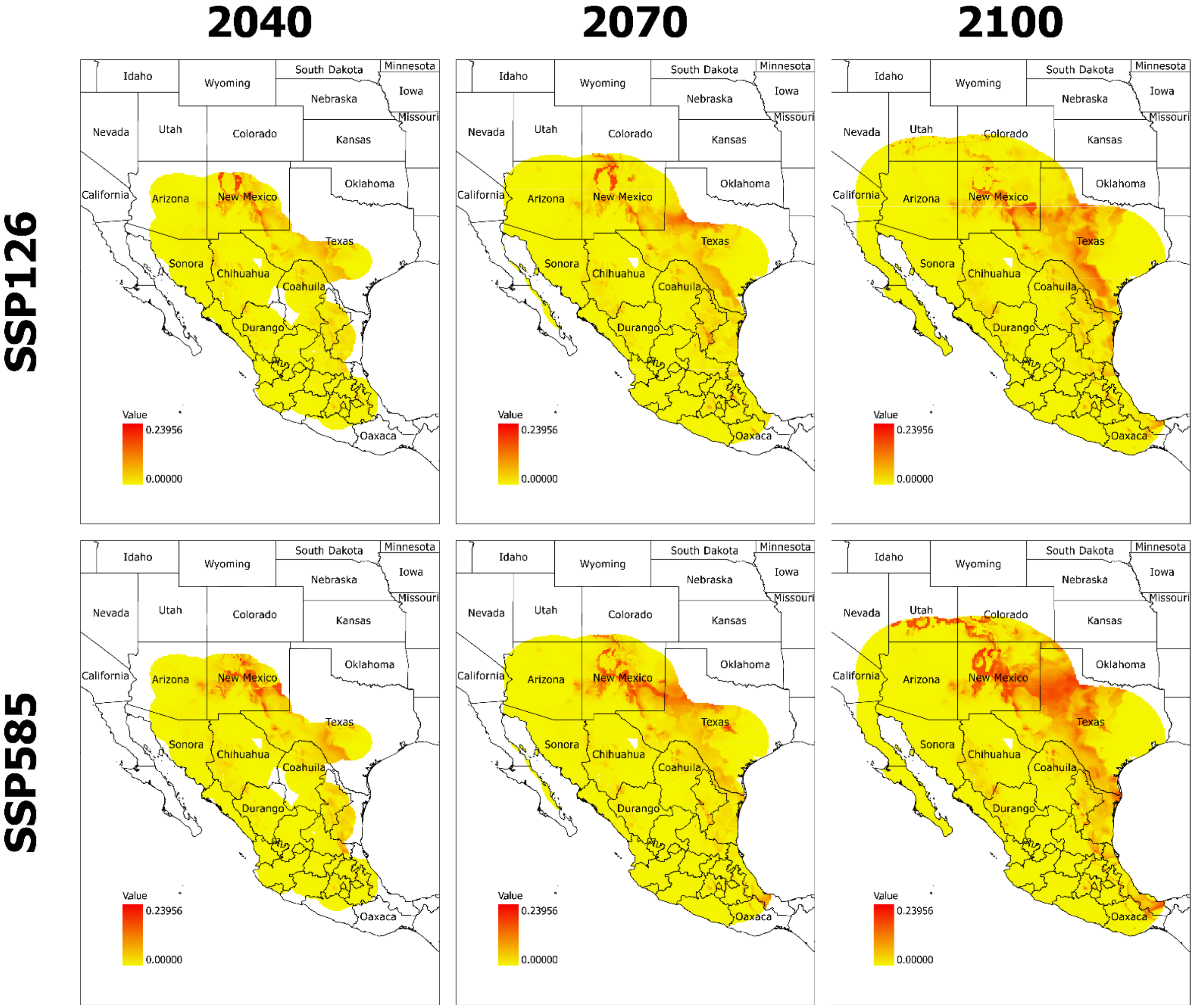

2040
2070
2100
SSP126
SSP585
Idaho
Wyoming
South Dakota
Minnesota
Nebraska
Iowa
Missouri
Nevada
Utah
Colorado
Kansas
California
Arizona
New Mexico
Oklahoma
Texas
Sonora
Chihuahua
Coahuila
Durango
Oaxaca
Value
0.23956
0.00000
Idaho
Wyoming
South Dakota
Minnesota
Nebraska
Iowa
Missouri
Nevada
Utah
Colorado
Kansas
California
Arizona
New Mexico
Oklahoma
Texas
Sonora
Chihuahua
Coahuila
Durango
Oaxaca
Value
0.23956
0.00000
Idaho
Wyoming
South Dakota
Minnesota
Nebraska
Iowa
Missouri
Nevada
Utah
Colorado
Kansas
California
Arizona
New Mexico
Oklahoma
Texas
Sonora
Chihuahua
Coahuila
Durango
Oaxaca
Value
0.23956
0.00000
Idaho
Wyoming
South Dakota
Minnesota
Nebraska
Iowa
Missouri
Nevada
Utah
Colorado
Kansas
California
Arizona
New Mexico
Oklahoma
Texas
Sonora
Chihuahua
Coahuila
Durango
Oaxaca
Value
0.23956
0.00000
Idaho
Wyoming
South Dakota
Minnesota
Nebraska
Iowa
Missouri
Nevada
Utah
Colorado
Kansas
California
Arizona
New Mexico
Oklahoma
Texas
Sonora
Chihuahua
Coahuila
Durango
Oaxaca
Value
0.23956
0.00000
Idaho
Wyoming
South Dakota
Minnesota
Nebraska
Iowa
Missouri
Nevada
Utah
Colorado
Kansas
California
Arizona
New Mexico
Oklahoma
Texas
Sonora
Chihuahua
Coahuila
Durango
Oaxaca
Value
0.23956
0.00000

**Fig. S32.** Projected local genomic offset derived from Generalized Dissimilarity Modeling (GDM) using outlier SNPs. Rows correspond to two climate scenarios: SSP126 (the most moderate scenario; top) and SSP585 (the most eextreme scenario; bottom). Columns represent three future time periods: 2040 (left), 2070 (middle), and 2100 (right). The depicted geographic range at each time period reflects the maximum possible extent of the species given its dispersal capacity up to that time. Regardless of the scenario, SSP126 or 585, southwestern USA and eastern Mexico regions show higher genomic mismatches than others.

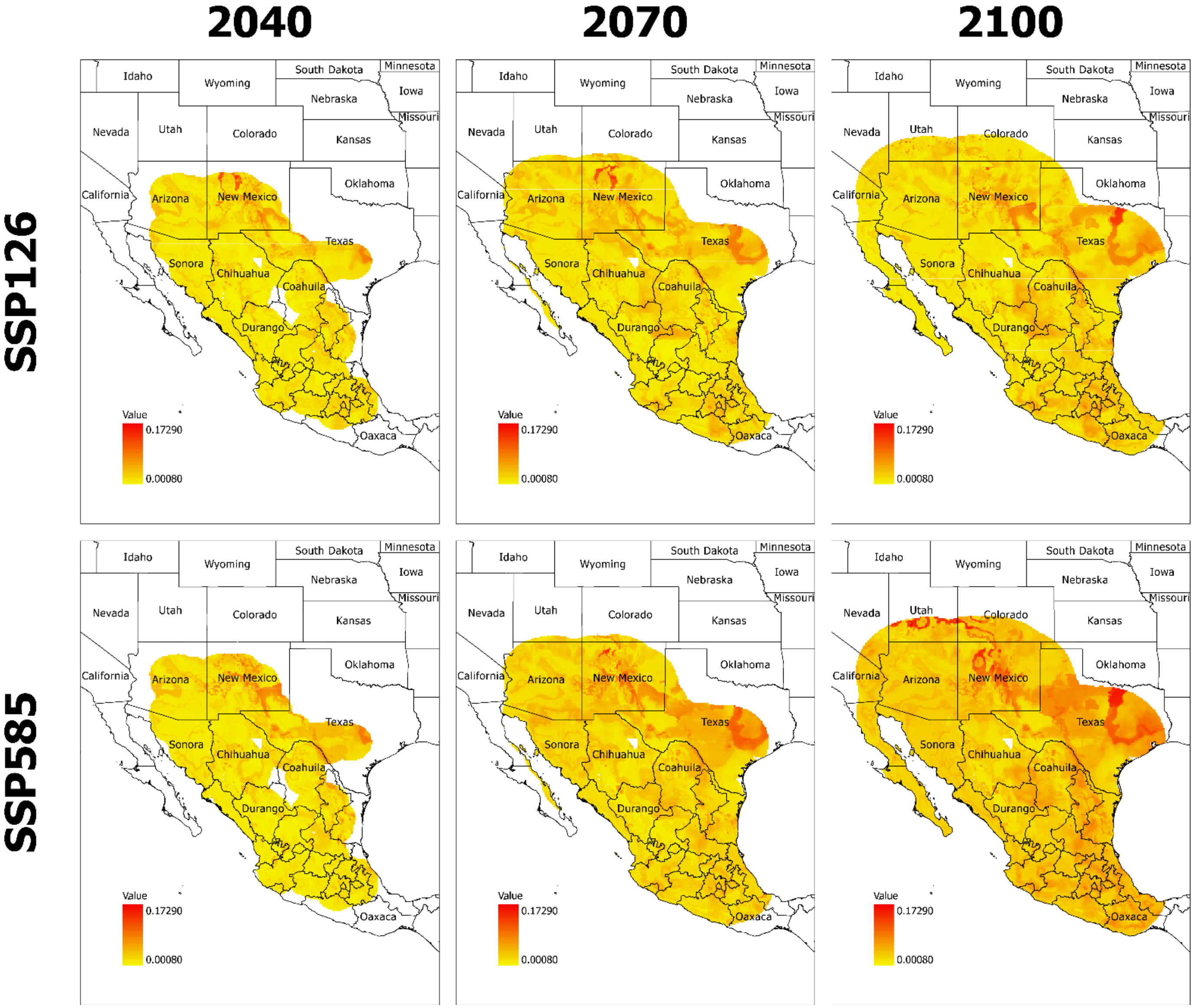

2040
2070
2100
SSP126
SSP585
Idaho
Wyoming
South Dakota
Minnesota
Iowa
Nebraska
Missouri
Nevada
Utah
Colorado
Kansas
California
Arizona
New Mexico
Oklahoma
Texas
Sonora
Chihuahua
Coahuila
Durango
Oaxaca
Value
0.17290
0.00080

**Fig. S33.** Projected local genomic offset derived from Gradient Forest (GF) using outlier SNPs. Rows correspond to two climate scenarios: SSP126 (the most moderate scenario; top) and SSP585 (the most eextreme scenario; bottom). Columns represent three future time periods: 2040 (left), 2070 (middle), and 2100 (right). The depicted geographic range at each time period reflects the maximum possible extent of the species given its dispersal capacity up to that time. Regardless of the scenario, SSP126 or 585, southwestern USA and eastern Mexico regions, central Texas in particular, show increasing genomic mismatches farther into the future and this pattern was more pronounced under SSP585.

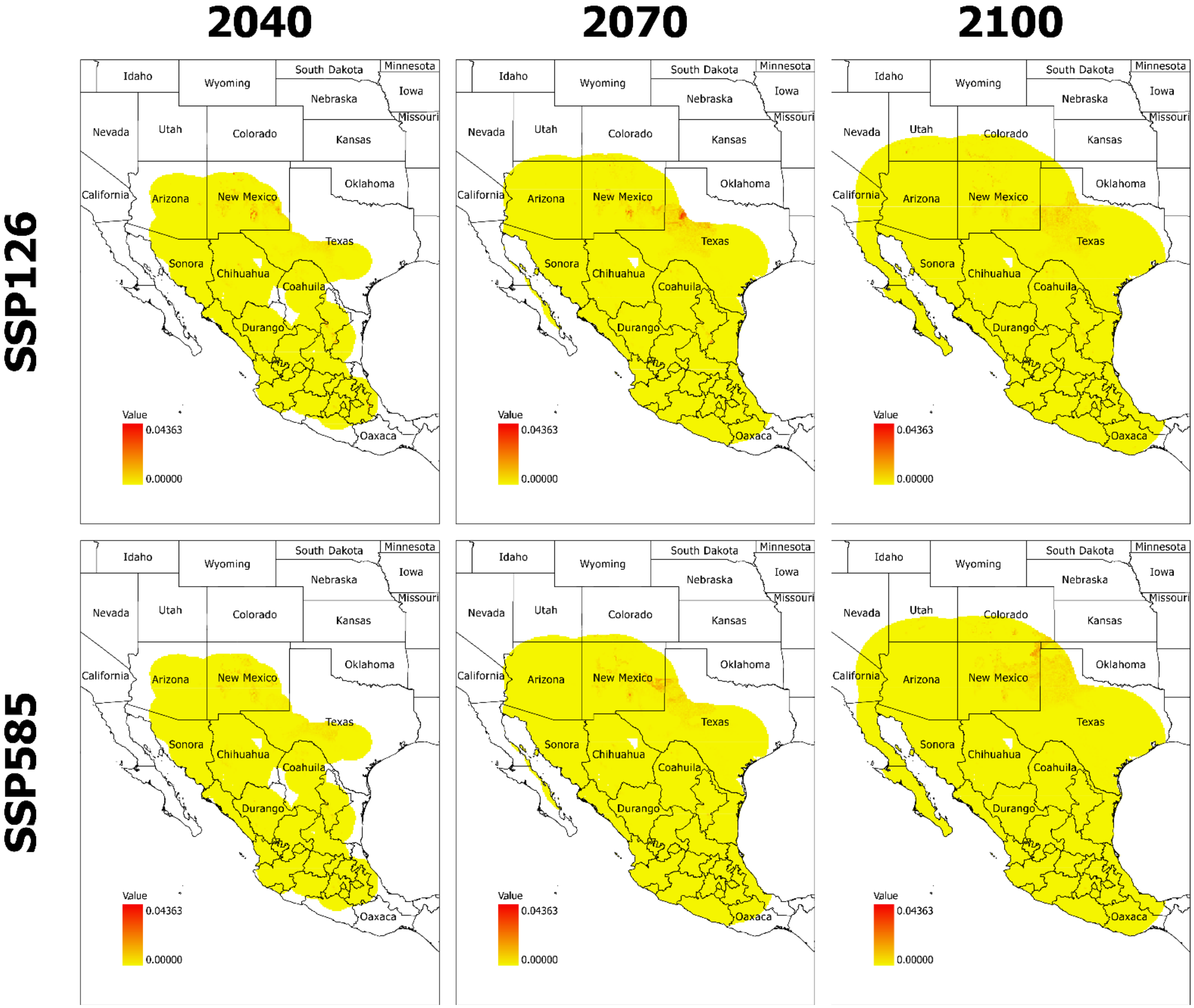

2040
2070
2100
SSP126
SSP585
Idaho
Wyoming
South Dakota
Minnesota
Iowa
Nebraska
Missouri
Nevada
Utah
Colorado
Kansas
California
Arizona
New Mexico
Oklahoma
Texas
Sonora
Chihuahua
Coahuila
Durango
Oaxaca
Value
0.04363
0.00000

**Fig. S34.** Projected reverse genomic offset derived from Generalized Dissimilarity Modeling (GDM) using outlier SNPs. Rows correspond to two climate scenarios: SSP126 (the most moderate scenario; top) and SSP585 (the most eextreme scenario; bottom). Columns represent three future time periods: 2040 (left), 2070 (middle), and 2100 (right). The depicted geographic range at each time period reflects the maximum possible extent of the species given its dispersal capacity up to that time. Regardless of the scenario, SSP126 or 585, Texas and New Mexico regions show higher genomic mismatches than other regions.

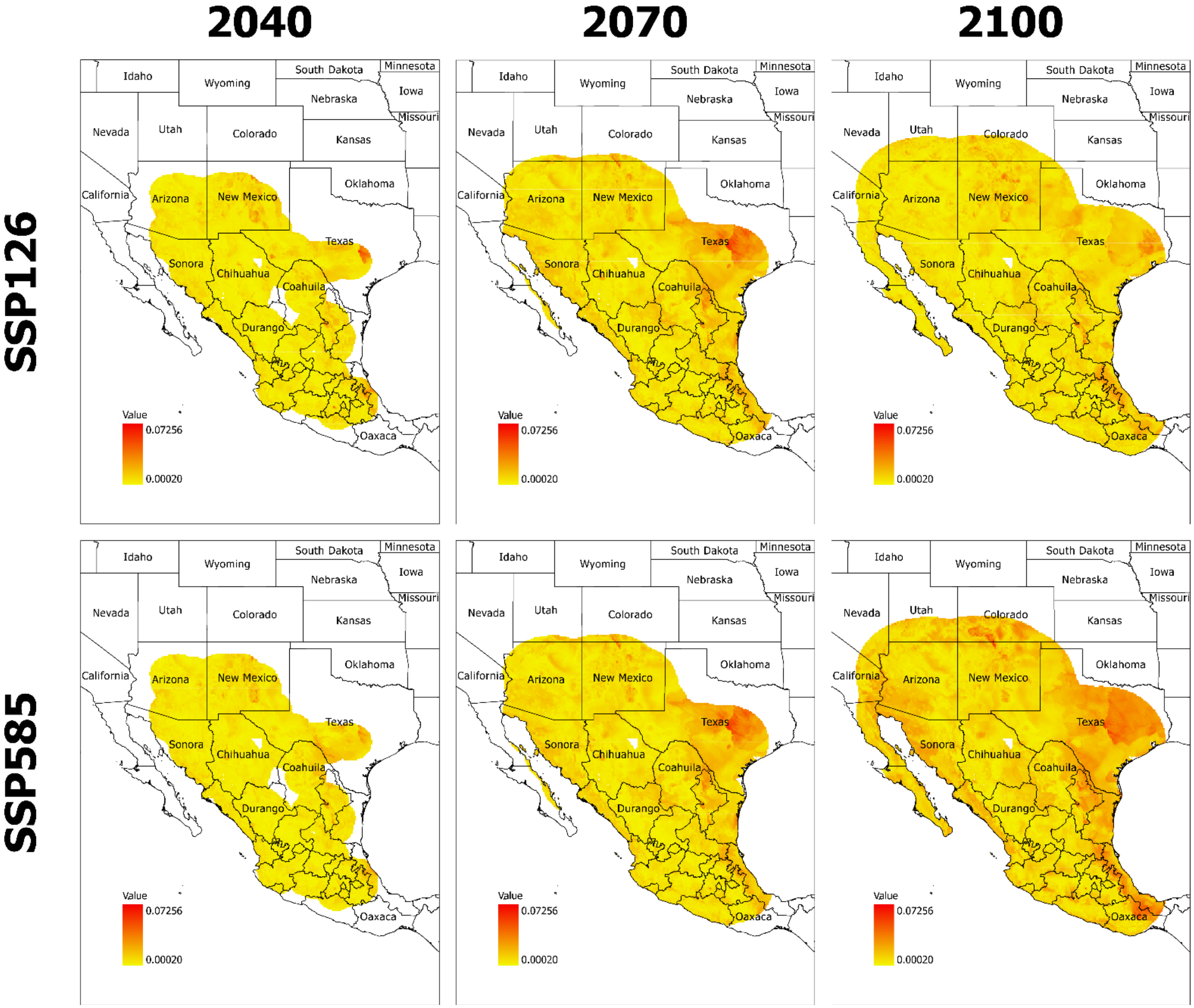

2040
2070
2100
SSP126
SSP585
Idaho
Wyoming
South Dakota
Minnesota
Iowa
Nebraska
Missouri
Nevada
Utah
Colorado
Kansas
California
Arizona
New Mexico
Oklahoma
Texas
Sonora
Chihuahua
Coahuila
Durango
Oaxaca
Value
0.07256
0.00020
Idaho
Wyoming
South Dakota
Minnesota
Iowa
Nebraska
Missouri
Nevada
Utah
Colorado
Kansas
California
Arizona
New Mexico
Oklahoma
Texas
Sonora
Chihuahua
Coahuila
Durango
Oaxaca
Value
0.07256
0.00020
Idaho
Wyoming
South Dakota
Minnesota
Iowa
Nebraska
Missouri
Nevada
Utah
Colorado
Kansas
California
Arizona
New Mexico
Oklahoma
Texas
Sonora
Chihuahua
Coahuila
Durango
Oaxaca
Value
0.07256
0.00020
Idaho
Wyoming
South Dakota
Minnesota
Iowa
Nebraska
Missouri
Nevada
Utah
Colorado
Kansas
California
Arizona
New Mexico
Oklahoma
Texas
Sonora
Chihuahua
Coahuila
Durango
Oaxaca
Value
0.07256
0.00020
Idaho
Wyoming
South Dakota
Minnesota
Iowa
Nebraska
Missouri
Nevada
Utah
Colorado
Kansas
California
Arizona
New Mexico
Oklahoma
Texas
Sonora
Chihuahua
Coahuila
Durango
Oaxaca
Value
0.07256
0.00020
Idaho
Wyoming
South Dakota
Minnesota
Iowa
Nebraska
Missouri
Nevada
Utah
Colorado
Kansas
California
Arizona
New Mexico
Oklahoma
Texas
Sonora
Chihuahua
Coahuila
Durango
Oaxaca
Value
0.07256
0.00020

**Fig. S35.** Projected reverse genomic offset derived from Gradient Forest (GF) using outlier SNPs. Rows correspond to two climate scenarios: SSP126 (the most moderate scenario; top) and SSP585 (the most extreme scenario; bottom). Columns represent three future time periods: 2040 (left), 2070 (middle), and 2100 (right). The depicted geographic range at each time period reflects the maximum possible extent of the species given its dispersal capacity up to that time. Regardless of the scenario, SSP126 or 585, central Texas and southeastern Mexico regions show increasing genomic mismatches farther into the future and this pattern was more pronounced under SSP585.

# Tables

**Table S1.** Montezuma quail genome assembly and annotation summary (separate file).

**Table S2.** Montezuma quail long-read assembly statistics (separate file).

**Table S3.** Summary of all and outlier structural variants. (separate file).

**Table S4.** Variable importance from ecological niche modeling, including percent contribution and permutation importance, and correlated bioclimatic variables identified for each predictor, and the number of outlier SV loci most strongly correlated with each predictor. (separate file).

**Table S5.** Candidate outlier SVs identified by functional annotation or gene ontology enrichment, with their associated environmental predictors and window-based population-genetic statistics

**Table S6.** Number and proportion of outlier SVs in each impact category as classified by VEP, calculated for each sample and each genetic cluster. (separate file).

**Table S7.** Number and proportion of genome-wide SVs in each impact category as classified by VEP, calculated for each sample and each genetic cluster. (separate file).

**Table S8.** Number and proportion of outlier SNPs in each impact category as classified by VEP, calculated for each sample and each genetic cluster. (separate file).

**Table S9.** Number and proportion of genome-wide SNPs in each impact category as classified by VEP, calculated for each sample and each genetic cluster. (separate file).

**Table S10.** Per-individual SNP heterozygosity, length-weighted and unweighted SV heterozygosity (of genome-wide and outlier variants), neutral and adaptive genetic cluster assignments, and final cluster designations for Montezuma quail samples. (separate file).

**Table S11.** Summary of genotype-environment RDA models examining the contributions of environmental, climatic, topographic, and geographic variables to genotypic variation, including model formulas, *R*-squared values, adjusted *R*-squared values, and model significance. (separate file).

**Table S12.** Associations between outlier SV genotypes and plumage traits ($L^*$, $a^*$, $b^*$) in *Cyrtonyx montezumae* ($n = 28$; separate file).

**Table S13.** Population size, relative fitness, heterozygosity, inbreeding load, runs of homozygosity, genetic load, mean age, and donor ancestry of the recipient population at 0, 3, 10, 20, 50, and 100 years after the burn-in under each genetic rescue scenario (mean ± SD of 10 replicate simulations; separate file).

**Table S14.** Relative fitness of translocated individuals at arrival in the recipient environment by donor population and number of individuals per translocation, and outlier SV allele-frequency differences from the recipient population before and after genotype assignment for Southeastern Mexico donors (separate file).

**SI References**

| **Montezuma quail genome assembly and annotation summary** | | |
| --- | --- | --- |
| **Assembly** | Draft genome size (Mb) | 1.012 |
| | Depth of coverage (×) | 35.7 (HiFi only), 164 (HiFi + Tell-seq) |
| | Number of scaffolds | 287 |
| | Largest scaffold (Mb) | 161 |
| | N50 (Mb) | 36.2 |
| | GC (%) | 41 |
| **BUSCO** | Complete BUSCOs (%) | 98.7 |
| | Complete and single-copy BUSCOs (%) | 98.4 |
| | Complete and duplicated BUSCOs (%) | 0.3 |
| | Fragmented BUSCOs (%) | 0.2 |
| | Missing BUSCOs (%) | 1.1 |
| **Annotation** | Total number of genes and pseudogenes | 16,760 |
| | Length of genes (mean [bp]) | 31,466 |
| | Number of protein-coding genes | 15,455 |
| | Number of transcripts per gene (mean) | 1.72 |
| | Number of exons per gene (mean) | 12.74 |

Note.—Benchmarking Universal Single-Copy Orthologs (BUSCO) is used to assess the completeness of nuclear sequences.

| Assembly | Number of contigs | Total size of contigs | Longest contig | Shortest contig | Number of contigs > 1K nt | Number of contigs > 10K nt | Number of contigs > 100K nt | Number of contigs > 1M nt | Number of contigs > 10M nt | Mean contig size | Median contig size | N50 contig length | L50 contig count | NG50 contig length | LG50 contig count | N50 contig - NG50 contig length difference | contig %A | contig %C | contig %G | contig %T |
|---|---|---|---|---|---|---|---|---|---|---|---|---|---|---|---|---|---|---|---|---|
| **E_9056.asm.p_ctg.fa** | 466 | 1009313855 | 34530083 | 16574 | 466 | 466 | 268 | 143 | 31 | 2165910 | 182834 | 10923540 | 29 | 10923540 | 29 | 0 | 29.39 | 20.64 | 20.70 | 29.27 |
| **F_1789.asm.p_ctg.fa** | 653 | 1018024896 | 39500135 | 12521 | 653 | 653 | 298 | 147 | 27 | 1558997 | 75518 | 9691650 | 29 | 9781746 | 28 | 90096 | 29.20 | 20.78 | 20.69 | 29.33 |
| **F_1803.asm.p_ctg.fa** | 478 | 1000185637 | 33753186 | 13810 | 478 | 478 | 282 | 156 | 25 | 2092439 | 216355 | 9020371 | 31 | 9020371 | 31 | 0 | 29.32 | 20.67 | 20.60 | 29.40 |
| **F_1847.asm.p_ctg.fa** | 654 | 1014994875 | 55696023 | 14049 | 654 | 654 | 346 | 164 | 25 | 1551980 | 122675 | 8615742 | 30 | 9161280 | 29 | 545538 | 29.23 | 20.76 | 20.65 | 29.36 |
| **F_1865.asm.p_ctg.fa** | 658 | 1005210274 | 40700133 | 10960 | 658 | 658 | 334 | 180 | 23 | 1527675 | 112918 | 7199385 | 40 | 7279157 | 39 | 79772 | 29.24 | 20.67 | 20.63 | 29.46 |
| **F_1867.asm.p_ctg.fa** | 720 | 1008592434 | 23879903 | 14758 | 720 | 720 | 350 | 193 | 19 | 1400823 | 91391 | 6671664 | 44 | 6671664 | 44 | 0 | 29.26 | 20.76 | 20.73 | 29.25 |
| **F_1915.asm.p_ctg.fa** | 829 | 1040862366 | 19161944 | 12143 | 829 | 829 | 536 | 229 | 14 | 1255564 | 273350 | 4598869 | 66 | 4698361 | 61 | 99492 | 29.39 | 20.55 | 20.56 | 29.50 |
| **F_1927.asm.p_ctg.fa** | 2972 | 1284424387 | 4819016 | 11017 | 2972 | 2972 | 2025 | 345 | 0 | 432175 | 204344 | 948288 | 376 | 1261737 | 245 | 313449 | 29.53 | 20.45 | 20.48 | 29.54 |
| **F_1934.asm.p_ctg.fa** | 545 | 1006270412 | 25572122 | 14160 | 545 | 545 | 320 | 174 | 27 | 1846368 | 245798 | 7924258 | 40 | 7924258 | 40 | 0 | 29.36 | 20.66 | 20.62 | 29.36 |
| **F_1952.asm.p_ctg.fa** | 631 | 1009247881 | 40731258 | 11764 | 631 | 631 | 322 | 155 | 26 | 1599442 | 110617 | 9369482 | 32 | 9369482 | 32 | 0 | 29.25 | 20.73 | 20.71 | 29.31 |
| **E_9056.asm.a_ctg.fa** | 2217 | 936958175 | 5186012 | 9662 | 2217 | 2216 | 1289 | 297 | 0 | 422624 | 163323 | 1133268 | 262 | 1033460 | 291 | 99808 | 29.29 | 20.58 | 20.67 | 29.46 |
| **F_1789.asm.a_ctg.fa** | 1516 | 771712401 | 7275408 | 9527 | 1516 | 1504 | 731 | 247 | 0 | 509045 | 87197 | 1755315 | 131 | 1223846 | 209 | 531469 | 29.27 | 20.68 | 20.70 | 29.34 |
| **F_1803.asm.a_ctg.fa** | 1946 | 986826114 | 16977150 | 9249 | 1946 | 1943 | 1022 | 324 | 2 | 507105 | 121010 | 1613904 | 173 | 1572104 | 178 | 41800 | 29.32 | 20.57 | 20.66 | 29.46 |
| **F_1847.asm.a_ctg.fa** | 1941 | 899422351 | 6161767 | 6402 | 1941 | 1939 | 1026 | 296 | 0 | 463381 | 121268 | 1394505 | 191 | 1214433 | 229 | 180072 | 29.25 | 20.64 | 20.76 | 29.34 |
| **F_1865.asm.a_ctg.fa** | 2682 | 982350153 | 7913972 | 6153 | 2682 | 2653 | 1413 | 289 | 0 | 366275 | 121821 | 986010 | 294 | 961589 | 303 | 24421 | 29.31 | 20.59 | 20.66 | 29.44 |
| **F_1867.asm.a_ctg.fa** | 2537 | 836745871 | 6374721 | 7356 | 2537 | 2518 | 1305 | 202 | 0 | 329817 | 110159 | 860833 | 262 | 663521 | 370 | 197312 | 29.21 | 20.64 | 20.72 | 29.43 |
| **F_1915.asm.a_ctg.fa** | 3704 | 936388358 | 4530414 | 6731 | 3704 | 3652 | 1677 | 223 | 0 | 252805 | 78519 | 726895 | 360 | 662633 | 406 | 64262 | 29.27 | 20.61 | 20.71 | 29.41 |
| **F_1927.asm.a_ctg.fa** | 5932 | 609835488 | 1569853 | 5451 | 5932 | 5809 | 1937 | 7 | 0 | 102804 | 51923 | 206089 | 857 | 76279 | 2380 | 129810 | 28.81 | 21.00 | 21.14 | 29.04 |
| **F_1934.asm.a_ctg.fa** | 3146 | 968567456 | 4116149 | 9694 | 3146 | 3145 | 1768 | 217 | 0 | 307873 | 139438 | 701350 | 408 | 679929 | 431 | 21421 | 29.31 | 20.51 | 20.68 | 29.51 |
| **F_1952.asm.a_ctg.fa** | 1923 | 921388332 | 12751953 | 5718 | 1923 | 1920 | 1037 | 296 | 1 | 479141 | 131994 | 1386708 | 188 | 1298241 | 217 | 88467 | 29.23 | 20.62 | 20.80 | 29.36 |

Note.—assembly names with "asm.p" and "asm.a" indicates primary and alternative assemblies respectively.

| **Summary of all structural variants** | | | | **Summary of outlier structural variants** | | | |
|---|---|---|---|---|---|---|---|
| Type | Count | Length (bp; average) | | Type | Count | Length (bp; average) | Outlier percentage (%) |
| Deletion | 4792 | 350.8 | | Deletion | 153 | 327.2 | 3.19 |
| Insertion | 24195 | 1054.8 | | Insertion | 373 | 625.5 | 1.54 |
| Unknown | 355 | 2.0 | | Unknown | 6 | 2.0 | 1.69 |

| **Variable** | **Percent Contribution** | **Permutation Importance** | **Correlated Variables** | **Number of loci most strongly correlated** |
|---|---|---|---|---|
| aspect | 0.177 | 0.229 | None | 9 |
| slope | 10.083 | 2.747 | None | 8 |
| Bio2 (Mean Diurnal Range) | 0.830 | 0.665 | None | 14 |
| Bio5 (Max Temperature of Warmest Month) | 0.487 | 8.584 | Bio1 (Annual Mean Temperature),<br>Bio10 (Mean Temperature of Warmest Quarter) | 9 |
| Bio7 (Temperature Annual Range) | 20.358 | 29.124 | Bio3 (Isothermality),<br>Bio4 (Temperature Seasonality),<br>Bio6 (Min Temperature of Coldest Month),<br>Bio11 (Mean Temperature of Coldest Quarter),<br>Bio13 (Precipitation of Wettest Month),<br>Bio16 (Precipitation of Wettest Quarter) | 62 |
| Bio8 (Mean Temperature of Wettest Quarter) | 2.468 | 1.607 | None | 15 |
| Bio9 (Mean Temperature of Driest Quarter) | 3.228 | 11.395 | Bio1 (Annual Mean Temperature),<br>Bio6 (Min Temperature of Coldest Month),<br>Bio11 (Mean Temperature of Coldest Quarter) | 79 |
| Bio14 (Precipitation of Driest Month) | 18.759 | 15.476 | Bio17 (Precipitation of Driest Quarter),<br>Bio19 (Precipitation of Coldest Quarter) | 200 |
| Bio15 (Precipitation Seasonality) | 27.055 | 7.464 | Bio3 (Isothermality),<br>Bio4 (Temperature Seasonality) | 144 |
| Bio18 (Precipitation of Warmest Quarter) | 16.555 | 22.708 | Bio12 (Annual Precipitation),<br>Bio13 (Precipitation of Wettest Month),<br>Bio16 (Precipitation of Wettest Quarter) | 10 |

| SV ID | Gene symbol | Candidate set | Chromosome | Position | Length | Bioclim predictor | Predictor correlation | $F_{ST}$ | Nucleotide diversity (Mexico-wde) | Tajima $D$ (Mexico-wide) | Nucleotide diversity (Central Texas + Coahuila) | Tajima $D$ (Central Texas + Coahuila) | LD | Number of overlapping windows | FST percentile | Nucleotide diversity percentile (Mexico-wide) | Tajima's $D$ percentile (Mexico-wide) | Nucleotide diversity percentile (Central Texas + Coahuila) | Tajima's $D$ percentile (Central Texas + Coahuila) | LD percentile |
|---|---|---|---|---|---|---|---|---|---|---|---|---|---|---|---|---|---|---|---|---|
| SV_NC_029516.1_RagTag_109663964_DEL_125 | CFAP47 | VEP | chr1 | 109663964 | 125 | Bio7 | 0.797 | 0.167 | 0.00173 | -1.270 | 0.00088 | -0.792 | 0.225 | 5 | 99.0 | 29.9 | 99.0 | 2.7 | 1.5 | 99.5 |
| SV_NC_029516.1_RagTag_39485097_INS_351 | LIN7A | GO | chr1 | 39485096 | 351 | Bio14 | 0.246 | 0.071 | 0.00197 | -1.752 | 0.00150 | -0.141 | 0.031 | 5 | 34.3 | 67.2 | 65.1 | 64.2 | 46.4 | 42.0 |
| SV_NC_029516.1_RagTag_117875841_DEL_489 | GLRA2 | GO | chr1 | 117875840 | 489 | Bio15 | 0.566 | 0.087 | 0.00176 | -1.881 | 0.00145 | -0.318 | 0.039 | 5 | 66.6 | 34.0 | 33.8 | 55.3 | 23.2 | 69.9 |
| SV_NC_029516.1_RagTag_130165586_INS_39 | NCK2 | GO | chr1 | 130165585 | 39 | Bio9 | 0.283 | 0.091 | 0.00199 | -1.740 | 0.00153 | -0.134 | 0.043 | 5 | 72.0 | 69.6 | 67.9 | 69.1 | 47.3 | 78.1 |
| SV_NC_029516.1_RagTag_154908832_INS_62 | DIAPH3 | GO | chr1 | 154908831 | 62 | Aspect | 0.199 | 0.077 | 0.00223 | -1.759 | 0.00146 | 0.172 | 0.053 | 5 | 48.4 | 91.7 | 63.4 | 57.6 | 83.9 | 88.5 |
| SV_NC_029517.1_RagTag_93856540_INS_749 | SPIRE1 | GO | chr2 | 93856539 | 749 | Bio15 | 0.325 | 0.066 | 0.00187 | -1.796 | 0.00147 | 0.002 | 0.047 | 5 | 25.3 | 51.0 | 54.2 | 60.0 | 66.2 | 83.5 |
| SV_NC_029517.1_RagTag_113768506_INS_77 | TERF1 | GO | chr2 | 113768505 | 77 | Bio7 | 0.425 | 0.063 | 0.00201 | -1.712 | 0.00171 | -0.198 | 0.035 | 5 | 20.2 | 72.6 | 74.0 | 87.5 | 38.3 | 56.2 |
| SV_NC_029517.1_RagTag_117116506_INS_92 | PAG1 | GO | chr2 | 117116505 | 92 | Bio15 | 0.373 | 0.078 | 0.00185 | -1.930 | 0.00158 | -0.023 | 0.032 | 5 | 50.1 | 47.7 | 24.3 | 75.2 | 62.9 | 43.9 |
| SV_NC_029517.1_RagTag_126692926_INS_1183 | ANGPT1 | GO | chr2 | 126692925 | 1183 | Bio14 | 0.561 | 0.071 | 0.00232 | -1.593 | 0.00183 | -0.086 | 0.038 | 5 | 35.1 | 95.3 | 91.8 | 94.1 | 54.3 | 64.8 |
| SV_NC_029518.1_RagTag_67376098_INS_74 | GRIK2 | GO | chr3 | 67376097 | 74 | Aspect | 0.194 | 0.080 | 0.00223 | -1.544 | 0.00176 | 0.027 | 0.035 | 5 | 53.4 | 92.0 | 95.1 | 91.0 | 69.3 | 55.8 |
| SV_NC_029518.1_RagTag_75882794_INS_624 | TTK | GO | chr3 | 75882793 | 624 | Bio14 | 0.321 | 0.096 | 0.00225 | -1.515 | 0.00185 | 0.043 | 0.041 | 5 | 78.4 | 93.0 | 96.4 | 95.0 | 71.2 | 73.0 |
| SV_NC_029518.1_RagTag_91999581_INS_110 | KIDINS220 | GO | chr3 | 91999580 | 110 | Bio15 | 0.497 | 0.179 | 0.00172 | -1.933 | 0.00104 | -0.548 | 0.039 | 5 | 99.3 | 28.3 | 23.7 | 6.5 | 6.3 | 68.2 |
| SV_NC_029519.1_RagTag_5641099_INS_68 | DIAPH2 | GO | chr4 | 5641098 | 68 | Bio14 | 0.166 | 0.081 | 0.00156 | -1.952 | 0.00128 | 0.158 | 0.051 | 5 | 55.7 | 11.1 | 20.5 | 29.5 | 82.7 | 87.5 |
| SV_NC_029519.1_RagTag_27652648_INS_60 | MAML3 | GO | chr4 | 27652647 | 60 | Bio15 | 0.501 | 0.075 | 0.00169 | -2.053 | 0.00134 | -0.053 | 0.019 | 5 | 42.7 | 24.2 | 8.6 | 38.8 | 58.9 | 1.2 |
| SV_NC_029519.1_RagTag_34687158_INS_241 | GRID2 | GO | chr4 | 34687157 | 241 | Bio9 | 0.398 | 0.078 | 0.00222 | -1.833 | 0.00151 | 0.119 | 0.036 | 5 | 50.2 | 91.4 | 45.0 | 65.3 | 79.2 | 58.1 |
| SV_NC_029519.1_RagTag_34687630_SNP_0 | GRID2 | GO | chr4 | 34687629 | 0 | Bio9 | 0.466 | 0.078 | 0.00222 | -1.833 | 0.00151 | 0.119 | 0.036 | 5 | 50.2 | 91.4 | 45.0 | 65.3 | 79.2 | 58.1 |
| SV_NC_029519.1_RagTag_69827200_INS_786 | RBPJ | GO | chr4 | 69827199 | 786 | Bio18 | 0.287 | 0.081 | 0.00190 | -1.789 | 0.00150 | -0.045 | 0.033 | 5 | 55.8 | 55.7 | 56.0 | 64.4 | 60.0 | 50.0 |
| SV_NC_029519.1_RagTag_78771637_INS_342 | ADD1 | GO | chr4 | 78771636 | 342 | Bio7 | 0.311 | 0.122 | 0.00169 | -1.894 | 0.00107 | 0.468 | 0.044 | 5 | 93.9 | 24.2 | 31.1 | 7.5 | 96.9 | 79.3 |
| SV_NC_029521.1_RagTag_21102557_DEL_108 | PIK3AP1 | VEP | chr6 | 21102557 | 108 | Bio15 | 0.447 | 0.099 | 0.00214 | -1.665 | 0.00154 | 0.045 | 0.042 | 5 | 81.4 | 85.6 | 82.9 | 69.9 | 71.5 | 75.4 |
| SV_NC_029521.1_RagTag_11713136_DEL_97 | GRID1 | GO | chr6 | 11713135 | 97 | Bio14 | 0.430 | 0.085 | 0.00213 | -1.681 | 0.00163 | 0.166 | 0.033 | 5 | 63.5 | 85.0 | 80.1 | 80.5 | 83.3 | 50.2 |
| SV_NC_029521.1_RagTag_23419252_DEL_1530 | NEURL1 | GO | chr6 | 23419251 | 1530 | Bio14 | 0.597 | 0.075 | 0.00165 | -1.875 | 0.00131 | -0.149 | 0.029 | 6 | 42.8 | 18.9 | 35.2 | 33.5 | 45.3 | 34.0 |
| SV_NC_029523.1_RagTag_2184836_INS_126 | BRINP3 | GO | chr8 | 2184835 | 126 | Bio7 | 0.557 | 0.035 | 0.00144 | -1.493 | 0.00130 | -0.699 | 0.375 | 5 | 0.6 | 5.8 | 97.0 | 31.7 | 2.5 | 99.9 |
| SV_NC_029530.1_RagTag_11031467_INS_474 | RAD9B | GO | chr15 | 11031466 | 474 | Bio14 | 0.427 | 0.062 | 0.00156 | -2.012 | 0.00127 | -0.352 | 0.024 | 5 | 18.4 | 11.1 | 12.5 | 27.4 | 19.5 | 13.4 |
| SV_NC_029547.1_RagTag_59058202_INS_53 | SHC3 | GO | chr29 | 59058201 | 53 | Bio7 | 0.607 | 0.180 | 0.00072 | -1.996 | 0.00026 | -1.108 | 0.208 | 5 | 99.3 | 0.8 | 14.4 | 0.3 | 0.4 | 99.4 |

**Number of outlier SVs in each impact category and the proportion of deleterious variants (high- and moderate-impact) as classified by VEP, calculated for each sample and each genetic cluster.**

| Sample | Variant_set | HIGH_impact | MODERATE_impact | LOW_impact | MODIFIER | Total_deleterious | Total_variants | Proportion_deleterious |
|---|---|---|---|---|---|---|---|---|
| E8947 | outlier SV | 0 | 0 | 0 | 25 | 0 | 25 | 0.00000 |
| E8949 | outlier SV | 0 | 0 | 0 | 25 | 0 | 25 | 0.00000 |
| E8954 | outlier SV | 0 | 0 | 0 | 31 | 0 | 31 | 0.00000 |
| E9030 | outlier SV | 0 | 0 | 0 | 36 | 0 | 36 | 0.00000 |
| E9031 | outlier SV | 0 | 0 | 0 | 39 | 0 | 39 | 0.00000 |
| E9032 | outlier SV | 0 | 0 | 0 | 35 | 0 | 35 | 0.00000 |
| E9035 | outlier SV | 0 | 0 | 0 | 38 | 0 | 38 | 0.00000 |
| E9037 | outlier SV | 0 | 0 | 0 | 35 | 0 | 35 | 0.00000 |
| E9040 | outlier SV | 0 | 0 | 0 | 30 | 0 | 30 | 0.00000 |
| E9042 | outlier SV | 0 | 0 | 0 | 36 | 0 | 36 | 0.00000 |
| E9044 | outlier SV | 0 | 0 | 0 | 28 | 0 | 28 | 0.00000 |
| E9046 | outlier SV | 0 | 0 | 0 | 33 | 0 | 33 | 0.00000 |
| E9047 | outlier SV | 0 | 0 | 0 | 35 | 0 | 35 | 0.00000 |
| E9054 | outlier SV | 0 | 0 | 0 | 29 | 0 | 29 | 0.00000 |
| E9055 | outlier SV | 0 | 0 | 0 | 28 | 0 | 28 | 0.00000 |
| E9056 | outlier SV | 0 | 0 | 0 | 33 | 0 | 33 | 0.00000 |
| E9058 | outlier SV | 0 | 0 | 0 | 33 | 0 | 33 | 0.00000 |
| E9067 | outlier SV | 0 | 0 | 0 | 31 | 0 | 31 | 0.00000 |
| E9570 | outlier SV | 0 | 0 | 0 | 32 | 0 | 32 | 0.00000 |
| F1306 | outlier SV | 0 | 0 | 0 | 32 | 0 | 32 | 0.00000 |
| F1788 | outlier SV | 0 | 0 | 0 | 25 | 0 | 25 | 0.00000 |
| F1789 | outlier SV | 0 | 0 | 0 | 25 | 0 | 25 | 0.00000 |
| F1792 | outlier SV | 0 | 0 | 0 | 27 | 0 | 27 | 0.00000 |
| F1793 | outlier SV | 0 | 0 | 0 | 22 | 0 | 22 | 0.00000 |
| F1800 | outlier SV | 0 | 0 | 0 | 22 | 0 | 22 | 0.00000 |
| F1801 | outlier SV | 0 | 0 | 0 | 22 | 0 | 22 | 0.00000 |
| F1803 | outlier SV | 0 | 0 | 0 | 20 | 0 | 20 | 0.00000 |
| F1811 | outlier SV | 0 | 0 | 0 | 23 | 0 | 23 | 0.00000 |
| F1814 | outlier SV | 0 | 0 | 0 | 26 | 0 | 26 | 0.00000 |
| F1815 | outlier SV | 0 | 0 | 0 | 27 | 0 | 27 | 0.00000 |
| F1819 | outlier SV | 0 | 0 | 0 | 23 | 0 | 23 | 0.00000 |
| F1825 | outlier SV | 0 | 0 | 0 | 19 | 0 | 19 | 0.00000 |
| F1827 | outlier SV | 0 | 0 | 0 | 23 | 0 | 23 | 0.00000 |
| F1828 | outlier SV | 0 | 0 | 0 | 23 | 0 | 23 | 0.00000 |
| F1832 | outlier SV | 0 | 0 | 0 | 22 | 0 | 22 | 0.00000 |
| F1833 | outlier SV | 0 | 0 | 0 | 25 | 0 | 25 | 0.00000 |
| F1835 | outlier SV | 0 | 0 | 0 | 24 | 0 | 24 | 0.00000 |
| F1840 | outlier SV | 0 | 0 | 0 | 23 | 0 | 23 | 0.00000 |
| F1847 | outlier SV | 0 | 0 | 0 | 22 | 0 | 22 | 0.00000 |
| F1852 | outlier SV | 0 | 0 | 0 | 26 | 0 | 26 | 0.00000 |
| F1853 | outlier SV | 0 | 0 | 0 | 25 | 0 | 25 | 0.00000 |
| F1857 | outlier SV | 0 | 0 | 0 | 21 | 0 | 21 | 0.00000 |
| F1858 | outlier SV | 0 | 0 | 0 | 24 | 0 | 24 | 0.00000 |
| F1860 | outlier SV | 0 | 0 | 0 | 22 | 0 | 22 | 0.00000 |
| F1864 | outlier SV | 0 | 0 | 0 | 28 | 0 | 28 | 0.00000 |
| F1865 | outlier SV | 0 | 0 | 0 | 26 | 0 | 26 | 0.00000 |
| F1866 | outlier SV | 0 | 0 | 0 | 28 | 0 | 28 | 0.00000 |
| F1867 | outlier SV | 0 | 0 | 0 | 24 | 0 | 24 | 0.00000 |
| F1872 | outlier SV | 0 | 0 | 0 | 23 | 0 | 23 | 0.00000 |
| F1873 | outlier SV | 0 | 0 | 0 | 29 | 0 | 29 | 0.00000 |
| F1874 | outlier SV | 0 | 0 | 0 | 26 | 0 | 26 | 0.00000 |
| F1876 | outlier SV | 0 | 0 | 0 | 20 | 0 | 20 | 0.00000 |
| F1878 | outlier SV | 0 | 0 | 0 | 25 | 0 | 25 | 0.00000 |
| F1879 | outlier SV | 0 | 0 | 0 | 27 | 0 | 27 | 0.00000 |
| F1882 | outlier SV | 0 | 0 | 0 | 23 | 0 | 23 | 0.00000 |
| F1888 | outlier SV | 0 | 0 | 0 | 24 | 0 | 24 | 0.00000 |
| F1889 | outlier SV | 0 | 0 | 0 | 24 | 0 | 24 | 0.00000 |
| F1890 | outlier SV | 0 | 0 | 0 | 27 | 0 | 27 | 0.00000 |
| F1891 | outlier SV | 0 | 0 | 0 | 24 | 0 | 24 | 0.00000 |
| F1895 | outlier SV | 0 | 0 | 0 | 26 | 0 | 26 | 0.00000 |
| F1897 | outlier SV | 0 | 0 | 0 | 23 | 0 | 23 | 0.00000 |
| F1900 | outlier SV | 0 | 0 | 0 | 23 | 0 | 23 | 0.00000 |
| F1901 | outlier SV | 0 | 0 | 0 | 25 | 0 | 25 | 0.00000 |
| F1902 | outlier SV | 0 | 0 | 0 | 24 | 0 | 24 | 0.00000 |
| F1903 | outlier SV | 0 | 0 | 0 | 25 | 0 | 25 | 0.00000 |
| F1904 | outlier SV | 0 | 0 | 0 | 23 | 0 | 23 | 0.00000 |
| F1910 | outlier SV | 0 | 0 | 0 | 20 | 0 | 20 | 0.00000 |
| F1911 | outlier SV | 0 | 0 | 0 | 28 | 0 | 28 | 0.00000 |
| F1913 | outlier SV | 0 | 0 | 0 | 25 | 0 | 25 | 0.00000 |
| F1914 | outlier SV | 0 | 0 | 0 | 26 | 0 | 26 | 0.00000 |
| F1915 | outlier SV | 0 | 0 | 0 | 28 | 0 | 28 | 0.00000 |
| F1916 | outlier SV | 0 | 0 | 0 | 23 | 0 | 23 | 0.00000 |
| F1926 | outlier SV | 0 | 0 | 0 | 24 | 0 | 24 | 0.00000 |
| F1927 | outlier SV | 0 | 0 | 0 | 24 | 0 | 24 | 0.00000 |
| F1928 | outlier SV | 0 | 0 | 0 | 20 | 0 | 20 | 0.00000 |
| F1930 | outlier SV | 0 | 0 | 0 | 38 | 0 | 38 | 0.00000 |
| F1933 | outlier SV | 0 | 0 | 0 | 35 | 0 | 35 | 0.00000 |
| F1934 | outlier SV | 0 | 0 | 0 | 35 | 0 | 35 | 0.00000 |
| F1940 | outlier SV | 0 | 0 | 0 | 24 | 0 | 24 | 0.00000 |
| F1941 | outlier SV | 0 | 0 | 0 | 29 | 0 | 29 | 0.00000 |
| F1942 | outlier SV | 0 | 0 | 0 | 27 | 0 | 27 | 0.00000 |
| F1944 | outlier SV | 0 | 0 | 0 | 26 | 0 | 26 | 0.00000 |
| F1946 | outlier SV | 0 | 0 | 0 | 22 | 0 | 22 | 0.00000 |
| F1947 | outlier SV | 0 | 0 | 0 | 25 | 0 | 25 | 0.00000 |
| F1949 | outlier SV | 0 | 0 | 0 | 25 | 0 | 25 | 0.00000 |
| F1952 | outlier SV | 0 | 0 | 0 | 26 | 0 | 26 | 0.00000 |
| F1953 | outlier SV | 0 | 0 | 0 | 33 | 0 | 33 | 0.00000 |
| F1955 | outlier SV | 0 | 0 | 0 | 32 | 0 | 32 | 0.00000 |
| F1957 | outlier SV | 0 | 0 | 0 | 31 | 0 | 31 | 0.00000 |
| F1958 | outlier SV | 0 | 0 | 0 | 28 | 0 | 28 | 0.00000 |
| | | | | | | | **Average** | 0.00000 |

| Cluster 1 (MX) | Variant_set | HIGH_impact | MODERATE_impact | LOW_impact | MODIFIER | Total_deleterious | Total_variants | Proportion_deleterious |
|---|---|---|---|---|---|---|---|---|
| E8947 | outlier SV | 0 | 0 | 0 | 25 | 0 | 25 | 0.00000 |
| E8949 | outlier SV | 0 | 0 | 0 | 25 | 0 | 25 | 0.00000 |
| F1788 | outlier SV | 0 | 0 | 0 | 25 | 0 | 25 | 0.00000 |
| F1789 | outlier SV | 0 | 0 | 0 | 25 | 0 | 25 | 0.00000 |
| F1792 | outlier SV | 0 | 0 | 0 | 27 | 0 | 27 | 0.00000 |
| F1793 | outlier SV | 0 | 0 | 0 | 22 | 0 | 22 | 0.00000 |
| F1800 | outlier SV | 0 | 0 | 0 | 22 | 0 | 22 | 0.00000 |
| F1801 | outlier SV | 0 | 0 | 0 | 22 | 0 | 22 | 0.00000 |
| F1803 | outlier SV | 0 | 0 | 0 | 20 | 0 | 20 | 0.00000 |
| F1811 | outlier SV | 0 | 0 | 0 | 23 | 0 | 23 | 0.00000 |
| F1814 | outlier SV | 0 | 0 | 0 | 26 | 0 | 26 | 0.00000 |
| F1815 | outlier SV | 0 | 0 | 0 | 27 | 0 | 27 | 0.00000 |
| F1819 | outlier SV | 0 | 0 | 0 | 23 | 0 | 23 | 0.00000 |
| F1825 | outlier SV | 0 | 0 | 0 | 19 | 0 | 19 | 0.00000 |
| F1827 | outlier SV | 0 | 0 | 0 | 23 | 0 | 23 | 0.00000 |
| F1828 | outlier SV | 0 | 0 | 0 | 23 | 0 | 23 | 0.00000 |
| F1832 | outlier SV | 0 | 0 | 0 | 22 | 0 | 22 | 0.00000 |
| F1833 | outlier SV | 0 | 0 | 0 | 25 | 0 | 25 | 0.00000 |
| F1835 | outlier SV | 0 | 0 | 0 | 24 | 0 | 24 | 0.00000 |
| F1840 | outlier SV | 0 | 0 | 0 | 23 | 0 | 23 | 0.00000 |
| F1847 | outlier SV | 0 | 0 | 0 | 22 | 0 | 22 | 0.00000 |
| F1852 | outlier SV | 0 | 0 | 0 | 26 | 0 | 26 | 0.00000 |
| F1853 | outlier SV | 0 | 0 | 0 | 25 | 0 | 25 | 0.00000 |
| F1857 | outlier SV | 0 | 0 | 0 | 21 | 0 | 21 | 0.00000 |
| F1858 | outlier SV | 0 | 0 | 0 | 24 | 0 | 24 | 0.00000 |
| F1860 | outlier SV | 0 | 0 | 0 | 22 | 0 | 22 | 0.00000 |
| F1864 | outlier SV | 0 | 0 | 0 | 28 | 0 | 28 | 0.00000 |
| F1865 | outlier SV | 0 | 0 | 0 | 26 | 0 | 26 | 0.00000 |
| F1866 | outlier SV | 0 | 0 | 0 | 28 | 0 | 28 | 0.00000 |
| F1867 | outlier SV | 0 | 0 | 0 | 24 | 0 | 24 | 0.00000 |
| F1872 | outlier SV | 0 | 0 | 0 | 23 | 0 | 23 | 0.00000 |
| F1873 | outlier SV | 0 | 0 | 0 | 29 | 0 | 29 | 0.00000 |
| F1874 | outlier SV | 0 | 0 | 0 | 26 | 0 | 26 | 0.00000 |
| F1876 | outlier SV | 0 | 0 | 0 | 20 | 0 | 20 | 0.00000 |
| F1878 | outlier SV | 0 | 0 | 0 | 25 | 0 | 25 | 0.00000 |
| F1879 | outlier SV | 0 | 0 | 0 | 27 | 0 | 27 | 0.00000 |
| F1882 | outlier SV | 0 | 0 | 0 | 23 | 0 | 23 | 0.00000 |
| F1888 | outlier SV | 0 | 0 | 0 | 24 | 0 | 24 | 0.00000 |
| F1889 | outlier SV | 0 | 0 | 0 | 24 | 0 | 24 | 0.00000 |
| F1890 | outlier SV | 0 | 0 | 0 | 27 | 0 | 27 | 0.00000 |
| F1891 | outlier SV | 0 | 0 | 0 | 24 | 0 | 24 | 0.00000 |
| F1895 | outlier SV | 0 | 0 | 0 | 26 | 0 | 26 | 0.00000 |
| F1897 | outlier SV | 0 | 0 | 0 | 23 | 0 | 23 | 0.00000 |
| F1900 | outlier SV | 0 | 0 | 0 | 23 | 0 | 23 | 0.00000 |
| F1901 | outlier SV | 0 | 0 | 0 | 25 | 0 | 25 | 0.00000 |
| F1902 | outlier SV | 0 | 0 | 0 | 24 | 0 | 24 | 0.00000 |
| F1903 | outlier SV | 0 | 0 | 0 | 25 | 0 | 25 | 0.00000 |
| F1904 | outlier SV | 0 | 0 | 0 | 23 | 0 | 23 | 0.00000 |
| F1910 | outlier SV | 0 | 0 | 0 | 20 | 0 | 20 | 0.00000 |
| F1911 | outlier SV | 0 | 0 | 0 | 28 | 0 | 28 | 0.00000 |
| F1913 | outlier SV | 0 | 0 | 0 | 25 | 0 | 25 | 0.00000 |
| F1914 | outlier SV | 0 | 0 | 0 | 26 | 0 | 26 | 0.00000 |
| F1915 | outlier SV | 0 | 0 | 0 | 28 | 0 | 28 | 0.00000 |
| F1916 | outlier SV | 0 | 0 | 0 | 23 | 0 | 23 | 0.00000 |
| F1926 | outlier SV | 0 | 0 | 0 | 24 | 0 | 24 | 0.00000 |
| F1927 | outlier SV | 0 | 0 | 0 | 24 | 0 | 24 | 0.00000 |
| F1928 | outlier SV | 0 | 0 | 0 | 20 | 0 | 20 | 0.00000 |
| F1940 | outlier SV | 0 | 0 | 0 | 24 | 0 | 24 | 0.00000 |
| F1941 | outlier SV | 0 | 0 | 0 | 29 | 0 | 29 | 0.00000 |
| F1942 | outlier SV | 0 | 0 | 0 | 27 | 0 | 27 | 0.00000 |
| F1944 | outlier SV | 0 | 0 | 0 | 26 | 0 | 26 | 0.00000 |
| F1946 | outlier SV | 0 | 0 | 0 | 22 | 0 | 22 | 0.00000 |
| F1947 | outlier SV | 0 | 0 | 0 | 25 | 0 | 25 | 0.00000 |
| F1949 | outlier SV | 0 | 0 | 0 | 25 | 0 | 25 | 0.00000 |
| F1952 | outlier SV | 0 | 0 | 0 | 26 | 0 | 26 | 0.00000 |
| | | | | | | | **Average** | 0.00000 |

| Cluster 2 (WTX) | Variant_set | HIGH_impact | MODERATE_impact | LOW_impact | MODIFIER | Total_deleterious | Total_variants | Proportion_deleterious |
|---|---|---|---|---|---|---|---|---|
| E8954 | outlier SV | 0 | 0 | 0 | 31 | 0 | 31 | 0.00000 |
| E9030 | outlier SV | 0 | 0 | 0 | 36 | 0 | 36 | 0.00000 |
| E9031 | outlier SV | 0 | 0 | 0 | 39 | 0 | 39 | 0.00000 |
| E9032 | outlier SV | 0 | 0 | 0 | 35 | 0 | 35 | 0.00000 |
| E9035 | outlier SV | 0 | 0 | 0 | 38 | 0 | 38 | 0.00000 |
| E9037 | outlier SV | 0 | 0 | 0 | 35 | 0 | 35 | 0.00000 |
| E9040 | outlier SV | 0 | 0 | 0 | 30 | 0 | 30 | 0.00000 |
| E9042 | outlier SV | 0 | 0 | 0 | 36 | 0 | 36 | 0.00000 |
| E9044 | outlier SV | 0 | 0 | 0 | 28 | 0 | 28 | 0.00000 |
| E9046 | outlier SV | 0 | 0 | 0 | 33 | 0 | 33 | 0.00000 |
| E9047 | outlier SV | 0 | 0 | 0 | 35 | 0 | 35 | 0.00000 |
| E9054 | outlier SV | 0 | 0 | 0 | 29 | 0 | 29 | 0.00000 |
| E9055 | outlier SV | 0 | 0 | 0 | 28 | 0 | 28 | 0.00000 |
| E9056 | outlier SV | 0 | 0 | 0 | 33 | 0 | 33 | 0.00000 |
| E9058 | outlier SV | 0 | 0 | 0 | 33 | 0 | 33 | 0.00000 |
| | | | | | | | **Average** | 0.00000 |

| Cluster 3 (CTX) | Variant_set | HIGH_impact | MODERATE_impact | LOW_impact | MODIFIER | Total_deleterious | Total_variants | Proportion_deleterious |
|---|---|---|---|---|---|---|---|---|
| E9067 | outlier SV | 0 | 0 | 0 | 31 | 0 | 31 | 0.00000 |
| E9570 | outlier SV | 0 | 0 | 0 | 32 | 0 | 32 | 0.00000 |
| F1306 | outlier SV | 0 | 0 | 0 | 32 | 0 | 32 | 0.00000 |
| F1930 | outlier SV | 0 | 0 | 0 | 38 | 0 | 38 | 0.00000 |
| F1933 | outlier SV | 0 | 0 | 0 | 35 | 0 | 35 | 0.00000 |
| F1934 | outlier SV | 0 | 0 | 0 | 35 | 0 | 35 | 0.00000 |
| F1953 | outlier SV | 0 | 0 | 0 | 33 | 0 | 33 | 0.00000 |
| F1955 | outlier SV | 0 | 0 | 0 | 32 | 0 | 32 | 0.00000 |
| F1957 | outlier SV | 0 | 0 | 0 | 31 | 0 | 31 | 0.00000 |
| F1958 | outlier SV | 0 | 0 | 0 | 28 | 0 | 28 | 0.00000 |
| | | | | | | | **Average** | 0.00000 |

**Number of genome-wide SVs in each impact category and the proportion of deleterious variants (high- and moderate-impact) as classified by VEP, calculated for each sample and each genetic cluster.**

| Sample | Variant_set | HIGH_impact | MODERATE_impact | LOW_impact | MODIFIER | Total_deleterious | Total_variants | Proportion_deleterious |
|---|---|---|---|---|---|---|---|---|
| E8947 | SV | 0 | 1 | 0 | 816 | 1 | 817 | 0.00122 |
| E8949 | SV | 0 | 2 | 0 | 857 | 2 | 859 | 0.00233 |
| E8954 | SV | 0 | 0 | 0 | 881 | 0 | 881 | 0.00000 |
| E9030 | SV | 0 | 0 | 0 | 794 | 0 | 794 | 0.00000 |
| E9031 | SV | 0 | 0 | 0 | 812 | 0 | 812 | 0.00000 |
| E9032 | SV | 2 | 2 | 0 | 844 | 4 | 848 | 0.00472 |
| E9035 | SV | 1 | 1 | 0 | 795 | 2 | 797 | 0.00251 |
| E9037 | SV | 0 | 1 | 0 | 817 | 1 | 818 | 0.00122 |
| E9040 | SV | 0 | 0 | 0 | 822 | 0 | 822 | 0.00000 |
| E9042 | SV | 0 | 0 | 0 | 817 | 0 | 817 | 0.00000 |
| E9044 | SV | 0 | 0 | 1 | 826 | 0 | 827 | 0.00000 |
| E9046 | SV | 0 | 0 | 0 | 828 | 0 | 828 | 0.00000 |
| E9047 | SV | 1 | 1 | 1 | 832 | 2 | 835 | 0.00240 |
| E9054 | SV | 0 | 1 | 0 | 793 | 1 | 794 | 0.00126 |
| E9055 | SV | 0 | 0 | 0 | 785 | 0 | 785 | 0.00000 |
| E9056 | SV | 1 | 1 | 0 | 876 | 2 | 878 | 0.00228 |
| E9058 | SV | 0 | 0 | 0 | 822 | 0 | 822 | 0.00000 |
| E9067 | SV | 0 | 0 | 0 | 696 | 0 | 696 | 0.00000 |
| E9570 | SV | 0 | 1 | 1 | 775 | 1 | 777 | 0.00129 |
| F1306 | SV | 1 | 0 | 0 | 749 | 1 | 750 | 0.00133 |
| F1788 | SV | 1 | 0 | 0 | 797 | 1 | 798 | 0.00125 |
| F1789 | SV | 1 | 0 | 0 | 937 | 1 | 938 | 0.00107 |
| F1792 | SV | 0 | 0 | 0 | 815 | 0 | 815 | 0.00000 |
| F1793 | SV | 0 | 0 | 0 | 803 | 0 | 803 | 0.00000 |
| F1800 | SV | 0 | 1 | 0 | 858 | 1 | 859 | 0.00116 |
| F1801 | SV | 1 | 2 | 0 | 849 | 3 | 852 | 0.00352 |
| F1803 | SV | 0 | 1 | 0 | 951 | 1 | 952 | 0.00105 |
| F1811 | SV | 0 | 1 | 0 | 850 | 1 | 851 | 0.00118 |
| F1814 | SV | 0 | 0 | 1 | 837 | 0 | 838 | 0.00000 |
| F1815 | SV | 0 | 0 | 0 | 840 | 0 | 840 | 0.00000 |
| F1819 | SV | 0 | 2 | 0 | 880 | 2 | 882 | 0.00227 |
| F1825 | SV | 0 | 2 | 1 | 831 | 2 | 834 | 0.00240 |
| F1827 | SV | 1 | 1 | 0 | 844 | 2 | 846 | 0.00236 |
| F1828 | SV | 0 | 2 | 1 | 857 | 2 | 860 | 0.00233 |
| F1832 | SV | 0 | 0 | 0 | 844 | 0 | 844 | 0.00000 |
| F1833 | SV | 0 | 1 | 0 | 837 | 1 | 838 | 0.00119 |
| F1835 | SV | 1 | 0 | 0 | 809 | 1 | 810 | 0.00123 |
| F1840 | SV | 0 | 1 | 0 | 813 | 1 | 814 | 0.00123 |
| F1847 | SV | 0 | 1 | 0 | 925 | 1 | 926 | 0.00108 |
| F1852 | SV | 0 | 1 | 0 | 829 | 1 | 830 | 0.00120 |
| F1853 | SV | 0 | 1 | 0 | 853 | 1 | 854 | 0.00117 |
| F1857 | SV | 0 | 0 | 0 | 821 | 0 | 821 | 0.00000 |
| F1858 | SV | 2 | 0 | 0 | 798 | 2 | 800 | 0.00250 |
| F1860 | SV | 0 | 1 | 0 | 855 | 1 | 856 | 0.00117 |
| F1864 | SV | 0 | 0 | 0 | 849 | 0 | 849 | 0.00000 |
| F1865 | SV | 0 | 0 | 0 | 929 | 0 | 929 | 0.00000 |
| F1866 | SV | 0 | 0 | 0 | 828 | 0 | 828 | 0.00000 |
| F1867 | SV | 0 | 1 | 0 | 875 | 1 | 876 | 0.00114 |
| F1872 | SV | 2 | 1 | 1 | 842 | 3 | 846 | 0.00355 |
| F1873 | SV | 0 | 1 | 0 | 863 | 1 | 864 | 0.00116 |
| F1874 | SV | 0 | 0 | 0 | 814 | 0 | 814 | 0.00000 |
| F1876 | SV | 2 | 1 | 0 | 858 | 3 | 861 | 0.00348 |
| F1878 | SV | 1 | 0 | 1 | 857 | 1 | 859 | 0.00116 |
| F1879 | SV | 0 | 1 | 0 | 846 | 1 | 847 | 0.00118 |
| F1882 | SV | 0 | 0 | 0 | 849 | 0 | 849 | 0.00000 |
| F1888 | SV | 0 | 1 | 0 | 855 | 1 | 856 | 0.00117 |
| F1889 | SV | 0 | 0 | 1 | 802 | 0 | 803 | 0.00000 |
| F1890 | SV | 1 | 1 | 1 | 841 | 2 | 844 | 0.00237 |
| F1891 | SV | 0 | 0 | 0 | 871 | 0 | 871 | 0.00000 |
| F1895 | SV | 0 | 0 | 0 | 876 | 0 | 876 | 0.00000 |
| F1897 | SV | 0 | 0 | 0 | 833 | 0 | 833 | 0.00000 |
| F1900 | SV | 1 | 0 | 0 | 815 | 1 | 816 | 0.00123 |
| F1901 | SV | 0 | 1 | 0 | 879 | 1 | 880 | 0.00114 |
| F1902 | SV | 0 | 0 | 0 | 825 | 0 | 825 | 0.00000 |
| F1903 | SV | 1 | 1 | 1 | 867 | 2 | 870 | 0.00230 |
| F1904 | SV | 0 | 0 | 0 | 861 | 0 | 861 | 0.00000 |
| F1910 | SV | 1 | 1 | 0 | 865 | 2 | 867 | 0.00231 |
| F1911 | SV | 0 | 0 | 1 | 844 | 0 | 845 | 0.00000 |
| F1913 | SV | 0 | 1 | 0 | 656 | 1 | 657 | 0.00152 |
| F1914 | SV | 0 | 1 | 0 | 857 | 1 | 858 | 0.00117 |
| F1915 | SV | 1 | 0 | 0 | 979 | 1 | 980 | 0.00102 |
| F1916 | SV | 0 | 0 | 0 | 852 | 0 | 852 | 0.00000 |
| F1926 | SV | 0 | 0 | 0 | 874 | 0 | 874 | 0.00000 |
| F1927 | SV | 1 | 0 | 1 | 944 | 1 | 946 | 0.00106 |
| F1928 | SV | 0 | 0 | 0 | 859 | 0 | 859 | 0.00000 |
| F1930 | SV | 1 | 1 | 0 | 796 | 2 | 798 | 0.00251 |
| F1933 | SV | 0 | 0 | 0 | 774 | 0 | 774 | 0.00000 |
| F1934 | SV | 1 | 0 | 1 | 834 | 1 | 836 | 0.00120 |
| F1940 | SV | 0 | 1 | 0 | 894 | 1 | 895 | 0.00112 |
| F1941 | SV | 0 | 0 | 0 | 874 | 0 | 874 | 0.00000 |
| F1942 | SV | 0 | 0 | 0 | 830 | 0 | 830 | 0.00000 |
| F1944 | SV | 1 | 1 | 0 | 969 | 2 | 971 | 0.00206 |
| F1946 | SV | 0 | 0 | 0 | 870 | 0 | 870 | 0.00000 |
| F1947 | SV | 0 | 1 | 3 | 858 | 1 | 862 | 0.00116 |
| F1949 | SV | 0 | 1 | 0 | 843 | 1 | 844 | 0.00118 |
| F1952 | SV | 1 | 0 | 3 | 958 | 1 | 962 | 0.00104 |
| F1953 | SV | 0 | 0 | 0 | 746 | 0 | 746 | 0.00000 |
| F1955 | SV | 0 | 1 | 1 | 734 | 1 | 736 | 0.00136 |
| F1957 | SV | 0 | 1 | 1 | 817 | 1 | 819 | 0.00122 |
| F1958 | SV | 0 | 1 | 0 | 791 | 1 | 792 | 0.00126 |
| | | | | | | | **Average** | 0.00101 |

| Cluster 1 (MX) | Variant_set | HIGH_impact | MODERATE_impact | LOW_impact | MODIFIER | Total_deleterious | Total_variants | Proportion_deleterious |
|---|---|---|---|---|---|---|---|---|
| E8947 | SV | 0 | 1 | 0 | 816 | 1 | 817 | 0.00122 |
| E8949 | SV | 0 | 2 | 0 | 857 | 2 | 859 | 0.00233 |
| F1788 | SV | 1 | 0 | 0 | 797 | 1 | 798 | 0.00125 |
| F1789 | SV | 1 | 0 | 0 | 937 | 1 | 938 | 0.00107 |
| F1792 | SV | 0 | 0 | 0 | 815 | 0 | 815 | 0.00000 |
| F1793 | SV | 0 | 0 | 0 | 803 | 0 | 803 | 0.00000 |
| F1800 | SV | 0 | 1 | 0 | 858 | 1 | 859 | 0.00116 |
| F1801 | SV | 1 | 2 | 0 | 849 | 3 | 852 | 0.00352 |
| F1803 | SV | 0 | 1 | 0 | 951 | 1 | 952 | 0.00105 |
| F1811 | SV | 0 | 1 | 0 | 850 | 1 | 851 | 0.00118 |
| F1814 | SV | 0 | 0 | 1 | 837 | 0 | 838 | 0.00000 |
| F1815 | SV | 0 | 0 | 0 | 840 | 0 | 840 | 0.00000 |
| F1819 | SV | 0 | 2 | 0 | 880 | 2 | 882 | 0.00227 |
| F1825 | SV | 0 | 2 | 1 | 831 | 2 | 834 | 0.00240 |
| F1827 | SV | 1 | 1 | 0 | 844 | 2 | 846 | 0.00236 |
| F1828 | SV | 0 | 2 | 1 | 857 | 2 | 860 | 0.00233 |
| F1832 | SV | 0 | 0 | 0 | 844 | 0 | 844 | 0.00000 |
| F1833 | SV | 0 | 1 | 0 | 837 | 1 | 838 | 0.00119 |
| F1835 | SV | 1 | 0 | 0 | 809 | 1 | 810 | 0.00123 |
| F1840 | SV | 0 | 1 | 0 | 813 | 1 | 814 | 0.00123 |
| F1847 | SV | 0 | 1 | 0 | 925 | 1 | 926 | 0.00108 |
| F1852 | SV | 0 | 1 | 0 | 829 | 1 | 830 | 0.00120 |
| F1853 | SV | 0 | 1 | 0 | 853 | 1 | 854 | 0.00117 |
| F1857 | SV | 0 | 0 | 0 | 821 | 0 | 821 | 0.00000 |
| F1858 | SV | 2 | 0 | 0 | 798 | 2 | 800 | 0.00250 |
| F1860 | SV | 0 | 1 | 0 | 855 | 1 | 856 | 0.00117 |
| F1864 | SV | 0 | 0 | 0 | 849 | 0 | 849 | 0.00000 |
| F1865 | SV | 0 | 0 | 0 | 929 | 0 | 929 | 0.00000 |
| F1866 | SV | 0 | 0 | 0 | 828 | 0 | 828 | 0.00000 |
| F1867 | SV | 0 | 1 | 0 | 875 | 1 | 876 | 0.00114 |
| F1872 | SV | 2 | 1 | 1 | 842 | 3 | 846 | 0.00355 |
| F1873 | SV | 0 | 1 | 0 | 863 | 1 | 864 | 0.00116 |
| F1874 | SV | 0 | 0 | 0 | 814 | 0 | 814 | 0.00000 |
| F1876 | SV | 2 | 1 | 0 | 858 | 3 | 861 | 0.00348 |
| F1878 | SV | 1 | 0 | 1 | 857 | 1 | 859 | 0.00116 |
| F1879 | SV | 0 | 1 | 0 | 846 | 1 | 847 | 0.00118 |
| F1882 | SV | 0 | 0 | 0 | 849 | 0 | 849 | 0.00000 |
| F1888 | SV | 0 | 1 | 0 | 855 | 1 | 856 | 0.00117 |
| F1889 | SV | 0 | 0 | 1 | 802 | 0 | 803 | 0.00000 |
| F1890 | SV | 1 | 1 | 1 | 841 | 2 | 844 | 0.00237 |
| F1891 | SV | 0 | 0 | 0 | 871 | 0 | 871 | 0.00000 |
| F1895 | SV | 0 | 0 | 0 | 876 | 0 | 876 | 0.00000 |
| F1897 | SV | 0 | 0 | 0 | 833 | 0 | 833 | 0.00000 |
| F1900 | SV | 1 | 0 | 0 | 815 | 1 | 816 | 0.00123 |
| F1901 | SV | 0 | 1 | 0 | 879 | 1 | 880 | 0.00114 |
| F1902 | SV | 0 | 0 | 0 | 825 | 0 | 825 | 0.00000 |
| F1903 | SV | 1 | 1 | 1 | 867 | 2 | 870 | 0.00230 |
| F1904 | SV | 0 | 0 | 0 | 861 | 0 | 861 | 0.00000 |
| F1910 | SV | 1 | 1 | 0 | 865 | 2 | 867 | 0.00231 |
| F1911 | SV | 0 | 0 | 1 | 844 | 0 | 845 | 0.00000 |
| F1913 | SV | 0 | 1 | 0 | 656 | 1 | 657 | 0.00152 |
| F1914 | SV | 0 | 1 | 0 | 857 | 1 | 858 | 0.00117 |
| F1915 | SV | 1 | 0 | 0 | 979 | 1 | 980 | 0.00102 |
| F1916 | SV | 0 | 0 | 0 | 852 | 0 | 852 | 0.00000 |
| F1926 | SV | 0 | 0 | 0 | 874 | 0 | 874 | 0.00000 |
| F1927 | SV | 1 | 0 | 1 | 944 | 1 | 946 | 0.00106 |
| F1928 | SV | 0 | 0 | 0 | 859 | 0 | 859 | 0.00000 |
| F1940 | SV | 0 | 1 | 0 | 894 | 1 | 895 | 0.00112 |
| F1941 | SV | 0 | 0 | 0 | 874 | 0 | 874 | 0.00000 |
| F1942 | SV | 0 | 0 | 0 | 830 | 0 | 830 | 0.00000 |
| F1944 | SV | 1 | 1 | 0 | 969 | 2 | 971 | 0.00206 |
| F1946 | SV | 0 | 0 | 0 | 870 | 0 | 870 | 0.00000 |
| F1947 | SV | 0 | 1 | 3 | 858 | 1 | 862 | 0.00116 |
| F1949 | SV | 0 | 1 | 0 | 843 | 1 | 844 | 0.00118 |
| F1952 | SV | 1 | 0 | 3 | 958 | 1 | 962 | 0.00104 |
| | | | | | | | **Average** | 0.00102 |

| Cluster 2 (WTX) | Variant_set | HIGH_impact | MODERATE_impact | LOW_impact | MODIFIER | Total_deleterious | Total_variants | Proportion_deleterious |
|---|---|---|---|---|---|---|---|---|
| E8954 | SV | 0 | 0 | 0 | 881 | 0 | 881 | 0.00000 |
| E9030 | SV | 0 | 0 | 0 | 794 | 0 | 794 | 0.00000 |
| E9031 | SV | 0 | 0 | 0 | 812 | 0 | 812 | 0.00000 |
| E9032 | SV | 2 | 2 | 0 | 844 | 4 | 848 | 0.00472 |
| E9035 | SV | 1 | 1 | 0 | 795 | 2 | 797 | 0.00251 |
| E9037 | SV | 0 | 1 | 0 | 817 | 1 | 818 | 0.00122 |
| E9040 | SV | 0 | 0 | 0 | 822 | 0 | 822 | 0.00000 |
| E9042 | SV | 0 | 0 | 0 | 817 | 0 | 817 | 0.00000 |
| E9044 | SV | 0 | 0 | 1 | 826 | 0 | 827 | 0.00000 |
| E9046 | SV | 0 | 0 | 0 | 828 | 0 | 828 | 0.00000 |
| E9047 | SV | 1 | 1 | 1 | 832 | 2 | 835 | 0.00240 |
| E9054 | SV | 0 | 1 | 0 | 793 | 1 | 794 | 0.00126 |
| E9055 | SV | 0 | 0 | 0 | 785 | 0 | 785 | 0.00000 |
| E9056 | SV | 1 | 1 | 0 | 876 | 2 | 878 | 0.00228 |
| E9058 | SV | 0 | 0 | 0 | 822 | 0 | 822 | 0.00000 |
| | | | | | | | **Average** | 0.00096 |

| Cluster 3 (CTX) | Variant_set | HIGH_impact | MODERATE_impact | LOW_impact | MODIFIER | Total_deleterious | Total_variants | Proportion_deleterious |
|---|---|---|---|---|---|---|---|---|
| E9067 | SV | 0 | 0 | 0 | 696 | 0 | 696 | 0.00000 |
| E9570 | SV | 0 | 1 | 1 | 775 | 1 | 777 | 0.00129 |
| F1306 | SV | 1 | 0 | 0 | 749 | 1 | 750 | 0.00133 |
| F1930 | SV | 1 | 1 | 0 | 796 | 2 | 798 | 0.00251 |
| F1933 | SV | 0 | 0 | 0 | 774 | 0 | 774 | 0.00000 |
| F1934 | SV | 1 | 0 | 1 | 834 | 1 | 836 | 0.00120 |
| F1953 | SV | 0 | 0 | 0 | 746 | 0 | 746 | 0.00000 |
| F1955 | SV | 0 | 1 | 1 | 734 | 1 | 736 | 0.00136 |
| F1957 | SV | 0 | 1 | 1 | 817 | 1 | 819 | 0.00122 |
| F1958 | SV | 0 | 1 | 0 | 791 | 1 | 792 | 0.00126 |
| | | | | | | | **Average** | 0.00102 |

**Number of outlier SNPs in each impact category and the proportion of deleterious variants (high- and moderate-impact) as classified by VEP, calculated for each sample and each genetic cluster.**

| Sample | Variant_set | HIGH_impact | MODERATE_impact | LOW_impact | MODIFIER | Total_deleterious | Total_variants | Proportion_deleterious |
|---|---|---|---|---|---|---|---|---|
| E8947 | outlier SNP | 2 | 0 | 2 | 29 | 2 | 33 | 0.06061 |
| E8949 | outlier SNP | 2 | 0 | 2 | 28 | 2 | 32 | 0.06250 |
| E8954 | outlier SNP | 2 | 0 | 2 | 26 | 2 | 30 | 0.06667 |
| E9030 | outlier SNP | 2 | 0 | 2 | 30 | 2 | 34 | 0.05882 |
| E9031 | outlier SNP | 2 | 0 | 2 | 31 | 2 | 35 | 0.05714 |
| E9032 | outlier SNP | 2 | 0 | 2 | 29 | 2 | 33 | 0.06061 |
| E9035 | outlier SNP | 2 | 0 | 2 | 29 | 2 | 33 | 0.06061 |
| E9037 | outlier SNP | 2 | 0 | 2 | 30 | 2 | 34 | 0.05882 |
| E9040 | outlier SNP | 2 | 0 | 2 | 29 | 2 | 33 | 0.06061 |
| E9042 | outlier SNP | 2 | 0 | 2 | 31 | 2 | 35 | 0.05714 |
| E9044 | outlier SNP | 2 | 0 | 2 | 26 | 2 | 30 | 0.06667 |
| E9046 | outlier SNP | 2 | 0 | 2 | 29 | 2 | 33 | 0.06061 |
| E9047 | outlier SNP | 2 | 0 | 2 | 28 | 2 | 32 | 0.06250 |
| E9054 | outlier SNP | 2 | 0 | 2 | 27 | 2 | 31 | 0.06452 |
| E9055 | outlier SNP | 0 | 0 | 1 | 29 | 0 | 30 | 0.00000 |
| E9056 | outlier SNP | 2 | 0 | 2 | 30 | 2 | 34 | 0.05882 |
| E9058 | outlier SNP | 2 | 0 | 2 | 30 | 2 | 34 | 0.05882 |
| E9067 | outlier SNP | 2 | 0 | 2 | 31 | 2 | 35 | 0.05714 |
| E9570 | outlier SNP | 2 | 0 | 2 | 25 | 2 | 29 | 0.06897 |
| F1306 | outlier SNP | 0 | 0 | 1 | 25 | 0 | 26 | 0.00000 |
| F1788 | outlier SNP | 2 | 0 | 2 | 29 | 2 | 33 | 0.06061 |
| F1789 | outlier SNP | 2 | 0 | 2 | 28 | 2 | 32 | 0.06250 |
| F1792 | outlier SNP | 2 | 0 | 2 | 29 | 2 | 33 | 0.06061 |
| F1793 | outlier SNP | 2 | 0 | 2 | 29 | 2 | 33 | 0.06061 |
| F1800 | outlier SNP | 2 | 0 | 2 | 28 | 2 | 32 | 0.06250 |
| F1801 | outlier SNP | 2 | 0 | 2 | 29 | 2 | 33 | 0.06061 |
| F1803 | outlier SNP | 2 | 0 | 2 | 29 | 2 | 33 | 0.06061 |
| F1811 | outlier SNP | 2 | 0 | 2 | 26 | 2 | 30 | 0.06667 |
| F1814 | outlier SNP | 2 | 0 | 2 | 27 | 2 | 31 | 0.06452 |
| F1815 | outlier SNP | 2 | 0 | 2 | 29 | 2 | 33 | 0.06061 |
| F1819 | outlier SNP | 2 | 0 | 2 | 28 | 2 | 32 | 0.06250 |
| F1825 | outlier SNP | 2 | 0 | 2 | 30 | 2 | 34 | 0.05882 |
| F1827 | outlier SNP | 2 | 0 | 2 | 29 | 2 | 33 | 0.06061 |
| F1828 | outlier SNP | 2 | 0 | 2 | 30 | 2 | 34 | 0.05882 |
| F1832 | outlier SNP | 2 | 0 | 2 | 32 | 2 | 36 | 0.05556 |
| F1833 | outlier SNP | 2 | 0 | 2 | 29 | 2 | 33 | 0.06061 |
| F1835 | outlier SNP | 2 | 0 | 2 | 29 | 2 | 33 | 0.06061 |
| F1840 | outlier SNP | 2 | 0 | 2 | 29 | 2 | 33 | 0.06061 |
| F1847 | outlier SNP | 2 | 0 | 2 | 30 | 2 | 34 | 0.05882 |
| F1852 | outlier SNP | 2 | 0 | 2 | 28 | 2 | 32 | 0.06250 |
| F1853 | outlier SNP | 2 | 0 | 2 | 30 | 2 | 34 | 0.05882 |
| F1857 | outlier SNP | 2 | 0 | 2 | 30 | 2 | 34 | 0.05882 |
| F1858 | outlier SNP | 2 | 0 | 2 | 29 | 2 | 33 | 0.06061 |
| F1860 | outlier SNP | 2 | 0 | 2 | 28 | 2 | 32 | 0.06250 |
| F1864 | outlier SNP | 2 | 0 | 2 | 29 | 2 | 33 | 0.06061 |
| F1865 | outlier SNP | 2 | 0 | 2 | 29 | 2 | 33 | 0.06061 |
| F1866 | outlier SNP | 2 | 0 | 2 | 30 | 2 | 34 | 0.05882 |
| F1867 | outlier SNP | 2 | 0 | 2 | 30 | 2 | 34 | 0.05882 |
| F1872 | outlier SNP | 2 | 0 | 2 | 28 | 2 | 32 | 0.06250 |
| F1873 | outlier SNP | 2 | 0 | 2 | 28 | 2 | 32 | 0.06250 |
| F1874 | outlier SNP | 2 | 0 | 2 | 30 | 2 | 34 | 0.05882 |
| F1876 | outlier SNP | 2 | 0 | 2 | 30 | 2 | 34 | 0.05882 |
| F1878 | outlier SNP | 2 | 0 | 2 | 29 | 2 | 33 | 0.06061 |
| F1879 | outlier SNP | 2 | 0 | 2 | 30 | 2 | 34 | 0.05882 |
| F1882 | outlier SNP | 2 | 0 | 2 | 29 | 2 | 33 | 0.06061 |
| F1888 | outlier SNP | 2 | 0 | 2 | 29 | 2 | 33 | 0.06061 |
| F1889 | outlier SNP | 2 | 0 | 2 | 28 | 2 | 32 | 0.06250 |
| F1890 | outlier SNP | 2 | 0 | 2 | 29 | 2 | 33 | 0.06061 |
| F1891 | outlier SNP | 2 | 0 | 2 | 27 | 2 | 31 | 0.06452 |
| F1895 | outlier SNP | 2 | 0 | 2 | 26 | 2 | 30 | 0.06667 |
| F1897 | outlier SNP | 2 | 0 | 2 | 30 | 2 | 34 | 0.05882 |
| F1900 | outlier SNP | 2 | 0 | 2 | 30 | 2 | 34 | 0.05882 |
| F1901 | outlier SNP | 2 | 0 | 2 | 29 | 2 | 33 | 0.06061 |
| F1902 | outlier SNP | 2 | 0 | 2 | 28 | 2 | 32 | 0.06250 |
| F1903 | outlier SNP | 2 | 0 | 2 | 27 | 2 | 31 | 0.06452 |
| F1904 | outlier SNP | 2 | 0 | 2 | 30 | 2 | 34 | 0.05882 |
| F1910 | outlier SNP | 2 | 0 | 2 | 30 | 2 | 34 | 0.05882 |
| F1911 | outlier SNP | 2 | 0 | 2 | 28 | 2 | 32 | 0.06250 |
| F1913 | outlier SNP | 2 | 0 | 2 | 30 | 2 | 34 | 0.05882 |
| F1914 | outlier SNP | 2 | 0 | 2 | 28 | 2 | 32 | 0.06250 |
| F1915 | outlier SNP | 2 | 0 | 2 | 30 | 2 | 34 | 0.05882 |
| F1916 | outlier SNP | 2 | 0 | 2 | 28 | 2 | 32 | 0.06250 |
| F1926 | outlier SNP | 2 | 0 | 2 | 28 | 2 | 32 | 0.06250 |
| F1927 | outlier SNP | 2 | 0 | 2 | 29 | 2 | 33 | 0.06061 |
| F1928 | outlier SNP | 2 | 0 | 2 | 29 | 2 | 33 | 0.06061 |
| F1930 | outlier SNP | 2 | 0 | 2 | 30 | 2 | 34 | 0.05882 |
| F1933 | outlier SNP | 2 | 0 | 2 | 28 | 2 | 32 | 0.06250 |
| F1934 | outlier SNP | 2 | 0 | 2 | 30 | 2 | 34 | 0.05882 |
| F1940 | outlier SNP | 0 | 0 | 1 | 25 | 0 | 26 | 0.00000 |
| F1941 | outlier SNP | 2 | 0 | 2 | 29 | 2 | 33 | 0.06061 |
| F1942 | outlier SNP | 2 | 0 | 2 | 29 | 2 | 33 | 0.06061 |
| F1944 | outlier SNP | 0 | 0 | 1 | 22 | 0 | 23 | 0.00000 |
| F1946 | outlier SNP | 2 | 0 | 2 | 30 | 2 | 34 | 0.05882 |
| F1947 | outlier SNP | 2 | 0 | 2 | 30 | 2 | 34 | 0.05882 |
| F1949 | outlier SNP | 2 | 0 | 2 | 26 | 2 | 30 | 0.06667 |
| F1952 | outlier SNP | 2 | 0 | 2 | 30 | 2 | 34 | 0.05882 |
| F1953 | outlier SNP | 2 | 0 | 2 | 29 | 2 | 33 | 0.06061 |
| F1955 | outlier SNP | 2 | 0 | 2 | 29 | 2 | 33 | 0.06061 |
| F1957 | outlier SNP | 2 | 0 | 2 | 27 | 2 | 31 | 0.06452 |
| F1958 | outlier SNP | 2 | 0 | 2 | 31 | 2 | 35 | 0.05714 |
| | | | | | | | **Average** | 0.05819 |

| Cluster 1 (MX) | Variant_set | HIGH_impact | MODERATE_impact | LOW_impact | MODIFIER | Total_deleterious | Total_variants | Proportion_deleterious |
|---|---|---|---|---|---|---|---|---|
| E8947 | outlier SNP | 2 | 0 | 2 | 29 | 2 | 33 | 0.06061 |
| E8949 | outlier SNP | 2 | 0 | 2 | 28 | 2 | 32 | 0.06250 |
| F1788 | outlier SNP | 2 | 0 | 2 | 29 | 2 | 33 | 0.06061 |
| F1789 | outlier SNP | 2 | 0 | 2 | 28 | 2 | 32 | 0.06250 |
| F1792 | outlier SNP | 2 | 0 | 2 | 29 | 2 | 33 | 0.06061 |
| F1793 | outlier SNP | 2 | 0 | 2 | 29 | 2 | 33 | 0.06061 |
| F1800 | outlier SNP | 2 | 0 | 2 | 28 | 2 | 32 | 0.06250 |
| F1801 | outlier SNP | 2 | 0 | 2 | 29 | 2 | 33 | 0.06061 |
| F1803 | outlier SNP | 2 | 0 | 2 | 29 | 2 | 33 | 0.06061 |
| F1811 | outlier SNP | 2 | 0 | 2 | 26 | 2 | 30 | 0.06667 |
| F1814 | outlier SNP | 2 | 0 | 2 | 27 | 2 | 31 | 0.06452 |
| F1815 | outlier SNP | 2 | 0 | 2 | 29 | 2 | 33 | 0.06061 |
| F1819 | outlier SNP | 2 | 0 | 2 | 28 | 2 | 32 | 0.06250 |
| F1825 | outlier SNP | 2 | 0 | 2 | 30 | 2 | 34 | 0.05882 |
| F1827 | outlier SNP | 2 | 0 | 2 | 29 | 2 | 33 | 0.06061 |
| F1828 | outlier SNP | 2 | 0 | 2 | 30 | 2 | 34 | 0.05882 |
| F1832 | outlier SNP | 2 | 0 | 2 | 32 | 2 | 36 | 0.05556 |
| F1833 | outlier SNP | 2 | 0 | 2 | 29 | 2 | 33 | 0.06061 |
| F1835 | outlier SNP | 2 | 0 | 2 | 29 | 2 | 33 | 0.06061 |
| F1840 | outlier SNP | 2 | 0 | 2 | 29 | 2 | 33 | 0.06061 |
| F1847 | outlier SNP | 2 | 0 | 2 | 30 | 2 | 34 | 0.05882 |
| F1852 | outlier SNP | 2 | 0 | 2 | 28 | 2 | 32 | 0.06250 |
| F1853 | outlier SNP | 2 | 0 | 2 | 30 | 2 | 34 | 0.05882 |
| F1857 | outlier SNP | 2 | 0 | 2 | 30 | 2 | 34 | 0.05882 |
| F1858 | outlier SNP | 2 | 0 | 2 | 29 | 2 | 33 | 0.06061 |
| F1860 | outlier SNP | 2 | 0 | 2 | 28 | 2 | 32 | 0.06250 |
| F1864 | outlier SNP | 2 | 0 | 2 | 29 | 2 | 33 | 0.06061 |
| F1865 | outlier SNP | 2 | 0 | 2 | 29 | 2 | 33 | 0.06061 |
| F1866 | outlier SNP | 2 | 0 | 2 | 30 | 2 | 34 | 0.05882 |
| F1867 | outlier SNP | 2 | 0 | 2 | 30 | 2 | 34 | 0.05882 |
| F1872 | outlier SNP | 2 | 0 | 2 | 28 | 2 | 32 | 0.06250 |
| F1873 | outlier SNP | 2 | 0 | 2 | 28 | 2 | 32 | 0.06250 |
| F1874 | outlier SNP | 2 | 0 | 2 | 30 | 2 | 34 | 0.05882 |
| F1876 | outlier SNP | 2 | 0 | 2 | 30 | 2 | 34 | 0.05882 |
| F1878 | outlier SNP | 2 | 0 | 2 | 29 | 2 | 33 | 0.06061 |
| F1879 | outlier SNP | 2 | 0 | 2 | 30 | 2 | 34 | 0.05882 |
| F1882 | outlier SNP | 2 | 0 | 2 | 29 | 2 | 33 | 0.06061 |
| F1888 | outlier SNP | 2 | 0 | 2 | 29 | 2 | 33 | 0.06061 |
| F1889 | outlier SNP | 2 | 0 | 2 | 28 | 2 | 32 | 0.06250 |
| F1890 | outlier SNP | 2 | 0 | 2 | 29 | 2 | 33 | 0.06061 |
| F1891 | outlier SNP | 2 | 0 | 2 | 27 | 2 | 31 | 0.06452 |
| F1895 | outlier SNP | 2 | 0 | 2 | 26 | 2 | 30 | 0.06667 |
| F1897 | outlier SNP | 2 | 0 | 2 | 30 | 2 | 34 | 0.05882 |
| F1900 | outlier SNP | 2 | 0 | 2 | 30 | 2 | 34 | 0.05882 |
| F1901 | outlier SNP | 2 | 0 | 2 | 29 | 2 | 33 | 0.06061 |
| F1902 | outlier SNP | 2 | 0 | 2 | 28 | 2 | 32 | 0.06250 |
| F1903 | outlier SNP | 2 | 0 | 2 | 27 | 2 | 31 | 0.06452 |
| F1904 | outlier SNP | 2 | 0 | 2 | 30 | 2 | 34 | 0.05882 |
| F1910 | outlier SNP | 2 | 0 | 2 | 30 | 2 | 34 | 0.05882 |
| F1911 | outlier SNP | 2 | 0 | 2 | 28 | 2 | 32 | 0.06250 |
| F1913 | outlier SNP | 2 | 0 | 2 | 30 | 2 | 34 | 0.05882 |
| F1914 | outlier SNP | 2 | 0 | 2 | 28 | 2 | 32 | 0.06250 |
| F1915 | outlier SNP | 2 | 0 | 2 | 30 | 2 | 34 | 0.05882 |
| F1916 | outlier SNP | 2 | 0 | 2 | 28 | 2 | 32 | 0.06250 |
| F1926 | outlier SNP | 2 | 0 | 2 | 28 | 2 | 32 | 0.06250 |
| F1927 | outlier SNP | 2 | 0 | 2 | 29 | 2 | 33 | 0.06061 |
| F1928 | outlier SNP | 2 | 0 | 2 | 29 | 2 | 33 | 0.06061 |
| F1940 | outlier SNP | 0 | 0 | 1 | 25 | 0 | 26 | 0.00000 |
| F1941 | outlier SNP | 2 | 0 | 2 | 29 | 2 | 33 | 0.06061 |
| F1942 | outlier SNP | 2 | 0 | 2 | 29 | 2 | 33 | 0.06061 |
| F1944 | outlier SNP | 0 | 0 | 1 | 22 | 0 | 23 | 0.00000 |
| F1946 | outlier SNP | 2 | 0 | 2 | 30 | 2 | 34 | 0.05882 |
| F1947 | outlier SNP | 2 | 0 | 2 | 30 | 2 | 34 | 0.05882 |
| F1949 | outlier SNP | 2 | 0 | 2 | 26 | 2 | 30 | 0.06667 |
| F1952 | outlier SNP | 2 | 0 | 2 | 30 | 2 | 34 | 0.05882 |
| | | | | | | | **Average** | 0.05901 |

| Cluster 2 (WTX) | Variant_set | HIGH_impact | MODERATE_impact | LOW_impact | MODIFIER | Total_deleterious | Total_variants | Proportion_deleterious |
|---|---|---|---|---|---|---|---|---|
| E8954 | outlier SNP | 2 | 0 | 2 | 26 | 2 | 30 | 0.06667 |
| E9030 | outlier SNP | 2 | 0 | 2 | 30 | 2 | 34 | 0.05882 |
| E9031 | outlier SNP | 2 | 0 | 2 | 31 | 2 | 35 | 0.05714 |
| E9032 | outlier SNP | 2 | 0 | 2 | 29 | 2 | 33 | 0.06061 |
| E9035 | outlier SNP | 2 | 0 | 2 | 29 | 2 | 33 | 0.06061 |
| E9037 | outlier SNP | 2 | 0 | 2 | 30 | 2 | 34 | 0.05882 |
| E9040 | outlier SNP | 2 | 0 | 2 | 29 | 2 | 33 | 0.06061 |
| E9042 | outlier SNP | 2 | 0 | 2 | 31 | 2 | 35 | 0.05714 |
| E9044 | outlier SNP | 2 | 0 | 2 | 26 | 2 | 30 | 0.06667 |
| E9046 | outlier SNP | 2 | 0 | 2 | 29 | 2 | 33 | 0.06061 |
| E9047 | outlier SNP | 2 | 0 | 2 | 28 | 2 | 32 | 0.06250 |
| E9054 | outlier SNP | 2 | 0 | 2 | 27 | 2 | 31 | 0.06452 |
| E9055 | outlier SNP | 0 | 0 | 1 | 29 | 0 | 30 | 0.00000 |
| E9056 | outlier SNP | 2 | 0 | 2 | 30 | 2 | 34 | 0.05882 |
| E9058 | outlier SNP | 2 | 0 | 2 | 30 | 2 | 34 | 0.05882 |
| | | | | | | | **Average** | 0.05682 |

| Cluster 3 (CTX) | Variant_set | HIGH_impact | MODERATE_impact | LOW_impact | MODIFIER | Total_deleterious | Total_variants | Proportion_deleterious |
|---|---|---|---|---|---|---|---|---|
| E9067 | outlier SNP | 2 | 0 | 2 | 31 | 2 | 35 | 0.05714 |
| E9570 | outlier SNP | 2 | 0 | 2 | 25 | 2 | 29 | 0.06897 |
| F1306 | outlier SNP | 0 | 0 | 1 | 25 | 0 | 26 | 0.00000 |
| F1930 | outlier SNP | 2 | 0 | 2 | 30 | 2 | 34 | 0.05882 |
| F1933 | outlier SNP | 2 | 0 | 2 | 28 | 2 | 32 | 0.06250 |
| F1934 | outlier SNP | 2 | 0 | 2 | 30 | 2 | 34 | 0.05882 |
| F1953 | outlier SNP | 2 | 0 | 2 | 29 | 2 | 33 | 0.06061 |
| F1955 | outlier SNP | 2 | 0 | 2 | 29 | 2 | 33 | 0.06061 |
| F1957 | outlier SNP | 2 | 0 | 2 | 27 | 2 | 31 | 0.06452 |
| F1958 | outlier SNP | 2 | 0 | 2 | 31 | 2 | 35 | 0.05714 |
| | | | | | | | **Average** | 0.05491 |

**Number of genome-wide SNPs in each impact category and the proportion of deleterious variants (high- and moderate-impact) as classified by VEP, calculated for each sample and each genetic cluster.**

| Sample | Variant_set | HIGH_impact | MODERATE_impact | LOW_impact | MODIFIER | Total_deleterious | Total_variants | Proportion_deleterious |
|---|---|---|---|---|---|---|---|---|
| E8947 | SNP | 17 | 1700 | 4255 | 282760 | 1717 | 288732 | 0.00595 |
| E8949 | SNP | 15 | 1681 | 4254 | 278696 | 1696 | 284646 | 0.00596 |
| E8954 | SNP | 16 | 1579 | 3970 | 260649 | 1595 | 266214 | 0.00599 |
| E9030 | SNP | 13 | 1635 | 4052 | 269975 | 1648 | 275675 | 0.00598 |
| E9031 | SNP | 18 | 1646 | 4119 | 274295 | 1664 | 280078 | 0.00594 |
| E9032 | SNP | 15 | 1567 | 3841 | 269027 | 1582 | 274450 | 0.00576 |
| E9035 | SNP | 16 | 1578 | 3950 | 261882 | 1594 | 267426 | 0.00596 |
| E9037 | SNP | 16 | 1684 | 4213 | 279110 | 1700 | 285023 | 0.00596 |
| E9040 | SNP | 17 | 1645 | 4146 | 273886 | 1662 | 279694 | 0.00594 |
| E9042 | SNP | 14 | 1639 | 4067 | 266886 | 1653 | 272606 | 0.00606 |
| E9044 | SNP | 17 | 1620 | 4088 | 270543 | 1637 | 276268 | 0.00593 |
| E9046 | SNP | 18 | 1655 | 4157 | 274422 | 1673 | 280252 | 0.00597 |
| E9047 | SNP | 15 | 1643 | 4043 | 273892 | 1658 | 279593 | 0.00593 |
| E9054 | SNP | 19 | 1638 | 4161 | 275426 | 1657 | 281244 | 0.00589 |
| E9055 | SNP | 16 | 1633 | 4096 | 273051 | 1649 | 278796 | 0.00591 |
| E9056 | SNP | 18 | 1651 | 4092 | 270852 | 1669 | 276613 | 0.00603 |
| E9058 | SNP | 17 | 1649 | 4158 | 275246 | 1666 | 281070 | 0.00593 |
| E9067 | SNP | 17 | 1575 | 3878 | 258187 | 1592 | 263657 | 0.00604 |
| E9570 | SNP | 16 | 1448 | 3613 | 242055 | 1464 | 247132 | 0.00592 |
| F1306 | SNP | 13 | 1322 | 3284 | 228152 | 1335 | 232771 | 0.00574 |
| F1788 | SNP | 18 | 1697 | 4318 | 283688 | 1715 | 289721 | 0.00592 |
| F1789 | SNP | 16 | 1662 | 4182 | 278279 | 1678 | 284139 | 0.00591 |
| F1792 | SNP | 16 | 1697 | 4194 | 278057 | 1713 | 283964 | 0.00603 |
| F1793 | SNP | 18 | 1728 | 4361 | 289326 | 1746 | 295433 | 0.00591 |
| F1800 | SNP | 17 | 1704 | 4259 | 282167 | 1721 | 288147 | 0.00597 |
| F1801 | SNP | 17 | 1723 | 4328 | 285116 | 1740 | 291184 | 0.00598 |
| F1803 | SNP | 18 | 1696 | 4245 | 282595 | 1714 | 288554 | 0.00594 |
| F1811 | SNP | 16 | 1621 | 4113 | 273981 | 1637 | 279731 | 0.00585 |
| F1814 | SNP | 18 | 1704 | 4280 | 284766 | 1722 | 290768 | 0.00592 |
| F1815 | SNP | 17 | 1645 | 4159 | 274601 | 1662 | 280422 | 0.00593 |
| F1819 | SNP | 18 | 1648 | 4223 | 281231 | 1666 | 287120 | 0.00580 |
| F1825 | SNP | 17 | 1656 | 4146 | 277501 | 1673 | 283320 | 0.00590 |
| F1827 | SNP | 17 | 1735 | 4419 | 292479 | 1752 | 298650 | 0.00587 |
| F1828 | SNP | 15 | 1688 | 4233 | 281542 | 1703 | 287478 | 0.00592 |
| F1832 | SNP | 18 | 1720 | 4368 | 290955 | 1738 | 297061 | 0.00585 |
| F1833 | SNP | 17 | 1708 | 4304 | 284844 | 1725 | 290873 | 0.00593 |
| F1835 | SNP | 16 | 1743 | 4379 | 291647 | 1759 | 297785 | 0.00591 |
| F1840 | SNP | 18 | 1719 | 4321 | 287701 | 1737 | 293759 | 0.00591 |
| F1847 | SNP | 17 | 1680 | 4299 | 285457 | 1697 | 291453 | 0.00582 |
| F1852 | SNP | 18 | 1715 | 4313 | 284549 | 1733 | 290595 | 0.00596 |
| F1853 | SNP | 18 | 1722 | 4340 | 288383 | 1740 | 294463 | 0.00591 |
| F1857 | SNP | 18 | 1681 | 4260 | 284365 | 1699 | 290324 | 0.00585 |
| F1858 | SNP | 18 | 1698 | 4260 | 284510 | 1716 | 290486 | 0.00591 |
| F1860 | SNP | 17 | 1714 | 4234 | 284153 | 1731 | 290118 | 0.00597 |
| F1864 | SNP | 19 | 1752 | 4407 | 291553 | 1771 | 297731 | 0.00595 |
| F1865 | SNP | 17 | 1693 | 4277 | 285174 | 1710 | 291161 | 0.00587 |
| F1866 | SNP | 18 | 1720 | 4316 | 287611 | 1738 | 293665 | 0.00592 |
| F1867 | SNP | 16 | 1656 | 4131 | 276136 | 1672 | 281939 | 0.00593 |
| F1872 | SNP | 18 | 1688 | 4279 | 284793 | 1706 | 290778 | 0.00587 |
| F1873 | SNP | 17 | 1704 | 4262 | 282831 | 1721 | 288814 | 0.00596 |
| F1874 | SNP | 16 | 1695 | 4283 | 285823 | 1711 | 291817 | 0.00586 |
| F1876 | SNP | 18 | 1637 | 4162 | 274216 | 1655 | 280033 | 0.00591 |
| F1878 | SNP | 18 | 1672 | 4224 | 280608 | 1690 | 286522 | 0.00590 |
| F1879 | SNP | 18 | 1731 | 4393 | 290892 | 1749 | 297034 | 0.00589 |
| F1882 | SNP | 17 | 1731 | 4412 | 290896 | 1748 | 297056 | 0.00588 |
| F1888 | SNP | 15 | 1682 | 4224 | 282499 | 1697 | 288420 | 0.00588 |
| F1889 | SNP | 17 | 1679 | 4202 | 276974 | 1696 | 282872 | 0.00600 |
| F1890 | SNP | 18 | 1707 | 4308 | 285109 | 1725 | 291142 | 0.00592 |
| F1891 | SNP | 18 | 1617 | 4074 | 272257 | 1635 | 277966 | 0.00588 |
| F1895 | SNP | 16 | 1658 | 4174 | 275122 | 1674 | 280970 | 0.00596 |
| F1897 | SNP | 18 | 1687 | 4260 | 281732 | 1705 | 287697 | 0.00593 |
| F1900 | SNP | 17 | 1668 | 4227 | 279734 | 1685 | 285646 | 0.00590 |
| F1901 | SNP | 18 | 1709 | 4336 | 288005 | 1727 | 294068 | 0.00587 |
| F1902 | SNP | 18 | 1736 | 4380 | 290074 | 1754 | 296208 | 0.00592 |
| F1903 | SNP | 17 | 1684 | 4210 | 277201 | 1701 | 283112 | 0.00601 |
| F1904 | SNP | 18 | 1755 | 4379 | 290648 | 1773 | 296800 | 0.00597 |
| F1910 | SNP | 17 | 1710 | 4298 | 286257 | 1727 | 292282 | 0.00591 |
| F1911 | SNP | 18 | 1760 | 4411 | 292698 | 1778 | 298887 | 0.00595 |
| F1913 | SNP | 18 | 1715 | 4354 | 287195 | 1733 | 293282 | 0.00591 |
| F1914 | SNP | 18 | 1716 | 4341 | 288422 | 1734 | 294497 | 0.00589 |
| F1915 | SNP | 17 | 1738 | 4393 | 292418 | 1755 | 298566 | 0.00588 |
| F1916 | SNP | 18 | 1686 | 4210 | 278908 | 1704 | 284822 | 0.00598 |
| F1926 | SNP | 18 | 1678 | 4213 | 280139 | 1696 | 286048 | 0.00593 |
| F1927 | SNP | 19 | 1668 | 4231 | 278177 | 1687 | 284095 | 0.00594 |
| F1928 | SNP | 18 | 1714 | 4329 | 285435 | 1732 | 291496 | 0.00594 |
| F1930 | SNP | 17 | 1573 | 3899 | 258576 | 1590 | 264065 | 0.00602 |
| F1933 | SNP | 17 | 1612 | 4031 | 264161 | 1629 | 269821 | 0.00604 |
| F1934 | SNP | 15 | 1557 | 3866 | 260754 | 1572 | 266192 | 0.00591 |
| F1940 | SNP | 14 | 1409 | 3547 | 246192 | 1423 | 251162 | 0.00567 |
| F1941 | SNP | 14 | 1659 | 4177 | 278160 | 1673 | 284010 | 0.00589 |
| F1942 | SNP | 16 | 1714 | 4283 | 283671 | 1730 | 289684 | 0.00597 |
| F1944 | SNP | 10 | 1064 | 2645 | 188237 | 1074 | 191956 | 0.00560 |
| F1946 | SNP | 18 | 1703 | 4276 | 285382 | 1721 | 291379 | 0.00591 |
| F1947 | SNP | 18 | 1727 | 4319 | 284816 | 1745 | 290880 | 0.00600 |
| F1949 | SNP | 17 | 1708 | 4253 | 282125 | 1725 | 288103 | 0.00599 |
| F1952 | SNP | 17 | 1702 | 4289 | 283260 | 1719 | 289268 | 0.00594 |
| F1953 | SNP | 14 | 1524 | 3773 | 251343 | 1538 | 256654 | 0.00599 |
| F1955 | SNP | 16 | 1571 | 3928 | 261043 | 1587 | 266558 | 0.00595 |
| F1957 | SNP | 16 | 1470 | 3585 | 241104 | 1486 | 246175 | 0.00604 |
| F1958 | SNP | 18 | 1531 | 3822 | 258668 | 1549 | 264039 | 0.00587 |
| | | | | | | | **Average** | 0.00592 |

| Cluster 1 (MX) | Variant_set | HIGH_impact | MODERATE_impact | LOW_impact | MODIFIER | Total_deleterious | Total_variants | Proportion_deleterious |
|---|---|---|---|---|---|---|---|---|
| E8947 | SNP | 17 | 1700 | 4255 | 282760 | 1717 | 288732 | 0.00595 |
| E8949 | SNP | 15 | 1681 | 4254 | 278696 | 1696 | 284646 | 0.00596 |
| F1788 | SNP | 18 | 1697 | 4318 | 283688 | 1715 | 289721 | 0.00592 |
| F1789 | SNP | 16 | 1662 | 4182 | 278279 | 1678 | 284139 | 0.00591 |
| F1792 | SNP | 16 | 1697 | 4194 | 278057 | 1713 | 283964 | 0.00603 |
| F1793 | SNP | 18 | 1728 | 4361 | 289326 | 1746 | 295433 | 0.00591 |
| F1800 | SNP | 17 | 1704 | 4259 | 282167 | 1721 | 288147 | 0.00597 |
| F1801 | SNP | 17 | 1723 | 4328 | 285116 | 1740 | 291184 | 0.00598 |
| F1803 | SNP | 18 | 1696 | 4245 | 282595 | 1714 | 288554 | 0.00594 |
| F1811 | SNP | 16 | 1621 | 4113 | 273981 | 1637 | 279731 | 0.00585 |
| F1814 | SNP | 18 | 1704 | 4280 | 284766 | 1722 | 290768 | 0.00592 |
| F1815 | SNP | 17 | 1645 | 4159 | 274601 | 1662 | 280422 | 0.00593 |
| F1819 | SNP | 18 | 1648 | 4223 | 281231 | 1666 | 287120 | 0.00580 |
| F1825 | SNP | 17 | 1656 | 4146 | 277501 | 1673 | 283320 | 0.00590 |
| F1827 | SNP | 17 | 1735 | 4419 | 292479 | 1752 | 298650 | 0.00587 |
| F1828 | SNP | 15 | 1688 | 4233 | 281542 | 1703 | 287478 | 0.00592 |
| F1832 | SNP | 18 | 1720 | 4368 | 290955 | 1738 | 297061 | 0.00585 |
| F1833 | SNP | 17 | 1708 | 4304 | 284844 | 1725 | 290873 | 0.00593 |
| F1835 | SNP | 16 | 1743 | 4379 | 291647 | 1759 | 297785 | 0.00591 |
| F1840 | SNP | 18 | 1719 | 4321 | 287701 | 1737 | 293759 | 0.00591 |
| F1847 | SNP | 17 | 1680 | 4299 | 285457 | 1697 | 291453 | 0.00582 |
| F1852 | SNP | 18 | 1715 | 4313 | 284549 | 1733 | 290595 | 0.00596 |
| F1853 | SNP | 18 | 1722 | 4340 | 288383 | 1740 | 294463 | 0.00591 |
| F1857 | SNP | 18 | 1681 | 4260 | 284365 | 1699 | 290324 | 0.00585 |
| F1858 | SNP | 18 | 1698 | 4260 | 284510 | 1716 | 290486 | 0.00591 |
| F1860 | SNP | 17 | 1714 | 4234 | 284153 | 1731 | 290118 | 0.00597 |
| F1864 | SNP | 19 | 1752 | 4407 | 291553 | 1771 | 297731 | 0.00595 |
| F1865 | SNP | 17 | 1693 | 4277 | 285174 | 1710 | 291161 | 0.00587 |
| F1866 | SNP | 18 | 1720 | 4316 | 287611 | 1738 | 293665 | 0.00592 |
| F1867 | SNP | 16 | 1656 | 4131 | 276136 | 1672 | 281939 | 0.00593 |
| F1872 | SNP | 18 | 1688 | 4279 | 284793 | 1706 | 290778 | 0.00587 |
| F1873 | SNP | 17 | 1704 | 4262 | 282831 | 1721 | 288814 | 0.00596 |
| F1874 | SNP | 16 | 1695 | 4283 | 285823 | 1711 | 291817 | 0.00586 |
| F1876 | SNP | 18 | 1637 | 4162 | 274216 | 1655 | 280033 | 0.00591 |
| F1878 | SNP | 18 | 1672 | 4224 | 280608 | 1690 | 286522 | 0.00590 |
| F1879 | SNP | 18 | 1731 | 4393 | 290892 | 1749 | 297034 | 0.00589 |
| F1882 | SNP | 17 | 1731 | 4412 | 290896 | 1748 | 297056 | 0.00588 |
| F1888 | SNP | 15 | 1682 | 4224 | 282499 | 1697 | 288420 | 0.00588 |
| F1889 | SNP | 17 | 1679 | 4202 | 276974 | 1696 | 282872 | 0.00600 |
| F1890 | SNP | 18 | 1707 | 4308 | 285109 | 1725 | 291142 | 0.00592 |
| F1891 | SNP | 18 | 1617 | 4074 | 272257 | 1635 | 277966 | 0.00588 |
| F1895 | SNP | 16 | 1658 | 4174 | 275122 | 1674 | 280970 | 0.00596 |
| F1897 | SNP | 18 | 1687 | 4260 | 281732 | 1705 | 287697 | 0.00593 |
| F1900 | SNP | 17 | 1668 | 4227 | 279734 | 1685 | 285646 | 0.00590 |
| F1901 | SNP | 18 | 1709 | 4336 | 288005 | 1727 | 294068 | 0.00587 |
| F1902 | SNP | 18 | 1736 | 4380 | 290074 | 1754 | 296208 | 0.00592 |
| F1903 | SNP | 17 | 1684 | 4210 | 277201 | 1701 | 283112 | 0.00601 |
| F1904 | SNP | 18 | 1755 | 4379 | 290648 | 1773 | 296800 | 0.00597 |
| F1910 | SNP | 17 | 1710 | 4298 | 286257 | 1727 | 292282 | 0.00591 |
| F1911 | SNP | 18 | 1760 | 4411 | 292698 | 1778 | 298887 | 0.00595 |
| F1913 | SNP | 18 | 1715 | 4354 | 287195 | 1733 | 293282 | 0.00591 |
| F1914 | SNP | 18 | 1716 | 4341 | 288422 | 1734 | 294497 | 0.00589 |
| F1915 | SNP | 17 | 1738 | 4393 | 292418 | 1755 | 298566 | 0.00588 |
| F1916 | SNP | 18 | 1686 | 4210 | 278908 | 1704 | 284822 | 0.00598 |
| F1926 | SNP | 18 | 1678 | 4213 | 280139 | 1696 | 286048 | 0.00593 |
| F1927 | SNP | 19 | 1668 | 4231 | 278177 | 1687 | 284095 | 0.00594 |
| F1928 | SNP | 18 | 1714 | 4329 | 285435 | 1732 | 291496 | 0.00594 |
| F1940 | SNP | 14 | 1409 | 3547 | 246192 | 1423 | 251162 | 0.00567 |
| F1941 | SNP | 14 | 1659 | 4177 | 278160 | 1673 | 284010 | 0.00589 |
| F1942 | SNP | 16 | 1714 | 4283 | 283671 | 1730 | 289684 | 0.00597 |
| F1944 | SNP | 10 | 1064 | 2645 | 188237 | 1074 | 191956 | 0.00560 |
| F1946 | SNP | 18 | 1703 | 4276 | 285382 | 1721 | 291379 | 0.00591 |
| F1947 | SNP | 18 | 1727 | 4319 | 284816 | 1745 | 290880 | 0.00600 |
| F1949 | SNP | 17 | 1708 | 4253 | 282125 | 1725 | 288103 | 0.00599 |
| F1952 | SNP | 17 | 1702 | 4289 | 283260 | 1719 | 289268 | 0.00594 |
| | | | | | | | **Average** | 0.00591 |

| Cluster 2 (WTX) | Variant_set | HIGH_impact | MODERATE_impact | LOW_impact | MODIFIER | Total_deleterious | Total_variants | Proportion_deleterious |
|---|---|---|---|---|---|---|---|---|
| E8954 | SNP | 16 | 1579 | 3970 | 260649 | 1595 | 266214 | 0.00599 |
| E9030 | SNP | 13 | 1635 | 4052 | 269975 | 1648 | 275675 | 0.00598 |
| E9031 | SNP | 18 | 1646 | 4119 | 274295 | 1664 | 280078 | 0.00594 |
| E9032 | SNP | 15 | 1567 | 3841 | 269027 | 1582 | 274450 | 0.00576 |
| E9035 | SNP | 16 | 1578 | 3950 | 261882 | 1594 | 267426 | 0.00596 |
| E9037 | SNP | 16 | 1684 | 4213 | 279110 | 1700 | 285023 | 0.00596 |
| E9040 | SNP | 17 | 1645 | 4146 | 273886 | 1662 | 279694 | 0.00594 |
| E9042 | SNP | 14 | 1639 | 4067 | 266886 | 1653 | 272606 | 0.00606 |
| E9044 | SNP | 17 | 1620 | 4088 | 270543 | 1637 | 276268 | 0.00593 |
| E9046 | SNP | 18 | 1655 | 4157 | 274422 | 1673 | 280252 | 0.00597 |
| E9047 | SNP | 15 | 1643 | 4043 | 273892 | 1658 | 279593 | 0.00593 |
| E9054 | SNP | 19 | 1638 | 4161 | 275426 | 1657 | 281244 | 0.00589 |
| E9055 | SNP | 16 | 1633 | 4096 | 273051 | 1649 | 278796 | 0.00591 |
| E9056 | SNP | 18 | 1651 | 4092 | 270852 | 1669 | 276613 | 0.00603 |
| E9058 | SNP | 17 | 1649 | 4158 | 275246 | 1666 | 281070 | 0.00593 |
| | | | | | | | **Average** | 0.00595 |

| Cluster 3 (CTX) | Variant_set | HIGH_impact | MODERATE_impact | LOW_impact | MODIFIER | Total_deleterious | Total_variants | Proportion_deleterious |
|---|---|---|---|---|---|---|---|---|
| E9067 | SNP | 17 | 1575 | 3878 | 258187 | 1592 | 263657 | 0.00604 |
| E9570 | SNP | 16 | 1448 | 3613 | 242055 | 1464 | 247132 | 0.00592 |
| F1306 | SNP | 13 | 1322 | 3284 | 228152 | 1335 | 232771 | 0.00574 |
| F1930 | SNP | 17 | 1573 | 3899 | 258576 | 1590 | 264065 | 0.00602 |
| F1933 | SNP | 17 | 1612 | 4031 | 264161 | 1629 | 269821 | 0.00604 |
| F1934 | SNP | 15 | 1557 | 3866 | 260754 | 1572 | 266192 | 0.00591 |
| F1953 | SNP | 14 | 1524 | 3773 | 251343 | 1538 | 256654 | 0.00599 |
| F1955 | SNP | 16 | 1571 | 3928 | 261043 | 1587 | 266558 | 0.00595 |
| F1957 | SNP | 16 | 1470 | 3585 | 241104 | 1486 | 246175 | 0.00604 |
| F1958 | SNP | 18 | 1531 | 3822 | 258668 | 1549 | 264039 | 0.00587 |
| | | | | | | | **Average** | 0.00595 |

| Sample | Sex | Collection date | Genome-wide SNP heterozygosity | Genome-wide SV heterozygosity | Genome-wide SV heterozygosity (length-weighted) | Outlier SV heterozygosity | Outlier SV heterozygosity (length-weighted) | Neutral cluster (K=2) | Adaptive cluster | Final_cluster | Note |
|---|---|---|---|---|---|---|---|---|---|---|---|
| E8947 | male | 10/22/2019 | 0.00206 | 0.10158 | 0.05939 | 0.08727 | 0.02205 | Cluster 1 | Cluster 1 | Cluster 1 | |
| E8949 | male | 10/22/2019 | 0.00204 | 0.10583 | 0.06305 | 0.10073 | 0.05066 | Cluster 1 | Cluster 1 | Cluster 1 | |
| E8954 | male | 9/24/2019 | 0.00169 | 0.11908 | 0.09137 | 0.22951 | 0.16409 | Cluster 2 | Cluster 2 | Cluster 2 | |
| E9030 | male | 12/24/2019 | 0.00174 | 0.10597 | 0.06859 | 0.23723 | 0.16081 | Cluster 2 | Cluster 2 | Cluster 2 | |
| E9031 | male | 12/24/2019 | 0.00172 | 0.10462 | 0.06294 | 0.25000 | 0.15698 | Cluster 2 | Cluster 2 | Cluster 2 | |
| E9032 | male | 12/24/2019 | 0.00180 | 0.11259 | 0.07062 | 0.23810 | 0.19514 | Cluster 2 | Cluster 2 | Cluster 2 | |
| E9035 | female | 12/24/2019 | 0.00167 | 0.11381 | 0.08772 | 0.22711 | 0.21288 | Cluster 2 | Cluster 2 | Cluster 2 | |
| E9037 | male | 12/24/2019 | 0.00179 | 0.10508 | 0.06044 | 0.21818 | 0.17304 | Cluster 2 | Cluster 2 | Cluster 2 | |
| E9040 | female | 12/24/2019 | 0.00174 | 0.10420 | 0.06283 | 0.19266 | 0.14057 | Cluster 2 | Cluster 2 | Cluster 2 | |
| E9042 | male | 12/24/2019 | 0.00171 | 0.10747 | 0.07622 | 0.25184 | 0.22575 | Cluster 2 | Cluster 2 | Cluster 2 | |
| E9044 | female | 12/24/2019 | 0.00171 | 0.10315 | 0.07223 | 0.19048 | 0.16027 | Cluster 2 | Cluster 2 | Cluster 2 | |
| E9046 | male | 12/24/2019 | 0.00178 | 0.10566 | 0.06685 | 0.20545 | 0.15243 | Cluster 2 | Cluster 2 | Cluster 2 | |
| E9047 | male | 12/24/2019 | 0.00173 | 0.10173 | 0.06300 | 0.21938 | 0.20127 | Cluster 2 | Cluster 2 | Cluster 2 | |
| E9054 | male | 12/24/2019 | 0.00177 | 0.10331 | 0.06252 | 0.20255 | 0.15310 | Cluster 2 | Cluster 2 | Cluster 2 | |
| E9055 | male | 12/24/2019 | 0.00173 | 0.10320 | 0.06715 | 0.19561 | 0.09392 | Cluster 2 | Cluster 2 | Cluster 2 | |
| E9056 | female | 12/24/2019 | 0.00161 | 0.12402 | 0.08700 | 0.24453 | 0.24978 | Cluster 2 | Cluster 2 | Cluster 2 | |
| E9058 | male | 12/24/2019 | 0.00178 | 0.10542 | 0.06148 | 0.20583 | 0.15070 | Cluster 2 | Cluster 2 | Cluster 2 | |
| E9067 | male | 6/24/2020 | 0.00163 | 0.10307 | 0.05913 | 0.29872 | 0.35954 | Cluster 2 | Cluster 3 | Cluster 3 | |
| E9570 | male | 7/22/2020 | 0.00158 | 0.11577 | 0.08841 | 0.28860 | 0.28125 | Cluster 2 | Cluster 3 | Cluster 3 | |
| F1306 | female | 3/12/2023 | 0.00153 | 0.11317 | 0.08669 | 0.28599 | 0.34552 | Cluster 2 | Cluster 3 | Cluster 3 | |
| F1788 | male | 11/5/2022 | 0.00220 | 0.10161 | 0.05798 | 0.08044 | 0.04252 | Cluster 1 | Cluster 1 | Cluster 1 | |
| F1789 | female | 12/26/2022 | 0.00164 | 0.11984 | 0.09623 | 0.07143 | 0.05616 | Cluster 1 | Cluster 1 | Cluster 1 | |
| F1792 | Not recorded | 11/19/2022 | 0.00181 | 0.09134 | 0.06293 | 0.09141 | 0.03332 | Cluster 1 | Cluster 1 | Cluster 1 | |
| F1793 | female | 10/16/2022 | 0.00220 | 0.09576 | 0.04114 | 0.06216 | 0.02428 | Cluster 1 | Cluster 1 | Cluster 1 | |
| F1800 | female | 3/25/2022 | 0.00212 | 0.09942 | 0.05707 | 0.08257 | 0.02745 | Cluster 1 | Cluster 1 | Cluster 1 | |
| F1801 | female | 3/25/2022 | 0.00210 | 0.09631 | 0.05271 | 0.08029 | 0.04796 | Cluster 1 | Cluster 1 | Cluster 1 | |
| F1803 | male | 5/31/2023 | 0.00185 | 0.13035 | 0.08340 | 0.10073 | 0.04512 | Cluster 1 | Cluster 1 | Cluster 1 | |
| F1811 | female | 4/20/2023 | 0.00183 | 0.10980 | 0.07902 | 0.07678 | 0.06103 | Cluster 1 | Cluster 1 | Cluster 1 | |
| F1814 | female | 4/20/2023 | 0.00190 | 0.10156 | 0.05782 | 0.10036 | 0.04952 | Cluster 1 | Cluster 1 | Cluster 1 | |
| F1815 | female | 4/21/2023 | 0.00182 | 0.10853 | 0.07926 | 0.10806 | 0.06059 | Cluster 1 | Cluster 1 | Cluster 1 | |
| F1819 | male | 3/7/2023 | 0.00221 | 0.09863 | 0.06311 | 0.08577 | 0.04244 | Cluster 1 | Cluster 1 | Cluster 1 | |
| F1825 | male | 3/9/2023 | 0.00214 | 0.10111 | 0.06718 | 0.07847 | 0.02960 | Cluster 1 | Cluster 1 | Cluster 1 | |
| F1827 | male | 1/19/2023 | 0.00242 | 0.10004 | 0.04159 | 0.07818 | 0.03829 | Cluster 1 | Cluster 1 | Cluster 1 | |
| F1828 | male | 11/29/2022 | 0.00216 | 0.10426 | 0.06129 | 0.10018 | 0.06537 | Cluster 1 | Cluster 1 | Cluster 1 | |
| F1832 | Not recorded | 9/22/2022 | 0.00234 | 0.10129 | 0.04764 | 0.07636 | 0.06007 | Cluster 1 | Cluster 1 | Cluster 1 | |
| F1833 | male | 11/13/2022 | 0.00218 | 0.09835 | 0.05587 | 0.08197 | 0.04071 | Cluster 1 | Cluster 1 | Cluster 1 | |
| F1835 | male | 12/13/2022 | 0.00232 | 0.10180 | 0.04358 | 0.08000 | 0.02948 | Cluster 1 | Cluster 1 | Cluster 1 | |
| F1840 | Not recorded | 11/2/2022 | 0.00214 | 0.09731 | 0.05456 | 0.07650 | 0.06171 | Cluster 1 | Cluster 1 | Cluster 1 | |
| F1847 | female | Dec-22 | 0.00185 | 0.12606 | 0.08599 | 0.07861 | 0.03754 | Cluster 1 | Cluster 1 | Cluster 1 | |
| F1852 | male | 10/9/2022 | 0.00210 | 0.09346 | 0.05011 | 0.07678 | 0.02687 | Cluster 1 | Cluster 1 | Cluster 1 | |
| F1853 | female | 12/18/2022 | 0.00205 | 0.08770 | 0.04180 | 0.07847 | 0.02100 | Cluster 1 | Cluster 1 | Cluster 1 | |
| F1856 | Not recorded | 9/13/2022 | NA | NA | NA | NA | NA | Cluster 1 | NA | Cluster 1 | Filtered out from heterozygosity estimation and SV- & SNP-based GEA due to low sequencing depth |
| F1857 | male | 12/15/2022 | 0.00215 | 0.09728 | 0.05426 | 0.08379 | 0.05483 | Cluster 1 | Cluster 1 | Cluster 1 | |
| F1858 | male | 1/4/2023 | 0.00213 | 0.09417 | 0.05110 | 0.08029 | 0.02741 | Cluster 1 | Cluster 1 | Cluster 1 | |
| F1860 | male | May-23 | 0.00210 | 0.09650 | 0.05413 | 0.06055 | 0.07013 | Cluster 1 | Cluster 1 | Cluster 1 | |
| F1864 | Not recorded | 10/8/2022 | 0.00198 | 0.10498 | 0.05625 | 0.08561 | 0.03636 | Cluster 1 | Cluster 1 | Cluster 1 | |
| F1865 | male | 10/7/2022 | 0.00179 | 0.12875 | 0.08157 | 0.06947 | 0.02072 | Cluster 1 | Cluster 1 | Cluster 1 | |
| F1866 | male | 10/3/2022 | 0.00213 | 0.10368 | 0.05070 | 0.13139 | 0.05131 | Cluster 1 | Cluster 1 | Cluster 1 | |
| F1867 | male | 4/20/2022 | 0.00161 | 0.11805 | 0.08636 | 0.10949 | 0.05795 | Cluster 1 | Cluster 1 | Cluster 1 | |
| F1872 | female | 12/8/2022 | 0.00186 | 0.09968 | 0.05860 | 0.07299 | 0.04865 | Cluster 1 | Cluster 1 | Cluster 1 | |
| F1873 | female | 12/9/2022 | 0.00187 | 0.10227 | 0.05905 | 0.09307 | 0.03575 | Cluster 1 | Cluster 1 | Cluster 1 | |
| F1874 | male | 1/5/2023 | 0.00183 | 0.09906 | 0.05247 | 0.08197 | 0.06473 | Cluster 1 | Cluster 1 | Cluster 1 | |
| F1876 | male | 1/18/2023 | 0.00226 | 0.10813 | 0.07650 | 0.08118 | 0.07568 | Cluster 1 | Cluster 1 | Cluster 1 | |
| F1878 | female | 1/18/2023 | 0.00223 | 0.09679 | 0.05930 | 0.07636 | 0.04830 | Cluster 1 | Cluster 1 | Cluster 1 | |
| F1879 | male | 1/18/2023 | 0.00244 | 0.09952 | 0.04280 | 0.09636 | 0.05843 | Cluster 1 | Cluster 1 | Cluster 1 | |
| F1882 | female | 1/18/2023 | 0.00237 | 0.09202 | 0.04066 | 0.09654 | 0.04793 | Cluster 1 | Cluster 1 | Cluster 1 | |
| F1888 | male | 2/23/2023 | 0.00188 | 0.10214 | 0.05923 | 0.08942 | 0.04618 | Cluster 1 | Cluster 1 | Cluster 1 | |
| F1889 | female | 2/17/2023 | 0.00186 | 0.10568 | 0.07783 | 0.07143 | 0.07276 | Cluster 1 | Cluster 1 | Cluster 1 | |
| F1890 | male | 2/18/2023 | 0.00190 | 0.10138 | 0.05273 | 0.06922 | 0.02618 | Cluster 1 | Cluster 1 | Cluster 1 | |
| F1891 | male | 2/18/2023 | 0.00185 | 0.11460 | 0.08814 | 0.09854 | 0.09180 | Cluster 1 | Cluster 1 | Cluster 1 | |
| F1895 | female | 12/21/2022 | 0.00183 | 0.11149 | 0.08267 | 0.10219 | 0.06810 | Cluster 1 | Cluster 1 | Cluster 1 | |
| F1897 | female | 12/21/2022 | 0.00187 | 0.10364 | 0.06424 | 0.08015 | 0.03727 | Cluster 1 | Cluster 1 | Cluster 1 | |
| F1900 | male | 12/22/2022 | 0.00188 | 0.10301 | 0.05851 | 0.09654 | 0.03105 | Cluster 1 | Cluster 1 | Cluster 1 | |
| F1901 | male | 12/22/2022 | 0.00196 | 0.10340 | 0.05370 | 0.08791 | 0.05185 | Cluster 1 | Cluster 1 | Cluster 1 | |
| F1902 | female | 2/9/2023 | 0.00193 | 0.09570 | 0.04818 | 0.06909 | 0.03703 | Cluster 1 | Cluster 1 | Cluster 1 | |
| F1903 | female | 2/23/2023 | 0.00184 | 0.10487 | 0.07562 | 0.07091 | 0.04582 | Cluster 1 | Cluster 1 | Cluster 1 | |
| F1904 | male | 2/23/2023 | 0.00199 | 0.10243 | 0.04746 | 0.08909 | 0.04388 | Cluster 1 | Cluster 1 | Cluster 1 | |
| F1910 | male | 1/17/2023 | 0.00224 | 0.09748 | 0.05342 | 0.07313 | 0.02816 | Cluster 1 | Cluster 1 | Cluster 1 | |
| F1911 | female | 10/13/2023 | 0.00198 | 0.09772 | 0.04138 | 0.09854 | 0.05493 | Cluster 1 | Cluster 1 | Cluster 1 | |
| F1913 | male | 10/13/2023 | 0.00193 | 0.09700 | 0.04837 | 0.11217 | 0.04520 | Cluster 1 | NA | Cluster 1 | Filtered out from SV-based GEA due to high missing data proportion |
| F1914 | male | 10/13/2023 | 0.00194 | 0.10103 | 0.04862 | 0.09672 | 0.03574 | Cluster 1 | Cluster 1 | Cluster 1 | |
| F1915 | male | 9/21/2023 | 0.00186 | 0.13306 | 0.07597 | 0.10929 | 0.05221 | Cluster 1 | Cluster 1 | Cluster 1 | |
| F1916 | male | 1/20/2023 | 0.00226 | 0.10476 | 0.07317 | 0.08227 | 0.05248 | Cluster 1 | Cluster 1 | Cluster 1 | |
| F1926 | female | 3/12/2023 | 0.00204 | 0.10574 | 0.06704 | 0.10786 | 0.07013 | Cluster 1 | Cluster 1 | Cluster 1 | |
| F1927 | female | 3/13/2023 | 0.00191 | 0.12487 | 0.09405 | 0.09455 | 0.05291 | Cluster 1 | Cluster 1 | Cluster 1 | |
| F1928 | male | 3/14/2023 | 0.00210 | 0.10497 | 0.05470 | 0.09091 | 0.04347 | Cluster 1 | Cluster 1 | Cluster 1 | |
| F1930 | male | 11/24/2023 | 0.00168 | 0.11034 | 0.07733 | 0.29068 | 0.19647 | Cluster 2 | Cluster 3 | Cluster 3 | |
| F1933 | male | 11/25/2023 | 0.00170 | 0.10366 | 0.06182 | 0.26825 | 0.18367 | Cluster 2 | Cluster 3 | Cluster 3 | |
| F1934 | male | 11/26/2023 | 0.00159 | 0.12348 | 0.08336 | 0.29487 | 0.28463 | Cluster 2 | Cluster 3 | Cluster 3 | |
| F1940 | female | 4/24/2023 | 0.00178 | 0.12898 | 0.11440 | 0.11004 | 0.07367 | Cluster 1 | Cluster 1 | Cluster 1 | |
| F1941 | female | 4/24/2023 | 0.00185 | 0.10953 | 0.07393 | 0.10256 | 0.05082 | Cluster 1 | Cluster 1 | Cluster 1 | |
| F1942 | male | 4/24/2023 | 0.00191 | 0.10218 | 0.05694 | 0.07286 | 0.05958 | Cluster 1 | Cluster 1 | Cluster 1 | |
| F1944 | female | 5/25/2023 | 0.00176 | 0.18772 | 0.21004 | 0.17927 | 0.17493 | Cluster 1 | Cluster 1 | Cluster 1 | Filtered out from SNP-based GEA and SV heterozygosity interpolation due to high missing data proportion |
| F1946 | male | 1/5/2024 | 0.00191 | 0.10344 | 0.05747 | 0.07482 | 0.06214 | Cluster 1 | Cluster 1 | Cluster 1 | |
| F1947 | male | 1/6/2024 | 0.00189 | 0.10118 | 0.05494 | 0.09091 | 0.04562 | Cluster 1 | Cluster 1 | Cluster 1 | |
| F1949 | female | 11/10/2021 | 0.00184 | 0.10537 | 0.07128 | 0.09107 | 0.03191 | Cluster 1 | Cluster 1 | Cluster 1 | |
| F1952 | female | 1/6/2022 | 0.00170 | 0.12345 | 0.08644 | 0.08044 | 0.05702 | Cluster 1 | Cluster 1 | Cluster 1 | |
| F1953 | male | 2/18/2024 | 0.00162 | 0.10458 | 0.06909 | 0.26230 | 0.21164 | Cluster 2 | Cluster 3 | Cluster 3 | |
| F1955 | female | 2/15/2024 | 0.00168 | 0.10083 | 0.06567 | 0.27322 | 0.22166 | Cluster 2 | Cluster 3 | Cluster 3 | |
| F1957 | female | 2/15/2024 | 0.00165 | 0.12577 | 0.10589 | 0.24176 | 0.18952 | Cluster 2 | Cluster 3 | Cluster 3 | Filtered out from SNP-based GEA due to high missing data proportion |
| F1958 | male | 2/15/2024 | 0.00168 | 0.10722 | 0.06996 | 0.26776 | 0.17149 | Cluster 2 | Cluster 3 | Cluster 3 | |

Neutral clustering applied PCA and Admixture based on genome-wide SNPs and SVs

Adaptive clustering applied PCA and GEA based on outlier SVs

Final clustering applied findings from both neutral and adaptive clusters

| **Model name** | **Model formula** | ***R*-squared** | **Adjusted *R*-squared** | **Model significance** |
| --- | --- | --- | --- | --- |
| **SV** | | | | |
| **Full model** | rda(SV genotypes ~ bio2 + bio5 + bio7 + bio8 + bio9 + bio14 + bio15 + bio18 + aspect + slope + PC1 + PC2 + x + y) | 0.32423 | 0.19463 | *** |
| **Environment model** | rda(SV genotypes ~ bio2 + bio5 + bio7 + bio8 + bio9 + bio14 + bio15 + bio18 + aspect + slope + Condition(PC1 + PC2 + x + y)) | 0.11433 | 0.02281 | *** |
| **Climate model 1** | rda(SV genotypes ~ bio2 + bio5 + bio7 + bio8 + bio9 + bio14 + bio15 + bio18 + Condition(aspect + slope + PC1 + PC2 + x + y)) | 0.09558 | 0.02312 | *** |
| **Climate model 2** | rda(SV genotypes ~ bio2 + bio5 + bio7 + bio8 + bio9 + bio14 + bio15 + bio18 + Condition(PC1 + PC2 + x + y)) | 0.09535 | 0.02226 | *** |
| **Climate model 3** | rda(SV genotypes ~ bio2 + bio5 + bio7 + bio8 + bio9 + bio14 + bio15 + bio18 + Condition(PC1 + PC2)) | 0.09502 | 0.02116 | *** |
| **Climate model 4** | rda(SV genotypes ~ bio2 + bio5 + bio7 + bio8 + bio9 + bio14 + bio15 + bio18 + Condition(x + y)) | 0.11020 | 0.03563 | *** |
| **Climate model 5** | rda(SV genotypes ~ bio2 + bio5 + bio7 + bio8 + bio9 + bio14 + bio15 + bio18 + Condition(aspect + slope)) | 0.24311 | 0.17109 | *** |
| **Neutral population structure model** | rda(SV genotypes ~ PC1 + PC2 + Condition(x + y + bio2 + bio5 + bio7 + bio8 + bio9 + bio14 + bio15 + bio18 + aspect + slope)) | 0.03121 | 0.01473 | *** |
| **Geography model** | rda(SV genotypes ~ x + y + Condition(bio2 + bio5 + bio7 + bio8 + bio9 + bio14 + bio15 + bio18 + aspect + slope + PC1 + PC2)) | 0.02050 | 0.00231 | * |
| **Topography model** | rda(SV genotypes ~ aspect + slope + Condition(bio2 + bio5 + bio7 + bio8 + bio9 + bio14 + bio15 + bio18 + PC1 + PC2 + x + y)) | 0.01898 | 0.00055 | NS |
| **Outlier model** | rda(outlier SV genotypes ~ bio2 + bio5 + bio7 + bio8 + bio9 + bio14 + bio15 + bio18 + aspect + slope + Condition(PC1 + PC2 + x + y)) | 0.12606 | 0.04226 | *** |
| | | | | |
| **SNP** | | | | |
| **Full model** | rda(SNP genotypes ~ bio2 + bio5 + bio7 + bio8 + bio9 + bio14 + bio15 + bio18 + aspect + slope + PC1 + PC2 + x + y) | 0.25384 | 0.10875 | ** |
| **Environment model** | rda(SNP genotypes ~ bio2 + bio5 + bio7 + bio8 + bio9 + bio14 + bio15 + bio18 + aspect + slope + Condition(PC1 + PC2 + x + y)) | 0.13056 | 0.02824 | NS |
| **Climate model 1** | rda(SNP genotypes ~ bio2 + bio5 + bio7 + bio8 + bio9 + bio14 + bio15 + bio18 + Condition(aspect + slope + PC1 + PC2 + x + y)) | 0.10822 | 0.02722 | NS |
| **Climate model 2** | rda(SNP genotypes ~ bio2 + bio5 + bio7 + bio8 + bio9 + bio14 + bio15 + bio18 + Condition(PC1 + PC2 + x + y)) | 0.11206 | 0.03083 | NS |
| **Climate model 3** | rda(SNP genotypes ~ bio2 + bio5 + bio7 + bio8 + bio9 + bio14 + bio15 + bio18 + Condition(PC1 + PC2)) | 0.09183 | 0.00816 | NS |
| **Climate model 4** | rda(SNP genotypes ~ bio2 + bio5 + bio7 + bio8 + bio9 + bio14 + bio15 + bio18 + Condition(x + y)) | 0.10289 | 0.01930 | NS |
| **Climate model 5** | rda(SNP genotypes ~ bio2 + bio5 + bio7 + bio8 + bio9 + bio14 + bio15 + bio18 + Condition(aspect + slope)) | 0.16096 | 0.07757 | ** |
| **Neutral population structure model** | rda(SNP genotypes ~ PC1 + PC2 + Condition(x + y + bio2 + bio5 + bio7 + bio8 + bio9 + bio14 + bio15 + bio18 + aspect + slope)) | 0.03530 | 0.01693 | NS |
| **Geography model** | rda(SNP genotypes ~ x + y + Condition(bio2 + bio5 + bio7 + bio8 + bio9 + bio14 + bio15 + bio18 + aspect + slope + PC1 + PC2)) | 0.03224 | 0.01338 | NS |
| **Topography model** | rda(SNP genotypes ~ aspect + slope + Condition(bio2 + bio5 + bio7 + bio8 + bio9 + bio14 + bio15 + bio18 + PC1 + PC2 + x + y)) | 0.01850 | -0.00260 | NS |
| **Outlier model** | rda(outlier SNP genotypes ~ bio2 + bio5 + bio7 + bio8 + bio9 + bio14 + bio15 + bio18 + aspect + slope + Condition(PC1 + PC2 + x + y)) | 0.14732 | 0.06243 | *** |
| | | | | |
| * "Genotypes" are of PCAdapt-based structure-defined outliers by stepwise procedure with 'ordi2step' function | | | | |

**(A) Redundancy analysis models, with and without conditioning on population structure or bioclimatic variation**

| Model formula | Condition on | Constrained variance | Proportion constrained | $R$-squared | Adjusted $R$-squared | $p$-value |
|---|---|---|---|---|---|---|
| rda(Phenotypes ~ Outlier SV genotypes PC1 + Outlier SV genotypes PC2) | NA | 0.764 | 0.255 | 0.32423 | 0.25500 | 0.0006 |
| Outlier SV genotypes PC1 | Population structure PC1 + Population structure PC2 | 0.274 | 0.091 | 0.11433 | 0.02281 | ? |
| Outlier SV genotypes PC1 | Bioclim variation PC1 + Bioclim variation PC2 | 0.365 | 0.122 | 0.09558 | 0.02312 | ? |

**(B) Marginal tests of genotype principal components and constrained axes in the unconditioned model, which was significant overall**

| Model formula | Condition on | Term / Axis | df | Variance | $p$-value |
|---|---|---|---|---|---|
| rda(Phenotypes ~ Outlier SV genotypes PC1 + Outlier SV genotypes PC2) | NA | Outlier SV genotypes PC1 | 1 | 0.647 | 0.003 |
| | | Outlier SV genotypes PC2 | 1 | 0.117 | 0.286 |
| | | RDA1 | 1 | 0.701 | 0.010 |
| | | RDA2 | 1 | 0.063 | 0.480 |
| | | Residual | 25 | 2.23600 | NA |

Conditional models were not significant and are therefore not detailed further

**(C) Loadings of genotype predictors and plumage responses on RDA1, the only significant constrained axis**

| Predictors | Score on RDA1 |
|---|---|
| Outlier SV genotypes PC1 | 0.957 |
| Outlier SV genotypes PC2 | 0.937 |
| **Responses** | |
| L* | 1.067 |
| a* | -0.519 |
| b* | 0.833 |

**(D) Variance partitioning of plumage phenotype among outlier SV genotypes, population structure and bioclimatic variation.**

| Variance fraction | Adjusted $R$-squared |
|---|---|
| **Explanatory set (marginal models)** | |
| Outlier SV genotypes | 0.195 |
| Population structure | 0.277 |
| Bioclim variation | 0.292 |
| Outlier SV genotypes + Population structure | 0.322 |
| Outlier SV genotypes + Bioclim variation | 0.373 |
| Population structure + Bioclim variation | 0.284 |
| All components | 0.328 |
| **Individual fractions** | |
| Outlier SV genotypes (unique) | 0.044 |
| Population structure (unique) | −0.045 |
| Bioclim variation (unique) | 0.007 |
| Outlier SV genotypes ∩ Population structure | 0.037 |
| Outlier SV genotypes ∩ Bioclim variation | 0.000 |
| Population structure ∩ Bioclim variation | 0.172 |
| Outlier SV genotypes ∩ Population structure ∩ Bioclim variation | 0.114 |
| Residual | 0.672 |
| **Partial (controlling one set)** | |
| Outlier SV genotypes \| Bioclim variation | 0.081 |
| Outlier SV genotypes \| Population structure | 0.044 |
| Population structure \| Outlier SV genotypes | 0.127 |
| Population structure \| Bioclim variation | −0.008 |
| Bioclim variation \| Outlier SV genotypes | 0.178 |
| Bioclim variation \| Population structure | 0.007 |

Values are adjusted $R^2$ from variance partitioning (vegan::varpart) of scaled plumage colour (L*, a*, b*) among outlier SV genotype PCs (2), population structure PCs (2) and bioclimatic PCs (2); n = 28.

Negative adjusted $R^2$ values arise when the explanatory set performs no better than expected by chance and are conventionally interpreted as zero.

Shared fractions cannot be tested for significance.

| Metric | Year | No Rescue (mean ± sd) | 50 Birds, 3 Times, from NM (mean ± sd) | 100 Birds, 3 Times, from NM (mean ± sd) | 200 Birds, 3 Times, from NM (mean ± sd) | 50 Birds, 3 Times, from SE MX (mean ± sd) | 100 Birds, 3 Times, from SE MX (mean ± sd) | 200 Birds, 3 Times, from SE MX (mean ± sd) |
|---|---|---|---|---|---|---|---|---|
| **pop_size** | 0 | 609 ± 12 | 609 ± 12 | 609 ± 12 | 609 ± 12 | 609 ± 12 | 609 ± 12 | 609 ± 12 |
| **pop_size** | 3 | 677 ± 17 | 660 ± 24 | 645 ± 26 | 624 ± 29 | 660 ± 21 | 643 ± 29 | 617 ± 20 |
| **pop_size** | 10 | 679 ± 20 | 681 ± 32 | 674 ± 21 | 660 ± 19 | 683 ± 30 | 674 ± 18 | 662 ± 22 |
| **pop_size** | 20 | 713 ± 20 | 710 ± 22 | 693 ± 23 | 684 ± 37 | 712 ± 25 | 707 ± 22 | 705 ± 15 |
| **pop_size** | 50 | 770 ± 11 | 758 ± 25 | 756 ± 25 | 742 ± 30 | 757 ± 18 | 768 ± 27 | 753 ± 29 |
| **pop_size** | 100 | 844 ± 14 | 835 ± 37 | 818 ± 31 | 818 ± 30 | 823 ± 37 | 846 ± 29 | 814 ± 40 |
| **rel_fitness** | 0 | 1.000 ± 0.009 | 1.000 ± 0.009 | 1.000 ± 0.009 | 1.000 ± 0.009 | 1.000 ± 0.009 | 1.000 ± 0.009 | 1.000 ± 0.009 |
| **rel_fitness** | 3 | 1.013 ± 0.007 | 1.009 ± 0.007 | 0.992 ± 0.016 | 0.967 ± 0.014 | 1.003 ± 0.008 | 0.993 ± 0.010 | 0.975 ± 0.020 |
| **rel_fitness** | 10 | 1.048 ± 0.011 | 1.039 ± 0.012 | 1.029 ± 0.013 | 1.020 ± 0.025 | 1.041 ± 0.012 | 1.031 ± 0.019 | 1.018 ± 0.019 |
| **rel_fitness** | 20 | 1.081 ± 0.016 | 1.074 ± 0.013 | 1.061 ± 0.016 | 1.048 ± 0.025 | 1.070 ± 0.014 | 1.067 ± 0.021 | 1.053 ± 0.017 |
| **rel_fitness** | 50 | 1.165 ± 0.015 | 1.157 ± 0.020 | 1.144 ± 0.020 | 1.135 ± 0.028 | 1.155 ± 0.019 | 1.150 ± 0.020 | 1.127 ± 0.028 |
| **rel_fitness** | 100 | 1.266 ± 0.018 | 1.269 ± 0.029 | 1.250 ± 0.030 | 1.246 ± 0.037 | 1.259 ± 0.025 | 1.256 ± 0.016 | 1.229 ± 0.033 |
| **rel_fitness_load** | 0 | 1.000 ± 0.009 | 1.000 ± 0.009 | 1.000 ± 0.009 | 1.000 ± 0.009 | 1.000 ± 0.009 | 1.000 ± 0.009 | 1.000 ± 0.009 |
| **rel_fitness_load** | 3 | 1.014 ± 0.009 | 1.018 ± 0.007 | 1.014 ± 0.010 | 1.005 ± 0.009 | 1.003 ± 0.009 | 0.992 ± 0.010 | 0.974 ± 0.019 |
| **rel_fitness_load** | 10 | 1.045 ± 0.010 | 1.049 ± 0.013 | 1.045 ± 0.012 | 1.049 ± 0.016 | 1.042 ± 0.013 | 1.029 ± 0.019 | 1.016 ± 0.018 |
| **rel_fitness_load** | 20 | 1.075 ± 0.016 | 1.079 ± 0.013 | 1.075 ± 0.015 | 1.072 ± 0.017 | 1.068 ± 0.017 | 1.062 ± 0.019 | 1.049 ± 0.017 |
| **rel_fitness_load** | 50 | 1.151 ± 0.016 | 1.148 ± 0.020 | 1.149 ± 0.016 | 1.148 ± 0.020 | 1.141 ± 0.023 | 1.130 ± 0.016 | 1.109 ± 0.027 |
| **rel_fitness_load** | 100 | 1.228 ± 0.021 | 1.233 ± 0.030 | 1.231 ± 0.024 | 1.233 ± 0.026 | 1.222 ± 0.028 | 1.215 ± 0.013 | 1.189 ± 0.038 |
| **rel_fitness_LA** | 0 | 1.000 ± 0.002 | 1.000 ± 0.002 | 1.000 ± 0.002 | 1.000 ± 0.002 | 1.000 ± 0.002 | 1.000 ± 0.002 | 1.000 ± 0.002 |
| **rel_fitness_LA** | 3 | 0.999 ± 0.003 | 0.991 ± 0.006 | 0.977 ± 0.011 | 0.960 ± 0.012 | 1.001 ± 0.003 | 1.001 ± 0.002 | 1.001 ± 0.002 |
| **rel_fitness_LA** | 10 | 1.002 ± 0.003 | 0.991 ± 0.005 | 0.985 ± 0.004 | 0.973 ± 0.012 | 0.999 ± 0.004 | 1.002 ± 0.004 | 1.002 ± 0.004 |
| **rel_fitness_LA** | 20 | 1.005 ± 0.005 | 0.996 ± 0.004 | 0.987 ± 0.004 | 0.977 ± 0.012 | 1.002 ± 0.005 | 1.005 ± 0.004 | 1.003 ± 0.005 |
| **rel_fitness_LA** | 50 | 1.012 ± 0.007 | 1.007 ± 0.005 | 0.996 ± 0.007 | 0.989 ± 0.013 | 1.012 ± 0.009 | 1.018 ± 0.005 | 1.017 ± 0.006 |
| **rel_fitness_LA** | 100 | 1.030 ± 0.011 | 1.028 ± 0.009 | 1.015 ± 0.007 | 1.010 ± 0.014 | 1.030 ± 0.009 | 1.033 ± 0.006 | 1.034 ± 0.009 |
| **mean_het** | 0 | 0.000122 ± 0.000001 | 0.000122 ± 0.000001 | 0.000122 ± 0.000001 | 0.000122 ± 0.000001 | 0.000122 ± 0.000001 | 0.000122 ± 0.000001 | 0.000122 ± 0.000001 |
| **mean_het** | 3 | 0.000122 ± 0.000001 | 0.000123 ± 0.000001 | 0.000123 ± 0.000001 | 0.000124 ± 0.000002 | 0.000121 ± 0.000001 | 0.000121 ± 0.000001 | 0.000120 ± 0.000002 |
| **mean_het** | 10 | 0.000121 ± 0.000001 | 0.000123 ± 0.000001 | 0.000124 ± 0.000000 | 0.000126 ± 0.000001 | 0.000122 ± 0.000001 | 0.000123 ± 0.000002 | 0.000123 ± 0.000001 |
| **mean_het** | 20 | 0.000121 ± 0.000001 | 0.000122 ± 0.000001 | 0.000123 ± 0.000001 | 0.000125 ± 0.000001 | 0.000121 ± 0.000001 | 0.000122 ± 0.000001 | 0.000122 ± 0.000001 |
| **mean_het** | 50 | 0.000118 ± 0.000001 | 0.000119 ± 0.000001 | 0.000120 ± 0.000001 | 0.000121 ± 0.000001 | 0.000118 ± 0.000001 | 0.000119 ± 0.000001 | 0.000118 ± 0.000001 |
| **mean_het** | 100 | 0.000113 ± 0.000001 | 0.000114 ± 0.000001 | 0.000114 ± 0.000001 | 0.000115 ± 0.000001 | 0.000113 ± 0.000001 | 0.000114 ± 0.000001 | 0.000113 ± 0.000001 |
| **mean_het_A** | 0 | 0.302 ± 0.003 | 0.302 ± 0.003 | 0.302 ± 0.003 | 0.302 ± 0.003 | 0.302 ± 0.003 | 0.302 ± 0.003 | 0.302 ± 0.003 |
| **mean_het_A** | 3 | 0.302 ± 0.002 | 0.304 ± 0.004 | 0.306 ± 0.002 | 0.307 ± 0.005 | 0.300 ± 0.004 | 0.300 ± 0.003 | 0.296 ± 0.005 |
| **mean_het_A** | 10 | 0.301 ± 0.003 | 0.305 ± 0.003 | 0.307 ± 0.001 | 0.313 ± 0.003 | 0.301 ± 0.003 | 0.304 ± 0.004 | 0.305 ± 0.002 |
| **mean_het_A** | 20 | 0.299 ± 0.002 | 0.303 ± 0.003 | 0.304 ± 0.003 | 0.309 ± 0.004 | 0.300 ± 0.002 | 0.302 ± 0.003 | 0.302 ± 0.003 |
| **mean_het_A** | 50 | 0.292 ± 0.002 | 0.294 ± 0.004 | 0.297 ± 0.002 | 0.301 ± 0.002 | 0.293 ± 0.003 | 0.295 ± 0.003 | 0.293 ± 0.003 |
| **mean_het_A** | 100 | 0.280 ± 0.003 | 0.282 ± 0.003 | 0.283 ± 0.003 | 0.286 ± 0.003 | 0.280 ± 0.004 | 0.282 ± 0.003 | 0.282 ± 0.003 |
| **mean_het_G** | 0 | 0.313 ± 0.003 | 0.313 ± 0.003 | 0.313 ± 0.003 | 0.313 ± 0.003 | 0.313 ± 0.003 | 0.313 ± 0.003 | 0.313 ± 0.003 |
| **mean_het_G** | 3 | 0.311 ± 0.003 | 0.312 ± 0.004 | 0.313 ± 0.002 | 0.313 ± 0.003 | 0.311 ± 0.004 | 0.313 ± 0.004 | 0.313 ± 0.004 |
| **mean_het_G** | 10 | 0.309 ± 0.005 | 0.311 ± 0.002 | 0.314 ± 0.003 | 0.316 ± 0.004 | 0.308 ± 0.002 | 0.309 ± 0.004 | 0.310 ± 0.003 |
| **mean_het_G** | 20 | 0.306 ± 0.004 | 0.306 ± 0.002 | 0.308 ± 0.003 | 0.311 ± 0.003 | 0.304 ± 0.002 | 0.304 ± 0.003 | 0.304 ± 0.003 |
| **mean_het_G** | 50 | 0.294 ± 0.004 | 0.296 ± 0.003 | 0.296 ± 0.004 | 0.299 ± 0.003 | 0.293 ± 0.003 | 0.295 ± 0.003 | 0.293 ± 0.004 |
| **mean_het_G** | 100 | 0.280 ± 0.005 | 0.278 ± 0.004 | 0.280 ± 0.003 | 0.282 ± 0.005 | 0.277 ± 0.004 | 0.278 ± 0.005 | 0.277 ± 0.003 |
| **inbreeding_load** | 0 | 0.1787 ± 0.0004 | 0.1787 ± 0.0004 | 0.1787 ± 0.0004 | 0.1787 ± 0.0004 | 0.1787 ± 0.0004 | 0.1787 ± 0.0004 | 0.1787 ± 0.0004 |
| **inbreeding_load** | 3 | 0.179 ± 0.001 | 0.180 ± 0.001 | 0.181 ± 0.001 | 0.184 ± 0.002 | 0.179 ± 0.001 | 0.180 ± 0.001 | 0.180 ± 0.001 |
| **inbreeding_load** | 10 | 0.179 ± 0.001 | 0.181 ± 0.002 | 0.180 ± 0.002 | 0.183 ± 0.002 | 0.178 ± 0.003 | 0.180 ± 0.002 | 0.180 ± 0.002 |
| **inbreeding_load** | 20 | 0.176 ± 0.002 | 0.180 ± 0.003 | 0.179 ± 0.003 | 0.181 ± 0.003 | 0.177 ± 0.003 | 0.178 ± 0.002 | 0.178 ± 0.002 |
| **inbreeding_load** | 50 | 0.173 ± 0.003 | 0.174 ± 0.004 | 0.174 ± 0.005 | 0.177 ± 0.005 | 0.172 ± 0.005 | 0.174 ± 0.004 | 0.175 ± 0.004 |
| **inbreeding_load** | 100 | 0.163 ± 0.005 | 0.164 ± 0.005 | 0.167 ± 0.006 | 0.166 ± 0.005 | 0.164 ± 0.006 | 0.168 ± 0.006 | 0.168 ± 0.005 |
| **ROH_100Kb** | 0 | 0.208 ± 0.007 | 0.208 ± 0.007 | 0.208 ± 0.007 | 0.208 ± 0.007 | 0.208 ± 0.007 | 0.208 ± 0.007 | 0.208 ± 0.007 |
| **ROH_100Kb** | 3 | 0.210 ± 0.005 | 0.207 ± 0.008 | 0.201 ± 0.003 | 0.198 ± 0.006 | 0.206 ± 0.007 | 0.199 ± 0.006 | 0.195 ± 0.007 |
| **ROH_100Kb** | 10 | 0.215 ± 0.007 | 0.211 ± 0.005 | 0.208 ± 0.002 | 0.198 ± 0.003 | 0.214 ± 0.005 | 0.204 ± 0.007 | 0.198 ± 0.004 |
| **ROH_100Kb** | 20 | 0.223 ± 0.006 | 0.221 ± 0.004 | 0.217 ± 0.004 | 0.211 ± 0.004 | 0.219 ± 0.005 | 0.215 ± 0.005 | 0.210 ± 0.005 |
| **ROH_100Kb** | 50 | 0.247 ± 0.002 | 0.247 ± 0.005 | 0.242 ± 0.005 | 0.237 ± 0.002 | 0.243 ± 0.007 | 0.239 ± 0.007 | 0.236 ± 0.005 |
| **ROH_100Kb** | 100 | 0.283 ± 0.005 | 0.282 ± 0.006 | 0.279 ± 0.007 | 0.275 ± 0.004 | 0.282 ± 0.007 | 0.278 ± 0.008 | 0.273 ± 0.004 |
| **ROH_500Kb** | 0 | 0.191 ± 0.007 | 0.191 ± 0.007 | 0.191 ± 0.007 | 0.191 ± 0.007 | 0.191 ± 0.007 | 0.191 ± 0.007 | 0.191 ± 0.007 |
| **ROH_500Kb** | 3 | 0.194 ± 0.005 | 0.190 ± 0.008 | 0.184 ± 0.003 | 0.181 ± 0.005 | 0.189 ± 0.007 | 0.181 ± 0.006 | 0.175 ± 0.007 |
| **ROH_500Kb** | 10 | 0.199 ± 0.007 | 0.194 ± 0.005 | 0.192 ± 0.003 | 0.183 ± 0.003 | 0.197 ± 0.005 | 0.187 ± 0.007 | 0.181 ± 0.004 |
| **ROH_500Kb** | 20 | 0.206 ± 0.006 | 0.204 ± 0.004 | 0.201 ± 0.004 | 0.195 ± 0.004 | 0.202 ± 0.005 | 0.197 ± 0.005 | 0.193 ± 0.005 |
| **ROH_500Kb** | 50 | 0.227 ± 0.002 | 0.227 ± 0.005 | 0.223 ± 0.005 | 0.218 ± 0.002 | 0.223 ± 0.007 | 0.219 ± 0.006 | 0.216 ± 0.005 |
| **ROH_500Kb** | 100 | 0.255 ± 0.004 | 0.254 ± 0.006 | 0.252 ± 0.006 | 0.248 ± 0.004 | 0.254 ± 0.006 | 0.250 ± 0.007 | 0.246 ± 0.004 |
| **ROH_1Mb** | 0 | 0.189 ± 0.007 | 0.189 ± 0.007 | 0.189 ± 0.007 | 0.189 ± 0.007 | 0.189 ± 0.007 | 0.189 ± 0.007 | 0.189 ± 0.007 |
| **ROH_1Mb** | 3 | 0.191 ± 0.005 | 0.187 ± 0.007 | 0.181 ± 0.003 | 0.178 ± 0.005 | 0.186 ± 0.007 | 0.178 ± 0.006 | 0.173 ± 0.007 |
| **ROH_1Mb** | 10 | 0.195 ± 0.007 | 0.191 ± 0.005 | 0.188 ± 0.003 | 0.179 ± 0.003 | 0.193 ± 0.005 | 0.184 ± 0.007 | 0.178 ± 0.004 |
| **ROH_1Mb** | 20 | 0.201 ± 0.006 | 0.199 ± 0.004 | 0.196 ± 0.004 | 0.190 ± 0.004 | 0.197 ± 0.005 | 0.192 ± 0.005 | 0.188 ± 0.005 |
| **ROH_1Mb** | 50 | 0.214 ± 0.002 | 0.214 ± 0.005 | 0.210 ± 0.005 | 0.206 ± 0.002 | 0.210 ± 0.006 | 0.207 ± 0.006 | 0.204 ± 0.005 |
| **ROH_1Mb** | 100 | 0.226 ± 0.004 | 0.225 ± 0.006 | 0.223 ± 0.006 | 0.221 ± 0.004 | 0.225 ± 0.006 | 0.222 ± 0.007 | 0.219 ± 0.004 |
| **ROH_10Mb** | 0 | 0.167 ± 0.007 | 0.167 ± 0.007 | 0.167 ± 0.007 | 0.167 ± 0.007 | 0.167 ± 0.007 | 0.167 ± 0.007 | 0.167 ± 0.007 |
| **ROH_10Mb** | 3 | 0.156 ± 0.005 | 0.153 ± 0.006 | 0.149 ± 0.003 | 0.146 ± 0.005 | 0.152 ± 0.006 | 0.145 ± 0.005 | 0.140 ± 0.007 |
| **ROH_10Mb** | 10 | 0.133 ± 0.005 | 0.130 ± 0.004 | 0.128 ± 0.003 | 0.125 ± 0.003 | 0.132 ± 0.005 | 0.127 ± 0.004 | 0.123 ± 0.003 |
| **ROH_10Mb** | 20 | 0.111 ± 0.003 | 0.110 ± 0.003 | 0.110 ± 0.003 | 0.109 ± 0.003 | 0.110 ± 0.003 | 0.109 ± 0.003 | 0.108 ± 0.003 |
| **ROH_10Mb** | 50 | 0.095 ± 0.002 | 0.096 ± 0.003 | 0.094 ± 0.003 | 0.095 ± 0.003 | 0.094 ± 0.003 | 0.094 ± 0.002 | 0.096 ± 0.003 |
| **ROH_10Mb** | 100 | 0.091 ± 0.001 | 0.093 ± 0.003 | 0.092 ± 0.003 | 0.093 ± 0.003 | 0.093 ± 0.003 | 0.093 ± 0.003 | 0.094 ± 0.002 |
| **LoadP_high** | 0 | 0.000189 ± 0.000001 | 0.000189 ± 0.000001 | 0.000189 ± 0.000001 | 0.000189 ± 0.000001 | 0.000189 ± 0.000001 | 0.000189 ± 0.000001 | 0.000189 ± 0.000001 |
| **LoadP_high** | 3 | 0.000188 ± 0.000001 | 0.000188 ± 0.000001 | 0.000189 ± 0.000001 | 0.000190 ± 0.000001 | 0.000187 ± 0.000002 | 0.000187 ± 0.000001 | 0.000186 ± 0.000001 |
| **LoadP_high** | 10 | 0.000184 ± 0.000001 | 0.000184 ± 0.000002 | 0.000184 ± 0.000002 | 0.000185 ± 0.000002 | 0.000183 ± 0.000001 | 0.000184 ± 0.000002 | 0.000184 ± 0.000002 |
| **LoadP_high** | 20 | 0.000179 ± 0.000002 | 0.000181 ± 0.000002 | 0.000180 ± 0.000003 | 0.000182 ± 0.000003 | 0.000179 ± 0.000002 | 0.000180 ± 0.000002 | 0.000178 ± 0.000003 |
| **LoadP_high** | 50 | 0.000166 ± 0.000003 | 0.000168 ± 0.000003 | 0.000167 ± 0.000003 | 0.000168 ± 0.000004 | 0.000167 ± 0.000003 | 0.000168 ± 0.000002 | 0.000168 ± 0.000004 |
| **LoadP_high** | 100 | 0.000150 ± 0.000004 | 0.000150 ± 0.000004 | 0.000150 ± 0.000004 | 0.000150 ± 0.000005 | 0.000150 ± 0.000004 | 0.000153 ± 0.000004 | 0.000151 ± 0.000009 |
| **LoadP_mod** | 0 | 0.00508 ± 0.00001 | 0.00508 ± 0.00001 | 0.00508 ± 0.00001 | 0.00508 ± 0.00001 | 0.00508 ± 0.00001 | 0.00508 ± 0.00001 | 0.00508 ± 0.00001 |
| **LoadP_mod** | 3 | 0.00507 ± 0.00001 | 0.00507 ± 0.00001 | 0.00507 ± 0.00001 | 0.00509 ± 0.00001 | 0.00507 ± 0.00001 | 0.00507 ± 0.00002 | 0.00507 ± 0.00001 |
| **LoadP_mod** | 10 | 0.00503 ± 0.00001 | 0.00504 ± 0.00002 | 0.00504 ± 0.00001 | 0.00505 ± 0.00002 | 0.00503 ± 0.00002 | 0.00504 ± 0.00002 | 0.00504 ± 0.00002 |
| **LoadP_mod** | 20 | 0.00500 ± 0.00002 | 0.00501 ± 0.00002 | 0.00500 ± 0.00001 | 0.00501 ± 0.00002 | 0.00501 ± 0.00002 | 0.00501 ± 0.00002 | 0.00500 ± 0.00002 |
| **LoadP_mod** | 50 | 0.00493 ± 0.00002 | 0.00494 ± 0.00002 | 0.00494 ± 0.00001 | 0.00494 ± 0.00003 | 0.00492 ± 0.00002 | 0.00494 ± 0.00003 | 0.00494 ± 0.00002 |
| **LoadP_mod** | 100 | 0.00484 ± 0.00003 | 0.00486 ± 0.00003 | 0.00485 ± 0.00002 | 0.00483 ± 0.00003 | 0.00484 ± 0.00003 | 0.00485 ± 0.00004 | 0.00486 ± 0.00002 |
| **LoadP_low** | 0 | 0.01348 ± 0.00001 | 0.01348 ± 0.00001 | 0.01348 ± 0.00001 | 0.01348 ± 0.00001 | 0.01348 ± 0.00001 | 0.01348 ± 0.00001 | 0.01348 ± 0.00001 |
| **LoadP_low** | 3 | 0.01347 ± 0.00001 | 0.01348 ± 0.00001 | 0.01349 ± 0.00002 | 0.01353 ± 0.00001 | 0.01347 ± 0.00001 | 0.01347 ± 0.00001 | 0.01348 ± 0.00002 |
| **LoadP_low** | 10 | 0.01343 ± 0.00003 | 0.01346 ± 0.00002 | 0.01347 ± 0.00002 | 0.01349 ± 0.00003 | 0.01345 ± 0.00002 | 0.01345 ± 0.00002 | 0.01347 ± 0.00002 |
| **LoadP_low** | 20 | 0.01340 ± 0.00003 | 0.01344 ± 0.00003 | 0.01344 ± 0.00002 | 0.01345 ± 0.00004 | 0.01344 ± 0.00003 | 0.01343 ± 0.00003 | 0.01344 ± 0.00002 |
| **LoadP_low** | 50 | 0.01333 ± 0.00003 | 0.01336 ± 0.00005 | 0.01336 ± 0.00004 | 0.01339 ± 0.00003 | 0.01337 ± 0.00006 | 0.01337 ± 0.00003 | 0.01338 ± 0.00004 |
| **LoadP_low** | 100 | 0.01326 ± 0.00004 | 0.01329 ± 0.00007 | 0.01328 ± 0.00005 | 0.01329 ± 0.00005 | 0.01327 ± 0.00011 | 0.01328 ± 0.00006 | 0.01330 ± 0.00006 |
| **LoadP_tot** | 0 | 0.01875 ± 0.00002 | 0.01875 ± 0.00002 | 0.01875 ± 0.00002 | 0.01875 ± 0.00002 | 0.01875 ± 0.00002 | 0.01875 ± 0.00002 | 0.01875 ± 0.00002 |
| **LoadP_tot** | 3 | 0.01873 ± 0.00002 | 0.01874 ± 0.00002 | 0.01875 ± 0.00002 | 0.01881 ± 0.00002 | 0.01873 ± 0.00002 | 0.01872 ± 0.00002 | 0.01873 ± 0.00003 |
| **LoadP_tot** | 10 | 0.01865 ± 0.00004 | 0.01869 ± 0.00003 | 0.01869 ± 0.00003 | 0.01872 ± 0.00005 | 0.01867 ± 0.00004 | 0.01868 ± 0.00004 | 0.01869 ± 0.00004 |
| **LoadP_tot** | 20 | 0.01858 ± 0.00005 | 0.01863 ± 0.00005 | 0.01862 ± 0.00003 | 0.01864 ± 0.00005 | 0.01863 ± 0.00005 | 0.01863 ± 0.00004 | 0.01862 ± 0.00003 |
| **LoadP_tot** | 50 | 0.01843 ± 0.00005 | 0.01847 ± 0.00005 | 0.01846 ± 0.00005 | 0.01850 ± 0.00005 | 0.01846 ± 0.00007 | 0.01848 ± 0.00005 | 0.01849 ± 0.00005 |
| **LoadP_tot** | 100 | 0.01825 ± 0.00007 | 0.01830 ± 0.00009 | 0.01828 ± 0.00006 | 0.01827 ± 0.00007 | 0.01826 ± 0.00013 | 0.01829 ± 0.00008 | 0.01831 ± 0.00008 |
| **LoadR_high** | 0 | 0.584 ± 0.006 | 0.584 ± 0.006 | 0.584 ± 0.006 | 0.584 ± 0.006 | 0.584 ± 0.006 | 0.584 ± 0.006 | 0.584 ± 0.006 |
| **LoadR_high** | 3 | 0.576 ± 0.004 | 0.571 ± 0.006 | 0.574 ± 0.006 | 0.577 ± 0.007 | 0.578 ± 0.010 | 0.577 ± 0.007 | 0.578 ± 0.008 |
| **LoadR_high** | 10 | 0.562 ± 0.004 | 0.563 ± 0.010 | 0.567 ± 0.008 | 0.557 ± 0.009 | 0.569 ± 0.010 | 0.569 ± 0.009 | 0.569 ± 0.009 |
| **LoadR_high** | 20 | 0.560 ± 0.010 | 0.555 ± 0.010 | 0.560 ± 0.014 | 0.560 ± 0.011 | 0.559 ± 0.011 | 0.564 ± 0.012 | 0.562 ± 0.009 |
| **LoadR_high** | 50 | 0.536 ± 0.008 | 0.538 ± 0.014 | 0.531 ± 0.015 | 0.530 ± 0.012 | 0.542 ± 0.017 | 0.540 ± 0.012 | 0.544 ± 0.013 |
| **LoadR_high** | 100 | 0.517 ± 0.016 | 0.515 ± 0.018 | 0.507 ± 0.025 | 0.511 ± 0.018 | 0.518 ± 0.021 | 0.512 ± 0.024 | 0.518 ± 0.018 |
| **LoadR_mod** | 0 | 0.627 ± 0.004 | 0.627 ± 0.004 | 0.627 ± 0.004 | 0.627 ± 0.004 | 0.627 ± 0.004 | 0.627 ± 0.004 | 0.627 ± 0.004 |
| **LoadR_mod** | 3 | 0.625 ± 0.004 | 0.622 ± 0.003 | 0.624 ± 0.003 | 0.625 ± 0.005 | 0.629 ± 0.004 | 0.631 ± 0.004 | 0.637 ± 0.008 |
| **LoadR_mod** | 10 | 0.623 ± 0.003 | 0.618 ± 0.005 | 0.618 ± 0.003 | 0.613 ± 0.004 | 0.623 ± 0.004 | 0.623 ± 0.004 | 0.625 ± 0.004 |
| **LoadR_mod** | 20 | 0.622 ± 0.003 | 0.616 ± 0.004 | 0.618 ± 0.004 | 0.615 ± 0.006 | 0.622 ± 0.003 | 0.622 ± 0.005 | 0.624 ± 0.004 |
| **LoadR_mod** | 50 | 0.624 ± 0.004 | 0.619 ± 0.006 | 0.620 ± 0.005 | 0.617 ± 0.006 | 0.623 ± 0.004 | 0.621 ± 0.005 | 0.627 ± 0.006 |
| **LoadR_mod** | 100 | 0.632 ± 0.005 | 0.627 ± 0.007 | 0.629 ± 0.008 | 0.626 ± 0.007 | 0.631 ± 0.007 | 0.628 ± 0.004 | 0.634 ± 0.008 |
| **LoadR_low** | 0 | 0.636 ± 0.004 | 0.636 ± 0.004 | 0.636 ± 0.004 | 0.636 ± 0.004 | 0.636 ± 0.004 | 0.636 ± 0.004 | 0.636 ± 0.004 |
| **LoadR_low** | 3 | 0.634 ± 0.004 | 0.632 ± 0.003 | 0.632 ± 0.003 | 0.633 ± 0.005 | 0.637 ± 0.004 | 0.639 ± 0.004 | 0.645 ± 0.007 |
| **LoadR_low** | 10 | 0.631 ± 0.003 | 0.628 ± 0.005 | 0.627 ± 0.003 | 0.623 ± 0.005 | 0.632 ± 0.004 | 0.630 ± 0.005 | 0.632 ± 0.003 |
| **LoadR_low** | 20 | 0.630 ± 0.003 | 0.627 ± 0.004 | 0.627 ± 0.004 | 0.623 ± 0.005 | 0.632 ± 0.004 | 0.629 ± 0.005 | 0.632 ± 0.004 |
| **LoadR_low** | 50 | 0.632 ± 0.005 | 0.629 ± 0.006 | 0.628 ± 0.005 | 0.626 ± 0.005 | 0.632 ± 0.005 | 0.630 ± 0.004 | 0.636 ± 0.006 |
| **LoadR_low** | 100 | 0.639 ± 0.006 | 0.636 ± 0.007 | 0.637 ± 0.006 | 0.634 ± 0.005 | 0.640 ± 0.007 | 0.638 ± 0.005 | 0.644 ± 0.007 |
| **LoadR_tot** | 0 | 0.633 ± 0.004 | 0.633 ± 0.004 | 0.633 ± 0.004 | 0.633 ± 0.004 | 0.633 ± 0.004 | 0.633 ± 0.004 | 0.633 ± 0.004 |
| **LoadR_tot** | 3 | 0.631 ± 0.004 | 0.629 ± 0.003 | 0.629 ± 0.002 | 0.630 ± 0.005 | 0.634 ± 0.004 | 0.636 ± 0.004 | 0.643 ± 0.007 |
| **LoadR_tot** | 10 | 0.629 ± 0.003 | 0.624 ± 0.005 | 0.624 ± 0.003 | 0.619 ± 0.005 | 0.629 ± 0.004 | 0.627 ± 0.004 | 0.630 ± 0.003 |
| **LoadR_tot** | 20 | 0.627 ± 0.003 | 0.623 ± 0.004 | 0.624 ± 0.004 | 0.620 ± 0.005 | 0.628 ± 0.004 | 0.627 ± 0.005 | 0.629 ± 0.004 |
| **LoadR_tot** | 50 | 0.629 ± 0.005 | 0.625 ± 0.006 | 0.625 ± 0.005 | 0.622 ± 0.005 | 0.629 ± 0.005 | 0.627 ± 0.004 | 0.633 ± 0.006 |
| **LoadR_tot** | 100 | 0.636 ± 0.005 | 0.633 ± 0.007 | 0.634 ± 0.007 | 0.631 ± 0.005 | 0.637 ± 0.007 | 0.634 ± 0.004 | 0.640 ± 0.007 |
| **LoadP_high_A** | 0 | 0.000189 ± 0.000001 | 0.000189 ± 0.000001 | 0.000189 ± 0.000001 | 0.000189 ± 0.000001 | 0.000189 ± 0.000001 | 0.000189 ± 0.000001 | 0.000189 ± 0.000001 |
| **LoadP_high_A** | 3 | 0.000188 ± 0.000001 | 0.000188 ± 0.000001 | 0.000189 ± 0.000001 | 0.000190 ± 0.000001 | 0.000187 ± 0.000002 | 0.000187 ± 0.000001 | 0.000187 ± 0.000001 |
| **LoadP_high_A** | 10 | 0.000184 ± 0.000001 | 0.000184 ± 0.000002 | 0.000184 ± 0.000002 | 0.000185 ± 0.000002 | 0.000183 ± 0.000001 | 0.000184 ± 0.000002 | 0.000184 ± 0.000002 |
| **LoadP_high_A** | 20 | 0.000179 ± 0.000002 | 0.000181 ± 0.000002 | 0.000181 ± 0.000003 | 0.000182 ± 0.000003 | 0.000179 ± 0.000002 | 0.000180 ± 0.000002 | 0.000179 ± 0.000003 |
| **LoadP_high_A** | 50 | 0.000166 ± 0.000003 | 0.000168 ± 0.000003 | 0.000167 ± 0.000003 | 0.000168 ± 0.000004 | 0.000167 ± 0.000003 | 0.000168 ± 0.000002 | 0.000168 ± 0.000004 |
| **LoadP_high_A** | 100 | 0.000150 ± 0.000004 | 0.000150 ± 0.000004 | 0.000150 ± 0.000004 | 0.000151 ± 0.000005 | 0.000150 ± 0.000004 | 0.000153 ± 0.000004 | 0.000151 ± 0.000009 |
| **LoadP_mod_A** | 0 | 0.00509 ± 0.00001 | 0.00509 ± 0.00001 | 0.00509 ± 0.00001 | 0.00509 ± 0.00001 | 0.00509 ± 0.00001 | 0.00509 ± 0.00001 | 0.00509 ± 0.00001 |
| **LoadP_mod_A** | 3 | 0.00507 ± 0.00001 | 0.00508 ± 0.00001 | 0.00508 ± 0.00001 | 0.00509 ± 0.00001 | 0.00507 ± 0.00001 | 0.00507 ± 0.00002 | 0.00507 ± 0.00001 |
| **LoadP_mod_A** | 10 | 0.00504 ± 0.00001 | 0.00505 ± 0.00002 | 0.00504 ± 0.00001 | 0.00505 ± 0.00002 | 0.00504 ± 0.00002 | 0.00505 ± 0.00002 | 0.00504 ± 0.00002 |
| **LoadP_mod_A** | 20 | 0.00500 ± 0.00002 | 0.00502 ± 0.00002 | 0.00501 ± 0.00001 | 0.00501 ± 0.00002 | 0.00501 ± 0.00002 | 0.00502 ± 0.00002 | 0.00501 ± 0.00002 |
| **LoadP_mod_A** | 50 | 0.00493 ± 0.00002 | 0.00494 ± 0.00002 | 0.00494 ± 0.00001 | 0.00494 ± 0.00003 | 0.00493 ± 0.00002 | 0.00494 ± 0.00003 | 0.00494 ± 0.00002 |
| **LoadP_mod_A** | 100 | 0.00485 ± 0.00003 | 0.00486 ± 0.00003 | 0.00486 ± 0.00002 | 0.00484 ± 0.00003 | 0.00484 ± 0.00003 | 0.00485 ± 0.00004 | 0.00486 ± 0.00002 |
| **LoadP_low_A** | 0 | 0.01349 ± 0.00001 | 0.01349 ± 0.00001 | 0.01349 ± 0.00001 | 0.01349 ± 0.00001 | 0.01349 ± 0.00001 | 0.01349 ± 0.00001 | 0.01349 ± 0.00001 |
| **LoadP_low_A** | 3 | 0.01348 ± 0.00001 | 0.01349 ± 0.00001 | 0.01350 ± 0.00002 | 0.01354 ± 0.00001 | 0.01348 ± 0.00001 | 0.01348 ± 0.00001 | 0.01349 ± 0.00002 |
| **LoadP_low_A** | 10 | 0.01344 ± 0.00003 | 0.01347 ± 0.00002 | 0.01348 ± 0.00002 | 0.01350 ± 0.00003 | 0.01346 ± 0.00002 | 0.01346 ± 0.00002 | 0.01348 ± 0.00002 |
| **LoadP_low_A** | 20 | 0.01341 ± 0.00003 | 0.01345 ± 0.00003 | 0.01345 ± 0.00002 | 0.01346 ± 0.00004 | 0.01345 ± 0.00003 | 0.01344 ± 0.00003 | 0.01345 ± 0.00002 |
| **LoadP_low_A** | 50 | 0.01334 ± 0.00003 | 0.01337 ± 0.00005 | 0.01337 ± 0.00004 | 0.01340 ± 0.00003 | 0.01338 ± 0.00006 | 0.01338 ± 0.00003 | 0.01339 ± 0.00004 |
| **LoadP_low_A** | 100 | 0.01327 ± 0.00004 | 0.01330 ± 0.00007 | 0.01329 ± 0.00005 | 0.01330 ± 0.00005 | 0.01328 ± 0.00011 | 0.01329 ± 0.00006 | 0.01331 ± 0.00006 |
| **LoadP_tot_A** | 0 | 0.01877 ± 0.00002 | 0.01877 ± 0.00002 | 0.01877 ± 0.00002 | 0.01877 ± 0.00002 | 0.01877 ± 0.00002 | 0.01877 ± 0.00002 | 0.01877 ± 0.00002 |
| **LoadP_tot_A** | 3 | 0.01874 ± 0.00002 | 0.01876 ± 0.00002 | 0.01877 ± 0.00002 | 0.01882 ± 0.00002 | 0.01874 ± 0.00002 | 0.01874 ± 0.00002 | 0.01875 ± 0.00003 |
| **LoadP_tot_A** | 10 | 0.01867 ± 0.00004 | 0.01870 ± 0.00003 | 0.01870 ± 0.00003 | 0.01874 ± 0.00005 | 0.01868 ± 0.00004 | 0.01869 ± 0.00004 | 0.01870 ± 0.00004 |
| **LoadP_tot_A** | 20 | 0.01859 ± 0.00005 | 0.01864 ± 0.00005 | 0.01864 ± 0.00003 | 0.01866 ± 0.00005 | 0.01864 ± 0.00005 | 0.01864 ± 0.00004 | 0.01863 ± 0.00003 |
| **LoadP_tot_A** | 50 | 0.01844 ± 0.00005 | 0.01848 ± 0.00005 | 0.01848 ± 0.00005 | 0.01851 ± 0.00005 | 0.01847 ± 0.00007 | 0.01850 ± 0.00005 | 0.01850 ± 0.00005 |
| **LoadP_tot_A** | 100 | 0.01826 ± 0.00007 | 0.01831 ± 0.00009 | 0.01829 ± 0.00006 | 0.01829 ± 0.00007 | 0.01828 ± 0.00013 | 0.01830 ± 0.00008 | 0.01832 ± 0.00008 |
| **LoadR_high_A** | 0 | 0.584 ± 0.006 | 0.584 ± 0.006 | 0.584 ± 0.006 | 0.584 ± 0.006 | 0.584 ± 0.006 | 0.584 ± 0.006 | 0.584 ± 0.006 |
| **LoadR_high_A** | 3 | 0.576 ± 0.004 | 0.571 ± 0.006 | 0.574 ± 0.006 | 0.577 ± 0.007 | 0.578 ± 0.010 | 0.577 ± 0.007 | 0.578 ± 0.008 |
| **LoadR_high_A** | 10 | 0.562 ± 0.004 | 0.563 ± 0.010 | 0.567 ± 0.008 | 0.557 ± 0.009 | 0.569 ± 0.010 | 0.569 ± 0.009 | 0.569 ± 0.009 |
| **LoadR_high_A** | 20 | 0.560 ± 0.010 | 0.555 ± 0.010 | 0.560 ± 0.014 | 0.560 ± 0.011 | 0.559 ± 0.011 | 0.564 ± 0.012 | 0.562 ± 0.009 |
| **LoadR_high_A** | 50 | 0.536 ± 0.008 | 0.538 ± 0.014 | 0.531 ± 0.015 | 0.530 ± 0.012 | 0.542 ± 0.017 | 0.540 ± 0.012 | 0.544 ± 0.013 |
| **LoadR_high_A** | 100 | 0.517 ± 0.016 | 0.515 ± 0.018 | 0.507 ± 0.025 | 0.511 ± 0.018 | 0.518 ± 0.021 | 0.512 ± 0.024 | 0.518 ± 0.018 |
| **LoadR_mod_A** | 0 | 0.627 ± 0.004 | 0.627 ± 0.004 | 0.627 ± 0.004 | 0.627 ± 0.004 | 0.627 ± 0.004 | 0.627 ± 0.004 | 0.627 ± 0.004 |
| **LoadR_mod_A** | 3 | 0.625 ± 0.004 | 0.622 ± 0.003 | 0.624 ± 0.003 | 0.625 ± 0.005 | 0.629 ± 0.004 | 0.631 ± 0.004 | 0.637 ± 0.008 |
| **LoadR_mod_A** | 10 | 0.623 ± 0.003 | 0.618 ± 0.005 | 0.618 ± 0.003 | 0.613 ± 0.004 | 0.623 ± 0.004 | 0.623 ± 0.004 | 0.625 ± 0.004 |
| **LoadR_mod_A** | 20 | 0.622 ± 0.003 | 0.616 ± 0.004 | 0.618 ± 0.004 | 0.615 ± 0.006 | 0.622 ± 0.003 | 0.622 ± 0.005 | 0.624 ± 0.004 |
| **LoadR_mod_A** | 50 | 0.624 ± 0.004 | 0.619 ± 0.006 | 0.620 ± 0.005 | 0.617 ± 0.006 | 0.623 ± 0.004 | 0.621 ± 0.005 | 0.627 ± 0.006 |
| **LoadR_mod_A** | 100 | 0.632 ± 0.005 | 0.627 ± 0.007 | 0.629 ± 0.008 | 0.626 ± 0.007 | 0.631 ± 0.007 | 0.628 ± 0.004 | 0.634 ± 0.008 |
| **LoadR_low_A** | 0 | 0.636 ± 0.004 | 0.636 ± 0.004 | 0.636 ± 0.004 | 0.636 ± 0.004 | 0.636 ± 0.004 | 0.636 ± 0.004 | 0.636 ± 0.004 |
| **LoadR_low_A** | 3 | 0.634 ± 0.004 | 0.632 ± 0.003 | 0.632 ± 0.003 | 0.633 ± 0.005 | 0.637 ± 0.004 | 0.639 ± 0.004 | 0.645 ± 0.007 |
| **LoadR_low_A** | 10 | 0.631 ± 0.003 | 0.628 ± 0.005 | 0.627 ± 0.003 | 0.623 ± 0.005 | 0.632 ± 0.004 | 0.630 ± 0.005 | 0.632 ± 0.003 |
| **LoadR_low_A** | 20 | 0.630 ± 0.003 | 0.627 ± 0.004 | 0.627 ± 0.004 | 0.623 ± 0.005 | 0.632 ± 0.004 | 0.629 ± 0.005 | 0.632 ± 0.004 |
| **LoadR_low_A** | 50 | 0.632 ± 0.005 | 0.629 ± 0.006 | 0.628 ± 0.005 | 0.626 ± 0.005 | 0.632 ± 0.005 | 0.630 ± 0.004 | 0.636 ± 0.006 |
| **LoadR_low_A** | 100 | 0.639 ± 0.006 | 0.636 ± 0.007 | 0.637 ± 0.006 | 0.634 ± 0.005 | 0.640 ± 0.007 | 0.638 ± 0.005 | 0.644 ± 0.007 |
| **LoadR_tot_A** | 0 | 0.633 ± 0.004 | 0.633 ± 0.004 | 0.633 ± 0.004 | 0.633 ± 0.004 | 0.633 ± 0.004 | 0.633 ± 0.004 | 0.633 ± 0.004 |
| **LoadR_tot_A** | 3 | 0.631 ± 0.004 | 0.629 ± 0.003 | 0.629 ± 0.002 | 0.630 ± 0.005 | 0.634 ± 0.004 | 0.636 ± 0.004 | 0.643 ± 0.007 |
| **LoadR_tot_A** | 10 | 0.629 ± 0.003 | 0.624 ± 0.005 | 0.624 ± 0.003 | 0.619 ± 0.005 | 0.629 ± 0.004 | 0.627 ± 0.004 | 0.630 ± 0.003 |
| **LoadR_tot_A** | 20 | 0.627 ± 0.003 | 0.623 ± 0.004 | 0.624 ± 0.004 | 0.620 ± 0.005 | 0.628 ± 0.004 | 0.627 ± 0.005 | 0.629 ± 0.004 |
| **LoadR_tot_A** | 50 | 0.629 ± 0.005 | 0.625 ± 0.006 | 0.625 ± 0.005 | 0.622 ± 0.005 | 0.629 ± 0.005 | 0.627 ± 0.004 | 0.633 ± 0.006 |
| **LoadR_tot_A** | 100 | 0.636 ± 0.005 | 0.633 ± 0.007 | 0.634 ± 0.007 | 0.631 ± 0.005 | 0.637 ± 0.007 | 0.634 ± 0.004 | 0.640 ± 0.007 |
| **Ho_w_allSV** | 0 | 0.076 ± 0.002 | 0.076 ± 0.002 | 0.076 ± 0.002 | 0.076 ± 0.002 | 0.076 ± 0.002 | 0.076 ± 0.002 | 0.076 ± 0.002 |
| **Ho_w_allSV** | 3 | 0.075 ± 0.001 | 0.078 ± 0.002 | 0.084 ± 0.004 | 0.090 ± 0.004 | 0.075 ± 0.001 | 0.075 ± 0.001 | 0.074 ± 0.001 |
| **Ho_w_allSV** | 10 | 0.074 ± 0.001 | 0.076 ± 0.002 | 0.080 ± 0.002 | 0.086 ± 0.003 | 0.073 ± 0.001 | 0.074 ± 0.001 | 0.074 ± 0.001 |
| **Ho_w_allSV** | 20 | 0.073 ± 0.002 | 0.074 ± 0.002 | 0.079 ± 0.002 | 0.082 ± 0.003 | 0.073 ± 0.001 | 0.073 ± 0.002 | 0.072 ± 0.001 |
| **Ho_w_allSV** | 50 | 0.070 ± 0.001 | 0.071 ± 0.002 | 0.075 ± 0.002 | 0.079 ± 0.003 | 0.070 ± 0.002 | 0.069 ± 0.002 | 0.069 ± 0.002 |
| **Ho_w_allSV** | 100 | 0.066 ± 0.002 | 0.067 ± 0.002 | 0.071 ± 0.002 | 0.074 ± 0.003 | 0.065 ± 0.002 | 0.065 ± 0.002 | 0.066 ± 0.002 |
| **Ho_w_outlierSV** | 0 | 0.281 ± 0.003 | 0.281 ± 0.003 | 0.281 ± 0.003 | 0.281 ± 0.003 | 0.281 ± 0.003 | 0.281 ± 0.003 | 0.281 ± 0.003 |
| **Ho_w_outlierSV** | 3 | 0.279 ± 0.005 | 0.280 ± 0.004 | 0.281 ± 0.006 | 0.278 ± 0.007 | 0.282 ± 0.006 | 0.281 ± 0.005 | 0.281 ± 0.008 |
| **Ho_w_outlierSV** | 10 | 0.276 ± 0.007 | 0.278 ± 0.005 | 0.282 ± 0.006 | 0.281 ± 0.007 | 0.277 ± 0.005 | 0.276 ± 0.004 | 0.276 ± 0.008 |
| **Ho_w_outlierSV** | 20 | 0.277 ± 0.006 | 0.273 ± 0.007 | 0.278 ± 0.008 | 0.275 ± 0.006 | 0.272 ± 0.004 | 0.269 ± 0.010 | 0.271 ± 0.007 |
| **Ho_w_outlierSV** | 50 | 0.268 ± 0.011 | 0.267 ± 0.013 | 0.268 ± 0.008 | 0.266 ± 0.009 | 0.264 ± 0.010 | 0.261 ± 0.015 | 0.264 ± 0.007 |
| **Ho_w_outlierSV** | 100 | 0.260 ± 0.010 | 0.257 ± 0.011 | 0.257 ± 0.013 | 0.254 ± 0.014 | 0.248 ± 0.012 | 0.249 ± 0.017 | 0.247 ± 0.012 |
| **mean_age** | 0 | 0.209 ± 0.004 | 0.209 ± 0.004 | 0.209 ± 0.004 | 0.209 ± 0.004 | 0.209 ± 0.004 | 0.209 ± 0.004 | 0.209 ± 0.004 |
| **mean_age** | 3 | 0.343 ± 0.030 | 0.359 ± 0.027 | 0.404 ± 0.034 | 0.409 ± 0.037 | 0.360 ± 0.053 | 0.400 ± 0.032 | 0.406 ± 0.029 |
| **mean_age** | 10 | 0.357 ± 0.035 | 0.365 ± 0.027 | 0.377 ± 0.031 | 0.350 ± 0.021 | 0.351 ± 0.028 | 0.372 ± 0.038 | 0.372 ± 0.042 |
| **mean_age** | 20 | 0.360 ± 0.026 | 0.354 ± 0.030 | 0.358 ± 0.023 | 0.324 ± 0.018 | 0.356 ± 0.021 | 0.355 ± 0.040 | 0.353 ± 0.026 |
| **mean_age** | 50 | 0.348 ± 0.021 | 0.362 ± 0.031 | 0.358 ± 0.023 | 0.360 ± 0.032 | 0.369 ± 0.022 | 0.352 ± 0.022 | 0.333 ± 0.024 |
| **mean_age** | 100 | 0.365 ± 0.034 | 0.363 ± 0.020 | 0.365 ± 0.027 | 0.359 ± 0.029 | 0.350 ± 0.025 | 0.358 ± 0.025 | 0.353 ± 0.022 |
| **migrant_prop_genomewide** | 3 | NA | 0.028 ± 0.008 | 0.062 ± 0.015 | 0.112 ± 0.024 | 0.036 ± 0.009 | 0.073 ± 0.009 | 0.135 ± 0.018 |
| **migrant_prop_genomewide** | 10 | NA | 0.017 ± 0.008 | 0.039 ± 0.011 | 0.071 ± 0.021 | 0.021 ± 0.007 | 0.045 ± 0.007 | 0.086 ± 0.013 |
| **migrant_prop_genomewide** | 20 | NA | 0.015 ± 0.007 | 0.038 ± 0.010 | 0.065 ± 0.020 | 0.020 ± 0.008 | 0.043 ± 0.010 | 0.081 ± 0.016 |
| **migrant_prop_genomewide** | 50 | NA | 0.013 ± 0.006 | 0.036 ± 0.010 | 0.063 ± 0.018 | 0.019 ± 0.008 | 0.042 ± 0.009 | 0.076 ± 0.015 |
| **migrant_prop_genomewide** | 100 | NA | 0.014 ± 0.006 | 0.035 ± 0.011 | 0.060 ± 0.018 | 0.019 ± 0.008 | 0.039 ± 0.008 | 0.075 ± 0.016 |
| **migrant_prop_empirical** | 3 | NA | 0.028 ± 0.008 | 0.062 ± 0.015 | 0.112 ± 0.024 | 0.036 ± 0.009 | 0.073 ± 0.009 | 0.135 ± 0.018 |
| **migrant_prop_empirical** | 10 | NA | 0.017 ± 0.008 | 0.039 ± 0.011 | 0.070 ± 0.020 | 0.021 ± 0.007 | 0.045 ± 0.007 | 0.085 ± 0.013 |
| **migrant_prop_empirical** | 20 | NA | 0.015 ± 0.007 | 0.038 ± 0.010 | 0.065 ± 0.020 | 0.020 ± 0.008 | 0.043 ± 0.010 | 0.081 ± 0.017 |
| **migrant_prop_empirical** | 50 | NA | 0.013 ± 0.006 | 0.036 ± 0.010 | 0.062 ± 0.017 | 0.019 ± 0.008 | 0.042 ± 0.010 | 0.076 ± 0.016 |
| **migrant_prop_empirical** | 100 | NA | 0.013 ± 0.006 | 0.035 ± 0.011 | 0.059 ± 0.018 | 0.018 ± 0.008 | 0.039 ± 0.010 | 0.074 ± 0.017 |
| **migrant_prop_adaptive** | 3 | NA | 0.028 ± 0.008 | 0.062 ± 0.015 | 0.112 ± 0.024 | 0.036 ± 0.009 | 0.073 ± 0.009 | 0.135 ± 0.018 |
| **migrant_prop_adaptive** | 10 | NA | 0.017 ± 0.008 | 0.038 ± 0.011 | 0.069 ± 0.020 | 0.021 ± 0.007 | 0.045 ± 0.007 | 0.086 ± 0.014 |
| **migrant_prop_adaptive** | 20 | NA | 0.015 ± 0.007 | 0.037 ± 0.010 | 0.064 ± 0.020 | 0.021 ± 0.008 | 0.042 ± 0.011 | 0.081 ± 0.016 |
| **migrant_prop_adaptive** | 50 | NA | 0.013 ± 0.006 | 0.035 ± 0.010 | 0.060 ± 0.017 | 0.020 ± 0.009 | 0.042 ± 0.011 | 0.076 ± 0.015 |
| **migrant_prop_adaptive** | 100 | NA | 0.012 ± 0.006 | 0.034 ± 0.010 | 0.056 ± 0.016 | 0.020 ± 0.010 | 0.040 ± 0.011 | 0.075 ± 0.016 |

| Donor population | Number of birds | Number of events | Relative fitness (deleterious load component) | Relative fitness (local adaptation component) | Relattive fitness (total) | Outlier allele frequency difference (original genotypes) | Outlier allele frequency difference (assigned genotypes) |
| --- | ---: | ---: | --- | --- | --- | --- | --- |
| NM | 50 | 30 | 0.877 ± 0.006 | 0.654 ± 0.002 | 0.574 ± 0.004 | NA | NA |
| NM | 100 | 30 | 0.875 ± 0.004 | 0.654 ± 0.001 | 0.572 ± 0.003 | NA | NA |
| NM | 200 | 30 | 0.876 ± 0.003 | 0.654 ± 0.001 | 0.573 ± 0.002 | NA | NA |
| NM | All | 90 | 0.876 ± 0.005 | 0.654 ± 0.002 | 0.573 ± 0.003 | NA | NA |
| SE MX | 50 | 30 | 0.633 ± 0.006 | 1.000 ± 0.002 | 0.633 ± 0.007 | 0.294 ± 0.001 | 0.029 ± 0.001 |
| SE MX | 100 | 30 | 0.633 ± 0.004 | 1.001 ± 0.002 | 0.633 ± 0.005 | 0.294 ± 0.001 | 0.020 ± 0.001 |
| SE MX | 200 | 30 | 0.634 ± 0.003 | 1.000 ± 0.002 | 0.634 ± 0.004 | 0.293 ± 0.001 | 0.014 ± 0.001 |
| SE MX | All | 90 | 0.633 ± 0.005 | 1.000 ± 0.002 | 0.633 ± 0.005 | 0.294 ± 0.001 | 0.021 ± 0.006 |